\RequirePackage{fix-cm}
\documentclass[aop,preprint]{imsart}

\RequirePackage{amsthm,amsmath,amsfonts,amssymb}
\RequirePackage[numbers]{natbib}
\RequirePackage[colorlinks,citecolor=blue,urlcolor=blue]{hyperref}
\RequirePackage{graphicx,booktabs,array,needspace}
\RequirePackage{mathtools,tabularx,tikz}
\RequirePackage{microtype}
\usetikzlibrary{calc,arrows.meta,positioning,patterns,decorations.pathreplacing,fit,shapes.geometric}

\startlocaldefs
\numberwithin{equation}{section}
\theoremstyle{plain}
\newtheorem{theorem}{Theorem}[section]
\newtheorem{proposition}[theorem]{Proposition}

\newtheorem{routelemma}{Lemma}[theorem]

\newtheorem{corollary}[theorem]{Corollary}
\theoremstyle{definition}

\newtheorem*{sourcefact}{Theorem}
\newtheorem*{comparisonrule}{Proposition}

\renewcommand{\theenumi}{\roman{enumi}}

\newcommand{\bits}{\log_2}
\providecommand{\dd}{\mathrm d}

\providecommand{\Rk}{\operatorname{rank}}

\newcolumntype{Y}{>{\raggedright\arraybackslash}X}
\newcolumntype{L}[1]{>{\raggedright\arraybackslash}p{#1}}
\renewcommand{\arraystretch}{1.16}
\DeclareFontShape{T1}{ptm}{m}{scit}{<->ssub*ptm/m/sc}{}
\makeatletter
\newcommand{\boxnote}[2]{\par\smallskip\needspace{3\baselineskip}\noindent\textit{#1\@addpunct{.}}\enspace #2\par\smallskip}
\newcommand{\firstreading}[1]{%
  \par\addvspace{6pt}\noindent
  {\color{teal}\vrule width 1.15pt}\hspace{7pt}%
  \begin{minipage}{\dimexpr\linewidth-8.2pt\relax}
    \small\noindent\textbf{\color{teal}A first reading.}\enspace\ignorespaces#1\par
  \end{minipage}\par\addvspace{6pt}}

\newenvironment{comparison}[2]{%
  \par\addvspace{\medskipamount}\noindent\begin{minipage}{\linewidth}%
  \def\@captype{table}\centering\caption{#1}\label{tab:#2}\par\nobreak\smallskip
}{\end{minipage}\par\addvspace{\medskipamount}}
\let\imsHeadingDot\setaftersec@dot
\def\setaftersec@dot#1{\imsHeadingDot{#1}%
  \if@autosecdot\ifdim\wd0>0pt\def\aftersec@dot{\@addpunct{.}}\fi\fi}
\newcommand{\figcaplabel}[2]{\par\nobreak\begingroup\def\@captype{figure}\caption{#2}\label{#1}\par\endgroup}
\newcommand{\figcap}[1]{\par\nobreak\begingroup\def\@captype{figure}\caption{#1}\par\endgroup}
\makeatother
\definecolor{ink}{HTML}{162A36}
\definecolor{navy}{HTML}{102E42}
\definecolor{teal}{HTML}{006961}
\definecolor{aqua}{HTML}{92D7C9}
\definecolor{pale}{HTML}{ECF6F3}
\definecolor{mist}{HTML}{F0F4F7}
\definecolor{rust}{HTML}{9C4528}
\definecolor{linec}{HTML}{A5BABB}
\definecolor{muted}{HTML}{405762}
\definecolor{gold}{HTML}{C98939}
\colorlet{slate}{muted}\colorlet{bluegray}{muted}
\tikzset{site/.style={circle,fill=ink,minimum size=5.4pt,inner sep=0pt},wire/.style={draw=teal,line width=1.4pt},ar/.style={-{Stealth[length=2.2mm]},thick,draw=teal},lbl/.style={font=\small\sffamily,align=center,text=ink},block/.style={rounded corners=2pt,fill=pale,inner sep=6pt,align=center,font=\small\sffamily,text=ink}}
\hypersetup{bookmarksdepth=2}
\endlocaldefs

\begin{document}
\begin{frontmatter}
\pdfsubject{Tensor restriction, Diophantine approximation, statistical information and learning}
\title{Arithmetic Tensor Geometry\\and the Cost of Sharing Information}
\pdftitle{Arithmetic Tensor Geometry and the Cost of Sharing Information}
\runtitle{The cost of sharing information}
\runauthor{P. Feng}
\begin{aug}
\author[A]{\fnms{Pengbin}~\snm{Feng}\ead[label=e1]{pengbinf@alumni.usc.edu}}
\address[A]{University of Southern California\printead[presep={,\ }]{e1}}
\end{aug}
\begin{abstract}
At the corners of a unit equilateral triangle, three people share information over pairwise wires. Sharing one bit among all three takes two bits of wire capacity. For long strings the cost per bit approaches half the perimeter, $3/2$.

In OpenAI's arithmetic tensor geometry, local linear maps cannot raise a tensor's price. Matrix multiplication reverses the task, turning one common label into three independent edge labels. Comparing size and divisibility links rounding and wraparound to the proposed proofs of $abc$, the extended Riemann hypothesis and Schanuel's conjecture.

For memory retrieval with two fixed input pairings, suppose the ratio of fractional to integer bits stays bounded. A determinant shows that the best relative error tends to one when the width exponents satisfy $\rho+\sigma<2$. We compare prices on a rectangle and take tensor powers to extend this limit to $\rho^2+\sigma^2<4$, even at fixed precision and where every coordinate rank test can pass. Known constructions give exact recovery on the arc.

Averaging over paths leads to the heat equation and back to the shared bit. As its odds vary, the gap above a tangent to the price curve is proportional to the excess expected log loss from using the wrong odds.
\end{abstract}
\end{frontmatter}
\makeatletter
\safe@footnotetext{\textit{Acknowledgments.} The theoretical analysis and mathematical verification in this article were carried out with the help of GPT-6.3~Astra~Ultra. Generative AI also assisted with drafting and revising the text.}
\makeatother

\setcounter{tocdepth}{1}
\newcommand{\readinggroup}[4]{%
  \pdfbookmark[0]{#1. #2}{reading-#1}%
  \addtocontents{toc}{\protect\contentsgroup{#1}{#2}{#3}{#4}}%
  \par\addvspace{8pt}\noindent\hbox to\linewidth{%
    \textcolor{teal}{\small\bfseries #1\enspace #2}\enspace
    \color{linec}\leaders\hrule height 2.8pt depth -2.45pt\hfill}\par\nobreak}
\makeatletter
\begingroup
\hypersetup{linktoc=all,linkcolor=ink}
\par\vspace{-2pt}
\noindent\hbox to\linewidth{\hfil\textsc{Contents}\hfil}\par
\fontsize{9.2}{10.4}\selectfont\parindent=0pt\parskip=0pt
\newcommand{\contentsgroup}[4]{%
  \par\vskip 2.4pt{\color{linec}\hrule height .35pt}\vskip 2.4pt
  \noindent\rlap{\smash{\vtop{\hsize=119pt
    \hbox{\color{teal}\bfseries \if\relax\detokenize{#1}\relax\else#1\enspace\fi#2}%
    \hbox{\color{muted}\itshape #3}%
    \hbox{\color{muted}\itshape #4}}}}\ignorespaces}
\def\numberline#1{\makebox[15pt][l]{\color{muted}#1}}
\def\l@section#1#2{\noindent\hspace*{121pt}#1\hfill\hbox{#2}\par}
\@starttoc{toc}
\endgroup
\makeatother
\clearpage

\readinggroup{I}{Tensor geometry}{What does it cost to share}{one bit among three sites?}
\nocite{A01,A02,A03,A04,A05,A06}
\section{Sharing a bit}\label{sec:start}

Alice, Bob and Carol want to share a bit. They could agree in advance to write down zero, but then they would already know the answer. A shared bit must leave two possibilities open. Of the eight triples they might write down, we want to keep exactly $000$ and $111$. How much information must pass between pairs of people for all three to agree?

Suppose each pair can share a private wire. Only the two people at its ends can see the bit on it. Give Alice and Bob one wire and Bob and Carol another. Alice and Carol each copy the bit they see. Bob sees both bits. If they agree, he copies their common value. If they differ, he discards the trial. The four assignments to the wires, $00,01,10,11$, have now become two accepted outputs, $000$ and $111$.

Bob's procedure needs two bits of wire capacity and, with independent fair bits on the wires, succeeds half the time. We will first count the capacity needed to produce the desired table of outputs. In Section~\ref{sec:postselection} we will ask how often we get to keep an output.

Now give Alice and Carol a wire of their own. Why should adding a wire ever save capacity? Imagine that the three want to share a hundred bits. Repeating Bob's procedure a hundred times costs two hundred bits of capacity. If they work with a whole string at once, they can divide the work among all three wires. As the strings grow longer, the cost per shared bit approaches $3/2$.

To understand the saving, we will first draw a table of the triples we want to keep. Then we will build that table using only decisions each person can make from the bits they see.

\subsection{Reading a table one slice at a time}

Fix Carol's bit at zero. That leaves two choices for Alice and two for Bob, so we can arrange the possibilities in a $2\times 2$ matrix. Alice's bit selects a row and Bob's a column. We put a one in the top left cell for $000$ and zeros elsewhere. When Carol's bit is one, we get a second matrix with a single mark at the bottom right for $111$.

\begin{figure}[htbp]
\centering
\raisebox{0pt}[86.63766pt][0pt]{\includegraphics{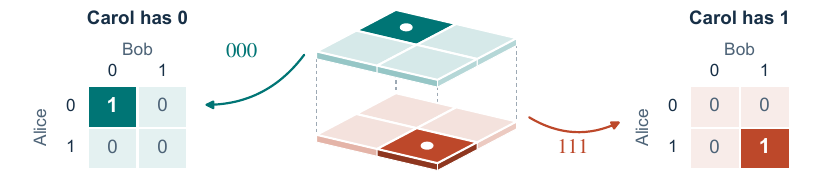}}
\caption{Fixing Carol's bit splits the table into two slices. The only ones occur at $(0,0,0)$ and $(1,1,1)$. Together the slices form a tensor of order three.}
\end{figure}

Stack the two matrices and call the resulting table $Y$. If Alice, Bob and Carol choose $i,j,k$, respectively, then
\[
 Y_{ijk}=\mathbf 1\{i=j=k\},\qquad i,j,k\in\{0,1\}.
\]
Here $\mathbf 1$ equals one when the condition in braces holds and zero otherwise. A matrix needs a row and a column to locate an entry. The third index tells us which matrix to open. We call the resulting three-index table a \emph{tensor of order three}.

\subsection{From one marked cell to a tensor product}

How can three people mark the cell $000$ if each controls just one index? Let $e_0=(1,0)^\top$ and $e_1=(0,1)^\top$. Each person chooses $e_0$ and looks up the entry at their own index. The product of the three entries equals one exactly when all three indices are zero. With arbitrary vectors $u,v,w$, the same rule gives their \emph{tensor product},
\[
 (u\otimes v\otimes w)_{ijk}=u_i v_j w_k.
\]
If everyone chooses $e_1$ instead, the product marks $111$. Adding the two tables gives
\[
 Y=e_0\otimes e_0\otimes e_0+e_1\otimes e_1\otimes e_1 .
\]

The table can also compute a score. Give Alice weights $x_0,x_1$ for her two choices, and give Bob and Carol weights $y_0,y_1$ and $z_0,z_1$. Each surviving triple contributes the product of its three weights. The total is
\[
 \sum_{i,j,k}Y_{ijk}x_i y_j z_k=x_0y_0z_0+x_1y_1z_1 .
\]
Choosing $x=e_i$, $y=e_j$ and $z=e_k$ recovers the entry $Y_{ijk}$. Taking $x=(2,3)^\top$ and $y=z=(1,1)^\top$ gives $2+3=5$. For fixed $y$ and $z$ the answer varies linearly with $x$, and the same holds for either of the other arguments. This is why the calculation is called a \emph{trilinear form}. The table records its coefficients.

\subsection{One label for three people}

At either marked cell of $Y$, knowing Alice's index tells us Bob's and Carol's as well. Any one of the three indices would do. We call their common value a \emph{shared label}.

Compare that arrangement with three separate wires around a triangle. This time $i,j,k$ label the wires. Alice and Bob share $i$, Bob and Carol share $j$, and Carol and Alice share $k$. Thus Alice sees $(k,i)$, Bob sees $(i,j)$ and Carol sees $(j,k)$. For example, when Bob sees $(0,1)$, he still has no way to tell whether $k$ is zero or one. The three wires allow eight assignments. A common bit allows only two.

\begin{figure}[htbp]
\centering
\raisebox{0pt}[119.875pt][0pt]{\includegraphics{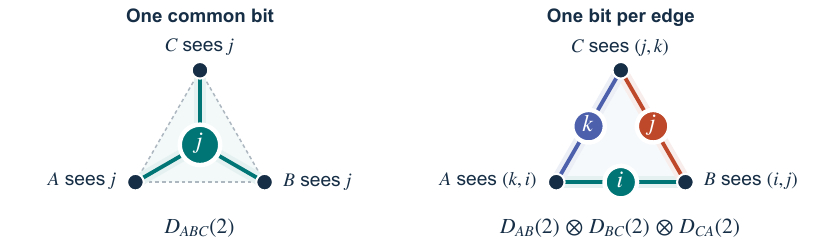}}
\caption{On the left the circle names the index that all three people see. On the right each person sees the indices of the two adjacent edges. Following the pairs around the triangle gives the index pattern of matrix multiplication.}
\end{figure}

To keep track of who sees a label, write $D_I(d)$ for a common choice among $d$ values at the sites in $I$. Thus $Y=D_{ABC}(2)$. Numbering the values from $1$ to $d$ gives
\[
 D_I(d)=\sum_{j=1}^{d}\bigotimes_{s\in I}e_j .
\]
Read the product as one copy of $e_j$ at each participating site. At a site outside $I$ we put the scalar $1$, so it contributes a factor of one to every product. For two people the sum is the identity matrix $I_d$, with a mark at each diagonal entry. This is a \emph{wire} of dimension $d$. We measure its capacity by $\log_2 d$, so a wire with eight possible labels costs three bits on an edge of length one.

\subsection{What Bob can do locally}

Cut the edge between Alice and Carol and return to the two-wire construction. Before Bob acts, the table of allowed assignments is
\[
 \sum_{i,j} \underbrace{e_i}_{\text{Alice}}\otimes
       \underbrace{(e_i\otimes e_j)}_{\text{Bob}}\otimes
       \underbrace{e_j}_{\text{Carol}} .
\]
Each term describes one assignment. For example, $i=0$ and $j=1$ give Alice $e_0$, Bob $e_0\otimes e_1$ and Carol $e_1$. Only Bob sees enough to recognize the disagreement. His rule is
\[
 e_i\otimes e_j\longmapsto
 \begin{cases} e_i,&i=j,\\0,&i\ne j.\end{cases}
\]
The zero in the second line is the zero \emph{vector}, so the whole term disappears from the sum. Had Bob sent an unequal pair to $e_0$, the term would have survived with Bob recording a zero bit. After Bob acts, the sum reduces to $\sum_i e_i\otimes e_i\otimes e_i$.

Bob's rule specifies the image of each basis vector. Putting these images side by side gives the matrix of his linear map. More generally, let Alice, Bob and Carol agree in advance on matrices $A,B,C$, each acting on the indices at that person's site. If they obtain $X$ from $T$ this way, we write
\[
 X\preceq T,\qquad X=(A\otimes B\otimes C)T,
 \qquad X_{abc}=\sum_{ijk}A_{ai}B_{bj}C_{ck}T_{ijk}.
\]
This operation is called a \emph{tensor restriction}. Read $X\preceq T$ from right to left, starting with the resource $T$ and ending with the desired table $X$. Bob's calculation proves
\[
 D_{ABC}(d)\preceq D_{AB}(d)\otimes D_{BC}(d).
\]
Bob could compare the two labels because he held both indices. If Alice and Carol could pool their indices, they could do the same check themselves. Throughout the paper, a \emph{site} is a collection of indices that one person, laboratory or part of a computation can act on together. Moving an index to a different site changes which operations are available. In a quantum experiment, Bob's rule amounts to keeping the runs in which a specified measurement outcome occurs.

\subsection{Where does an index go when we sum over it?}

Bob used two wire labels to produce one output. Where did the original labels go? The same thing happens in ordinary matrix multiplication. When $A$ has two columns and $B$ has two rows, each entry of their product has two contributions,
\[
 C_{ik}=A_{i1}B_{1k}+A_{i2}B_{2k}.
\]
To look up a result we supply $i$ and $k$. The intermediate label, $1$ or $2$, has disappeared into the sum. We could even swap the columns of $A$ and the rows of $B$ together without changing a single answer.

With $r$ intermediate labels we get $C_{ik}=\sum_{j=1}^r A_{ij}B_{jk}$. Summing over the shared index $j$ is called \emph{contraction}. Although $j$ disappears, the product still tells us something about how many values $j$ could take.

For a fixed $j$ the term $A_{\cdot j}B_{j\cdot}$ multiplies a column of $A$ by a row of $B$. Every column of this \emph{outer product} is a multiple of the same column of $A$. After summing over $j$, every column of $C$ therefore lies in the span of the $r$ columns of $A$. The \emph{rank} of $C$, the largest number of independent columns we can choose, satisfies $\Rk C\le r$. Finding three independent columns in $C$, for example, rules out any factorization with only two intermediate labels.

A \emph{tensor network} repeats this calculation with more sites. Each site holds an array, and each wire gives two arrays a common index. In Bob's example the two sums run over the labels on his wires. After we add up their contributions, the three indices we can still look up are the bits that Alice, Bob and Carol write down. We call these the \emph{exposed indices} of the network.

\subsection{Where the half bit comes from}

Return to the triangle. To share a string of $m$ bits, Alice must be able to distinguish $2^m$ words. Think of the table one column at a time, with Alice's word indexing the rows and the pair of words held by Bob and Carol indexing the columns. When Bob and Carol both hold the word $w$, their column has a single one in row $w$. As $w$ runs through the words, these columns form an identity matrix of rank $2^m$.

Suppose the wires reaching Alice have capacities $a$ and $c$ bits. Together they supply at most $2^a 2^c=2^{a+c}$ possible pairs of labels. Each pair gives Alice one vector, so every output column lies in the span of at most $2^{a+c}$ vectors. To produce the identity columns we need $2^{a+c}\ge 2^m$, or $a+c\ge m$.

Let $b$ be the capacity between Bob and Carol. Applying the same argument at the three sites gives
\[
 a+c\ge m,\qquad a+b\ge m,\qquad b+c\ge m .
\]
When we add the three inequalities, each wire contributes once at each end. Dividing by two gives
\[
                   a+b+c\ \ge\ \tfrac32 m .
\]
Why does one shared bit still cost two? A single wire with three possible values would cost $\log_2 3\simeq1.585$, enough to clear the total bound. But the person opposite that wire would see no label at all. We need at least two active wires, each carrying at least one bit.

For an even number $m$ of bits, the choice $a=b=c=m/2$ meets all three inequalities with equality. Each person would see exactly enough pairs of labels to name every word. But how can Alice know which word Bob will name when she cannot see his other wire? Section~\ref{sec:geo} gives a way to choose the pairs that survive. The construction approaches the counting bound as the block grows~\cite{A01}.

\subsection{What survives a change of representation?}

The counting argument depended on finding an identity matrix inside the output. Would it still work if the table we read differed from the one the machine produced?

Consider a register that keeps the last six binary digits of an integer. Both $1$ and $65$ leave the same six digits. If the machine first rounds to the nearest integer, it can even produce $65+1/16$ and still display $1$. We have two ways to change an entry without changing what the reader sees. Across a whole table, could those changes let us use fewer wires?

This example leads to the question we will follow through three preprints by OpenAI~\cite{A01,A02,A06}. How much of the cost of sharing information survives when a calculation loses digits?

To put a lower bound on the cost of a computation, draw its participants in the plane. Give a wire a cost equal to its length times its capacity. The geometry in~\cite{A01} assigns the output a \emph{price} that no local construction can undercut. What if we change the drawing? Every construction has to pass the test in every drawing. One well-chosen placement can therefore rule out a whole family of constructions.

In the register example, the two errors have to fit the same entry. One is small in ordinary size and the other is divisible by a large power of two. The arithmetic comparison in~\cite{A02} controls how much these freedoms can lower the price of a table. In number theory the same coefficients have to satisfy constraints at many primes. The comparison in~\cite{A06} limits their total loss across these measurements. We follow the arguments proposed for $abc$, the extended Riemann hypothesis and Schanuel's conjecture~\cite{A03,A04,A05}, asking at which step a putative exception would force incompatible estimates.

OpenAI attributes these manuscripts to an internal AI model. We cite editions dated September through December 2026. The \href{https://github.com/openai/math}{repository} gives no record of peer review for these editions. Lean checks cover specific formal statements. The lower bound in Theorem~\ref{thm:routes} for the open quarter disk relies on the mathematical proofs in~\cite{A02}. Appendix~\ref{app:status} traces these dependencies.

Schanuel's conjecture concerns relations among numbers and their exponentials. Such relations can decide whether two scores in a neural network are exactly equal. More often we want to reproduce scores only approximately. An image, a sound and a caption might all carry the same identifier. Our first table, with one mark for each matching triple, describes this task. If a small model can store only some of the matches, which should it keep?

A wrong match in a memory lookup can send us to the wrong address. Suppose two groups of features must reproduce the same table of matches together. The \emph{width} of each group counts the products of features it can add. In Section~\ref{sec:frontier} we put the two groups in a single rectangle. Changing its shape tells us how much extra width one group needs when the other has fewer channels. Combining our lower bound with the construction of~\cite{A01} determines the boundary for the two growth exponents. Suppose each address has two fields, with $d$ choices for each. How well can two groups with $d$ channels apiece reproduce the table of matches?

We begin with narrower groups, where a determinant gives the answer. At $d$ channels per group a single choice of weights can pass every coordinate rank test before decoding. Yet even at fixed precision the best relative error tends to one, the error of a memory that always returns zero. Figure~\ref{fig:arc} shows how far this conclusion extends.

Could we learn more from the singular values? Section~\ref{sec:codes} adds two fields to the address and gives two encodings with identical singular values in every matrix arrangement of the indices. Their best real approximations are equally good. After modular decoding, one encoding admits an exact fit while the best relative error for the other tends to one. The change of basis preserves lengths but moves the integer grid.

Sometimes information disappears before any computation begins. A sensor gives the endpoint of a walk. How much would we gain by recording one more bit, whether the path crossed a barrier? We calculate the improvement in prediction and then let a random path choose where to measure a tensor. Back at the triangle, varying the weights of $000$ and $111$ gives a price curve. Its gap above a tangent tells us exactly how much a forecaster pays for using the wrong odds.

\emph{How to use this article.} The guide on pages~\pageref{guide:first}--\pageref{guide:paths} collects the comparisons and gives an application map on page~\pageref{guide:map}. Readers who prefer to build the theory from the beginning can continue directly to Section~\ref{sec:spectrum} on page~\pageref{sec:spectrum}. Appendix~\ref{app:status} separates the results we use from the arguments developed here and identifies the statements covered by formal checks.

\clearpage
\begingroup
\newcommand{\guidepage}[3]{%
  \phantomsection\label{guide:#1}%
  \ifnum#2=1\relax
    \addcontentsline{toc}{section}{\protect\numberline{}The framework at a glance}%
  \else
    \pdfbookmark[2]{#3}{guide-#1}%
  \fi
  \noindent{\small\color{teal}\textsc{The framework at a glance}\hfill
  \textsc{#2\enspace of\enspace 5}}\par\nobreak
  \vspace{2pt}\hrule height .45pt\relax\vspace{8pt}
  \noindent{\large\bfseries\color{ink}#3}\par\nobreak\smallskip}
\newcommand{\readon}[1]{\par\vfill\noindent{\color{linec}\rule{\linewidth}{.45pt}}\par\nobreak
  \noindent{\small\color{muted}#1\par}}
\newcommand{\lead}[1]{\par\medskip\noindent{\bfseries\color{teal}#1}\enspace\ignorespaces}
\newcommand{\gref}[1]{\S\ref{#1}, p.~\pageref{#1}}
\guidepage{first}{1}{What does a drawing prove?}

\noindent Imagine that Alice, Bob and Carol have found a way to share a long string. Draw the three people at new positions without changing a single instruction in their protocol. The wire lengths have changed. The protocol still works. This freedom to change the drawing lets us test a proposed construction against many different lower bounds.

\lead{A site specifies who can act.} A site holds a group of indices. A local linear map may combine all the indices at that site. If a product of such maps takes a tensor $X$ to a tensor $Y$, we write $Y\preceq X$. Bob can compare the labels on both of his wires. Alice cannot inspect the wire between Bob and Carol.

\lead{A price bounds what those operations can produce.} A geometric price $H$ obeys $H(Y)\le H(X)$ when $Y\preceq X$. It adds on tensor products, so independent wires contribute separately. A compatible family leaves the price unchanged when we add an idle site with just one possible label. In the plane we choose the scale so that a one-bit wire costs its length.

\lead{A place specifies how to measure a coefficient.} The number $8$ has ordinary size $8$ and $2$-adic size $1/8$ because it contains three factors of two. Changing the place changes the measurement while the sites and the instructions stay fixed.

\medskip
\noindent One further rule lets us count alternatives. For a finite set $S$ of at least two sites and a scale $\Delta(S)>0$, a \emph{spectral price} has the form $H=\Delta(S)\log_2\phi_S$. The count $\phi_S$ adds on direct sums, multiplies on tensor products, takes the value one on a nonzero outer product and vanishes at zero. Thus $H(0)=-\infty$. The count cannot increase under local maps.

For a nonempty finite set of sites $I$ in the plane, let $\Delta(I)$ be half the perimeter of its convex hull. A segment counts twice around the boundary, and a point has perimeter zero. Write $D_I(d)$ for the tensor with a one on each of the $d$ constant labelings of $I$ and zeros elsewhere.

\begin{sourcefact}[Half the perimeter, {\cite[Theorems 1.1 and 5.3]{A01}}]
Compatible Euclidean spectral prices exist on the plane. Every such system assigns to independent shared labels the price
\[
 H(Y)=w(Y)=\sum_\nu\Delta(I_\nu)\log_2 d_\nu,\qquad
 Y=\bigotimes_\nu D_{I_\nu}(d_\nu).
\]
\end{sourcefact}
\noindent A common bit on a unit equilateral triangle has price $3/2$. Two binary wires cost $2$. The difference matters for a single bit. For long strings a construction using arithmetic progressions approaches the lower bound.

\lead{Why several prices?} Different systems can value a general tensor $X$ differently. They all agree on the target $Y$ above. To disprove $Y\preceq X$, it suffices to find one system and one placement with $H(X)<w(Y)$. To prove that an entire class of circuits fails, we can instead bound what every circuit in the class can supply at that placement. Section~\ref{sec:frontier} does this for two competing ways to wire a memory.

\readon{The counting argument begins on page~\pageref{sec:start}. Section~\ref{sec:spectrum} builds spectral prices from rank. Section~\ref{sec:geo} explains their normalization and the construction on the triangle.}
\clearpage
\guidepage{errors}{2}{How much can a computation save by losing digits?}

\noindent Suppose the raw output is a sum $Z=\sum_{a=1}^m X_a$ of $m\ge1$ branches in the same format. A branch starts with independent wires and applies local maps. Write $C_a$ for its total wire cost, summing length times capacity, and put $\Delta=\Delta(S)>0$ for the full set of sites.

\lead{Combining branches.} Put their outputs in disjoint blocks, then erase the block label at each site. The direct sum rule and monotonicity give~\eqref{eq:branches},
\[
 H(Z)\le\Delta\log_2\sum_a 2^{H(X_a)/\Delta}
       \le\max_a C_a+\Delta\log_2 m .
\]
This argument holds for every compatible Euclidean spectral price on the whole plane. For each scalar field write $P(Z)=\sup_H H(Z)$, taking the supremum over these systems.

\lead{Reading the output.} The six low bits of $65$ agree with those of $1$. A change of $1/16$ might also disappear when we round. Let $Y$ be the product of shared labels on the previous page, with $D_Y$ entries including zeros. Write $Y=Z+G+L$, where $Z$ has entries in $2^{-b}\mathbb Z$ and $G$ in $2^q\mathbb Z$ for integers $b\ge0$, $q\ge1$. The Frobenius norm $\|\cdot\|_F$ is the square root of the sum of squared absolute entries. Set
\[
 \varepsilon=\frac{\|L\|_F}{\|Y\|_F},\qquad
 \alpha=\log_2(1+3\varepsilon),\qquad
 \beta=\frac{b}{b+q}.
\]
\begin{sourcefact}[Two errors, {\cite[Theorem 1.1]{A02}}]
If $\alpha+\beta<1$, then over $\mathbb C$
\[
 (1-\alpha-\beta)\big[w(Y)-P(Z)\big]
 \le(\alpha+\beta)\operatorname{diam}(S)\log_2 D_Y+\Delta\log_2 3 .
\]
\end{sourcefact}
\begin{comparisonrule}[A cost bound for a sum of branches]
Under these assumptions some branch must cost at least
\[
 w(Y)-\Delta\log_2 m
 -\frac{(\alpha+\beta)\operatorname{diam}(S)\log_2 D_Y+\Delta\log_2 3}
        {1-\alpha-\beta}.
\]
\end{comparisonrule}
\noindent Indeed, solve the theorem for $P(Z)$ and use the upper bound from the block construction. The two terms subtracted from the target price account for the choice of branch and the uncertainty in the digits.

\lead{What survives for long strings?} Replace $Y$ by $n$ copies, so that $w(Y)$ and $\log_2 D_Y$ both grow by a factor of $n$. If $\log_2 m=o(n)$, the relative error tends to zero and $b/q\to0$, both deductions are $o(n)$. Thus some branch must pay at least $w(Y)-o(1)$ per copy. If $b=q$, the second deduction can grow linearly with $n$. We then have to use more information about the geometry.
\readon{See \eqref{eq:finite} on page~\pageref{eq:finite} for the finite estimate. The rectangle in \eqref{eq:zerogather} removes the term involving $\log_2 D_Y$ for the two retrieval routes.}
\clearpage
\guidepage{places}{3}{How far can matrices take us?}

\noindent For nonzero real tables let $\gamma=|\langle X,Y\rangle|/(\|X\|_F\|Y\|_F)$. Projecting $Y$ onto the line through $X$ recovers a fraction $\gamma^2$ of the squared length of $Y$.

\begin{sourcefact}[Correlation, {\cite[Theorems 5.8 and 8.3]{A02}}]
For a product $Y$ of shared labels on $S$ with $\Delta(S)>0$, a nonzero real tensor $X$ of the same format and $\gamma>0$, the real planar supremum satisfies
\[
 w(Y)\le P(X)+\Delta(S)\log_2(\gamma^{-2}).
\]
\end{sourcefact}
\noindent A price deficit of $\Delta(S)$ therefore gives $\gamma^2\le1/2$. In the model of Section~\ref{sec:bound} with one shared label, projection always gives at least as strong a bound. For example, match a photograph, a recording and a caption to one of $d$ birds. With three branches of the form in Section~\ref{sec:single-edge}, the largest possible $\gamma^2$ is $\min(1,3/d)$. Each branch can remember one bird.

\lead{From a line to a circle.} To retrieve a word with two fields, we need \emph{both} fields to match. Let each field have $d$ possible values. Two banks of features pair the inputs differently. Suppose their widths grow as $d^{\rho+o(1)}$ and $d^{\sigma+o(1)}$, and keep the ratio of fractional to integer bits bounded.

If $\rho+\sigma<2$, a determinant shows that the best relative error tends to one. Give both banks exponent $1.2$. One choice of weights can now meet every coordinate rank bound, yet $1.2^2+1.2^2=2.88<4$. By placing the banks in one rectangle and taking tensor powers, we obtain the same limit throughout $\rho^2+\sigma^2<4$, even at fixed precision. On the arc, known constructions recover every entry. See Figure~\ref{fig:arc} on page~\pageref{fig:arc}.

\lead{One tensor measured at many places.} A binary register brings the prime $2$ into the problem. What if we use all primes at once? The number $12/5$ has ordinary size $12/5$ and sizes $1/4,1/3,5$ at the primes $2,3,5$. Their product is one. For a tensor we can bound the sum of the losses at all places.

Take a number field $K$ with no real embeddings. Give each place $v$ above $v_0$ of $\mathbb Q$ weight $n_v=[K_v:\mathbb Q_{v_0}]/[K:\mathbb Q]$. Let $F_v(T)$ be the Euclidean norm of the entries at infinity and their maximum absolute value at a finite place. Put $h_F(T)=\sum_v n_v\log F_v(T)$ with natural logarithms.

\begin{sourcefact}[Adelic comparison, {\cite[Theorem A.1]{A06}}]
There is a geometric functional $H$ on tensors placed in the plane, normalized by $H(D_I(d))=\Delta(I)\log d$. For each $\lambda>0$ the theorem supplies a distribution of local prices $P_v$ at each place. For every nonzero $T$ over $K$,
\[
 P_v(T)\le H(T)+\lambda\log F_v(T),\quad
 \sum_v n_v\big(\mathbb E P_v(T)-H(T)\big)\ge0 .
\]
\end{sourcefact}
\noindent Let $g_v$ be the gap in the first inequality. Subtracting and summing gives
\[
 0\le\sum_v n_v\,\mathbb E g_v\le\lambda h_F(T).
\]
We average over prices, keeping $T$ fixed. Any relation that forces larger losses for that same tensor is impossible.
\readon{The adelic bounds are \eqref{eq:adel1}--\eqref{eq:height} on page~\pageref{eq:height}. For correlation see \eqref{eq:correl} on page~\pageref{eq:correl}.}
\clearpage
\guidepage{map}{4}{A map of the applications}

\noindent A price gap can rule out a local conversion directly. The link to network verification passes through a theorem in logic. The prediction argument uses the geometry of observations. Each page number leads to the relevant argument or statement.

\medskip
\begingroup
\small\setlength{\tabcolsep}{3.1pt}\renewcommand{\arraystretch}{1.12}
\newcommand{\entryref}[1]{\S\ref{#1}\newline p.~\pageref{#1}}
\newcommand{\entrygroup}[1]{\multicolumn{4}{@{}l}{\color{teal}\textsc{#1}}\\[3pt]}
\noindent
\begin{tabularx}{\linewidth}{@{}L{.200\linewidth}L{.246\linewidth}YL{.105\linewidth}@{}}
\toprule
\textbf{Problem} & \textbf{Comparison or tool} & \textbf{Result and source} & \textbf{Start}\\
\midrule
\entrygroup{Geometry and computation}
Matrix multiplication & Spectral prices on three sites & The upper bound~\cite{OpenMM,LuMM,ABZ} and proposed matching lower bound~\cite{A18}. & \entryref{sec:complex}\\[5pt]
Sunflowers & Cost of a common label & We follow the extraction of a shared label in the sunflower argument~\cite{A19}. & \entryref{sec:sun}\\[5pt]
Arithmetic circuits & Price of a sum \eqref{eq:branches} & We follow the lower bounds in~\cite{A14,A15} through the permitted partitions. & \entryref{sec:circuits}\\[3pt]
\midrule
\entrygroup{Number theory}
Repeated prime factors & Local prices and carries & The proposed $abc$ proof~\cite{A03} compares two costs of naming a position in \S\ref{sec:abc-label}. & \S\ref{sec:abc}\newline p.~\pageref{thm:abc-stated}\\[5pt]
Zeros of zeta functions & Rank loss modulo a prime & The proposed ERH proof~\cite{A04} bounds the cost of an extra digit in \S\ref{sec:erh-digit}. & \S\ref{sec:erh}\newline p.~\pageref{thm:erh-stated}\\[5pt]
Periods and exponentials & Adelic comparison \eqref{eq:adel1}--\eqref{eq:height} & The proposed proof of Schanuel's conjecture~\cite{A05} controls vanishing orders in \S\S\ref{sec:vanishing}--\ref{sec:mean-order}. & \S\ref{sec:periods}\newline p.~\pageref{thm:schanuel-stated}\\[5pt]
Approximating $\pi$ & Polynomial values~\cite{PiEstimate} & The degree-one estimate implies the proposed value $\mu(\pi)=2$~\cite{PiExponent}. & \entryref{sec:irrational}\\[3pt]
\midrule
\entrygroup{Learning and verification}
Exact verification & Logic of exponentials~\cite{MW96} & Our reductions in \S\ref{sec:head} are unconditional. The decision procedure assumes Schanuel's inequality over $\mathbb R$. & \entryref{sec:ai}\\[5pt]
Matching & Correlation \eqref{eq:correl} and projection & Storing three matches attains our bound in \S\ref{sec:single-edge} for $d\ge3$. & \entryref{sec:bound}\\[5pt]
Compression & Projection under a product law & Our calculation gives the cost of discarding rare matches. & \entryref{sec:weighted}\\[5pt]
Retrieval & Minors and Lemmas~\ref{lem:fullprice} and~\ref{lem:fixedpower} & Our lower bound meets the construction in~\cite{A01} on the arc in Figure~\ref{fig:arc}. & \entryref{sec:frontier}\\[5pt]
Encoding & Theorem~\ref{thm:routes} and a change of basis & Our two encodings agree in every singular value and differ after decoding. & \entryref{sec:codes}\\[3pt]
\midrule
\entrygroup{Observation and evolution}
Barrier crossing & Geometry of observations~\cite{A06} & We compute the gain from keeping one more bit in~\eqref{eq:bridge}. & \entryref{sec:walk}\\[5pt]
Random tests & Query probabilities and projections & We vary the query law, then show how a model can fit the probes in \S\ref{sec:probe}. & \entryref{sec:mask}\\[5pt]
Heat flow and prediction & Circle means and local prices & We derive~\eqref{eq:pde-kl} and explain how smoothing preserves separation in~\cite{A06}. & \entryref{sec:pde}\\
\bottomrule
\end{tabularx}\par
\endgroup
\readon{For the objects being compared see Table~\ref{tab:trace1}. Table~\ref{tab:scope} describes the formal statements. Tables~\ref{tab:widthproof} and~\ref{tab:proofinputs} give the assumptions behind individual proofs.}

\clearpage
\guidepage{paths}{5}{Reading paths}

\noindent The first three sections develop the theory from matrices. For a particular question you can take one of the shorter routes below.

\lead{Complexity.} Start with a triangle whose edges carry independent labels. Section~\ref{sec:geo} asks how many common labels we can extract. Matrix multiplication in Section~\ref{sec:complex} reverses the conversion. Why would the same drawing give only the familiar lower bound of two for the exponent? Figure~\ref{fig:tripod} shows what changes when we require a price on three sites alone instead of an entire plane.

\lead{Number theory.} Work out the product formula for $12/5$ in Section~\ref{sec:trace}. Then try the matrix in Section~\ref{sec:erh-digit}. Its entries are all units at $3$, yet the two rows agree modulo $3$. This is a first example of a loss that becomes visible only when we consider several coefficients together. Section~\ref{sec:abc} follows repeated prime factors through carries. For periods, begin with the integral in Section~\ref{sec:small-period} before reading the vanishing argument.

\lead{Machine learning.} Choose the output you want the model to reproduce. An exact comparison of two scores leads to Sections~\ref{sec:ai} and~\ref{sec:head}. A table evaluated by squared error leads to Sections~\ref{sec:bound} and~\ref{sec:research}. If a register keeps only the low bits, start with the determinant in Proposition~\ref{prop:fixedgrid}. Then compare Proposition~\ref{prop:allcuts} with Theorem~\ref{thm:routes}. How can every submatrix have enough independent rows when the best approximation is scarcely better than zero?

\lead{Probability and analysis.} Start with the six paths back to zero in Section~\ref{sec:information}. Only one reaches height two. Section~\ref{sec:heat} changes the role of a path. We follow a particle to choose where to measure a function. In Section~\ref{sec:pde} that function is the local price of the very bit that Alice, Bob and Carol wanted to share.

\medskip
\noindent\textit{One calculation connects the last two paths.}
Suppose the bit is fair but the model forecasts probabilities $1/5$ and $4/5$. Its mean logarithmic loss exceeds that of a fair forecast by
\[
 \tfrac12\log\frac{1/2}{1/5}+\tfrac12\log\frac{1/2}{4/5}
 =\log(5/4).
\]
For the choice of scale in Section~\ref{sec:pde}, the price of a weighted bit is $U(s)=3\log(1+e^{2s})$. A fair bit corresponds to $s=0$ and the forecast above to $s=\log 2$. Since $U'(0)=3$, the height above the tangent is
\[
 U(\log 2)-U(0)-U'(0)\log 2=3\log(5/4).
\]
The factor three is the scale of the local price. Proposition~\ref{prop:pde-prediction} explains why the two computations agree after rescaling for a whole family of labels.

\readon{To follow the development in order, begin with the matrix on the next page.}
\clearpage
\endgroup

\Needspace{7\baselineskip}
\section{The asymptotic spectrum of tensors}\label{sec:spectrum}
Take Carol out of the picture. Alice and Bob are left with a matrix. The rank that gave us a lower bound on the triangle now tells us exactly which tables they can produce.

Suppose Alice and Bob want to produce the table
\[
 M=\begin{pmatrix}1&2\\2&4\end{pmatrix}.
\]
What is the smallest number of labels Alice and Bob need to produce $M$? Alice can write down the column $(1,2)^\top$ and Bob the row $(1,2)$. Their outer product gives the whole table. A single label suffices. Change the lower right entry from 4 to 5 and the columns become independent. We now need at least two labels. Two suffice if Alice supplies the columns in turn and Bob selects which one to use.

\subsection{What rank tells us about two sites}
A wire with $r$ possible labels lets Alice and Bob form a sum of $r$ outer products. To see this, let their local maps send the $j$th basis vector to $u_j$ and $v_j$, respectively. Then
\[
 (A\otimes B)D_{AB}(r)=\sum_{j=1}^r u_jv_j^\top .
\]
Every column of the result lies in the span of the $u_j$. Conversely, choosing a basis for the column space and recording each column's coordinates in this basis produces just such a sum. The smallest possible $r$ is the matrix rank.

The conversion also works in reverse. Row and column operations turn a rank-$r$ matrix into $I_r$ surrounded by zeros. Alice and Bob can delete the zero rows and columns to recover the wire. Since they can shorten a wire by discarding labels, we have a complete test for two sites,
\[
 M\preceq N\quad\Longleftrightarrow\quad \Rk M\le \Rk N .
\]
Bring Carol back and let Alice and Bob work as a team. We can now use their pair of indices as a single row index and Carol's index as the column index. The matrix $M_{(i,j),k}=T_{ijk}$ contains exactly the same entries as the original table. This way of arranging them is called a \emph{flattening}, and the rank of $M$ is a \emph{flattening rank}. The division into teams is a \emph{cut}.

If three people can produce a table separately, they can still do so when two of them join forces. The converse is more delicate. A team can keep just the pairs with $i=j$, for example, even if neither member can see both indices alone. Each of the three cuts gives a necessary rank test. To pass all three is to have enough rank under each division of labor. We still need to know whether a single set of local maps works for the three people acting separately.

\subsection{Products, direct sums and spectral points}
What features of rank should a test for several sites keep? Suppose we have a binary label and a label with three values. If we use both labels at once, each site sees one of six pairs. If we use just one label and mark which kind it is, each site sees one of five possibilities. Table~\ref{tab:spectrum1} translates these two counts into matrix operations.
\begin{comparison}{Two ways to combine equality tests}{spectrum1}
\small
\setlength{\tabcolsep}{4pt}
\begin{tabularx}{\linewidth}{@{}L{.22\linewidth}L{.27\linewidth}Y@{}}
\toprule
Operation & Example & What each site sees\\\midrule
Tensor product & $I_2\otimes I_3=I_6$ & Both labels at once, with $2\times3$ independent choices.\\
Direct sum & $I_2\oplus I_3=I_5$ & Disjoint blocks. Each site can tell which branch was chosen.\\
Ordinary sum & $I_2+(-I_2)=0$ & Adding entries loses the branch information. Terms may cancel.\\
\bottomrule
\end{tabularx}
\end{comparison}

For tensors the same distinction applies at each site. In a tensor product the local index is a pair. In a direct sum the local index belongs to one of two disjoint blocks, and an entry vanishes unless all sites choose the same block.

We can use the two counting rules to look for tests beyond matrix rank. Fix a set of at least two sites. A \emph{spectral point} assigns a nonnegative number $\phi(T)$ to each tensor on those sites. Think of this number as a count that can take fractional values. The zero tensor counts as zero. A nonzero outer product, also called a \emph{simple tensor}, counts as one. We add the counts for alternatives and multiply them for independent choices. Finally, applying a local map can only lower the count or leave it unchanged. In symbols,
\begin{equation}\label{eq:rules}
\begin{aligned}
 \phi(T\oplus U)&=\phi(T)+\phi(U),\\
 \phi(T\otimes U)&=\phi(T)\phi(U),\\
 X\preceq T&\ \Longrightarrow\ \phi(X)\le\phi(T).
\end{aligned}
\end{equation}
Every flattening rank is an example. A direct sum gives a block diagonal matrix, whose ranks add. A tensor product gives a Kronecker product, whose ranks multiply. Local maps act by matrix multiplication on the two sides of the cut, so they cannot increase rank.

A label with $d$ values shared across a cut gives an identity matrix on the matching rows and columns. Its rank is $d$. To express that count in bits we take $\log_2 d$. Two independent labels now cost the sum of their individual costs. For alternatives we add the counts \emph{before} taking the logarithm~\cite{C05,C03}.

\subsection{Why entropy appears when we count alternatives}
Suppose a label has ten possible values. Put nine in one block and the remaining one in a block of its own. A string of a thousand labels has $10^{1000}$ possibilities. To describe one such string, first mark the positions that use the large block. Then name one of nine values at each marked position. The unmarked positions need no further description. How many bits go into the pattern of marks?

If we pick the string uniformly, each position is marked with probability $0.9$. The marks have the distribution of tosses of a biased coin. For a single toss we need one bit in the worst case. For a long sequence of independent tosses, the number of bits per toss needed to encode the sequence with vanishing error probability tends to the binary entropy
\[
 h_2(0.9)=-0.9\log_2 0.9-0.1\log_2 0.1\simeq0.469 .
\]
With exactly $900$ marks in $1\,000$ positions, there are $\binom{1000}{900}$ possible patterns. The binary logarithm of that count is about $464.42$. To capture most of the probability we also need counts near $900$. The entropy estimate of $469$ bits gives the leading term for this wider range~\cite{C01}.

The same count works for tensors. Give the two blocks $T,U$ spectral values $a=\phi(T)>0$ and $b=\phi(U)>0$. Write $(T\oplus U)^{\otimes n}$ for $n$ independent copies. To use $T$ exactly $k$ times, we first choose its $k$ positions. Every such choice contributes $a^k b^{n-k}$ by the product rule. Adding over the choices gives
\[
 \binom nk a^k b^{n-k}.
\]
These $n+1$ contributions add up to $(a+b)^n$. If we keep only the largest one, we underestimate the sum by a factor of at most $n+1$. In bits per copy the difference is at most $\log_2(n+1)/n$, which tends to zero.

Write $p=k/n$ and $h_2(p)=-p\log_2 p-(1-p)\log_2(1-p)$, with $0\log_2 0=0$. Stirling's formula gives $\log_2\binom nk=n h_2(p)+O(\log n)$. Taking logarithms, dividing by $n$ and choosing the largest contribution therefore gives
\begin{equation}
 \log_2(a+b)=\max_{0\le p\le1}
 \big\{h_2(p)+p\bits a+(1-p)\bits b\big\}.\label{eq:gibbs}
\end{equation}
The maximum occurs at $p=a/(a+b)$. In our example the identity reads $\log_2 10=h_2(0.9)+0.9\log_2 9$. The first term pays for the marks and the second pays for the labels at those positions~\cite{C03}.

\subsection{What changes when we work with many copies?}
In the counting argument, a long string let us spend fewer bits describing each choice. Working in blocks can also change what we can transmit with no risk of error. Consider a channel with five inputs arranged in a cycle. Two neighboring inputs may give the same output, while nonneighbors can always be distinguished. In Shannon's graph description, the largest set of mutually nonadjacent vertices counts the messages that a single use of the channel can transmit without error~\cite{C02,C03}. One use distinguishes at most two messages. Applying a one-use code twice therefore gives four possible messages.

If we design the two uses together, we can send five messages in the same time. Number the vertices from 0 to 4 and use the pairs
\[
  (0,0),\ (1,2),\ (2,4),\ (3,1),\ (4,3).
\]
The second coordinate is twice the first modulo 5. Whenever the first coordinates of two messages are neighbors, their second coordinates are two steps apart. Thus at least one coordinate always distinguishes the messages.

Can combining many copies also improve a tensor conversion? Fix the field, the sites and the local linear operations. Write $\langle r\rangle$ for the diagonal tensor sharing a single $r$-valued label among all sites. For a matrix of rank $r$ we could use a shared label of size $r$ to produce the matrix and then recover the whole label. For more sites the two directions give separate quantities
\[
 R(T)=\min\{r:T\preceq\langle r\rangle\},\qquad
 Q(T)=\max\{r:\langle r\rangle\preceq T\}.
\]
The \emph{rank} $R(T)$ measures what we have to put in. Each value of the common label supplies one simple term, so $R(T)$ is the smallest number of such terms whose sum is $T$. The \emph{subrank} $Q(T)$ measures what we can take out, namely the largest number of distinct values in a common label recovered from $T$. Every spectral point counts the $r$ disjoint terms of $\langle r\rangle$ as $r$. Applying it to the two conversions gives $Q(T)\le\phi(T)\le R(T)$.

Building $n$ copies costs $\log_2 R(T^{\otimes n})$ bits of shared label. To express the cost per copy we divide this logarithm by $n$, or equivalently take the $n$th root of the count before taking the logarithm. We can do the same for the labels we recover. The limiting counts per copy are the \emph{asymptotic rank} and the \emph{asymptotic subrank},
\[
\begin{aligned}
 \widetilde R(T)&=\lim_{n\to\infty} R(T^{\otimes n})^{1/n},\\
 \widetilde Q(T)&=\lim_{n\to\infty} Q(T^{\otimes n})^{1/n}.
\end{aligned}
\]
To process $m+n$ copies we can always process $m$ and $n$ separately. The minimum cost in bits is therefore subadditive, and the maximum number of bits extracted is superadditive. For nonzero $T$ these properties ensure that both limits exist.

\subsection{A complete test for asymptotic conversion}
How much extra help should we allow when comparing rates? Suppose a procedure needs one extra shared label with $m_n=n^2$ possible values to process a batch of $n$ copies. The label costs $2\log_2 n$ bits in total. Its cost per copy tends to zero. By comparison, one extra bit for each block of 100 copies still costs $0.01$ bits per copy however large $n$ becomes. We allow the first kind of help. In general we require $\log_2 m_n=o(n)$, meaning that $\log_2(m_n)/n$ tends to zero.

Write $X\lesssim T$ if there is a sequence of positive integers $m_n$ meeting this condition for which
\[
 X^{\otimes n}\preceq T^{\otimes n}\otimes\langle m_n\rangle .
\]
Applying any spectral point gives $\phi(X)^n\le\phi(T)^n m_n$. Take $n$th roots and let $n$ grow. Since $m_n^{1/n}\to1$, every such test must give $\phi(X)\le\phi(T)$. Strassen's duality theorem says that these tests together suffice. With $\mathcal X$ the set of all spectral points, called the \emph{asymptotic spectrum}, we have
\begin{equation}
 X\lesssim T\quad\Longleftrightarrow\quad
 \phi(X)\le\phi(T)\quad(\text{all }\phi\in\mathcal X).\label{eq:duality}
\end{equation}
Whenever the conversion fails, at least one spectral point detects the failure. The largest and smallest values in the tensor spectrum recover the two asymptotic quantities above,
\[
 \widetilde R(T)=\max_{\phi\in\mathcal X}\phi(T),\qquad
 \widetilde Q(T)=\min_{\phi\in\mathcal X}\phi(T).
\]
The extremes of the spectrum thus measure the cost of building a tensor and the yield from taking it apart. Even in the limit of many copies, these two rates can differ. The ordered semiring formulation gives the hypotheses for the subrank identity in greater generality~\cite[Theorem 3.41]{C03}\cite{C05,C08}.

\subsection{An irreversible conversion in quantum information}
Take three laboratories, each with two basis states. A common bit allows the two strings $000$ and $111$. Another state allows exactly one of the laboratories to hold a 1. Over the complex numbers, write $|ijk\rangle=e_i\otimes e_j\otimes e_k$. Omitting normalization factors, the two states are
\[
 G=|000\rangle+|111\rangle,\qquad
 W=|100\rangle+|010\rangle+|001\rangle .
\]
The first is the Greenberger--Horne--Zeilinger (GHZ) state, the quantum version of the shared bit. Separate one laboratory from the other two. For $G$, the two rows have their marks at $00$ and $11$. For $W$, one row has marks at $10$ and $01$ and the other at $00$. Either way the rows are independent. By symmetry all three flattening ranks are two for both states. Suppose we convert a large supply of $G$ into $W$ and then reverse the operation. How much of $G$ can we recover?

Allow stochastic local operations and classical communication (SLOCC). We keep a specified outcome whenever it occurs and require that its probability be positive. Vrana and Christandl show that in the many-copy limit each copy of $G$ yields one copy of $W$. On the return trip each copy of $W$ yields only
\[
 h_2(1/3)=0.9182958\ldots
\]
copies of $G$. Their $\omega$ counts inputs per output, so these rates are its reciprocals~\cite[Eq.~(15) and Theorem 11]{D03}.

To understand the forward rate, look for the three terms of $W$ inside the expansion of a polynomial with just two simple terms,
\[
 F(t)=(e_0+t e_1)^{\otimes3}-e_0^{\otimes3}.
\]
The subtraction cancels the constant term. Choosing $t e_1$ in exactly one factor gives $tW$. For example, subtracting $F(-1)$ from $F(1)$ cancels the even powers. Dividing by two leaves $W+|111\rangle$. Since we already know $F(0)=0$, one more evaluation at $t=2$ determines all the coefficients of the cubic. This recovery of a coefficient from polynomial values is called \emph{interpolation}.

For two copies, $F(t)\otimes F(t)$ starts with $t^2(W\otimes W)$. Any choice of a higher power from either factor raises the total degree. For the same reason, the lowest power of $t$ in $F(t)^{\otimes n}$ is $t^n$, with coefficient exactly $W^{\otimes n}$. The largest power is $t^{3n}$, so evaluations at $3n+1$ distinct complex points determine every coefficient by interpolation.

Why does this help us count simple terms? Interpolation expresses the coefficient of $t^n$ as a linear combination of the evaluated tensors. The weights depend only on the evaluation points and the coefficient we want, so the same combination works for every entry. Each evaluation expands into at most $2^n$ simple terms. We can absorb the interpolation weights into the first factor of each term. Altogether $(3n+1)2^n$ terms suffice.

Each simple term needs just one value of a common label. Since $m$ copies of $G$ supply $2^m$ values, it suffices to choose $m$ so that $2^m\ge(3n+1)2^n$. We can take
\[
 m=n+\lceil\log_2(3n+1)\rceil .
\]
Every one-party flattening of $W^{\otimes n}$ has rank $2^n$, so we also need $2^m\ge 2^n$. The minimum number of inputs per output lies between $1$ and $1+\lceil\log_2(3n+1)\rceil/n$. Both bounds tend to one.

\begin{comparison}{The number of GHZ states needed to produce copies of the $W$ state}{wit1}
\small
\setlength{\tabcolsep}{5pt}
\begin{tabular}{@{}rrrr@{}}
\toprule
Copies of $W$ & \shortstack[r]{Lower bound\\on copies of $G$} & \shortstack[r]{Copies of $G$\\sufficient} & \shortstack[r]{Extra copies\\per output}\\ \midrule
10 & 10 & 15 & 0.5 \\
100 & 100 & 109 & 0.09 \\
1\,000 & 1\,000 & 1\,012 & 0.012 \\
10\,000 & 10\,000 & 10\,015 & 0.0015\\
\bottomrule
\end{tabular}
\end{comparison}
For $1\,000$ outputs, interpolation costs at most twelve extra copies of $G$. This counts common bits under exact complex arithmetic. To plan an experiment we also need to know how often the local filters succeed and how sensitive the interpolation is to errors in the evaluations. A positive success probability for every $n$ can still tend to zero as $n$ grows.

On the return trip the lone $1$ in $W$ occupies each laboratory in one third of the terms. Counting which copies carry that $1$ brings back the binary entropy, now at $1/3$. An entropy bound and a matching construction give the reverse rate. Thus the round trip loses a fraction of the common bits even though all three flattening ranks agree.

Which other tests can distinguish tensors? Quantum functionals over the complex numbers~\cite{C06}, their equivalence to support functionals~\cite{C07} and the path connectedness of the spectrum~\cite{C08} describe the choices available. We will narrow the question by fixing the cost for each pair of sites to share one bit. How much freedom does that leave for the cost of sharing a bit among all three?

\Needspace{7\baselineskip}
\section{The geometry of sharing}\label{sec:geo}
Put Alice and Bob two units apart and Carol at the midpoint. A one-bit wire joining the two endpoints would cost two units. For the same cost we can run a unit wire from each endpoint to Carol. She compares the two bits and keeps the equal pairs, just as Bob did in the opening example. All three now have a copy.

Move Carol one unit off the line. The table we want still has its two marks at $000$ and $111$, but both wires have grown longer. How much of the extra cost could we save by using a different construction?

\subsection{How wire lengths determine a price}
We will distinguish the cost of a construction from the \emph{price} we assign to its output. To find the cost, multiply each wire's capacity in bits by its length and add the results. A one-bit wire from $x$ to $y$ costs $d(x,y)=\|x-y\|_2$. We want a price that agrees with this cost for independent wires and can never increase when we apply local maps. Then every construction must cost at least the price of its output.

Consider any intermediate site $z$. After testing for equality there, we can erase the copy at $z$ by sending every basis vector to the scalar 1. This produces a wire from $x$ to $y$ out of two wires through $z$. The conversion gives
\[
 d(x,y)\le d(x,z)+d(z,y).
\]
We have recovered the triangle inequality. With Alice and Bob two units apart, erasing Carol's copy gives a lower bound of 2. The two sloping wires give an upper bound of $2\sqrt2$. Which number between these two should we assign to the common bit?

The spectral points of Section~\ref{sec:spectrum} give us numbers that can only decrease under local maps. Taking logarithms turns the product rule for independent wires into addition. On each finite set $S$ of sites, we therefore choose a spectral point $\phi_S$ and multiply its logarithm by a scale factor to obtain a price $H$.

There is one more requirement. Imagine opening an empty laboratory down the street. Its only index has one possible value, so it contributes a one-dimensional factor to the tensor. Adding this idle site should leave every existing price unchanged. A family of prices that agrees in this way as we add sites is called \emph{compatible}. Once we impose this requirement throughout the plane and fix the prices of the wires, the price of every common label is determined.

Imagine stretching a rubber band tightly around a collection of sites $I$. It traces the boundary of their convex hull. Write $\Delta(I)$ for half the length of this boundary. Around a segment the band travels out and back, so $\Delta(I)$ is the length of the segment. At a single point we set $\Delta(I)=0$.

\boxnote{Euclidean prices in the plane~\cite[Theorems 1.1 and 5.3]{A01}}{
There exists a compatible system of prices that assigns every binary wire its Euclidean length. Every such system on the whole plane gives
\[
 H(D_I(d))=\Delta(I)\bits d .
\]
For $\Delta(S)>0$ the price takes the form $H(T)=\Delta(S)\bits\phi_S(T)$. Since independent labels combine by tensor product, the price of $Y=\bigotimes_\nu D_{I_\nu}(d_\nu)$ is
\[
 w(Y)=\sum_\nu \Delta(I_\nu)\bits d_\nu .
\]
The price of a general tensor may depend on the system.}

\subsection{The cost of moving a copy}
For Alice at $(-1,0)$, Bob at $(1,0)$ and Carol at $(0,h)$, the triangle has one side of length 2 and two of length $\sqrt{1+h^2}$. Taking half the perimeter gives
\[
 w(h)=1+\sqrt{1+h^2},\qquad
 w(h)-w(0)=\sqrt{1+h^2}-1 .
\]
At height 1 the price is $1+\sqrt2$, strictly between the two bounds we found above.
\begin{figure}[htbp]
\centering
\raisebox{0pt}[105.07922pt][0pt]{\includegraphics{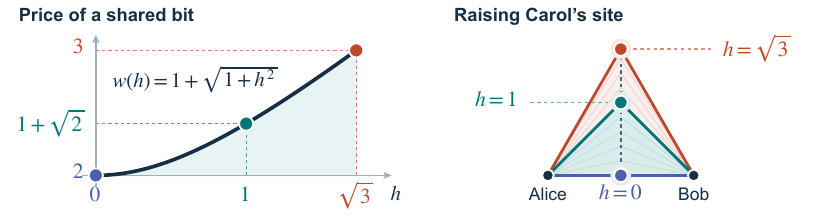}}
\caption{The base has length 2. A copy on the segment is free. Raising it to height 1 adds $\sqrt2-1$. Raising it to the apex of an equilateral triangle adds 1.}
\end{figure}

Carol can move a little way off the line with very little effect on the price. To see how the extra cost depends on height, rationalize the difference,
\[
 \sqrt{1+h^2}-1=\frac{h^2}{\sqrt{1+h^2}+1}\sim h^2/2.
\]
Thus doubling a small height roughly quadruples the extra cost. Halving every coordinate in the last diagram gives the unit equilateral triangle of Section~\ref{sec:start}. A common bit has price $3/2$. Three independent edge bits have total price $1+1+1=3$. With 256 choices per label, each label carries eight bits, so the respective prices become 12 and 24.

On the unit triangle the cheapest construction for a single common bit still uses two wires and costs 2. The price $3/2$ is a lower bound. The question is whether a construction for many bits can come close to it on average.

\subsection{Why half the perimeter?}
Why should local operations lead to a formula involving the boundary of a polygon? We can see where the perimeter comes from by projecting the three sites onto a line. The extreme points determine the cost of a common bit on that line. A site between the extremes adds nothing, just as Carol did at the start of this section. As we rotate the line, the distance between the extremes changes. What is its average?

Call this distance the width $b(\theta)$ in direction $\theta$. Imagine walking around the boundary of a convex polygon while watching your shadow on the line. Starting at the leftmost projection, your shadow travels to the rightmost point and back. Its total journey is twice the width. Edge $i$ of length $\ell_i$ and direction $\theta_i$ contributes the absolute length of its projection. Thus
\[
 2\,b(\theta)=\sum_i \ell_i|\cos(\theta-\theta_i)| .
\]
Over a half-turn the average of $|\cos|$ is $2/\pi$. A polygon therefore has mean width equal to its perimeter divided by $\pi$. A segment of length $L$ has mean width $2L/\pi$. The factor $\pi/2$ that restores the length of a segment gives exactly half the perimeter for a polygon.
\begin{figure}[htbp]
\centering
\raisebox{0pt}[109.27036pt][0pt]{\includegraphics{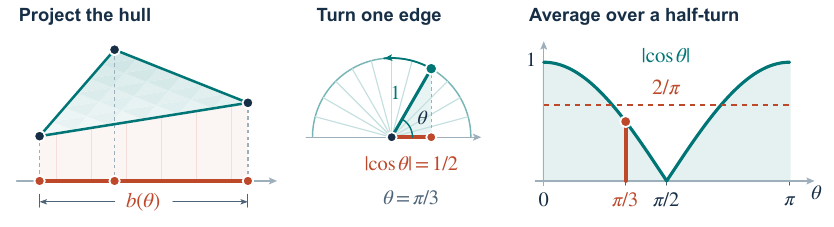}}
\caption{The projection on the left has width $b(\theta)$. The curve on the right shows the fraction of an edge that survives projection as the angle varies. The dashed line marks its average. In higher dimensions the analogous quantity is normalized mean width, which differs from surface area and total edge length.}
\end{figure}

In higher dimensions a random projection gives the same calibration. Choose $g$ with independent standard normal coordinates. Its direction is uniform, and the projected coordinate of $x$ along $g$ is $\langle g,x\rangle$ up to the common factor $\|g\|$. By symmetry, the expected minimum of these coordinates is the negative of the expected maximum. Thus the \emph{normalized mean width} can be written in terms of just one extreme~\cite[Section 5]{A01},
\[
 W(S)=\sqrt{2\pi}\,\mathbb E\max_{x\in S}\langle g,x\rangle .
\]
Translating all sites by $a$ adds $\langle g,a\rangle$, which has mean zero. For $S=\{0,v\}$ the maximum is the positive part of a centered normal variable with standard deviation $\|v\|$. Its expectation is $\|v\|/\sqrt{2\pi}$, so $W(S)$ again gives the length of the segment.

\subsection{Why averaging ranks misses a rule}
Projecting the sites told us what to charge for one shared label. To use this price in a calculation, we must also assign prices to the intermediate tensors. A natural idea is to average the logarithms of flattening ranks over cuts. A binary wire contributes one bit whenever a cut separates its endpoints. Suitable weights recover the wire lengths, and the average still adds under tensor products. What happens when we give the sites a choice between two alternatives?

To test direct sums, place a horizontal one-bit wire $U$ and a vertical one-bit wire $V$ along two sides of a square. Give the unused sites one-dimensional factors. A vertical cut separates the endpoints of $U$ and leaves the endpoints of $V$ together. A horizontal cut reverses the roles. Averaging the two log ranks and exponentiating gives the geometric mean in Table~\ref{tab:geometry1}.
\begin{comparison}{A geometric mean of cut ranks fails the direct sum test}{geometry1}
\small
\begin{tabular}{@{}lccc@{}}\toprule
Tensor & Vertical cut & Horizontal cut & Geometric mean of ranks\\\midrule
$U$ &2&1&$\sqrt2$\\
$V$ &1&2&$\sqrt2$\\
$U\oplus V$ &3&3&$3$\\\bottomrule
\end{tabular}
\end{comparison}
The direct sum rule would give $\sqrt2+\sqrt2=2\sqrt2$. The geometric mean gives $3$. The order of the two operations matters. In one calculation we average the ranks geometrically for each wire and then add. In the other we add the ranks at each cut and then take the geometric mean. Even an ordinary sum of two outputs will require us to control this distinction.

Suppose $m$ constructions produce tensors $T_a$ in the same format on the same sites. First store the outputs in disjoint blocks. Then let each site send corresponding basis vectors in all blocks to the same output vector. The block labels disappear and the outputs add. This local conversion from the direct sum to the ordinary sum gives, for $\Delta(S)>0$,
\begin{equation}\label{eq:branches}
\begin{aligned}
 H\Big(\sum_{a=1}^m T_a\Big)
 &\le\Delta(S)\log_2\sum_{a=1}^m2^{H(T_a)/\Delta(S)}\\
 &\le \max_a H(T_a)+\Delta(S)\log_2 m .
\end{aligned}
\end{equation}
The first inequality uses the exact direct sum rule for $\phi_S$. The second charges every branch as much as the most expensive one. A cancellation in the ordinary sum can lower the output price further~\cite[\S1.1]{A01}.

For example, take the corners of a unit square, so $\Delta(S)=2$, and suppose two branches cost 2 and 6. Charging both at the higher price gives $6+2=8$. Using their individual prices gives
\[
  2\log_2(2^{2/2}+2^{6/2})=2\log_2(2+8)\simeq6.644 .
\]
The estimates agree when the branches cost the same. In Section~\ref{sec:bound} we will change the shape of a rectangle to adjust the prices of two competing pairings.

For a fixed field, the strongest lower bound that these planar prices give for a tensor $T$ is
\[
 P(T)=\sup_H H(T),
\]
where $H$ runs over compatible systems realizing Euclidean wire lengths on the whole plane. Replacing $H(T_a)$ on the right of \eqref{eq:branches} by $P(T_a)$ gives an upper bound valid for every $H$ on the left. Taking the supremum there shows that $P$ obeys the same sum inequality. On a product of independent shared labels, all systems already give the same answer.

\subsection{How three edges produce a common label}
We now have a candidate price and a reason to look beyond individual cuts. To see what forces the price on a triangle, we can start with the construction itself. Recall the difficulty Alice faced. She had to name the same word as Bob and Carol without seeing the wire between them.

Give each edge an independent label from 1 to $n$. As in Section~\ref{sec:start}, Alice sees $(k,i)$, Bob sees $(i,j)$ and Carol sees $(j,k)$. Suppose the surviving triples were all arithmetic progressions $(i,i+b,i+2b)$. From the endpoints $4$ and $10$, Alice could fill in the missing $7$. Bob, seeing $4$ and $7$, could infer $10$. Carol could recover $4$ from $7$ and $10$. All three could use the full triple $(4,7,10)$ as their shared word.

The difficulty is that no one sees enough to check that the three numbers are equally spaced. Can the three enforce equal spacing with a separate test at each corner?

Choose a large set $B\subseteq\{1,\ldots,\lfloor n/3\rfloor\}$ that contains no three distinct numbers in arithmetic progression. We use its elements as allowed step sizes. Bob and Carol each check one step. Alice sees the two endpoints, so she checks half their difference. In that order, the tests are
\[
 j-i\in B,\qquad k-j\in B,\qquad k-i\in 2B,
 \qquad 2B=\{2b:b\in B\}.
\]
If all three tests pass, $B$ contains both steps and their average, since $((j-i)+(k-j))/2=(k-i)/2$. Two unequal steps and their average would give the very progression we excluded from $B$. Hence the steps agree. We used a set with no progressions of distinct \emph{steps} to make every surviving triple of \emph{labels} a progression.

For instance, let $n=12$ and $B=\{1,3,4\}$. The triple $(4,7,10)$ passes all three tests. For $(4,5,8)$, Bob accepts the step $1$ and Carol accepts the step $3$. Alice sees only the endpoints $(4,8)$, yet she can reject the triple because half the gap is $2$, which is missing from $B$.

How many different words can the three share this way? There are sets $B$ of size $n^{1-o(1)}$ with the required property. This notation means that $\log |B|/\log n$ tends to one. For each $b\in B$, at least $n/3$ starting values fit because $2b\le 2n/3$. Counting the choices of starting value and step gives $n^{2-o(1)}$ surviving triples. On the unit triangle the three wires cost $3\log_2 n$ bits and the shared word carries nearly $2\log_2 n$ bits. This is where the ratio $3/2$ comes from.

The same tests work on a triangle with unequal sides. Let $\delta$ be the price of a common bit. The output price cannot exceed the cost of the three wires, so
\[
 (2-o(1))\delta\log_2 n\le
 (\text{sum of the side lengths})\log_2 n .
\]
Dividing by $\log_2 n$ and taking the limit gives the half-perimeter upper bound~\cite[pp.~24--25]{A01}.

\textit{Why the price cannot be smaller.}
The reverse argument in~\cite[\S5]{A01} compares the triangle with its reflection. It first uses convexity to show that adding copies inside a convex hull leaves the price unchanged. Write $\delta(K)$ for the resulting price of a common bit on a hull $K$. The relevant addition of two sets is the \emph{Minkowski sum} $K+L=\{x+y:x\in K,\ y\in L\}$. For instance, adding a segment to a point translates the segment by that point.

First consider a price that scales in proportion to length. In this case a copying inequality gives exact additivity whenever we add a segment. This explains the choice of a reflection. The set $T+(-T)$ consists of all differences of two points of the triangle $T$. It is a hexagon, and we can build it by adding three segments, one from the origin to each oriented edge vector of $T$. Its price is therefore the sum of those three lengths, the perimeter of $T$.

We can also bound the price of the hexagon by adding the prices of its two triangles. Each triangle costs at most half its perimeter by the construction above. Together these estimates give
\[
 \operatorname{per}(T)=\delta(T+(-T))
 \le\delta(T)+\delta(-T)\le\operatorname{per}(T).
\]
The two ends of this chain are equal. If either triangle cost less than half its perimeter, the last inequality would be strict. The proof in~\cite[\S5]{A01} reduces the general case to prices that scale with length and extends the argument to general polytopes.

\subsection{Why compatible prices exist}
We have shown what a compatible family of prices must charge for a common bit. We still need to know that such a family exists. The proof in~\cite[\S\S7--16]{A01} argues by contradiction. Suppose the spectral space could accommodate at most $k$ independent Euclidean directions. The difficult step in that proof turns the absence of higher-dimensional cubes into a way of simulating computational networks with fewer resources. Here is how such a saving leads to a contradiction.

Write $Z$ for the exact output of a network, $\widehat Z$ for the output of its cheaper simulation and $I$ for a borrowed wire. The simulation guarantees $H(Z-\widehat Z)<H(I)$. Now use the resources saved by the simulation to check its computation and add $I$ to the answer. When the simulated network is the very one performing this check, its exact output satisfies $Z=\widehat Z+I$. Subtracting $\widehat Z$ gives $Z-\widehat Z=I$. The guarantee would now read $H(I)<H(I)$.

To implement this argument within the budget, the program receives its own encoding as part of the input and checks a finite computation history. The arithmetic version also tracks denominators, norms and divisibility. There the contradiction takes the form of two estimates for one auxiliary tensor. Its price must be at least $2E-O(\log h)$ and at most $2E-cE$, with $c>0$ and $E/\log h\to\infty$. The saving $cE$ eventually exceeds the entire logarithmic allowance. This diagonal argument has a precedent in Williams's route from faster algorithms to circuit lower bounds~\cite[\S15]{A02}\cite{C04}.

\subsection{Entanglement distribution with postselection}\label{sec:postselection}
Return to the unit equilateral triangle. The extraction retained $q=n^{2-o(1)}$ of the $n^3$ possible triples. If the original triples all have equal weight, how often do we actually keep one? Quantum entanglement gives a setting where the answer has a direct experimental meaning.

Let laboratories at a finite set $S$ of distinct sites in the plane share independent maximally entangled pairs. Edge $e$ has length $\ell_e$ and carries the normalized state
\[
 |\Phi_{r_e}\rangle=r_e^{-1/2}\sum_{j=1}^{r_e}|j\rangle|j\rangle .
\]
The desired state is the normalized common label
$|\mathrm{GHZ}_q\rangle=q^{-1/2}\sum_{j=1}^q|j\rangle^{\otimes |S|}$. Each laboratory applies a local filter. We keep the trial only if all the filters succeed. This selection of trials is called \emph{postselection}.

A fixed successful branch of a local protocol on pure states acts by a product of local linear maps. Conversely, given a restriction with nonzero output, we can rescale each map to have operator norm at most one and use it as a local filter~\cite{D03}. The rescaling changes the probability of success but leaves the normalized output unchanged.

The total cost of the pairs is $C=\sum_e\ell_e\log_2 r_e$. Monotonicity gives $C\ge\Delta(S)\log_2 q$ for exact conversion. For an approximate output $|\psi\rangle$ of norm one, measure agreement by the \emph{fidelity} $F=|\langle\mathrm{GHZ}_q|\psi\rangle|^2$. It equals one for the target and zero for an orthogonal state. The correlation inequality of~\cite[Theorems 5.8 and 8.3]{A02} gives, for $\Delta(S)>0$,
\[
 F\le \min\{1,\,2^{C/\Delta(S)}/q\}.
\]
Indeed, for $F>0$ the target price is at most the output price plus $\Delta(S)\log_2(1/F)$, and the output price is at most $C$. For $F=0$ the bound holds directly. A cost shortfall of $t\Delta(S)$ limits the fidelity on the retained trials to $2^{-t}$, however rare those trials are.

On the unit triangle, three pairs of dimension $n$ give $C=3\log_2 n$ and $\Delta(S)=3/2$. Exact conversion requires $q\le n^2$. Grouping two laboratories together gives the same bound. The matrix rank across that cut, called the Schmidt rank, is $n^2$ for the input and $q$ for the target.

The progression-free construction attains this exponent with the laboratories working separately. Local coordinate projections and relabelings give exactly $|\mathrm{GHZ}_q\rangle$ on success, with $q=n^{2-o(1)}$. The cost per common bit tends to
\[
 \frac{3\log_2 n}{\log_2 q}\longrightarrow\frac32 .
\]
This settles the capacity question in Section~\ref{sec:start}. What about Bob's discarded trials? The filter retains $q$ equally weighted terms out of $n^3$, so its success probability is $q/n^3=n^{-1-o(1)}$. We need $n^3/q$ independent trials on average for one success. In this construction the cost per bit approaches its lower bound at the same time as the probability of success tends to zero. A deterministic protocol would have to succeed on every trial.

The fidelity bound measures error by an ordinary inner product. A computer that keeps only the low bits of an integer can treat two widely separated values as identical. We next ask how much of the same lower bound survives that change.

\Needspace{10\baselineskip}
\readinggroup{II}{Finite precision}{Which costs survive when}{a calculation loses digits?}
\section{Arithmetic stability under two kinds of error}\label{sec:two}
\subsection{Size and divisibility}
A six-bit register cycles through 64 readings. Start at 1 and advance by 64 steps. The register still reads 1. In Section~\ref{sec:start} we also allowed the score to drift by a small fraction. Recovering 1 from that score now takes two corrections,
\[
 1=\underbrace{(65+1/16)}_{Z}+
 \underbrace{(-64)}_{G}+\underbrace{(-1/16)}_{L}.
\]
The correction $G$ has no effect on the six low bits, while $L$ is small in ordinary absolute value. We can also go around the register in the opposite direction, writing $1=(-63+1/16)+64-1/16$. In each case the score $Z$ uses four fractional bits.

Can we describe both corrections as small? For $L$ the usual absolute value works. For $G$ we need a measure that gets smaller each time one more low bit agrees. To count matching digits in any prime base $p$, write a nonzero rational $x$ as $p^m a/b$ with neither $a$ nor $b$ divisible by $p$. A negative $m$ means that the extra factors of $p$ occur in the denominator. We call $m$ the \emph{$p$-adic valuation} and use it to define the \emph{$p$-adic absolute value},
\[
 v_p(x)=m,\qquad |x|_p=p^{-m},\qquad |0|_p=0 .
\]
Two integers agree modulo $2^q$ precisely when their difference has $2$-adic absolute value at most $2^{-q}$. Thus $64$ has ordinary size $64$ and $2$-adic size $1/64$. The two sizes switch for $1/64$.

The two corrections are small in their respective measures, $|G|_2=1/64$ and $|L|=1/16$. Their sum $G+L=-1025/16$ is large in both. Its ordinary size exceeds 64 and its $2$-adic size is 16. To keep track of the rounding accuracy and the surviving bits, we have to keep the two corrections separate.

\subsection{Can two small corrections hide a missing direction?}
Consider a table with two identical diagonal entries and two unwanted off-diagonal entries. One unwanted entry can be removed by a full turn of the register and the other by rounding. Together the corrections turn a rank-one table into the identity matrix,
\[
 I_2=\underbrace{\begin{pmatrix}1&-64\\-1/64&1\end{pmatrix}}_{Z}
  +\underbrace{\begin{pmatrix}0&64\\0&0\end{pmatrix}}_{G}
  +\underbrace{\begin{pmatrix}0&0\\1/64&0\end{pmatrix}}_{L}.
\]
The second row of $Z$ is $-1/64$ times the first. After the corrections the rows are independent. Replace 64 by $2^q$. Both errors now have size $2^{-q}$ in their respective measures, yet the rank still doubles. The entry $-2^{-q}$ shows what we paid for this effect. Each extra low bit we protect requires one more fractional bit in $Z$.

Could either correction hide a missing direction on its own? Suppose first that $I_r=Z+G$ and $G$ has even integer entries. Reducing modulo 2 leaves $Z$ equal to the identity. Its determinant is odd, so $Z$ has full rank $r$ over the reals.

If $I_r=Z+L$, measure the total error by the Frobenius norm $\|L\|_F=(\sum_{ij}|L_{ij}|^2)^{1/2}$. Suppose $\|L\|_F\le\varepsilon\sqrt r$, where $\sqrt r=\|I_r\|_F$. On every direction that $Z$ sends to zero, $L$ must act as the identity. Choose an orthonormal basis of this kernel and extend it to the whole space. The squared Frobenius norm is the sum of the squared lengths of the images of these basis vectors. Each missing direction contributes one, so
\[
 \Rk Z\ge(1-\varepsilon^2)r .
\]
At $r=100$, a relative error of $10\%$ leaves room for just one missing direction.

\subsection{A determinant measured in two ways}\label{sec:rank-digits}
Return to the case of two corrections, this time with a limited supply of fractional bits. Adding the full turns $G$ back to $Z$ leaves a matrix close to the identity. How much rank could $G$ have restored? Following~\cite[Theorem 2.1]{A02}, we measure the same determinant twice. Each restored direction forces more factors of two into the determinant. Closeness to the identity puts a ceiling on its size. We sharpen this ceiling by asking how much error the missing directions have already cost us.

Assume $I_r=Z+G+L$ with $\|L\|_F\le\varepsilon\sqrt r$, $0\le\varepsilon<1$. Let $Z$ have entries in $2^{-b}\mathbb Z$ and $G$ have entries in $2^q\mathbb Z$, with integers $b\ge0$ and $q\ge1$. Thus $b$ counts the fractional bits available to $Z$ and $q$ counts the low bits unaffected by $G$. Put
\[
 B=Z+G=I_r-L,\qquad s=\Rk B,\qquad R=\Rk Z.
\]
The kernel argument gives $s\ge(1-\varepsilon^2)r>0$. Select $s$ rows and $s$ columns of $B$ whose intersection has nonzero determinant $D$.

Suppose $R\le s$. Each selected row of $B$ is the sum of a row from $Z$ and one from $G$. Expand the determinant by choosing one source for each row. Any term with more than $R$ rows from $Z$ vanishes by linear dependence. Every surviving term must therefore use at least $s-R$ rows from $G$.

If a term uses $k\le R$ rows from $Z$, we can factor out $2^{-bk}$ from those rows and $2^{q(s-k)}$ from the others, leaving an integer determinant. The exponent $q(s-k)-bk$ is smallest at $k=R$. Thus all terms are integer multiples of $2^{q(s-R)-bR}$. Their sum is nonzero by our choice of rows and columns, so
\[
 |D|\ge 2^{q(s-R)-bR}.
\]

For the upper bound, we could allow the entire error $\varepsilon\sqrt r$ to fall on the selected submatrix. This would give a norm bound of $\sqrt s+\varepsilon\sqrt r$. But $B$ already incurs one unit of squared error on each of the $r-s$ directions in its kernel. How much freedom remains on the other $s$ directions?

Let $P$ be the orthogonal projection onto the row space of $B$. On the kernel of $B$, both $B$ and $P$ vanish. On its orthogonal complement, $P$ acts as the identity. Summing the squared errors over an orthonormal basis adapted to these two spaces gives
\[
 \|I_r-B\|_F^2=(r-s)+\|P-B\|_F^2 .
\]
Hence $\|P-B\|_F^2\le\varepsilon^2r-(r-s)\le\varepsilon^2s$. Since $\|P\|_F=\sqrt s$, the entire matrix $B$ has norm at most $(1+\varepsilon)\sqrt s$. The same bound holds for the selected submatrix. The geometric mean of its $s$ singular values is $|D|^{1/s}$, at most their root mean square. Thus $|D|\le(1+\varepsilon)^s$.

Comparing the two estimates and taking binary logarithms gives $R\ge s\,[q-\bits(1+\varepsilon)]/(q+b)$. This also holds when $R>s$. Since $q\ge1$ and $\varepsilon<1$, the bracket is positive. Using $s\ge(1-\varepsilon^2)r$ gives our refinement of the rank bound,
\[
 \boxed{\displaystyle
 \frac Rr\ge(1-\varepsilon^2)\,
 \frac{q-\bits(1+\varepsilon)}{q+b}.}
\]
Even at $q=1$, the raw matrix $Z$ needs rank proportional to $r$ for every fixed $\varepsilon<1$ and fixed $b$. In the opening example $s=2$, $R=1$ and $b=q$. The denominator of the tiny entry cancels every factor of two contributed by the large one. When both $b/q$ and $\varepsilon$ tend to zero, the bound forces $R/r$ to tend to one.

\subsection{A gap invisible to every flattening rank}
At three sites we can still form a matrix by grouping two sites together. We have three ways to do this. Can we recover the full cost of sharing by testing the rank of all three matrices?

Place the sites at the vertices of a unit equilateral triangle. In one table all three sites must agree. In a second table one site displays 1 and the other two agree on some value greater than 1. For example, $(1,3,3)$ and $(3,1,3)$ occur in the second table, while $(3,3,3)$ occurs in the first. With $d\ge2$ possible values we obtain two tensors of format $d\times d\times d$,
\[
\begin{aligned}
 Y&=\sum_{j=1}^d e_j\otimes e_j\otimes e_j,\\
 U&=\sum_{j=2}^d\big(e_1\otimes e_j\otimes e_j+
 e_j\otimes e_1\otimes e_j+e_j\otimes e_j\otimes e_1\big).
\end{aligned}
\]
In a flattening of $U$, put one site on the rows and the other two on the columns. A column such as $(3,3)$ requires row 1, while $(1,3)$ requires row 3. Each column admits at most one row, so distinct rows have disjoint supports. Every row occurs. Both $Y$ and $U$ therefore have rank $d$ across every cut.

Now compare their prices using $P$ from Section~\ref{sec:geo} over the complex numbers. Each of the three sums in $U$ is a wire with $d-1$ values, accompanied by a fixed vector at the remaining site. The half-perimeter formula for $Y$ and the sum bound \eqref{eq:branches} for $U$ give
\[
 P(Y)=\tfrac32\bits d,\qquad
 P(U)\le\bits(d-1)+\tfrac32\bits3 .
\]
For $d=64$ the price of $Y$ is 9 and the upper bound for $U$ is about 8.355. Each doubling of the alphabet adds $3/2$ to the first price and just over one to the second bound. By $d=4096$ the gap is at least 3.62 to two decimal places, and it grows without bound~\cite[p.~3]{A02}.

Once we have a positive gap at a fixed alphabet size, we can amplify it by taking copies. Each $H$ is additive on tensor products, so $P(T^{\otimes n})=nP(T)$. For different tensors the maximizing systems may differ, giving the general inequality $P(T\otimes U)\le P(T)+P(U)$.

How well can we approximate $Y$ starting from $U$? Normalize both states as in Section~\ref{sec:postselection}. Substituting the upper bound on $P(U)$ for the resource cost in the correlation inequality gives
\[
 F\le\min\!\left\{1,\frac{3(d-1)^{2/3}}{d}\right\}.
\]
Every Schmidt rank test allows exact preparation, yet the conditional fidelity tends to zero. The three pairings in $U$ enter as alternatives in a coherent sum. In the triangle construction we had all three labels available at once, one on each edge. Their tensor product supplied a more expensive resource.

\subsection{The two-error bound}
Rank tests can miss a growing price gap even with exact entries. To handle rounding and lost digits together, we now ask about the price $P$ itself. Take a product $Y$ of shared labels with geometric price $w(Y)$. If we use relatively few fractional bits and the relative rounding error vanishes, then producing many copies of $Y$ still costs at least $w(Y)$ per copy in the limit.
\begin{theorem}[Planar specialization of \cite{A02}, Corollary 1.2]
On a fixed finite set $S$ in the plane, let $Y$ be a product of independent shared labels. For each $n$ let $Z_n$ approximate $n$ copies of $Y$ in the sense that
\begin{equation}\label{eq:two}
 \begin{gathered}
 Y^{\otimes n}= Z_n+G_n+L_n,\\
 Z_n\in 2^{-b_n}\mathbb Z,\qquad G_n\in 2^{q_n}\mathbb Z
 \quad\text{entrywise}.
 \end{gathered}
\end{equation}
Suppose the integer bit counts satisfy $b_n\ge0$, $q_n\ge1$, $b_n/q_n\to0$, and the relative error $\|L_n\|_F/\|Y\|_F^n$ tends to zero. Then
\begin{equation}
 \liminf_{n\to\infty}\frac{P(Z_n)}n\ge w(Y).\label{eq:asym}
\end{equation}
If $Z_n$ is a sum of $2^{o(n)}$ branches, each obtained from a product of wires by local linear maps, at least one branch has weighted wire length at least $nw(Y)-o(n)$. \end{theorem}
A wire of length $\ell$ and dimension $d$ contributes $\ell\bits d$. On the unit triangle the most expensive branch therefore costs at least $1.5n-o(n)$ for $n$ independent common bits~\cite[Corollary 1.2]{A02}.

Why limit the number of branches? With $2^n$ branches we could assign one to each binary word of length $n$. Each would produce a single outer product at zero wire cost. Their sum would give the exact shared label, with all $n$ bits of information carried by the branch index. In general the branches are terms in a sum and can cancel. The theorem bounds the cost of the most expensive term. To discuss average running time we would also need probabilities for the executions.

\textit{A finite bound.}
To see how the two errors affect the price, drop the subscripts $n$ and write $Y=Z+G+L$. Count all $D_Y$ entries of $Y$, including zeros. Define
\[
 \varepsilon=\frac{\|L\|_F}{\|Y\|_F},\qquad
 \alpha=\bits(1+3\varepsilon),\qquad \beta=\frac b{b+q}.
\]
When $\alpha+\beta<1$, the finite estimate of~\cite[Theorem 1.1, Eq.~(1.1)]{A02} reads
\begin{equation}\label{eq:finite}
\begin{aligned}
 &(1-\alpha-\beta)\big[w(Y)-P(Z)\big]\\
 &\quad\le(\alpha+\beta)\operatorname{diam}(S)\bits D_Y+\Delta(S)\bits3 .
\end{aligned}
\end{equation}
The left side measures the saving we hope to achieve by allowing errors. On the right, $\operatorname{diam}(S)$ is the largest distance between sites. The factor $\alpha$ grows with the relative norm error, and $\beta$ is the fraction of the $b+q$ bits used for the fractional part.

Apply \eqref{eq:finite} to $Y^{\otimes n}$ and divide by $n$. The table has $D_Y^n$ entries, so the logarithm of its size contributes just $\bits D_Y$ per copy. Its coefficient tends to zero with $\alpha+\beta$, while the last term vanishes as $1/n$. Thus the limit inferior of the price per copy is bounded below by $w(Y)$. For $2^{o(n)}$ branches the cost of combining them in \eqref{eq:branches} also vanishes per copy.

\begin{comparison}{Assumptions in the asymptotic two-error estimate}{two2}
\small
\setlength{\tabcolsep}{4pt}
\begin{tabularx}{\linewidth}{@{}L{.23\linewidth}Y Y@{}}\toprule
Hypothesis & Role & What can go wrong\\\midrule
Relative error tends to zero & The norm error cannot supply the target by itself. & $L=Y$ and $Z=G=0$ would give no information.\\
$b/q\to0$ & Preserves the divisibility gain in the determinant. & For $b=q$ the $2$ by $2$ example keeps only half the rank.\\
Subexponential branch count & The sum overhead vanishes per copy. & Enumerating all labels leaves only simple terms.\\
Product of shared labels & Supplies symmetry and a known price. & For a general target, different spectral points may assign different prices.\\
\bottomrule
\end{tabularx}
\end{comparison}

\subsection{How the proof treats several sites}
A square grid of side $N$ contains roughly $N^2$ points but only about $4N$ on its boundary. If we can confine a correction to the boundary, its cost per point shrinks as the grid grows.

In the proof of~\cite[\S\S5--8]{A02}, the authors allow both kinds of error in a local conversion. They place a copy of the network at each lattice point in a large Euclidean box. Inside the box they join outputs to inputs of neighboring copies, summing over each shared index. The boundary retains enough information to recover the shared labels. In fixed dimension $k$, the number of interior sites grows as $N^k$ and the number of boundary sites as $N^{k-1}$. The cost of the boundary correction per interior site therefore falls in proportion to $1/N$.

The construction also records which copies involve a norm error, which involve a divisibility error and which remain unchanged. Counting these patterns extends the argument about marked positions in Section~\ref{sec:spectrum} to three possibilities per position. The resulting term is the ternary entropy in~\cite[Theorem 8.1]{A02}, bounded above by $\log_2 3$. The proof in~\cite[\S\S9--15]{A02} proceeds by induction. Given the geometry in dimension $k$, the authors prove stability in that dimension and use it to construct the geometry in dimension $k+1$. When $G=0$, Theorem 8.1 also allows arbitrary real or complex entries. We use that case for approximate models.

\subsection{Finite-size effects on the unit triangle}
How quickly does our lower bound approach $3/2$? For $n$ common bits the table has $2^{3n}$ entries. Allow one fractional bit, require divisibility by $2^n$ and limit the relative norm error to $1/n$. Then $\alpha+\beta$ is at most $x=\log_2(1+3/n)+1/(n+1)$. For $x<1$, inequality \eqref{eq:finite} yields
\[
 \frac{P(Z_n)}{n}\ge \frac32-\frac{3x+1.5(\log_2 3)/n}{1-x}.
\]
With at most $n^2$ branches, we subtract another $3\log_2(n)/n$ from the right side to account for the sum in~\eqref{eq:branches}. What remains bounds the cost per copy of the most expensive branch from below.

\begin{comparison}{Finite lower bounds for the unit equilateral triangle}{two1}
\small
\begin{tabular}{@{}rrrr@{}}\toprule
$n$ & $x$ & \shortstack[r]{Price per copy\\lower bound} & \shortstack[r]{Largest branch cost per copy\\lower bound}\\ \midrule
$10$ & $0.46942$ & $-1.6023$ & $-2.5989$\\
$100$ & $0.05255$ & $1.3085$ & $1.1092$\\
$1\,000$ & $0.00532$ & $1.4816$ & $1.4517$\\
$10\,000$ & $0.00053$ & $1.4982$ & $1.4942$\\
\bottomrule\end{tabular}
\end{comparison}
At ten copies the numerical estimate is negative, so the elementary lower bound of zero is stronger. At a thousand copies the guarantee is about $1.482$ per copy for the price and $1.452$ for the most expensive branch. The difference between the last two columns is the extra allowance for combining branches. All values are rounded.

A register gives us a concrete reason to separate rounding from divisibility. In number theory the same two errors arise when we try to reconcile different measurements of a single algebraic number.

\Needspace{7\baselineskip}
\section{Comparing one tensor across places}\label{sec:trace}
In our $2$ by $2$ example, the entries $-64$ and $-1/64$ multiplied to one. We saw the same cancellation in a single number. The ordinary and $2$-adic sizes of 64 are 64 and $1/64$. To recover this balance for a general rational number we have to include all its prime factors.

\subsection{The product formula and the depth of a rank drop}
Take $x=12/5$. Since $12=2^2\cdot3$, we have $|x|_2=1/4$ and $|x|_3=1/3$. The factor of 5 occurs in the denominator, so $|x|_5=5$. All other primes give absolute value 1. Multiplying these measurements by the ordinary absolute value gives
\[
 \frac{12}{5}\cdot\frac14\cdot\frac13\cdot5=1.
\]
Each prime factor in the numerator or denominator cancels exactly once. Unique factorization gives the same identity for every nonzero rational number. The ordinary absolute value and the absolute values associated with primes represent the different \emph{places} of $\mathbb Q$. In logarithms, the contributions from all places sum to zero.

Consider $M_m=\operatorname{diag}(1,p^m)$ for a prime $p$ and $m\ge1$. Its determinant contributes $m\log p$ at the ordinary place and $-m\log p$ at the prime $p$ in the logarithmic product formula. What information does $m$ carry? Every $M_m$ has rank 2 over the rationals and rank 1 modulo $p$. To tell the matrices apart, reveal the digits of the second diagonal entry one at a time, starting with the lowest. We see $m$ zeros before the first 1. The determinant thus records the depth of the rank drop. For a rectangular matrix or a higher-order tensor, we would like a measure that also remembers which sites share a label~\cite[Introduction]{A06}.

\subsection{Two real values of one number}
Even the instruction to measure ordinary size becomes ambiguous when we work with algebraic numbers. In the field $\mathbb Q(\sqrt2)$ we can evaluate $a+b\sqrt2$, with $a,b$ rational, by sending $\sqrt2$ to either root of $t^2=2$. Both choices preserve addition and multiplication. We call these maps into the reals \emph{embeddings}. For $u=3+2\sqrt2$ the two values are approximately $5.828$ and $0.172$. Their product is $9-8=1$.

Raise both values to the power $m$. One grows quickly and the other shrinks just as quickly. Their sum
\[
 s_m=(3+2\sqrt2)^m+(3-2\sqrt2)^m
\]
is an integer because the terms involving odd powers of $\sqrt2$ cancel. This sum is the \emph{field trace} of $u^m$. Both values of $u$ solve $t^2-6t+1=0$, so $s_{m+2}=6s_{m+1}-s_m$. From $s_0=2$ and $s_1=6$, the recurrence gives the next two values, $34$ and $198$. In particular,
\[
 198-(3+2\sqrt2)^3=(3-2\sqrt2)^3\simeq 0.00505.
\]
The tiny value at the second embedding explains why the large value at the first embedding is so close to an integer.

A \emph{number field} $K$ is a finite extension of $\mathbb Q$ obtained by adjoining algebraic numbers. Its embeddings can take real or complex values. A single prime can also give rise to several places. How do we divide the contribution of one place of $\mathbb Q$ among the places of $K$ above it?

We keep the usual normalizations on $\mathbb Q$ and assign each place $v$ of $K$ a weight $n_v$ proportional to its local degree. For every nonzero $x\in K$ the product formula becomes
\[
 \sum_v n_v\log |x|_v=0,\qquad
 n_v=\frac{[K_v:\mathbb Q_{v_0}]}{[K:\mathbb Q]} .
\]
Here $v_0$ is the place of $\mathbb Q$ whose absolute value we extended to $v$. Completing the fields means adjoining limits of Cauchy sequences for the chosen absolute values, just as completing $\mathbb Q$ in the ordinary absolute value gives $\mathbb R$. The brackets count dimensions as vector spaces over the smaller fields.

In $K=\mathbb Q(\sqrt2)$ each real embedding has weight $1/2$. Look again at $x=12/5$, now viewed as an element of $K$. Both real embeddings give $12/5$, so together they still contribute $\log(12/5)$. The same principle applies at each prime because the weights above a given rational place sum to one. Thus passing to the larger field leaves the product formula for $12/5$ intact. The term \emph{adelic} describes the practice of studying these measurements together.

\subsection{How the field trace produces two errors}
The trace of $(3+2\sqrt2)^3$ gave us a way to write 198 as a large term plus a small error. Now take the trace of a tensor entry by entry. At one embedding we want the tensor to approximate a target $Y$. At a second embedding the entries might be huge, even if one wire suffices to generate them. We can exploit that wire by keeping the contribution from this embedding separate.

The construction in~\cite[\S16]{A02} first chooses a multiplier $\xi$ to control divisibility while retaining the target contribution. It then takes the trace of $\xi T$ or of a related expression involving tensor powers. In the diagram, $G$ denotes the divisible trace. The target contributes $Y$, the terms with inexpensive descriptions sum to $A$, and the small errors sum to $R$. Thus $G=Y+A+R$. Solving for $Y$ gives $Y=-A+G-R$.
\begin{figure}[htbp]
\centering
\raisebox{0pt}[125.29039pt][0pt]{\includegraphics{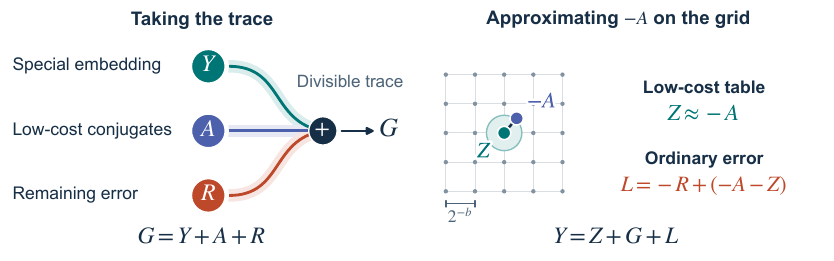}}
\caption{The multiplier controls divisibility while preserving the contribution of the special embedding. After clearing denominators and taking the trace, we replace $-A$ by a nearby inexpensive table $Z$ on the grid. The difference joins the ordinary error $L$.}
\end{figure}

We have the divisible correction $G$ and a small error $-R$. One obstacle remains. The two-error theorem requires the inexpensive approximation to lie on the grid $2^{-b}\mathbb Z$, and $-A$ may even have complex entries. If we can replace $-A$ by a nearby inexpensive table $Z$ on that grid, the discrepancy joins the ordinary error,
\[
  Y=Z+G+L,\qquad L=-R-A-Z .
\]
Rounding each entry separately risks destroying the very structure that made the table inexpensive. For example, rounding the entries of this rank-one matrix to the nearest integers gives
\[
 \begin{pmatrix}1&0.6\\0.6&0.36\end{pmatrix}=
 \begin{pmatrix}1\\0.6\end{pmatrix}(1,0.6)
 \quad\longmapsto\quad
 \begin{pmatrix}1&1\\1&0\end{pmatrix}.
\]
The rounded matrix has determinant $-1$, so its rank is two. Try rounding the factors instead. Replace $0.6$ by $5/8$ in each factor and multiply. The rank stays one for any such choice. The lower right entry, $25/64$, shows the price we pay in precision. Two factors with three fractional bits each can produce an entry with six.

\subsection{A price bound that survives rounding}
A \emph{polynomial certificate} extends this idea to a tensor price. Consider a network of wires. Once we fix the wiring, we can vary the entries of the local matrices freely without exceeding the price of the wires. Every output entry is a sum of products of matrix entries, hence a polynomial in these parameters~\cite[Definition 16.1]{A02}.

In general the certificate writes our tensor as a value of a family $\Phi(z)$ with integer polynomial entries and guarantees $P(\Phi(z'))\le u$ for every complex choice $z'$ of the parameters. We can now round the parameters while preserving the price bound. To control the resulting error we also need the degrees, the sizes of the parameters and the extent to which the polynomials amplify small changes.

How accurately can a low-price description approximate this tensor at other embeddings? We begin with the real and complex embeddings, called \emph{archimedean} places. Let the distinguished target have price $w$. At selected other archimedean places of total weight $\rho$, suppose the approximations have $Q$ bits of accuracy and certificates of price at most $w-g$. Here $g>0$ is the saving in price. Write $M$ for a bound on logarithmic size. One of the conditions in the archimedean transfer theorem~\cite[Theorem 16.4]{A02} is
\[
 \rho Q\ge M/g^4 .
\]
With $M$ and $\rho$ fixed, halving the saving $g$ multiplies the required precision by sixteen.

Under the remaining hypotheses of the theorem, a sequence of such inexpensive approximations cannot reach this precision. The theorem requires certificates of price at most $w+1$ at all embeddings, prescribed accuracy at the special embedding, a gap $g$ tending to zero sufficiently slowly and uniform growth conditions on parameters, degrees, dimensions and scales.

At a finite prime, accuracy means agreement of low digits. To relate this congruence to descriptions at complex embeddings, the finite-prime version~\cite[Theorem 16.7]{A02} lifts coefficients to a number field and interpolates on different complex sheets of a parameter variety.

\subsection{A global measure of size}
The threshold depends on a size bound. What should count as size when a common scale carries no information? The vectors $(3,4)$ and $(6,8)$ describe the same ratio. Their ordinary Euclidean lengths are 5 and 10. To make these measurements agree, look at the prime 2.

At every prime at least one of 3 and 4 has absolute value 1. Thus the maximum absolute value of the two coordinates is 1 at each finite place. For $(6,8)$ that maximum drops to $1/2$ at the prime 2 and stays 1 at all other primes. The extra factor of 2 in ordinary length cancels exactly. In logarithms both vectors have total size $\log 5$.

This quantity is the \emph{logarithmic height}. We use natural logarithms in the adelic comparison. Write $F_v(T)$ for the Euclidean norm of the entries at an infinite place and the maximum of their absolute values at a finite place. For a nonzero tensor $T$ set
\[
 h_F(T)=\sum_v n_v\log F_v(T).
\]
Scaling $T$ by $x\in K\setminus\{0\}$ adds $\sum_v n_v\log |x|_v$ to its height. The product formula makes this change zero, just as in our example.

\subsection{The adelic comparison inequality}
For a scalar, any gain at one place must be paid for at others. What limits the total loss of tensor price? Following~\cite{A06}, take a totally imaginary number field $K$, one with no real embeddings. Adjoining $i$ ensures this condition.

The adelic comparison theorem~\cite[Theorem A.1]{A06} supplies a global geometric functional $H$ and, for each $\lambda>0$ and each place $v$, a probability distribution on local functionals $P_v$. Recall that in Section~\ref{sec:two} we could multiply a tensor by any nonzero scalar without changing its planar price $P$. The local price $P_v$ also measures coefficient sizes, so we must now account for the operator norms of the local maps.

The theorem gives two bounds for every nonzero tensor $T$ over $K$,
\begin{align}
 P_v(T)&\le H(T)+\lambda\log F_v(T),\label{eq:adel1}\\
 \sum_v n_v\big(\mathbb E P_v(T)-H(T)\big)&\ge0.\label{eq:adel2}
\end{align}
Read the first line as a local upper bound. The shortfall from it is
\[
 g_v=H(T)+\lambda\log F_v(T)-P_v(T)\ge0 .
\]
Take expectations and add with weights $n_v$. The size terms sum to $\lambda h_F(T)$. By the second line, the remaining terms contribute at most zero. Hence
\begin{equation}
 \boxed{\quad 0\le\sum_v n_v\,\mathbb E g_v\le \lambda h_F(T).\quad}\label{eq:height}
\end{equation}
The height limits the total loss. To compute the expectation at $v$, hold the tensor fixed and average over the local functionals supplied by the theorem.

For example, let $\lambda=2$ and suppose the tensor has height $0.03$. Its weighted loss is at most $0.06$. If a proposed counterexample forced expected losses of at least $0.3$ at places of total weight $1/4$, those places alone would contribute
\[
  \tfrac14\cdot0.3=0.075>0.06 .
\]
Every other term is nonnegative, so the proposed tensor cannot exist. A single loss of 100 at a place of weight $10^{-5}$, however, would contribute only $0.001$.

An expected loss of at least $a$ at places of total weight $\rho$ forces $\rho a\le\lambda h_F(T)$. This gives us a way to rule out a proposed relation. Use it to build one tensor, bound its height from above and show that its local losses exceed that bound after weighting and scaling. Both calculations must use the same normalization of the tensor.

\subsection{Geometric sites and arithmetic places}
A \emph{site} tells us which indices a laboratory can process jointly. A \emph{place} tells us how to measure a coefficient. Imagine three laboratories at the vertices of a triangle, using rational entries throughout. We can measure every entry at 2, at 3 or with the ordinary absolute value. The sites stay fixed as we change places. Table~\ref{tab:trace1} shows which comparisons the applications use.

Two parts of this construction will return when we study random observations. The geometric encoding of finite statistics~\cite[Lemma D.2]{A06} leads to a prediction problem in Section~\ref{sec:information}. The local averaging operation uses Brownian stopping~\cite[Theorem C.25]{A06}, whose time scale we derive in Section~\ref{sec:heat}. We begin with an application where geometry alone already imposes a constraint. How much information must a multiplication distribute among the cells of a matrix?

\begin{comparison}{Which comparison does each application use?}{trace1}
\small
\setlength{\tabcolsep}{4pt}
\begin{tabularx}{\linewidth}{@{}L{.24\linewidth}Y Y@{}}
\toprule
Problem & Objects to study & Key comparison\\\midrule
Matrix multiplication and combinatorics & Independent wires, shared labels, computational graphs and set families. & The prices of independent wires and common labels bound the cost of local conversions.\\
$abc$ & Patterns of zeros and ones, repeated prime factors and Witt coordinates. & Local carries impose a structural cost that can be compared with height.\\
Extended Riemann hypothesis & Families of matrices from the distribution of primes and intervals of scales. & The proposed proof compares the gain from a persistent excess of primes with a universal upper bound.\\
Periods and transcendence & Lattices encoding filtrations, maps and orders of vanishing of analytic functions. & The proposed argument transports local constraints between embeddings to bound algebraic relations.\\
Neural networks & Finite computational graphs or tables with specified interactions between sites. & Logical definability and structural bounds on approximation answer different questions.\\
Statistical experiments & Finite observations of labels and random probes of a table. & Conditional entropy prices a refinement. Testing a representation also requires specifying when its coefficients are chosen.\\
\bottomrule
\end{tabularx}
\end{comparison}

\Needspace{7\baselineskip}
\section{Matrix multiplication, sunflowers and circuits}\label{sec:complex}
On the triangle, Alice, Bob and Carol began with an independent label on each edge and tried to produce one common label. Matrix multiplication runs this conversion backwards. The three sites now stand for the two input matrices and the output. A common label specifies which product to form and where to use it. To see how the three edges arise, let us follow one product through a calculation.

\subsection{How saving one multiplication changes an exponent}
Take two matrices,
\[
 A=\begin{pmatrix}a&b\\c&d\end{pmatrix},\qquad
 B=\begin{pmatrix}e&f\\g&h\end{pmatrix}.
\]
The usual rule for $AB$ uses two products for each of four entries. If we let one product serve several entries, it will also introduce unwanted terms. Strassen~\cite[pp.~354--355]{C09} arranged for those terms to cancel using just seven products,
\[
\begin{array}{ll}
 p_1=(a+d)(e+h), &p_2=(c+d)e,\\
 p_3=a(f-h), &p_4=d(g-e),\\
 p_5=(a+b)h, &p_6=(c-a)(e+f),\\
 p_7=(b-d)(g+h).&
\end{array}
\]
Follow $p_1$. It contains $ae$, which belongs in the top left entry, and $dh$, which belongs in the bottom right. The other products cancel the terms we do not want in each of these two cells,
\[
 AB=\begin{pmatrix}
 p_1+p_4-p_5+p_7&p_3+p_5\\
 p_2+p_4&p_1-p_2+p_3+p_6
 \end{pmatrix}.
\]
With $(a,b,\ldots,h)=(1,2,\ldots,8)$ the products are
\[
 (p_1,p_2,p_3,p_4,p_5,p_6,p_7)=(65,35,-2,8,24,22,-30).
\]
The upper left entry is $65+8-24-30=19$, as in $1\cdot5+2\cdot7$. For the lower right we get $65-35-2+22=50$, as in $3\cdot6+4\cdot8$.

Why does saving a single multiplication matter? In every product the factor from the left matrix comes first. The cancellation therefore works even when the letters stand for square matrices that need not commute. Split each $n$ by $n$ matrix into four blocks. One multiplication now requires seven multiplications of half the size, plus a fixed number of block additions and subtractions. For $n$ a power of two the operation count satisfies
\[
 C(n)=7C(n/2)+O(n^2),\qquad C(n)=O(n^{\log_2 7}).
\]
At $n=2^m$ the last level of the recursion has $7^m$ products where the usual method has $8^m$. Repeating the saving at every level lowers the exponent from 3 to $\log_2 7\simeq2.807$.

\subsection{How the three edges enter}
To record the destinations of the seven products, give each output cell $(i,k)$ its own variable $z_{ki}$. Multiply the entry of $AB$ in that cell by $z_{ki}$ and sum over the cells. We can recover any entry by reading off the coefficient of its variable. Writing out the multiplication gives a trilinear form and its tensor,
\[
 \sum_{i,j,k=1}^n a_{ij}b_{jk}z_{ki}
 \quad\longleftrightarrow\quad
 T_n=\sum_{i,j,k=1}^n e_{ij}\otimes e_{jk}\otimes e_{ki}.
\]
Here $e_{ij}$ names cell $(i,j)$. Look at one term. The first two tables share $j$, the last two share $k$, and the third and first share $i$. Each index can range from 1 to $n$ independently of the others. Thus $T_n$ is exactly the triangle with an $n$-valued label on each edge.

Now read the seven-product formula in this language. The term $p_1$ contributes
\[
 (a+d)(e+h)(z_{11}+z_{22}).
\]
Each factor belongs to just one table, so this is a simple tensor. Every product in a bilinear algorithm works the same way. One factor specifies a linear combination of entries of $A$, another a linear combination of entries of $B$, and the third distributes the result among the output cells.

An algorithm using $R$ products gives $R$ simple terms. To produce them from a common label, let label $a$ name the $a$th product. Each site sends $e_a$ to its own factor in that term. Summing over the label gives $T_n$. Conversely, a decomposition into $R$ simple terms specifies the factors and hence the algorithm. The rank of $T_n$ is exactly the minimum number of products.

Let $\Pi$ denote the sum of the three pairwise distances and $D>0$ the price of one common bit. A shared product number must supply all three target wires. Monotonicity gives
\[
 \underbrace{\Pi\log_2 n}_{\text{three target wires}}
 \le \underbrace{D\log_2 R}_{\text{one common label}}
 \quad\Longrightarrow\quad R\ge n^{\Pi/D}.
\]
In the Euclidean plane $D=\Pi/2$, so this yields $R\ge n^2$, the number of output cells. Moving the three vertices anywhere in the plane keeps the ratio equal to two. To get a larger exponent we need a spectral point that puts a lower price on the common bit relative to the wires.
\begin{figure}[htbp]
\centering
\raisebox{0pt}[116.63358pt][0pt]{\includegraphics{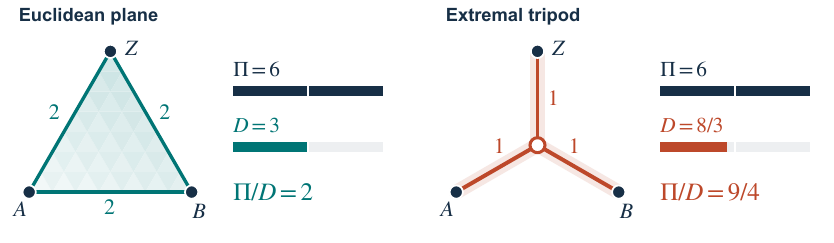}}
\caption{Both drawings assign distance 2 to each pair of endpoints. On the right distances run along the branches. The price $8/3$ corresponds to equality in the lower bound of~\cite[Proposition 8.1]{A18}.}\label{fig:tripod}
\end{figure}

How can the two drawings in Figure~\ref{fig:tripod} give the same pairwise distances and different prices for a common bit? The half-perimeter theorem~\cite[Theorem 1.1]{A01} assumes that the prices extend compatibly to every finite set of sites in the Euclidean plane. A spectral point defined only on three sites has more freedom. Its pairwise distances may fit a drawing in the plane even when its price for the common label prevents such an extension.

\subsection{Where nine fourths comes from}
In the figure, the three pairwise distances add up to 6. Pricing a common bit at $8/3$ gives the ratio $6/(8/3)=9/4$. To turn this calculation into an exponent, we need to know how large a ratio the spectral points allow and whether the extreme ratio can actually occur.

The matrix multiplication exponent $\omega_F$ is the infimum of the $s$ for which $O(n^s)$ scalar operations suffice over a field $F$. The model in~\cite{A18} allows addition, subtraction, multiplication and division by nonzero rational functions. Outputs must agree as formal identities, even over finite fields.

Two bounds give the proposed value $\omega_F=9/4$~\cite[Theorem 1.1, Corollary 1.2 and Section 1.5]{A18}. An inequality for three lengths bounds the ratio for every spectral point. The converse argument asks how quickly we could find duplicates in a list if the exponent were smaller.

\textit{Bounding the ratio for every spectral point.}
First put all prices in the same units. For a spectral point $\phi$, take $\log_2\phi$ as the price. A common bit now costs $1$ because its tensor is the direct sum of two simple terms. In these units the ratio $\Pi/D$ is just the sum $\Pi$ of the three wire prices $d_{ij}$.

When $n=2^k$, the tensor $T_n$ supplies $k$ bits on each edge, so its price is $k\Pi$. For general $n$, take $m$ copies of a single edge label. From their $n^m$ values we can extract $\lfloor m\log_2 n\rfloor$ bits, and we can produce the labels from $\lceil m\log_2 n\rceil$ bits. Divide both prices by $m$ and let $m$ grow. We obtain the same formula with $k=\log_2 n$, so $\phi(T_n)=n^\Pi$.

Draw three arms of lengths $a_1,a_2,a_3$ meeting at a center, so the distance between tips $i$ and $j$ is $d_{ij}=a_i+a_j$. Every three-point metric has this form, and the construction still works when two tips coincide. Solving for the first arm gives $a_1=(d_{12}+d_{13}-d_{23})/2\ge0$ by the triangle inequality, and similarly for the other two. Put $s=a_1+a_2+a_3$. Each arm contributes to two pairwise distances, so $\Pi=2s$.

The key estimate from~\cite[Proposition 8.1 and (11.6)]{A18} bounds the common bit price from below in terms of the arms. Its proof uses polynomial multiplication over an algebraically closed field and transfers the estimate back to general fields while preserving the wire prices. In our normalization,
\[
 1\ge s-\frac{1}{1/a_1+1/a_2+1/a_3}\ge\frac89s .
\]
For positive arms the last inequality follows from Cauchy--Schwarz, since $(\sum_i a_i)(\sum_i 1/a_i)\ge9$. If an arm has length zero, the fraction is taken to be zero. For three equal arms the fraction is exactly $s/9$, which explains the factor $8/9$.

It follows that $\Pi=2s\le9/4$. Every spectral point therefore gives $\phi(T_n)\le n^{9/4}$. Why does an upper bound on all these tests give us an algorithm? Strassen's maximum formula in Section~\ref{sec:spectrum} identifies the largest spectral value with the asymptotic rank. In $T_n^{\otimes m}$ each edge carries a word of length $m$, so $T_n^{\otimes m}\simeq T_{n^m}$. A decomposition for a large power gives a block recursion for matrices of that size, just as the seven products did for two by two matrices. This gives the upper bound~\cite{C05,A18}. OpenAI~\cite{OpenMM} treated the complex case. L\"u~\cite{LuMM} extended the separation step to arbitrary characteristic. Amanov, van den Berg and Zuiddam~\cite{ABZ} gave the argument over every field.

\textit{Why a smaller exponent would make duplicate detection too cheap.}
Suppose $\omega_F<9/4$. Then no spectral point could realize the extreme prices in Figure~\ref{fig:tripod}. The argument in~\cite{A18} exploits this restriction. For a family of tensors specified by marked points on a sphere, the remaining range of prices would be narrow enough to compress certain networks. In particular, we could take a network that checks lists for duplicates and repeatedly reduce its cost per input bit.

Two ideas help make the compression possible. Sorting batches of table lookups lets many requests share the sorting cost. Concentrating wires from many nodes onto fewer nodes lets several copies of a network share operations. Sections 7--27 of~\cite{A18} establish the estimates that allow us to repeat the compression.

To see why repeated compression leads to a contradiction, take a list of $2^w$ records of $2w$ bits each. The required output is 1 if all records are distinct and 0 if two coincide. Over a finite field, each network node holds a small table and meets at most three binary wires. The network multiplies local entries and sums over internal bit assignments. Its volume counts each node and wire once.

Compression can combine several lists into one computation. The network must then return 1 precisely when every list passes its own test. For some $\sigma>0$ the volume lower bound in~\cite{A18} exceeds $w^\sigma$ per input bit, even for a joint computation on any number of lists from one to $2^w$. Thus we can allow the number of lists to grow as we compress, provided we stay within this range.

One list has $N=2w\,2^w$ bits. Write $h=\lceil\log_2 N\rceil$, which grows in proportion to $w$. At round $j$ let $t_j$ count lists and let $M_j$ count vertices plus exterior bits. We track the cost per bit $x_j=M_j/(t_jN)$. Start with a sorting test for one list, so $t_0=1$ and $x_0=O(w^2)$. Choose $0<\eta<\sigma$. Under the assumed saving in matrix multiplication, the compression theorem supplies $\gamma>0$ such that each round shrinks the old cost by a factor $h^{-\gamma}$ and adds at most $h^\eta$. Iterating gives
\begin{align*}
 x_{j+1}&\le h^{-\gamma}x_j+h^\eta,\\
 x_J&\le h^{-J\gamma}x_0+h^\eta\sum_{j=0}^{J-1}h^{-j\gamma}.
\end{align*}
The first term is the part of the original sorting cost that survives $J$ rounds. It tends to zero for any fixed $J>2/\gamma$. The second term accounts for all the work added along the way. Its geometric sum stays bounded, so $x_J=O(w^\eta)$.

To check that every round fits the theorem, recall that it requires $M_j\le N^{1.05}$ and guarantees $t_{j+1}/t_j\le N^{o(1)}$ uniformly. For this fixed number of rounds, induction gives $t_j=N^{o(1)}$ and $x_j=O(w^2+h^\eta)$. Hence $M_j=t_jNx_j\le N^{1.05}$ for large $w$, and $t_J\le2^w$. Since every node has bounded degree, volume and size differ by at most a constant factor. The final cost $O(w^\eta)$ contradicts the lower bound because $\eta<\sigma$. The proof transfers the result from finite fields to arbitrary fields by specializing coefficients~\cite[Theorems 2.1--2.2, Proposition 2.3 and Section 2.3]{A18}.

For a fixed matrix size $n$, the rank estimate in this argument requires at least $n^{9/4}$ products in a bilinear algorithm. A general formal circuit with $q$ nonscalar multiplications or divisions gives a decomposition with at most $2q$ products~\cite[Lemma 2.4]{A18}. Combining the inequalities gives $q\ge\lceil n^{9/4}/2\rceil$ for $n\ge2$.

\boxnote{Reading an exponent}{For each fixed $\varepsilon>0$, the conclusion permits $O_{F,\varepsilon}(n^{9/4+\varepsilon})$ operations. In the two by two case, $2^{9/4}\simeq4.76$ is a limit of roots of ranks of tensor powers. For a single pair of matrices we still need an explicit recipe, such as the seven products above. The exponent counts formal arithmetic operations. Floating-point error, memory traffic and hardware parallelism enter when we implement an algorithm.}

\subsection{Turning a sunflower into a common label}\label{sec:sun}
In matrix multiplication a repeated index tells two tables to agree. In a family of sets we can look for a more unusual pattern of agreement. Consider the three sets $\{a,b,c\},\{a,d,e\},\{a,f,g\}$. Every pair intersects in $\{a\}$. Removing this common core leaves disjoint petals. Such a family is a \emph{sunflower}, and we allow its core to be empty. Replace $f$ in the last set by $d$. Now two sets share an extra element and the sunflower disappears.

\begin{comparison}{Three sets with and without a common core of pairwise intersections}{complex1}
\begin{tabular}{ccc@{\qquad\qquad}ccc}
\toprule
\multicolumn{3}{c}{A sunflower}&\multicolumn{3}{c}{Partial agreement in column 2}\\
\cmidrule(r){1-3}\cmidrule(l){4-6}
$a$ & $b$ & $c$ & $a$ & $b$ & $c$\\
$a$ & $d$ & $e$ & $a$ & $\mathbf d$ & $e$\\
$a$ & $f$ & $g$ & $a$ & $\mathbf d$ & $g$\\
\bottomrule
\end{tabular}
\end{comparison}

How many distinct sets can we collect before a sunflower is forced? First suppose every set picks one element from each of $k$ disjoint classes. Write a set as a word, with the classes in a fixed order as in Table~\ref{tab:complex1}. A letter that occurs in two rows but is missing from another makes the pairwise intersections unequal. Thus $r$ distinct words form a sunflower exactly when each column is constant or has all its letters distinct.

Now choose $r$ words \emph{with replacement} from a sunflower-free family of $N$ words. Which of the $N^r$ ordered choices pass the column tests? The rows cannot all be distinct, since that would give a sunflower. Once two rows coincide, every column contains a repetition and must therefore be constant. Exactly $N$ choices survive, one for each word repeated $r$ times. The table of successful choices is our equality tensor again.

To bound $N$, we need to know what it costs to produce that equality tensor. Assign each of the $r$ rows to a group $J$ of sites. The sites in that group share a word label $G_J(N)=D_J(N)$ with $N$ possible values. Write $S$ for the set of all sites. At the start, the groups choose their words independently. After the column tests, all sites must share the same word in each surviving term.

The tests also use an auxiliary tensor $R$. On success they return a fixed nonzero tensor $Q$ together with the labels. A partial agreement erases the whole term. We thus seek a local linear transformation of the form
\[
 \left(\bigotimes_J G_J(N)\right)\otimes R
 \longrightarrow G_S(N)\otimes Q .
\]
How can a linear map choose a different test for every word $x$? Give the map a separate block for each label, set $e_x\otimes v\mapsto e_x\otimes M_xv$, and extend linearly. A column of distinct letters may return anything. In a sunflower-free family every nonconstant selection of rows has a partial agreement in some column, and that column alone erases the term~\cite[Proposition 2.1]{A19}.

Normalize the price of a common bit on $S$ to 1. Write $w(J)$ for the price within group $J$. The successful output has price $\log_2 N+H(Q)$ and the input has price $(\sum_J w(J))\log_2 N+H(R)$. If each column test has net cost at most $f$, monotonicity yields
\[
 \rho\log_2 N\le H(R)-H(Q)\le kf,\qquad
 \rho=1-\sum_J w(J).
\]
Each bit shared among all sites costs 1. Sharing a separate bit within each group costs $\sum_J w(J)$ in all. The difference is $\rho$. For $\rho>0$ we get $N\le (2^{f/\rho})^k$. We now need a placement with $\rho>0$ and a column test whose cost $f$ stays bounded as the alphabet grows.

\textit{Finding a positive difference.}
For three groups, the placement in~\cite[Section 3.2]{A19} uses two vertical unit segments separated by $1+1/64$. Each of the first two groups occupies the endpoints and midpoint of one segment. The third group occupies a single point on the line between the midpoints, a distance $1/4$ from the left segment. Their joint hull is a rectangle of half-perimeter $2+1/64$, while the individual groups have widths $1,1,0$. Normalization gives
\[
 \rho=1-\frac{2}{2+1/64}=\frac1{129}.
\]
Even this small difference suffices, since $N\le (2^{129f})^k$. The interior point also lets the two sides pass on a common label at bounded net cost when they agree.

\textit{Keeping the cost independent of the alphabet.}
To see how the equality test can shorten a label without losing track of errors, write each label as a binary string. For each nonzero mask $p$, pair $x$ with $x\oplus p$, where $\oplus$ here denotes bitwise exclusive or. Pairing halves the number of labels. The strings $01$ and $11$ merge under the mask $10$ and under no other mask. More generally, distinct $x,y$ merge for exactly one mask, $p=x\oplus y$. The construction exploits this uniqueness to subtract the erroneous contribution. Over successive rounds the net costs are bounded by a geometric series~\cite[Theorem 3.1, Lemma 3.2 and Section 5]{A19}. Here the net cost is the difference $H(R)-H(Q)$ between two auxiliary tensor prices. The time an ordinary computer spends reading the strings is a separate quantity.

For general $k$-element sets, color each element independently and uniformly with one of $k$ colors. A given set sees all colors with probability $k!/k^k$, so some coloring retains at least this fraction of the family. Each retained set is now a word in color order. Passing back to the original family costs a factor $k^k/k!\le e^k$, still exponential in $k$. We can first pad smaller sets with private elements, preserving all intersections.

For each fixed $r\ge3$, Theorem 1.1 of~\cite{A19} bounds the size of a family of distinct sets of size at most $k$ with no $r$-petal sunflower by $B_r^k$. The base is independent of $k$ and the size of the universe. To see why exponential growth is necessary, take $k$ classes of size $r-1$ and choose one item from each. There are $(r-1)^k$ words. No column can contain $r$ distinct letters, so the only way to pass every test is to repeat one word. How close to linear in $r$ can the optimal base be?

\subsection{Reusing intermediate results in circuits}\label{sec:circuits}
In the sunflower test the same label can participate in many comparisons. A related question arises in arithmetic circuits. How much do we save by using the same intermediate result more than once? To compute $(x+y)^4$, form $z=x+y$, then $u=z\cdot z$ and finally $v=u\cdot u$. A circuit can feed the same result to both inputs of the next gate, using just three binary gates. Unfold this calculation into a tree. Each use now requires its own copy. We get four copies of $z$, two of $u$ and one of $v$, for seven gates in all.

\begin{figure}[htbp]
\centering
\raisebox{0pt}[96.07742pt][0pt]{\includegraphics{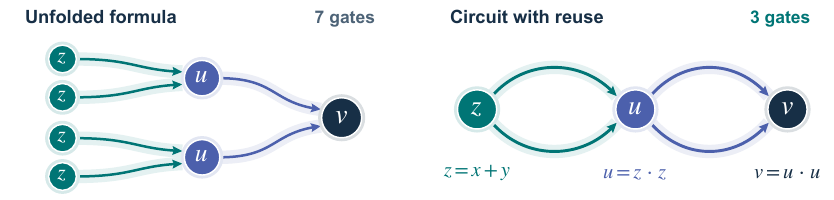}}
\caption{Each $z$ stands for one addition. The leaves $x,y$ are omitted. In the circuit, a single result can feed both inputs of the next gate.}
\end{figure}

Unfolding gives one formula with seven gates. Could a different formula recover the saving? To prove that reuse gives a genuine advantage for a family of polynomials, we need a lower bound against \emph{every} formula for those polynomials. Both the degree and the number of variables must stay polynomially bounded.

To obtain such a lower bound, the construction in~\cite{A14} encodes agreement on a graph as a polynomial. Assign a $q$-valued label to every edge. At each vertex, use the incident labels to select an entry from a table. Multiply the entries and sum over all edge assignments. A path on three vertices gives $\sum_{i,j}x_iY_{ij}z_j$. If we regard the entries as variables, a monomial appears precisely when both ends of every edge agree on its label.

To see how geometry measures these agreements, give each edge its own coordinate axis. Place its ends at the positive and negative unit vectors on that axis. Choose a subset of vertices and add the vectors attached to their incident edge ends. An edge inside the subset contributes two opposite vectors. A crossing edge contributes just one. Since the axes are orthogonal, $b$ crossing edges give a vector of length $\sqrt b$.

Imagine supplying these terminals from the origin. Moving the source a short distance toward a terminal shortens its wire. Moving away lengthens it. Adding the incident vectors gives the direction of steepest decrease in total length whenever the sum is nonzero. Different low-rank terms may partition the vertices differently and save in different directions. Since all terms deliver the answer to the same terminals, we can compare their sum using one price~\cite[Section 3]{A14}.

For $L$ terms $T_1,\ldots,T_L$ on terminals $S$, merge corresponding basis vectors of the $L$ blocks in their direct sum. As in \eqref{eq:branches}, the ordinary sum has price at most the normalized mean width $W(S)$ times the binary logarithm of the sum of the spectral values. Bounding that sum by $L$ times its largest term gives~\cite[Theorem 3.1(3)]{A14}
\[
 H(T_1+\cdots+T_L)\le\max_i H(T_i)+W(S)\log_2 L .
\]
If every term falls short of the target by more than $W(S)\log_2 L$, even their sum is too inexpensive to produce it.

Paths, binary trees and grids allow different partitions. The proposed separation in~\cite{A14} uses these differences to obtain the strict inclusions
\[
 \mathrm{VF}\subsetneq\mathrm{VBP}\subsetneq\mathrm{VP}\subsetneq\mathrm{VNP}
\]
over every field. Read the classes from left to right. A family in $\mathrm{VF}$ has polynomial-size formulas, as in the tree above. A family in $\mathrm{VBP}$ has polynomial-size algebraic branching programs, in which one sums products of edge labels along directed paths. In $\mathrm{VP}$, polynomial-size circuits can reuse intermediate results. Finally $\mathrm{VNP}$ allows a sum of circuit outputs over all settings of polynomially many auxiliary bits.

The superpolynomial circuit lower bounds stated in~\cite[Theorem 1.1]{A14,A15} concern the directed Hamiltonian cycle polynomial and, in characteristic other than two, the permanent. In characteristic two the permanent equals the determinant. Computing a formal polynomial and deciding whether a graph has a Hamiltonian cycle are different tasks. A lower bound for the former alone would not settle the Boolean question $\mathrm P$ versus $\mathrm{NP}$.

\subsection{From linear gates to the cost of moving data}
A permutation matrix of order $N$ simply rearranges its inputs. A discrete Fourier matrix of the same order mixes every input into every output. Both have rank $N$. How can a price distinguish them?

Copy the row index to both left corners of a rectangle and the column index to both right corners. Now flatten the rectangle until its height is zero. The two copies of each index coincide, leaving a matrix between two sites. Its price is the width times the logarithm of its rank.

Next collapse the width instead. Each remaining site sees a pair of indices, and both must see the same pair. Each nonzero entry therefore supplies one possible value of a common label. The price is the height times the logarithm of the number of nonzero entries. A permutation matrix has $N$ such entries and a Fourier matrix has $N^2$. Varying the shape of the rectangle lets the price detect both rank and the pattern of nonzero entries.

For width one and height $L$, the respective prices are~\cite[Theorem 2.2]{A16}
\[
 (L+1)\log_2 N,\qquad (L+\sqrt{1+L^2})\log_2 N .
\]
To see how much of the difference persists in a very thin rectangle, put $h=\log_2 N$ and $L=1/\sqrt h$. The linear terms in $L$ cancel. The difference is
\[
 h\big(\sqrt{1+1/h}-1\big)=\frac1{\sqrt{1+1/h}+1}.
\]
For $h=4,16,64$ the gap is about $0.4721,0.4924,0.4981$. It tends to $1/2$ even as the rectangle flattens. This is the same quadratic dependence on height that we saw when Carol moved off the line. Here the growing number of bits compensates for the shrinking height.

To count gates, compare the total change in price with the largest change one operation $au+bv$ can produce. For the exact complex discrete Fourier transform, Theorem~1.1 of~\cite{A16} states a lower bound of $N(\log N)^{1/2+o(1)}$ binary linear gates. For a general finite abelian group the field must contain the requisite roots of unity and the group order must be invertible in the field.

\textit{Integer multiplication on tapes.}
On a tape even a permutation takes time. Write a four by four array in row order. To read the first column, visit positions $1,5,9,13$. Starting at position 1, four reads require twelve steps of travel because the head can move at most one cell at a time. A second tape may let us store the other columns as we go. To prove a lower bound we have to account for these possible rearrangements.

The argument in~\cite{A17} divides the head trajectories of a transposition algorithm into pieces and represents them by a network. It compares the information exchanged between pieces with the destination required for each bit. The multiplication algorithm in the same work takes two $n$-bit integers as input. On a fixed deterministic multitape Turing machine it uses $n(1+\log n)^{1/2+o(1)}$ time and visits $O(n)$ cells.

The lower bound uses a weak exponential time hypothesis about 3-SAT. In that problem we ask whether one truth assignment satisfies all clauses, each a disjunction of at most three literals. The hypothesis in~\cite[Theorems 1.1--1.2]{A17} says that for every fixed $0<\delta<1$, no deterministic algorithm decides 3-SAT on $v$ variables with input length $L$ in time $2^{O(v^{1-\delta})}\operatorname{poly}(L)$. Under this assumption the worst-case time for integer multiplication is $\Omega(n\sqrt{\log n})$, matching the logarithmic exponent of the upper bound.

The same permutation that cost no arithmetic at the start of this subsection can be expensive on a tape. What counts as a saving depends on which operations the model charges for. Appendix~\ref{app:status} describes the scope of the formal statements for matrix multiplication and sunflowers.

We have used wires to count the cost of agreement, first between entries of matrices and then between positions in a computation. In number theory, two integers can agree through many low digits at one prime and disagree at the very first digit at another. How often can high powers of small primes occur among three coprime integers linked by a single addition?

\Needspace{10\baselineskip}
\readinggroup{III}{Number theory}{How can a cost bound rule}{out an exact relation?}
\section{The abc conjecture and repeated prime factors}
\label{sec:abc}

The integers $80$ and $81$ differ by one. Each contains the fourth power of a prime, yet between them they use just three primes. Could we find arbitrarily large consecutive integers using only those three primes?

\subsection{How much does a list of primes tell us?}
Write $1+80=81$ and factor the terms. Since $80=2^4\cdot5$ and $81=3^4$, the product $1\cdot80\cdot81$ is $6480$. Keeping each prime once reduces the product to $2\cdot3\cdot5=30$. This smaller number is the \emph{radical} of $6480$. In general,
\[
  \operatorname{rad}(n)=\prod_{\substack{p\mid n\\p\ {\rm prime}}}p.
\]
An integer can grow arbitrarily large while its radical stays fixed. Every power $2^k$ with $k\ge1$ has radical $2$. For our two neighbors, however, each choice of the first number fixes the second. More generally, suppose that three pairwise coprime positive integers $a,b,c$ satisfy $a+b=c$. How much can we learn about $c$ from the radical of their product?

The $abc$ conjecture asks for a bound that works even when the list of primes changes from one triple to the next.

\Needspace{5\baselineskip}
\begin{theorem}[$abc$, proposed proof in {\cite[Theorem~A]{A03}}]\label{thm:abc-stated}
For each real $\varepsilon>0$ there is an explicit constant $K_\varepsilon$ such that all coprime positive integers $a,b,c$ with $a+b=c$ satisfy
\[
 c\le K_\varepsilon\operatorname{rad}(abc)^{1+\varepsilon}.
\]
\end{theorem}
For our two neighbors the radical is $30$, so $K_\varepsilon$ must be at least $81/30^{1+\varepsilon}$. Conversely, a bound of this form would answer the opening question. If all the prime factors come from $\{2,3,5\}$, then $c\le K_\varepsilon 30^{1+\varepsilon}$.

\firstreading{
Imagine hiding one marked card in a row of $m$ cards. If the ratio $c/\operatorname{rad}(abc)^{1+\varepsilon}$ could grow without bound, the proposed proof would let one observer encode the position at a bounded extra cost. Yet several observers could recover it, and sharing a choice among $m$ positions costs an amount that grows like $\log m$. To see the conflict, start with the three cards in Section~\ref{sec:abc-label}. The preceding sections explain how repeated prime factors make the encoding cheap. Section~\ref{sec:abc-effective} takes up the separate problem of finding an explicit cutoff.}

\boxnote{Why the exponent exceeds one}{
Take $m=2^j$ with $j\ge 1$. For $j=1$ the neighbors $3^m-1$ and $3^m$ are $8$ and $9$. Each time we double $m$, the identity $3^{2m}-1=(3^m-1)(3^m+1)$ supplies another factor of $2$. Thus $2^{j+2}$ divides $3^m-1$. Taking the radical removes at least $2^{j+1}$ from the first number and leaves only $3$ from the second. Consequently
\[
  \frac{3^m}{\operatorname{rad}((3^m-1)3^m)}
  \ \ge\ \frac{2^{j+1}}{3}.
\]
As $j$ grows, the right side exceeds any constant we could choose. This rules out the exponent $1$ and explains the extra factor $\operatorname{rad}(abc)^\varepsilon$ in the conjecture~\cite[Introduction]{A03}.}

\subsection{The polynomial analogue}
Repeated prime factors have a useful analogue in polynomials over $\mathbb C$. Linear factors take the place of primes, and degree measures size. Now we have a way to remove one copy of a repeated factor. Differentiating $(t-\alpha)^r$ leaves $r(t-\alpha)^{r-1}$.

Suppose $f+g=h$, where $f,g,h$ are nonzero and pairwise coprime and at least one is nonconstant. If $s$ is the number of distinct complex roots of $fgh$, the Mason--Stothers theorem gives
\[
  \max(\deg f,\deg g,\deg h)\le s-1.
\]
The example $t^3+(1-t^3)=1$ attains equality. The maximum degree is $3$, and the four roots are $0$ and the three cube roots of unity.

To bound the degrees, we need a polynomial that records repeated roots of all three terms. Differentiating $f/g$ gives us one. The numerator in the quotient rule has three expressions, since $h=f+g$ and $h'=f'+g'$.
\[
  W=f'g-fg'=f'h-fh'=h'g-hg'.
\]
If $W=0$, the rational function $f/g$ has zero derivative. In characteristic zero it must be constant. Coprimality would then force all three polynomials to be constant. So $W\ne0$.

Take a root of $fgh$ of multiplicity $r$. By coprimality it belongs to just one factor, say $f$. In $f'g-fg'$ the first term vanishes to order at least $r-1$ and the second to order at least $r$. The other expressions for $W$ let us repeat the argument at roots of $g$ and $h$. Summing $r-1$ over the roots gives a lower bound on $\deg W$. Reading off the degrees in $f'g-fg'$ gives an upper bound.
\[
 \begin{aligned}
 \deg f+\deg g+\deg h-s&\le\deg W\\
 &\le\deg f+\deg g-1.
 \end{aligned}
\]
Cancellation gives $\deg h\le s-1$. The other two formulas give the two remaining bounds \cite[\S1.4]{A03}.

In the example $f=t^3$, $g=1-t^3$, the polynomial $W=3t^2$ accounts for both extra copies of the root at zero. In general we get to choose a convenient expression at every root because \emph{all three expressions give the same polynomial}. Its degree enters the bound just once.

For integers the same differentiation trick fails. The product rule applied to $1\cdot1$ gives $D(1)=2D(1)$, so $D(1)=0$. Additivity then gives $D(n)=0$ for every integer $n$. What did we actually use about $W$? Each repeated root contributed to a lower bound on its degree, and a single formula gave us an independent upper bound. For integers we can compare divisibility with ordinary size in the same way.

\subsection{Why all the primes need a common integer}
Take natural logarithms so that factors contribute additively. Write $a\le b$, $H=\log c$ and $R=\log\operatorname{rad}(abc)$. If $c/\operatorname{rad}(abc)^{1+\varepsilon}$ were unbounded for a fixed $\varepsilon$, we could find arbitrarily large $H$ with $H>(1+\varepsilon)R$. Equivalently, $R<(1-\eta)H$ for $\eta=\varepsilon/(1+\varepsilon)>0$.

The quotient $x/\operatorname{rad}(x)$ contains exactly the extra copies of the primes of $x$. For $80$ this quotient is $8$, and for $81$ it is $27$. A single nonzero integer divisible by both must have absolute value at least $216$. We can magnify this effect by raising each quotient to a power. Suppose, as a first model, that for some large positive even integer $T$ we could find a nonzero integer $N$ with
\[
 \begin{aligned}
 \frac{\log|N|}{T}&\le \frac{H+\log a}{2},\\
 \left(\frac{x}{\operatorname{rad}(x)}\right)^{T/2}&\mid N
      \qquad(x=a,b,c).
 \end{aligned}
\]
Coprimality lets us multiply the divisors. Combining the resulting lower bound on $\log|N|$ with the upper bound and using $b\ge c/2$ gives
\[
 \begin{aligned}
 0&\le \frac{H+\log a}{2}
   -\frac{\log a+\log b+\log c-R}{2}\\
  &=\frac{R-\log b}{2}\le \frac{-\eta H+\log 2}{2}.
 \end{aligned}
\]
For large $H$ the right side is negative. The cancellation of $\log a$ explains the choice of the size bound. It works even for neighbors, where $a=1$~\cite[\S1.6]{A03}.

Can we make all the primes contribute to the same integer? The construction in~\cite{A03} gives three integer matrices, called \emph{probes}. Each place has a probe of small local size. Different places may favor different probes. To see the danger, take the one-by-one matrices $2$ and $3$. Choose $2$ at the ordinary absolute value and at the prime $2$, choose $3$ at the prime $3$, and use either elsewhere. Then
\[
 \begin{aligned}
 \sum_v\min\{\log|2|_v,\log|3|_v\}
  &=\log 2-\log 2-\log 3\\
  &=-\log 3.
 \end{aligned}
\]
Each integer separately has sum zero by the product formula. Switching integers lets us count the divisibility of $3$ while paying only for the ordinary size of $2$. The proposed proof keeps the freedom to choose a different probe at each prime by requiring the probes to agree after a common polynomial transformation. To specify how closely they must agree, we first need a way to track carries.

\subsection{Witt coordinates and carries}
Begin modulo $4$. Write a number as $x_0+2x_1$ with both digits in $\{0,1\}$. In the field $\mathbb F_2$ the low and high digits of a sum satisfy
\[
 z_0=x_0+y_0,\qquad z_1=x_1+y_1+x_0y_0.
\]
The term $x_0y_0$ is the carry. It equals $1$ precisely when both low digits equal $1$. Assigning weight $1$ to a low digit and $2$ to a high digit puts all three terms in $z_1$ at weight $2$. We can now sort terms by weight even when a computation moves information from one digit to the next. This is Witt addition at length two for $p=2$. At other primes the Witt coordinates can differ from ordinary base-$p$ digits.

To track carries through a longer expansion, we use $p$-typical Witt vectors. A vector of length $s$ represents a residue modulo $p^s$ through the ring isomorphism $W_s(\mathbb F_p)\simeq\mathbb Z/p^s\mathbb Z$. Here $p$ is a large auxiliary prime chosen later. It organizes the digits, while the radical counts the prime factors of $abc$. Coordinate $j$, starting at $0$, has degree weight $p^j$. Degree alone treats $x_0^p$ and $x_1$ alike. To distinguish them, assign coordinate $j$ a second weight $jp^j$, called its energy. The two monomials have energies $0$ and $p$, respectively. Bounding the energy limits how much degree can come from higher coordinates~\cite[\S\S2--4]{A03}. Section~\ref{sec:lineage} relates this notation to the big Witt ring~\cite{B06}.

What would it mean for two formulas to agree near a point in these coordinates? Take $p=2$ again and perturb the point $(1,0)$ by $\Delta=(\Delta_0,\Delta_1)$ using Witt addition. The resulting digits are $u_0=1+\Delta_0$ and $u_1=\Delta_1+\Delta_0$. Compare the two formulas
\[
 u_1=\Delta_0+\Delta_1,\qquad u_0+1=\Delta_0
 \qquad\text{over }\mathbb F_2 .
\]
Their constant terms and all terms of weight one agree. The first difference, $\Delta_1$, has weight two. Ignoring the carry would have made us miss the agreement at weight one.

We can test agreement between the three probes in the same way. Encode triple $i$ by a point $z_i$ and denote its probes by $S_{i,1},S_{i,2},S_{i,3}$. We seek a polynomial matrix $G$ that makes the probes agree near $z_i$. To check this, expand each product $GS_{i,k}$ at $z_i+\Delta$ using Witt addition and keep every monomial up to a specified weight. The three lists of coefficients must coincide. At one chosen point, the \emph{target}, the common expansion must equal that of the identity matrix. This last condition gives us a way to recognize the target later.

One matrix $G$ must work at every point in a chosen sublist. Under the assumption of unbounded ratios, the construction supplies arbitrarily large auxiliary primes once the sublist and its probes are fixed. Any triple on the sublist can serve as the target, with a fresh $G$ for each prime and target. Write $P=p^{s-1}$. The degree budget for $G$ is $C_*TP$, and the expansions must agree through weight $\rho TP$. Both constants $C_*,\rho>0$ stay fixed as the list grows. Theorem~2.1 of~\cite{A03} excludes this pattern on sufficiently long, separated lists satisfying its size and local saving hypotheses.

The estimates begin with three directions $X,Y,X+Y$, reflecting the three terms in a sum. The dimension estimate in Section~3 of~\cite{A03} limits how unevenly degree can be distributed among them. Substituting $V^e$ for $X$ multiplies the corresponding lower bound on directional degree by $e$. The energy bound forces much of that degree into coordinate zero. The resulting order of vanishing for the integer probes is close to $(e-1)/2$ times the corresponding degree bound.

The authors of~\cite[\S\S4--8]{A03} convert this vanishing into divisibility. They use interpolation to put the encoded points on a common input and linear maps to carry the probes to that input, with bounds on the ranks of the errors. Once the probes share an input, one test can compare many possible locations of the target.

\subsection{Encoding and recovering a position}\label{sec:abc-label}
Imagine a row of identical cards with one odd card mixed in. A single observer knows its position. How much would it cost to share that position with three more observers? In the proof the cards are tensors, and the position of the exceptional tensor is the label we want to share.

Suppose again that the ratios in the $abc$ inequality are unbounded. By waiting long enough between choices we can select as many triples as we wish, each with height $\log c$ exceeding the preceding height by any prescribed factor.

Group the triples and add the probe differences and their transport matrices one group at a time. Only one site $M$ in the plane knows which group was chosen. Lemma~11.1 of~\cite{A03} gives a nondecreasing sequence of tensor prices. Once the auxiliary parameters are fixed, the total increase stays bounded regardless of the number of groups. If the increase is at most $D$ over $s$ steps, some step costs at most $D/s$. We can therefore choose a group that costs very little to add. Write $U,U'$ for the tensors just before and after that step, and $C$ for the first probe of the target group with its transport.

In $m$ positions, replace exactly one copy of $U$ by $C$. For $m=3$ the three blocks are
\[
 \begin{array}{c}
 C\otimes U\otimes U,\\
 U\otimes C\otimes U,\\
 U\otimes U\otimes C.
 \end{array}
\]
Give $M$ one extra index for the row of this list. For $m$ positions the resulting tensor is
\[
 X_m=\sum_{j=1}^m e_j^{(M)}\otimes
 U^{\otimes(j-1)}\otimes C\otimes U^{\otimes(m-j)} .
\]
Only $M$ receives a copy of $e_j$. A direct sum would have supplied that index to every site, giving away precisely the information the others are trying to recover. Let $\mathcal P$ be the geometric price supplied by the adelic comparison in~\cite[Theorem~A.1]{A06}. How much does hiding one exceptional position among $m$ copies cost?

At each place we split the first probe into two terms, the smallest probe at that place and the difference between the first probe and the smallest one. One choice at $M$ in $(U')^{\otimes m}$ handles the differences for \emph{all} positions. The large gaps in height supply the local saving on the part involving the smallest probe. The comparison in~\cite[Propositions 9.3 and 11.2]{A03} yields
\[
  \mathcal P(X_m)\le m\mathcal P(U)+L_c,\qquad 1\le m\le m_* .
\]
Here $L_c$ stays bounded as $m_*$ grows. Pricing the blocks separately would add a term of order $\log m$, large enough to absorb the entire cost of a shared position~\cite[\S\S9--11]{A03}.

\begin{figure}[htbp]
\centering
\raisebox{0pt}[58.6656pt][0pt]{\includegraphics{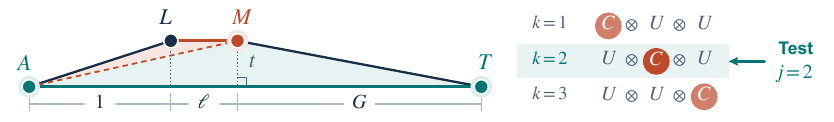}}
\caption{Site $M$ knows where $C$ sits. Sites $A$ and $T$ choose a position to test. The drawing exaggerates the height $t$ and the short edge $\ell$. The $G$ in this diagram denotes a horizontal length.}
\end{figure}

To see what the hidden position is worth, let sites $A$ and $T$ share a guess $j$ at cost $|AT|\log m$. In an ideal test, the probe differences in $U$ vanish and $C$ returns the identity. Testing position $2$ in the three-block example eliminates the first and last blocks because both have $U$ in the middle. Only the middle block survives. In general the test keeps exactly the block whose actual position $k$ equals $j$. Now $A,T$ and $M$ all know the same label. Copying it to $L$ lets all four sites distinguish the blocks, so we can use the direct-sum formula.

The semiperimeter $w$ of the quadrilateral measures the price per unit of shared information at the four sites. Subtracting the original two-site cost per unit gives
\[
 \begin{aligned}
 e&=w-|AT|\\
 &=\tfrac12\big(\sqrt{1+t^2}-1+\sqrt{G^2+t^2}-G\big)>0.
 \end{aligned}
\]
Copying to $L$ costs at most $(|AL|+\ell-|AM|)\log m$ more. A sufficiently short edge $\ell$ leaves a positive fraction of the gain.

The actual polynomial tests agree only through a prescribed weight. To count the errors, fix $j$ and delete the tested position. A correct guess leaves $m-1$ copies of $U$. A wrong guess leaves one $C$, which can occupy any of the remaining $m-1$ positions. The wrong guesses together therefore form $X_{m-1}$. This reduces the $m^2$ possible pairs to two terms per test index, a match and a smaller copy of the original problem. Bounds on ranks in two directions preserve a gain of order $\log m$.

\textit{Where the prices conflict.}
The number of possible positions grows while the extra cost of encoding one stays bounded. To see what remains after paying for the tests, take $m=\lceil\exp(100nB)\rceil$ as in~\cite[eq.~(8.1)]{A03}. The positive integer $n$ sets the scale. Thus $(\log m)/n$ lies between $100B$ and $100B+(\log 2)/n$. The proof uses residue fields to run the tests and Proposition~9.4 of~\cite{A03} to approximate the prices of the finitely many tensors involved.

Both estimates include the cost of the $m-1$ untouched copies. Cancelling the common terms, dividing by $n$ and passing to the limit in the auxiliary prime would give $85eB\le C_0$, where $C_0$ collects the fixed costs of the probes, the geometry and the final sums~\cite[eqs.~(12.3)--(12.6)]{A03}. The order of choices is decisive. We fix $e>0$ and $C_0$ first, choose $B>C_0/(85e)$, then use the assumed unbounded ratios to supply a sufficiently long, separated list of triples. The two prices are incompatible. This rules out unbounded ratios for the chosen $\varepsilon$.

\subsection{From three marked points to higher dimensions}\label{sec:abc-effective}
Bounding the ratios and computing the best constant are different problems. The direct argument bounds the number of dyadic intervals for $\log_2 c$ containing a triple with $c\ge\operatorname{rad}(abc)^{1+\varepsilon}$. Even if there were just one such interval $[2^k,2^{k+1})$, we would still need to find $k$~\cite[Theorem~D and \S13]{A03}. To see where the exceptions can lie, we first represent a triple by a point.

On the projective line the point $x=[a:c]$ represents $a/c$. Reduce the two coordinates modulo a prime $p$. If $p$ divides $a$, the fraction becomes $0$. If $p$ divides $c-a=b$, it becomes $1$. If $p$ divides $c$, the denominator vanishes and we get the point at infinity. Coprimality keeps the two coordinates from vanishing together. Count each such contact once, with weight $\log p$. The total is exactly $R$, and the height of the point is $\log\max(a,c)=H$. For instance, $1/81$ reduces to $1$ modulo $2$ and $5$, and to $\infty$ modulo $3$. The contacts contribute $\log 30$.

The three marked points $0,1,\infty$ form the boundary in this example of Vojta's truncated height inequality. Counting a contact just once is the \emph{truncation}. In higher dimensions a variety $X$ takes the place of the line, and a divisor $D$, a collection of hypersurfaces, takes the place of the marks. In the general inequality below, look for the same two quantities, the height of a point and the sum of its contacts with the boundary.

More precisely, let $X$ be smooth, proper and integral over a number field $K$, with a reduced divisor $D$ having geometric normal crossings. Fix a big line bundle $\mathcal L$, the height data, the model, the places to omit, an integer $r\ge1$ and a rational $\eta>0$. Theorem~A of~\cite{A12} states that there are a proper closed $K$-subset $Z$ containing $D$ and a constant $C$ such that every algebraic point $x$ outside $Z$ with $F=K(x)$ and $[F:K]\le r$ satisfies
\[
 \begin{aligned}
 h_{K_X+D}(x)\le {}&
 \frac{\log|\operatorname{Disc} F|}{[F:\mathbb Q]}
 +N^{(1)}(D,x)\\
 &+\eta h_{\mathcal L}(x)+C .
 \end{aligned}
\]
The discriminant measures the arithmetic complexity of the field of definition. The term $N^{(1)}$ counts contacts once at each place outside the omitted set, with normalized weights. The height for $\mathcal L$ sets the scale of the allowable error. The canonical class of the variety and the boundary together determine the height on the left.

Why do three marks give exactly the height we need? On the projective line the canonical class records the zeros and poles of a differential such as $dt$. At every finite point $dt$ has neither a zero nor a pole. Near infinity use $u=1/t$. Then $dt=-u^{-2}\,du$ has a pole of order two, giving the canonical class degree $-2$. Each mark adds one, so $K_X+D$ has degree $1$, the degree of a single point.

Take $K=\mathbb Q$, $r=1$, $\mathcal L=\mathcal O(1)$ and the standard model with all finite primes counted. The discriminant term vanishes. With compatible heights we obtain $H\le R+\eta H+C$. Choose a rational $0<\eta\le\varepsilon/(1+\varepsilon)$, so $1/(1-\eta)\le1+\varepsilon$. Exponentiating gives the desired bound off $Z$. The finitely many exceptional rational points can be absorbed into $K_\varepsilon$, since each reduced ratio $a/c$ determines its triple. In higher dimensions a proper closed set may contain infinitely many rational points~\cite[Theorem~A and Corollary~1.1]{A12}.

We can now return to the problem of locating exceptions for the original triple. Section~13 of~\cite{A03} replaces the long list of triples by congruence approximations at many auxiliary primes. To write the resulting threshold, put $T_0(u)=u$, $T_{j+1}(u)=2^{T_j(u)}$ and $N=1+\lceil1/\varepsilon\rceil$. The proposed effective form of Theorem~\ref{thm:abc-stated} is
\[
 c\le\max\left\{T_6(10^{15}N),
                  \operatorname{rad}(abc)^{1+\varepsilon}\right\}.
\]
Why does this give a finite search? Beyond the threshold for $\varepsilon/2$ the ratio $c/\operatorname{rad}(abc)^{1+\varepsilon}$ is at most $c^{-\varepsilon/(2+\varepsilon)}$. Eventually this falls below $2^{-\varepsilon}$, the value at $(1,1,2)$. For positive rational $\varepsilon$ we can compare the remaining finitely many ratios by raising them to a common integer power. The cutoff involves six successive exponentiations. We can see how the search works on a much shorter range~\cite[\S13.2]{A03}\cite[Appendix~A]{A12}.

\boxnote{A finite search for record ratios}{
For $\varepsilon=1/3$ and $2\le c\le1000$, the search covers $1\le a\le c/2$ with $\gcd(a,c)=1$ and $b=c-a$. With $r=\operatorname{rad}(abc)$, integer cross multiplication compares $c^3/r^4$ exactly. Table~\ref{tab:abc1} lists each strict record in order of increasing $c$ and then $a$.
\begin{comparison}{Successive records for coprime sums with $c\le 1000$}{abc1}
\begin{tabular}{rrrrr}
\toprule
$a$ & $b$ & $c$ & $r$ & $c/r^{4/3}$ (approx.)\\
\midrule
1 & 1 & 2 & 2 & 0.7937\\
1 & 8 & 9 & 6 & 0.8255\\
1 & 80 & 81 & 30 & 0.8689\\
3 & 125 & 128 & 30 & 1.3731\\
\bottomrule
\end{tabular}
\end{comparison}
The sum $1+80=81$ from the opening paragraph sets the third record. The next one, $3+125=128$, uses exactly the same three primes. It raises the lower bound on the global optimum to $128/30^{4/3}$, about $1.3731$.}

\subsection{From size bounds to finiteness}
A bound on size can settle a finiteness question even when the constant is too large to compute in practice. Suppose coprime positive integers satisfy $x^n+y^n=z^n$. Apply $abc$ with $\varepsilon=1/3$ to obtain
\[
 \begin{aligned}
 z^n&\le K_{1/3}\operatorname{rad}(xyz)^{4/3}\\
 &\le K_{1/3}(xyz)^{4/3}<K_{1/3}z^4.
 \end{aligned}
\]
Since $z\ge2$, any solution with $n\ge5$ would satisfy $2^{n-4}<K_{1/3}$. Thus the proposed bound for a single $\varepsilon$ would already exclude all sufficiently large exponents. Fermat's last theorem gives the sharper cutoff $n>2$.

The same reasoning applies to points on curves once we have a bound on their heights. Consider a smooth, projective, geometrically integral curve $C$ over a fixed number field $K$. Write $g$ for its genus and $N$ for its degree in the chosen embedding. With no marked points, Theorem~C of \cite{A03} gives
\[
 \left(\frac{2g-2}{N}-\eta\right)h(P)\le O_{C,K,\eta}(1),
 \qquad P\in C(K).
\]
When $g\ge2$ we may choose $\eta>0$ small enough to make the coefficient positive. The heights of all rational points are then bounded. Only finitely many projective points over a fixed number field have bounded height. Over $\mathbb Q$ the reason is particularly transparent. After reducing the coordinates to coprime integers, the height bound limits the absolute value of each coordinate. For genus $1$ the coefficient is negative, so the estimate loses this force.

In higher dimensions a variety can contain entire lines of rational points. Which subvarieties should we set aside before asking for finiteness? The strong Bombieri--Lang statement in~\cite[Theorems~B, C and 14.1]{A12} answers this geometrically.

Take a geometrically integral projective variety of general type over a finitely generated field $K$ of characteristic zero. General type means that the canonical bundle on a smooth projective model is big. Over an algebraic closure, collect all positive-dimensional irreducible subvarieties that fail to be of general type. According to the strong Bombieri--Lang statement, their union is a proper closed subset and its complement has finitely many $K'$-points for each finitely generated extension $K'/K$. Calculating this particular union asks for more information than finding any exceptional set in Vojta's inequality.

\boxnote{Optimal subvarieties and the Zilber--Pink problem}{
Imagine choosing three elliptic curves. Their three $j$-invariants give a point in a three-dimensional parameter space. If the curves are pairwise isogenous, meaning that each pair is linked by a surjective algebraic group map with finite kernel, their invariants satisfy modular equations. Fixing the isogeny data puts the point on a special curve. If none of the curves has complex multiplication, this special curve is the smallest special subvariety containing the point. How much more constrained is the point than its surroundings?

Fix a complex mixed Shimura variety with a locally closed projective embedding, and let $Y$ be an irreducible locally closed subvariety. For an irreducible relatively closed subvariety $Z$ of $Y$, its \emph{defect} is the dimension of the smallest special subvariety containing $Z$ minus $\dim Z$. Call $Z$ \emph{optimal} if every strictly larger irreducible relatively closed subvariety of $Y$ containing it has greater defect. The triple above has defect $1-0=1$. An irreducible curve through it contained in no proper special subvariety has defect $3-1=2$. The point is therefore optimal on this curve.

How large can the collection of optimal subvarieties be? The proposed bound for Zilber--Pink controls the sum of their degrees by a recursive function of the degree of $Y$~\cite[Theorem~1.1 and \S1.3]{A13}. The argument detects special relations by comparing Hodge tensors and certain integrals called periods at finite precision. We will meet those integrals in Section~\ref{sec:periods}.}

For $1+80=81$, a short list of primes helped us bound the size of an integer. We can also work in reverse. Can the size of one carefully chosen integer tell us how many primes lie in an interval?

\Needspace{7\baselineskip}
\section{The extended Riemann hypothesis and the distribution of primes}
\label{sec:erh}

Between $10$ and $20$ there are four primes. Between $100$ and $200$ there are twenty-one. Each interval ends at twice its starting point, yet the second is ten times as long. How can we compare the two counts on equal terms? Giving each prime $p$ the weight $(\log p)/p$ brings the totals remarkably close. To understand both the weight and the difference that remains, we start with a function that records all the primes.

\subsection{How a zero produces an oscillation}
For each prime $p$ take the geometric series $1+p^{-s}+p^{-2s}+\cdots$. Multiply the series together. Choosing $2^{-2s}$ from the first, $3^{-s}$ from the second and $1$ elsewhere produces $12^{-s}$. Unique prime factorization gives each positive integer exactly one such description. For a complex number $s$ with $\Re s>1$ the series converge absolutely and give Euler's product
\[
 \zeta(s)=\sum_{n\ge1}n^{-s}=\prod_{p\ {\rm prime}}\frac{1}{1-p^{-s}}.
\]
To separate the primes again, take the logarithm and differentiate. Each factor contributes $(\log p)p^{-s}/(1-p^{-s})$ to the negative derivative, so
\[
 -\frac{\zeta'(s)}{\zeta(s)}=\sum_p\sum_{k\ge1}\frac{\log p}{p^{ks}}.
\]
On the right we can read off every prime power and its weight $\log p$. On the left a different pattern emerges when we extend $\zeta$ beyond the region where its series converges. Near a zero $\rho$ of multiplicity $m$, the function has a factor $(s-\rho)^m$. The logarithmic derivative of $\zeta$ therefore has a term $m/(s-\rho)$, a pole at $\rho$.

The Riemann hypothesis (RH) concerns the zeros of this analytic continuation in the strip $0<\Re s<1$. It places them all on the line $\Re s=1/2$.

To see what a pole has to do with counting, draw a staircase $\psi(X)$ that rises by $\log p$ at each prime power $p^k$, with $k\ge1$. For example, the steps at $2,4,8$ all have height $\log 2$. A step at $p^k$ contributes $(p^k)^{-s}\log p$ to the following integral, since $s\int_{p^k}^\infty X^{-s-1}\,dX=(p^k)^{-s}$. Adding the steps gives
\[
 s\int_1^\infty \psi(X)X^{-s-1}\,dX
 =-\frac{\zeta'(s)}{\zeta(s)}\qquad(\Re s>1).
\]
Replace $\psi(X)$ by a power $X^\rho$ with $0<\Re\rho<1$. For $\Re s>\Re\rho$ the integral, including its factor $s$, becomes $s/(s-\rho)$. The exponent tells us the location of the pole. A relation called the \emph{explicit formula} reads this correspondence in reverse for a suitably smoothed prime count. A zero $\rho=\beta+i\gamma$ contributes a term involving
\[
  X^\rho=X^\beta\big(\cos(\gamma\log X)+i\sin(\gamma\log X)\big).
\]
The conjugate zero supplies the conjugate term, so the pair produces a real oscillation. Doubling $X$ multiplies its amplitude by $2^\beta$ and shifts its phase by $\gamma\log 2$. A zero to the right of the central line would produce an oscillation whose amplitude grows faster than $\sqrt X$. Other zeros can cancel it over part of its cycle. The proposed proof in~\cite{A04} looks for an excess of primes that persists across a whole range of scales.

\textit{The scope of the extended hypothesis.}
What changes if our numbers include $i=\sqrt{-1}$? The ordinary prime $5$ factors as $(2+i)(2-i)$ in $\mathbb Z[i]$. To speak about prime counts in a way that works for every number field $K$, we count prime ideals in its ring of integers $\mathcal O_K$. An ideal is an additive subgroup closed under multiplication by ring elements. We measure the size of a nonzero integral ideal $\mathfrak a$ by the number of residue classes $N\mathfrak a=\#(\mathcal O_K/\mathfrak a)$. The Dedekind zeta function is
\[
 \zeta_K(s)=\sum_{\mathfrak a\ne0}(N\mathfrak a)^{-s}
 \qquad(\Re s>1).
\]
Every nonzero integral ideal factors uniquely into prime ideals, so the Euler product survives.

\Needspace{5\baselineskip}
\begin{theorem}[ERH, proposed proof in {\cite[Theorem~1.1]{A04}}]\label{thm:erh-stated}
For every number field $K$, each zero $s$ of the continued Dedekind zeta function $\zeta_K$ in the open strip $0<\Re s<1$ satisfies $\Re s=1/2$.
\end{theorem}
We begin over $\mathbb Q$, where the ideals $n\mathbb Z$ have norm $n$ and the series is the familiar $\zeta(s)$. The distinction between one field and all fields will matter when we ask how often $1/p$ has the longest possible binary period. Appendix~\ref{app:status} describes the formal statements.

\firstreading{
Cover the first digit of a four-digit code, allowing leading zeros. The three visible digits leave ten possibilities. What would it cost to reveal the missing digit? Start with the base-three example in Section~\ref{sec:erh-encoding}, then follow the comparison in Section~\ref{sec:erh-digit}. A persistent excess of primes would supply enough divisibility conditions to make the extra digits almost free. Yet geometry gives a family for which the cost per output grows without bound. The next two sections explain how the primes enter this comparison.}

\subsection{Counting primes with a determinant}
The polynomial argument for $abc$ counted repeated roots by comparing degrees. Here we know the degree and want to bound the number of roots. A nonzero polynomial of degree $D$ has at most $D/r$ distinct roots of multiplicity at least $r$. Over a field with $Q$ elements, every element satisfies $a^Q=a$, so we can attain the bound with the polynomial
\[
 (t^Q-t)^r=\prod_{a\in\mathbb F_Q}(t-a)^r.
\]
The Stepanov--Bombieri method extends this idea by constructing a function with high multiplicity at the points of interest and controlling the total degree of its poles. Over the integers we can count factors in place of roots. If each prime $p\le M$ divides a single nonzero integer $n$ to order at least $r$, then
\[
 r\sum_{p\le M}\log p\le\log |n|.
\]
Fermat's little theorem offers a way to arrange divisibility. For any integer $y$, the difference $y^p-y$ is a multiple of $p$. The difficulty is that the difference changes with $p$, while the bound above requires all the divisors to occur in one integer. The determinant construction in~\cite[\S\S1.2 and 2.1]{A04} lets us choose a different polynomial at each prime and still measure the same integer.

Choose distinct integers $y_0,\ldots,y_M$ between $0$ and $B$. At these points, evaluating the monomials $1,Y,\ldots,Y^M$ gives the Vandermonde determinant
\[
 n=\det(y_i^j)_{0\le i,j\le M}=\prod_{i<j}(y_j-y_i)\ne0.
\]
Consider the cubic column. Subtracting the linear column gives values of $Y^3-Y$, all divisible by $3$. Starting again from the original matrix, subtracting the quadratic column gives values of $Y(Y^2-Y)$, all divisible by $2$. Each operation preserves the determinant. Thus the same integer $n$ has both prime factors even though we used a different column operation to expose each one.

In general, write $j=kp+r$ with $0\le r<p$. Use the values of $Y^r(Y^p-Y)^k$ for column $j$. This polynomial is monic of degree $j$, so we have added only combinations of lower-degree columns. Each entry in the new column is divisible by $p^k$. Combining these bounds for all primes and using $|y_j-y_i|\le B$ gives
\[
 \sum_{p\le M}\sum_{j=1}^M
       \left\lfloor\frac jp\right\rfloor\log p
 \ \le\ \log|n|\ \le\ \binom{M+1}{2}\log B .
\]

For $(y_0,y_1,y_2,y_3)=(0,1,2,3)$ the absolute determinant is $1\cdot2\cdot3\cdot1\cdot2\cdot1=12$. The cubic column gives the factors $3$ and $2$ we just found. The quadratic column supplies one more factor of $2$, accounting for all of $12$. As in the polynomial proof of $abc$, we can change the expression because the quantity being bounded stays fixed.

Divide by the total degree $d_M=M(M+1)/2$. Replacing $\lfloor j/p\rfloor$ by $j/p$ would give a sum of $d_M/p$ over the columns. Rounding down loses less than one per column. After division the coefficient of $\log p$ therefore lies between $1/p-M/d_M$ and $1/p$. This is where the weight $(\log p)/p$ comes from.

How accurate is the bound on a single interval? The prime number theorem gives an average density of about $1/\log t$ for primes of size $t$. Weighting each prime by $(\log t)/t$ cancels the logarithm in this density and leaves $1/t$. More precisely, for fixed $q>1$ the sum of $(\log p)/p$ over $(x,qx]$ tends to $\int_x^{qx}dt/t=\log q$ by partial summation.

To cover the interval we need $M\ge qx$. Fitting $M+1$ distinct integers between $0$ and $B$ then requires $B\ge M$. Our upper bound $\log B$ grows while the weighted count approaches a constant. Raising the determinant to a power scales the degree and the divisibility together, leaving the same gap. To detect a small fluctuation, we need the main terms of the two estimates to cancel.

\subsection{How to make a small excess visible}
For positive $a<b$, the \emph{logarithmic length} of $(a,b]$ is $\int_a^b dt/t=\log(b/a)$. The intervals $(10,20]$ and $(100,200]$ that opened this section both have logarithmic length $\log 2$. Weight each prime by $(\log p)/p$. The four primes in the first interval contribute $0.737$ in total and the twenty-one in the second contribute $0.723$, both close to $\log 2\approx0.693$.

The proposed proof compares many intervals at once. Fix a sufficiently large prime $q$ and choose a union of intervals $E$ of total logarithmic length close to $\log q$. We sample primes in $(X/u)E$, where varying $u>0$ moves the intervals without changing their logarithmic lengths. To compare the contributions from different scales, we use a slightly adjusted weight,
\[
 S(X,u;E)=\sum_{up/X\in E}\frac{p-1}{p^2}\log p.
\]
For $E=(1,q]$ this picks out $X/u<p\le qX/u$. The weight differs from $(\log p)/p$ by $(\log p)/p^2$. The adjustment comes from a Frobenius congruence used to modify an exponential generating function. In the resulting correction factor the coefficient of degree $j$ has $p$-adic valuation at least $j(p-1)/p^2$~\cite[\S9]{A04}.

Suppose a zero lies off the central line. The symmetry of the functional equation guarantees a zero to the right. Recall that $\gamma$ is the frequency of its oscillation when we plot the count against $\log X$. Averaging with a Gaussian on that scale damps the high frequencies. The argument in~\cite[\S2.3, Definition~3.2, Lemmas 3.3 and 3.5]{A04} then finds ranges where the combined oscillation is positive, even if no single zero lies farthest to the right.

A smooth weight gives each prime a fractional contribution. We need a set of actual intervals. Cut a segment of length $\log q$ into short pieces. Slide each piece by an integer multiple of $\log q$, choosing the multiple at random according to the smoothed weights. The pieces sample different primes but still cover each position modulo $\log q$ exactly once, apart from endpoints. Exponentiating turns a shift by $j\log q$ into multiplication by $q^j$. Thus the resulting set $L$ has dilates $q^jL$ that tile the positive axis. Trimming the endpoints gives $E$.

If RH fails, Lemma~3.3 of~\cite{A04} supplies $\delta\in(0,10^{-3})$. Put $\xi=\delta/1000$ and choose a power $m$ of $q$ of order $X^{1/2-\delta}$. For every sufficiently large $X$, the construction gives $E=L^\circ$ and a band of dilations $I_X$, both contained in $[m^{-\xi},m^\xi]$. Trimming removes at most $m^{-3}$ in logarithmic length. The band has on the order of $\log m$ components. Their logarithmic lengths and the intervening logarithmic gaps are bounded above and below by positive constants. A single choice of $E$ gives
\[
   S(X,u;E)\ge\log q+m^{-1+\xi}
   \qquad\text{for all }u\in I_X.
\]
At a single dilation we could surround the sampled primes with tiny intervals and manufacture an excess at almost no cost in length. Here one choice of $E$ must work as $u$ moves. We need this uniformity because each direction in which we estimate the tensor requires its own dilation.

Although the excess $m^{-1+\xi}$ tends to zero, counting each selected prime with multiplicity $m$ raises it to $m^\xi$. How many extra digits could this pay for? Give a nonzero integer $y$ room for $A=\lfloor\sqrt{\log m}\rfloor$ additional base-$q$ digits above its $m$ low digits, so $0<|y|<q^{m+A}$. Compare the two estimates
\[
 \begin{aligned}
 m S(X,u;E)&\ge m\log q+m^\xi,\\
 \log |y|&\le m\log q+A\log q .
 \end{aligned}
\]
Now the main terms cancel. For fixed $q$, the excess $m^\xi$ eventually exceeds the entire allowance $A\log q$ for extra digits. To turn this gap into a contradiction, we must show that the extra digits really convey information to someone who knows the low digits. Start with one extra digit.

\subsection{Encoding an extra digit}\label{sec:erh-encoding}
Consider all integers $0\le y<q^{m+1}$. Write $y=a+q^m v$ with $0\le a<q^m$ and $v$ the extra digit. Knowing $a$ leaves $q$ candidates for $y$. Knowing $v$ as well determines $y$. Suppose instead that we see $a$ and the difference $c=(v-b)\bmod q$, where $b$ is a second digit free to vary. For every $v$ we can choose $b$ to fit the observed difference.

Take $q=3$, $m=3$, $a=1$, $c=1$. Pair $v=0,1,2$ with $b=2,0,1$, respectively. All three choices work, giving $y=1,28,55$. Give each candidate one column and each possible observation one row. In each column put a $1$ in the row for the observation it produces. Omitting empty rows, we get
\[
 \begin{array}{c@{\qquad\qquad}c}
 \text{Observe }(a,c)&\text{Observe }(a,c,y)\\[3pt]
 \begin{pmatrix}1&1&1\end{pmatrix}&
 \begin{pmatrix}1&0&0\\0&1&0\\0&0&1\end{pmatrix}.
 \end{array}
\]
All three candidates give the same pair $(1,1)$, while their values of $y$ pick out three different rows. The rank rises from $1$ to $3$ when we add $y$, a logarithmic gain of $\log 3$. If $b$ and $c$ were both known in addition to $a$, the gain would be zero \cite[eq.~(2.5)]{A04}.

Since $m$ is a power of the prime $q$, we have $b^m\equiv b\pmod q$, so the identity
\[
 y=\underbrace{a+q^m(v-b^m)}_{w}+\underbrace{(qb)^m}_{z}
\]
does two jobs. Modulo $q^{m+1}$ the first term $w$ equals $a+q^mc$, which leaves all $q$ choices for the extra digit open. The second term $z$ is a product of $m$ factors. If one site held both terms, its local linear map $e_{(w,z)}\mapsto e_{(w,z)}\otimes e_{w+z}$ could append the exact sum for free. When the terms sit at different sites, neither site has both inputs. Their locations now affect the cost of revealing $y$.

\boxnote{How an extra variable isolates a divisible term}{
For a counted prime $p\ne q$, the factor $qb$ can be a unit modulo $p$. The proof has to locate divisible terms within an expansion. To see how they can disappear in the sum, take $F(X)=1+pX+X^2$. The coefficient of $X^2$ in $F(X)^2$ is $2+p^2$. Only the product of the middle terms supplies two factors of $p$ directly. Mark the degree chosen in the first factor by a new variable $Y$. Writing brackets for coefficient extraction, we obtain
\[
 \begin{aligned}
 [X^2]\,F(XY)F(X)&=1+p^2Y+Y^2,\\
 [X^2Y]\,F(XY)F(X)&=p^2 .
 \end{aligned}
\]
The extra variable lets us recover a term that was mixed with two others. This models selection by direction in~\cite[\S2.7, eqs.~(2.11)--(2.14)]{A04}. There the selected terms must also retain enough information to distinguish the high digits at $q$.}

\subsection{What is the extra digit worth?}\label{sec:erh-digit}
For the three candidates $1,28,55$, the rank calculation measured the cost of learning which candidate was correct. We now distribute the observations among sites. Give each input $i$ a basis vector and send the value of a function $f_j$ to site $j$. The whole table is the tensor
\[
 T=\sum_i e_i\otimes e_{f_1(i)}\otimes\cdots\otimes e_{f_k(i)} .
\]
At designated sites we add labels recording auxiliary residues and $n$ exact outputs. Call the enlarged tensor $T^+$. Write $H$ for the geometric price in characteristic zero and $J$ for the corresponding price over the residue field. Supplying the residues alone could increase the price. To allow for their full cost, charge for each as an independent $q$-valued label and call the resulting bound $B_{\rm low}$. After subtracting that allowance, the net increment per output in \cite[eq.~(5.1)]{A04} is
\[
 e(T)=\frac{J(T^+)-H(T)-B_{\rm low}}{n}.
\]
What happens to the labels when we pass to the residue field? Our three candidates all reduce to $1$ modulo $3$. Their labels $e_1,e_{28},e_{55}$ still occupy three separate coordinate axes over $\mathbb F_3$. This is why the proof first recovers the labels by interpolation and only then reduces the \emph{coefficients} of the tensor. Reducing the candidates themselves would lose the extra digit.

\textit{How divisibility limits the increment.}
If a prime divides a scalar, its $p$-adic absolute value falls. For a nonzero integral tensor $U$ we measure a corresponding drop in price. Fix the scalar normalization $\lambda=1$. Evaluate each allowed $p$-adic local functional paired with $H$ on $U$, and write $B_p(U)$ for the supremum of these values. Equation~(2.6) of~\cite{A04} gives
\[
 0\le \sum_p\big(H(U)-B_p(U)\big)\le\log\|U\|_2 .
\]
For an integer this amounts to reconstructing its absolute value from all its prime powers. For a tensor the estimate can also detect less visible divisibility.

\boxnote{Hidden savings when no entry is divisible by $3$}{
Put the row and column sites one unit apart and take
\[
 U=\begin{pmatrix}1&1\\1&4\end{pmatrix}
 \ \longrightarrow\
 \begin{pmatrix}1&1\\0&3\end{pmatrix}
 \ \longrightarrow\
 \begin{pmatrix}1&0\\0&3\end{pmatrix}.
\]
Subtract the first row from the second, then the first column from the second. Both steps have integral inverses. The geometric price sees rank $2$, so $H(U)=\log 2$. Under the normalization $\lambda=1$ the local price on a nonzero scalar $a$ is $\log|a|_3$. By the direct-sum rule, every admissible $3$-adic functional $P$ gives
\[
  P(U)=\log(|1|_3+|3|_3)=\log(4/3).
\]
Thus $B_3(U)=\log(4/3)$, leaving a gap of $\log(3/2)$. At every other prime $3$ is a unit and the gap disappears. The two original rows agree modulo $3$, a relation invisible in an entrywise divisibility test \cite[\S2.5 and Theorem~4.2]{A04}.}

The example shows why the comparison can draw on more than the divisibility of individual entries. There is still a gap between the argument about numbers and the one about labels. The labels in $T^+$ are distinct basis vectors, even when the numbers they represent are congruent. To use congruences we first work with powers of the numbers, then recover the labels by interpolation. How high a power of $y$ survives a translation? The expansion of $(Y+y)^l$ contains the term $\binom lk y^kY^{l-k}$. Suppose each copy of $y$ costs at least $R$ more in local losses than it gains from its ordinary size. The $k$ copies leave a deficit of at least $kR$, so the binomial coefficient can compensate only if
\[
 \begin{aligned}
 kR&\le\log\binom lk\le k\log(el/k),\\
 k/l&\le e^{1-R}\qquad(k>0).
 \end{aligned}
\]
With $R=m^\xi/2$ the surviving fraction of powers is exponentially small in $m^\xi$. This calculation models the decay in Section~2.6 of~\cite{A04}.

To track all the degrees at once, draw a line $a_k+kt$ for each group of degree $k$ and price $a_k$. Increasing $t$ favors the steeper lines, hence the higher degrees. The upper envelope of the lines is the \emph{pressure}. Wherever a single line lies highest, the slope gives its degree. For several outputs, slopes in different directions track the degrees of nearly optimal groups. Sections~9--12 of~\cite{A04} turn local multiplicities into bounds on these slopes and use interpolation to recover the exact labels.

\textit{How the extra digits force a gain.}
The opposite estimate builds outputs whose extra $A$ digits vary independently. The authors of~\cite[\S\S13--20]{A04} select products in different directions and control the carries. The resulting gain covers both the cost $B_{\rm low}$ of the supplied residues and the loss when passing from $H$ to $J$.

\textit{Comparing the two increments.}
Fix a sufficiently large prime $q$ and regular data in the sense of Definition~3.2 of~\cite{A04}. Choose $H$ from Theorem~4.2 and an associated $J$ from Lemma~4.3 there. A family is admissible if it passes the size, placement and multiplicity tests of Definition~5.3. We use the same $H$ and $J$ in both estimates as $m$ grows.
\begin{itemize}
\item Under the prime excess hypothesis of~\cite[eq.~(3.4), Theorem~5.5]{A04}, \emph{every} admissible family satisfies $e(T)\le o(1)$.
\item For the same intervals, the geometric construction of~\cite[Theorem~5.6]{A04} supplies \emph{one} admissible family with $e(T)\ge c_0A-o(A)$, where $A=\lfloor\sqrt{\log m}\rfloor$. It works irrespective of the prime count.
\end{itemize}
The positive coefficient comes from integrating over a range of directions. One permitted choice is
\[
 \begin{aligned}
 c_0&=\frac{\log q}{200}\int_2^3 \frac{dt}{(1+t^2)^{3/2}}\\
 &=\frac{\log q}{200}\left(\frac3{\sqrt{10}}-\frac2{\sqrt5}\right).
 \end{aligned}
\]
For fixed $q$, the family in the second assertion has $e(T)$ tending to infinity as $A$ grows. The first assertion would force the very same increment to stay below a quantity tending to zero. Thus the proposed comparison rules out a persistent excess. By Lemma~3.3 of~\cite{A04}, a zero off the central line would force just such an excess. This closes the argument over $\mathbb Q$.

For a general number field one must also group primes by splitting behavior. In a quadratic extension, for example, an excess in one class might mask a shortage in the other. After passing to a Galois extension of $\mathbb Q$ of degree $d$, the argument takes an auxiliary $q$ splitting completely with a principal prime above it. It selects unramified primes $p$ in a Frobenius conjugacy class $\mathcal C$ and multiplies their weights by $1/|\mathcal C|$. The main term becomes $(\log q)/d$, and the corresponding height per digit is divided by $d$ as well~\cite[\S3 and eq.~(5.2)]{A04}.

\subsection{Artin's primitive root problem and binary periods}
To see why prime counts in many number fields matter, try writing $1/p$ in binary for an odd prime $p$. Long division starts with remainder $1$. At each step we double the remainder and reduce it modulo $p$. After $d$ steps the remainder is $2^d\bmod p$, so the block begins again as soon as $2^d\equiv1\pmod p$. For example,
\[
  \frac17=0.\overline{001}_{\,2},\qquad
  \frac1{11}=0.\overline{0001011101}_{\,2}.
\]
The periods have lengths $3$ and $10$. Fermat's little theorem gives $2^{p-1}\equiv1\pmod p$, so $p-1$ is the longest possible period. The denominator $11$ attains it, whereas $7$ reaches only half its maximum. We call $2$ a primitive root modulo $p$ when the period is full. How often does this happen?

Write $d$ for the period. It divides $p-1$, since dividing $p-1$ by $d$ with a nonzero remainder would give a shorter return to $1$. If $d<p-1$, pick a prime factor $\ell$ of $(p-1)/d$. Then $2^{(p-1)/\ell}\equiv1\pmod p$. Conversely, a single such congruence certifies a short period. For $p=7$ we can take $\ell=2$.

To count these primes, choose a generator $g$ of the nonzero residues and write $2=g^k$ modulo $p$. For $\ell\mid p-1$, the congruence holds exactly when $\ell$ divides $k$, or equivalently when $2$ has an $\ell$th root modulo $p$. Together these conditions say that $p$ splits completely in the field obtained by adjoining the $\ell$th roots of unity and an $\ell$th root of $2$. The tests overlap, so counting their union requires estimates across a whole family of fields.

Hooley's density theorem~\cite{D05} assumes the Riemann hypothesis for the Dedekind zeta functions of the number fields that enter the count. The extended hypothesis in~\cite[Theorem~1.1]{A04} covers all these fields. Under that hypothesis, the limiting proportion of all primes with full period is
\[
  \prod_{\ell\ {\rm prime}}\left(1-\frac{1}{\ell(\ell-1)}\right)
     \approx 0.3739558 .
\]
Each factor comes from excluding one prime divisor $\ell$ in the inclusion--exclusion calculation. Controlling the combined contribution of large $\ell$ is where uniform error estimates enter~\cite{D05,D04}.

\begin{comparison}{Primes for which $2$ is a primitive root}{erh1}
\begin{tabular}{rrrr}
\toprule
Bound $X$ & Primes & $2$ a primitive root & Share \\
\midrule
$10^2$ & 25 & 12 & $48.000\%$\\
$10^3$ & 168 & 67 & $39.881\%$\\
$10^4$ & $1\,229$ & 470 & $38.242\%$\\
$10^5$ & $9\,592$ & $3\,603$ & $37.563\%$\\
$10^6$ & $78\,498$ & $29\,341$ & $37.378\%$\\
\bottomrule
\end{tabular}
\end{comparison}
Table~\ref{tab:erh1} includes every prime $p\le X$, counting $2$ only in the denominator. At a million the observed share is about $0.018$ percentage points from the predicted limit. Although the shares fall at these five cutoffs, the density formula allows fluctuations along the way.

Knowing the denominator lets us predict when the digits will repeat. Can we go the other way and tell from a very long string of digits whether the number is rational?

\Needspace{7\baselineskip}
\section{Periods, transcendence and Schanuel's conjecture}
\label{sec:periods}

Could $e+\pi$ be rational? A trillion decimal places alone could never settle the question. The same first trillion digits could be followed by zeros or by a sequence that never becomes periodic. To rule out every possible denominator, we need to use how the two constants arise.

Start at $1$ and integrate $du/u$ along the positive real axis. The integral up to $x$ is $\log x$, so when it reaches $1$ we are at $e$. Now start at $1$ again and follow the upper unit semicircle to $-1$. Along this path $u=e^{it}$ and $du/u=i\,dt$. As $t$ runs from $0$ to $\pi$, the integral grows to $i\pi$. One constant appears in the endpoint of a path, the other in the value of an integral. Schanuel's conjecture gives a lower bound on how many of the integrals and endpoints are algebraically independent.

\firstreading{
After the example of $e+\pi$, follow the path from $1$ to $2$ in Section~\ref{sec:small-period}. Both endpoints are rational, and the integral is $\log 2$. A two-by-two matrix records what changes when we go once around the origin. Now move the endpoint slightly. If a polynomial relation holds at the starting value, how many derivatives must we take to detect that it fails nearby? Sections~\ref{sec:vanishing} and~\ref{sec:mean-order} explain how arithmetic comparison limits the average wait. For a question about the accuracy of a single fraction, turn to Section~\ref{sec:irrational}.}

\subsection{Schanuel's inequality}
A number is \emph{algebraic} if it satisfies a nonzero polynomial equation over $\mathbb Q$. For instance, $\sqrt 2$ satisfies $X^2-2=0$. A number that satisfies no such equation is \emph{transcendental}.

For a pair of numbers there is a new question. Both $\pi$ and $\pi^2$ are transcendental, yet we can recover the second from the first by the equation $Y-X^2=0$. How many entries of a longer list can we keep without any polynomial relation among them? A tuple is \emph{algebraically independent} if no nonzero polynomial with rational coefficients vanishes at that tuple. The largest size of an algebraically independent subset is the \emph{transcendence degree} over $\mathbb Q$ of the field generated by the tuple. For $(\pi,\pi^2)$ it is one.

For exponentials, even a linear relation among the inputs can produce a polynomial relation among the outputs. If $z_2=2z_1$, then $e^{z_2}=(e^{z_1})^2$. Choose as many inputs as possible subject to rational linear independence. Schanuel's conjecture compares that count with the number of algebraically independent quantities we can recover from both lists together.

\Needspace{5\baselineskip}
\begin{theorem}[Schanuel's conjecture, proposed proof in {\cite[Theorem~1.1]{A05}}]\label{thm:schanuel-stated}
For any $m\ge1$ and $z=(z_1,\ldots,z_m)\in\mathbb C^m$, let $r=\dim_{\mathbb Q}\langle z_1,\ldots,z_m\rangle$. Then
\[
 \operatorname{trdeg}_{\mathbb Q}
 \mathbb Q(z_1,\ldots,z_m,e^{z_1},\ldots,e^{z_m})\ \geq\ r .
\]
\end{theorem}
On the right we need only check rational linear relations among the inputs. On the left a polynomial of any degree can involve both inputs and outputs. The inequality lets us use the easier count to rule out a whole family of polynomial equations.

\boxnote{What the inequality implies for $e+\pi$}{
Use the integrals $z_1=1$ and $z_2=i\pi$ as inputs. One is real and the other purely imaginary, so $r=2$. Their exponential outputs are the endpoints $e$ and $-1$. Under Theorem~\ref{thm:schanuel-stated}, two members of $(1,i\pi,e,-1)$ must therefore be algebraically independent. There is only one possible pair, $i\pi$ and $e$. Adjoining the algebraic number $i$ leaves the transcendence degree unchanged, so $e$ and $\pi$ are algebraically independent as well.

If $e+\pi$ satisfied a nonzero rational polynomial $P$, then $P(X+Y)$ would vanish at $(e,\pi)$. Setting $Y=0$ recovers $P(X)$, so this would be a genuine polynomial relation. Thus Schanuel's inequality implies that $e+\pi$ is transcendental. Using $P(XY)$ and setting $Y=1$ gives the same conclusion for $e\pi$.}

For a second example, take $\log 2$ and $\log 3$. Clearing denominators and exponentiating a rational linear relation would give $2^a3^b=1$ for integers $a,b$. Unique factorization forces $a=b=0$. The outputs $2,3$ are already rational, so Schanuel's inequality would force the two logarithms themselves to be algebraically independent. Two further consequences derived from the same inequality are the four exponentials conjecture and the joint algebraic independence of $e,\pi,\log\pi,e^\pi,\pi^e$~\cite[Corollaries 1.2 and 1.3]{A05}.

In each example exponentiation loses some information. The output $-1$, for instance, could have come from $i\pi$ or $-i\pi$. A path from $1$ to the output records the difference.

\subsection{Logarithms as path integrals}
For any complex $z$ we can travel from $1$ to $y=e^z$ along $u(s)=e^{sz}$, with $0\leq s\leq1$. Along this path $u'(s)=zu(s)$, so
\[
 \int_{u}\frac{du}{u}
 =\int_0^1 \frac{ze^{sz}}{e^{sz}}\,ds=z.
\]
Two different trips can end at the same place. The upper semicircle to $-1$ gives $i\pi$, while the lower one gives $-i\pi$. The difference, $\theta=2\pi i$, is the integral around one complete counterclockwise loop. To recover the logarithm we need the endpoint and the number of extra turns around zero, counted with sign.

\begin{figure}[htbp]
\centering
\raisebox{0pt}[116.95033pt][0pt]{\includegraphics{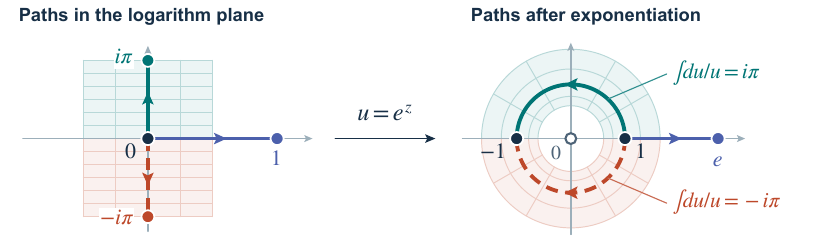}}
\caption{Follow a segment on the left and its image of the same color on the right. Both vertical segments lead to $-1$ under exponentiation. Integrating $du/u$ distinguishes the two trips. Going out along the upper arc and back along the lower one gives a full turn and an integral of $2\pi i$.}
\label{fig:log-paths}
\end{figure}

Figure~\ref{fig:log-paths} shows how each straight segment in the logarithm plane traces out a path in the plane of endpoints.

We have just used the word \emph{period} for the length of a repeating block of digits. In the study of integrals, a period is a number obtained by integrating a differential form over a domain, both specified by algebraic data. For example, the equation $uv=1$ describes the punctured line in two coordinates. On this curve $v\,du$ equals $du/u$. Integrating around the loop based at $1$ gives the period $2\pi i$. Integrating along $[1,2]$ gives $\log 2$, a \emph{relative period} because the path has a prescribed boundary. Both examples use rational equations and rational marked points.

\subsection{A period matrix we can compute by hand}\label{sec:small-period}
If all we want is $\log 2$, a single integral suffices. Suppose instead that we want to keep track of a combination of loops and intervals, some traversed in reverse. Which measurements tell us how many times each path occurs, counting orientation?

Call the positive loop $\gamma$ and the path from $1$ to $2$ along the real axis $\sigma$. Count a reversed path with a minus sign. For the combination $m\gamma+n\sigma$ we can take two measurements. Integration gives $m\theta+n\log 2$. The net number of arrivals at $2$ gives $n$, since the loop contributes nothing at either end. With the paths as columns the two readings are
\[
 \begin{array}{c@{\quad}c@{\quad}c}
    &\gamma&\sigma\\[-2pt]
    \displaystyle\int du/u &\theta&\log 2\\
    \text{net arrivals at }2&0&1
 \end{array}
 \qquad
 C(2)\binom{m}{n}=
 \begin{pmatrix}\theta&\log 2\\0&1\end{pmatrix}
 \binom{m}{n}.
\]
The second reading is also an integral. Integrating $du$ gives the final coordinate minus the initial one, hence zero on the loop and one on the interval. If we take an extra turn around zero before walking to $2$, we replace $\sigma$ by $\sigma+\gamma$. In the matrix we add the first column to the second. The bottom entry stays at $1$ and the top entry increases by $\theta$. The ambiguity of the logarithm has become a column operation.

We can now put names to the two descriptions. On the \emph{Betti} side we describe paths by winding and boundary. Two combinations represent the same class if they have the same winding relative to the chosen interval and the same boundary. The loop and the interval form a basis for this space of classes, called \emph{relative homology}. On the \emph{de Rham} side we specify the two differential forms whose integrals give the readings. The \emph{period matrix} $C(2)$ takes the path coefficients $(m,n)$ to those readings~\cite[\S3.1]{A05}. With paths as rows we would use its transpose.

For a new marked point $Y\ne 0,1$, the integral of $du$ along the path is $Y-1$. Dividing the form by $Y-1$ restores the value $1$ for a single arrival. Thus the only entry we have to change in $C(2)$ is $\log 2$. Replacing it by the integral along the chosen path to $Y$ gives $C(Y)$.

\textit{Why take tensor powers?}
Suppose we want to test whether $(\log 2)^2=a\theta+b$ for specified algebraic numbers $a,b$. Put $C=C(2)$. Take the following combination of three entries.
\[
 \underbrace{(C\otimes C)_{(1,1),(2,2)}}_{(\log 2)^2}
   -a\,\underbrace{C_{11}}_{\theta}-b\,\underbrace{C_{22}}_{1}.
\]
This is a linear measurement on $(C\otimes C)\oplus C$. Each time we increase the degree by one, another tensor factor supplies room for one more entry in a product. Every polynomial of degree at most $d$ becomes a linear test on $\bigoplus_{k=0}^d C^{\otimes k}$, where the zeroth power is $1$.

There is one condition on these linear tests. The factors all refer to the same path. If we add a loop to the path, we must change \emph{both} copies of $C$ in the tensor square. The entry $(\log 2)^2$ then increases by $2\theta\log 2+\theta^2$. Changing only one copy would miss one cross term and the square of the loop integral.

A polynomial test that vanishes at our chosen matrix might keep vanishing as the endpoint moves. To find out, we can expand the test in powers of the change in the endpoint and look for its first nonzero coefficient.

\subsection{From tensor inequalities to orders of vanishing}\label{sec:vanishing}
The functions $t$ and $t^{10}$ both vanish at $0$. The first has a nonzero derivative there, while the second requires ten differentiations before we get a nonzero value. We call the degree of the first nonzero term the \emph{order of vanishing}. For $t^3+2t^5$ it is $3$.

We can see this directly in our matrix. Slide the endpoint from $2$ to $2+t$ and compare its logarithm with the tangent line. The difference is
\[
 \log(2+t)-\log 2-\frac{t}{2}
 =\log(1+t/2)-\frac{t}{2}=-\frac{t^2}{8}+O(t^3).
\]
The two functions have the same value and slope at $t=0$. Their second derivatives differ. The order of vanishing tells us exactly how long we have to keep differentiating before the test detects the difference.

One polynomial is easy to track. For a space of tests, simply averaging the orders of a chosen basis can hide cancellations. The polynomials $1$ and $1+t$ both have order zero, yet their difference has order one. To get a quantity independent of the basis, we count how many independent combinations vanish to each order. In $V=\langle1,t,t^2,t^3\rangle$, keep only those polynomials that vanish to order at least $j$, including the zero polynomial. Denote this subspace by $F^j$. Increasing $j$ gives a nested family, called a \emph{filtration},
\[
 \underbrace{V}_{4}\supset
 \underbrace{\langle t,t^2,t^3\rangle}_{3}\supset
 \underbrace{\langle t^2,t^3\rangle}_{2}\supset
 \underbrace{\langle t^3\rangle}_{1}\supset 0 .
\]
The numbers underneath are dimensions. The monomials have orders $0,1,2,3$, with mean $1.5$. We can get the same answer by counting the monomials that survive each step. Three survive the first, two the second and one the third. The sum is six, the sum of the four orders. To include tests that vanish identically, stop counting after $n$ steps. This gives the mean truncated order
\[
 \bar\nu_n=\frac{1}{\dim V}\sum_{j=1}^{n}\dim F^j,
\]
because a vector of order $k$ survives the first $\min(k,n)$ steps. To count vectors this way, choose an \emph{adapted basis}, one in which each $F^j$ is spanned by a subset of the basis. The dimensions in the formula are independent of that choice. Now substitute $t^{10}$ for $t$. The orders become $0,10,20,30$ and the mean at cutoff $30$ rises to $15$. Evaluating at zero still reveals just the constant term.

How can a mean detect one unwanted relation? Suppose a nonzero test in a space of dimension $q$ vanishes to every order. Its line lies in every $F^j$, so it contributes $n/q$ to the mean by itself. A bound independent of the cutoff $n$ would rule this out. We will see how the price comparison gives such a bound for certain spaces of tests in Section~\ref{sec:mean-order}. When an endpoint moves, the proof uses a stronger consequence. A missing direction would hide almost an entire space of tests at once (Sections~\ref{sec:moving-period}--\ref{sec:residue}).

\textit{Choosing compatible measurements.}
First we must control how much precision a change of coordinates can cost. A measurement that works well at one prime can lose many digits at another. The height estimate~\eqref{eq:height} from Section~\ref{sec:trace} limits how often this happens.

The adelic comparison in~\cite[Theorem~A.1]{A06} builds on the modular comparison and trace methods of~\cite[\S\S5, 8 and 16]{A02}. Take a number field $K$ with no real embeddings, such as $\mathbb Q(i)$. Such a field is called \emph{totally imaginary}. There is one geometric functional $H$ and, for each $\lambda>0$, a distribution of local functionals at each place $v$. Draw $P_v$ from that distribution. For a nonzero placed tensor $T$ over $K$, let $F_v(T)$ be the Euclidean norm of its coefficients at an infinite place and the maximum norm at a finite place. With natural logarithms and weights $n_v=[K_v:\mathbb Q_{v_0}]/[K:\mathbb Q]$, where $v_0$ lies below $v$, the estimate reads
\[
 \begin{aligned}
  g_v&=H(T)+\lambda\log F_v(T)-P_v(T)\geq 0,\\
  \sum_v n_v\,\mathbb E g_v
  &\leq \lambda\underbrace{\sum_v n_v\log F_v(T)}_{h(T)} .
 \end{aligned}
\]
Here $h(T)$ is the logarithmic height for the chosen norms. For a nonzero scalar, the right side vanishes by the product formula. For a general tensor we can still ask how often $g_v$ exceeds a tolerance $a>0$. Take a finite set of places of total weight $\delta>0$. Choose $v$ in this set with probability $n_v/\delta$ and then draw its functional. Markov's inequality gives
\[
 \Pr(g_v>a)\le \frac{\lambda h(T)}{a\delta}.
\]
For instance, if $\lambda h(T)<a\delta/10$, more than nine times out of ten the loss is at most $a$.

For several tests we need the same choices to work throughout. If we draw the functionals together, the probability that any one of finitely many losses $g_v^{(i)}$ exceeds $a$ is at most the sum of the individual bounds. The period problem also asks us to match measurements taken in two different coordinate systems.

\textit{Keeping the same coordinates across tests.}
Suppose we read the first coordinate of a vector and then ask for its second coordinate. If someone swaps the axes between readings, we measure the original first coordinate twice. Both readings can be exact and still fail to determine the vector.

For algebraic numbers the choices of coordinates include embeddings. The two embeddings of $\mathbb Q(\sqrt2)$ send $\sqrt2$ to $+\sqrt2$ and $-\sqrt2$ while preserving rational arithmetic. What can change when we change the embedding? The dimensions of a family of subspaces may stay fixed while their positions relative to the chosen coordinates change.

For a concrete picture, write $z=x+iy$ on a complex torus. The differentials $dz=dx+i\,dy$ and $d\bar z=dx-i\,dy$ span a plane over $\mathbb C$. Inside it the line spanned by $dz$ singles out the holomorphic forms, those that use only the complex variable $z$. Complex conjugation exchanges that line with the line spanned by $d\bar z$. The plane and its distinguished line are the simplest example on a torus of the \emph{Hodge filtration}. We will meet the two directions of the torus again in Section~\ref{sec:elliptic-period}.

The two filtrations answer different questions. The Hodge filtration tells us the type of a differential form. The vanishing filtration tells us how many derivatives of a test vanish. In either case a line can move inside a plane while the dimensions of both spaces stay fixed. The comparison in~\cite{A06} measures this motion by recording a block of binary digits in the lattice coordinates and tracking the change in volume in a tensor representation.

Under its hypotheses on heights, admissible tests and geometric families, Theorem~H.1 of~\cite{A06} selects one embedding from each of two sets at every scale. One pair serves the entire list of tests. For each test the normalized squared displacements on the two sides have a common limit along the prescribed ultrafilter, a rule for taking limits consistently across the list~\cite[Parts B and G]{A06}. Different tests can have different limits.

\subsection{Why the mean can stay bounded}\label{sec:mean-order}
Even compatible measurements can lose information at finite precision. To measure the loss, return to the diagonal matrix of Section~\ref{sec:trace}. We take two readings of a pair $(x,y)$ of integers using the rows of
\[
 \begin{pmatrix}1&0\\0&2^b\end{pmatrix}.
\]
Over the rationals we can recover $y$ by division. Modulo $2^b$, every $y$ gives the same second reading. Even with $k>b$ binary digits we recover just $k-b$ digits of $y$. The rows span a lattice of index $2^b$ in $\mathbb Z^2$, since the second coordinate of any integer combination is a multiple of $2^b$. The base-two logarithm of the index counts the lost digits exactly when $k\ge b$.

In the period problem a row evaluates a test. Evaluation at zero on the coefficients of $a_0+a_1t+a_2t^2$ gives the row $(1,0,0)$. Every polynomial in $F^1$ lies in its kernel. Repeating that reading at arbitrarily high precision still tells us nothing about $a_1$ or $a_2$.

To obtain different rows, we apply arithmetic symmetries of the underlying paths to the original row. The new rows are its \emph{Galois translates}. In the original coordinates their kernels can differ, so the rows together can detect vectors the first row missed. At each corresponding conjugate point the row again has the familiar form of an evaluation. We can therefore measure its cost there.

Theorems~6.1 and 5.5 of~\cite{A07} address recovery and cost, respectively. The first controls the index of the lattice spanned by the translates in the systems under consideration. Together the rows recover all but a negligible fraction of the block of digits used in the comparison. The second lets us measure the rows at the conjugate points and bring their sizes back to the original coordinates. Why must all the rows act on the same object? On a finite group $E$ with homomorphisms $r_i$ the count is
\[
 |E|\le \bigl|\bigcap_i\ker r_i\bigr|\,\prod_i |r_i(E)|.
\]
Once the readings are fixed, any two possible inputs differ by an element of the common kernel. Taking logarithms bounds the information in $E$ by the sum of the individual readings and the remaining uncertainty. The period argument uses a version of this count on successive blocks of digits.

\textit{The cost of one more vanishing derivative.}
How can we compare layers in the two filtrations? The derivative of $t^j$ is $jt^{j-1}$, so a single differentiation lowers the vanishing order by at most one. A corresponding rule for a varying Hodge filtration, called \emph{Griffiths transversality}, allows a derivative to move down at most one level. These two rules let us compare the filtrations one level at a time. To see how this leads to a bound, write
\[
 B_n=\dim F^1+\cdots+\dim F^n=q\bar\nu_n .
\]
Each nonzero layer adds to $B_n$, the quantity we have to recover from all the rows together. At a conjugate point a single row already vanishes on $F^1$. Since every deeper layer lies inside $F^1$, adding layers leaves the upper bound on the cost of that row unchanged. The two sides of the count respond differently to an increase in $n$.

What keeps the comparison from deteriorating as we take more derivatives? Proposition~7.1 of~\cite{A07} charges the individual readings according to the underlying arithmetic data. These data carry integer weights. Write $a$ for a bound on the absolute values of the weights and Hodge indices, and $W_0$ for the sum of the $q$ weights with multiplicity. Then $W_0\le aq$. The comparison uses a fraction $\eta$ of the available length, with $\eta\ge\eta_0>0$. After the common cost on the two sides cancels, the limiting comparison reads
\[
 \underbrace{\eta(2B_n-W_0)}_{\text{size to recover}}
 \ \le\ \underbrace{(3-2\eta_0)aq}_{\text{budget for the }q\text{ readings}} .
\]
Dividing by $q\eta$ gives
\[
 2\bar\nu_n\le a+\frac{3-2\eta_0}{\eta_0}a,
 \qquad
 \bar\nu_n\le\frac{3-\eta_0}{2\eta_0}\,a .
\]
This bound depends on the weights, and we can read those from the polynomial degree. In our path calculation the loop has weight $-2$ and the boundary has weight zero. Passing to dual coordinates reverses the signs. Weights add under tensor products, so a product of at most $d$ coordinates has weight at most $2d$. The Hodge indices satisfy the same absolute bound~\cite[\S3]{A05}. Taking $a=2d$ gives a bound linear in $d$ that stays fixed however many derivatives we include~\cite[\S6]{A05}.

The order of the limits matters. Under the height, spanning and filtration hypotheses of~\cite[Proposition~7.1]{A07}, fix the degree and the cutoff. As the arithmetic scale grows, the proposition selects points in prescribed groups of embeddings, called \emph{packets}. The inequality bounds the limit superior of the mean at the selected points. When the mean is constant on each packet, the bound applies throughout that packet. We may repeat the argument with a higher cutoff and the same right-hand side.

\textit{One fixed endpoint.}
At a fixed point we have no variable to differentiate, but we can still build a filtration. Suppose that after comparison an integral Betti row vanishes on a nonzero vector $v$ with algebraic de Rham coordinates. Put the line through that vector in every layer up to the cutoff,
\[
  F^0=V,\qquad F^1=F^2=\cdots=F^n=\langle v\rangle,\qquad F^{n+1}=0 .
\]
The mean is $n/q$. For fixed $q$ it eventually exceeds any bound independent of $n$. To apply the bound here, the arithmetic translates of the row must span the dual over $\mathbb Q_2$, the field of $2$-adic numbers, even after any finite extension of the field of definition. The extension matters because specifying the line may require adjoining the coordinates of $v$. Under this spanning hypothesis, the fixed line test~\cite[Corollary~7.2]{A07} excludes $v$ for sufficiently large $n$.

How can arithmetic symmetries detect turns around zero? Divide the logarithm of $2$ by $k$ and exponentiate. We get a $k$th root of $2$. Taking a loop first changes that root by a factor of $\exp(\theta/k)$. The possible roots are $\exp((\log 2+j\theta)/k)$ for $j=0,\ldots,k-1$. The algebraic equation $X^k=2$ therefore remembers winding modulo $k$. Section~3 of~\cite{A05} uses successive roots to prove the required spanning property for the polynomial tests when the endpoints are algebraic and the chosen logarithms are rationally independent together with $\theta$.

\subsection{What varies when the endpoint is unknown?}\label{sec:moving-period}
For the path to $2$ we could apply arithmetic symmetries to roots of an algebraic endpoint. The path to $e$ presents a different problem. The integral is the integer $1$, yet the endpoint is transcendental and lies in no number field. We can still ask which motions of the pair preserve all its polynomial relations.

Write $Z$ for the integral and $Y$ for the endpoint. The pair $(1,e)$ lies both on the curve $Y=\exp Z$ and on the line $Z=1$. These two descriptions agree at our point, but they allow us to move away from it in different directions.

\par\smallskip\noindent\begin{minipage}{\linewidth}
\centering
\raisebox{0pt}[129.40315pt][0pt]{\includegraphics{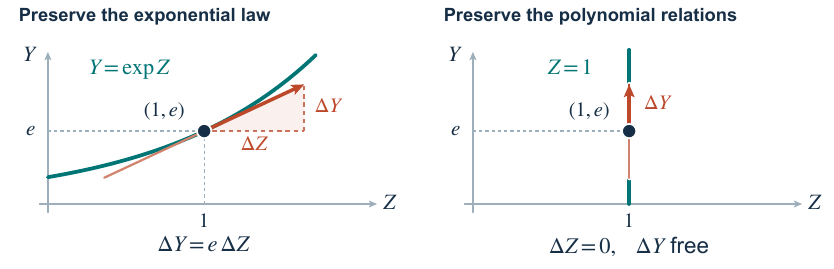}}
\figcaplabel{fig:two-tangents}{Two ways of varying the same point $(1,e)$. On the left the exponential law holds along the entire curve. On the right we impose every rational polynomial equation true at the point. The arrows show the first-order changes allowed by the two rules.}
\end{minipage}\par\smallskip

On the exponential curve the chain rule gives $dY/Y=dZ$. To see why the right panel is a line, take any rational polynomial $P$ such that $P(1,e)=0$. The polynomial $P(1,Y)$ has $e$ as a root. Since $e$ is transcendental, $P(1,Y)$ must vanish identically. Thus every point $(1,Y)$ passes every one of our polynomial tests. The equation $Z=1$ itself rules out everything else.

A \emph{formal differential} records the first-order changes allowed by the polynomial equations. Start with symbols $dZ,dY$ and apply the sum and product rules. For instance, $Y=Z^2$ imposes $dY=2Z\,dZ$. At $(1,e)$ the line $Z=1$ gives $d1=0$ and leaves $de$ free. Here $de$ records a change in the second coordinate while we hold the first fixed.

For example, we can define a differentiation rule on $\mathbb Q(e)$ with $D(e)=1$. Write an element as a rational function of $e$, replace $e$ by an indeterminate $T$, differentiate and substitute $T=e$. Transcendence ensures that equal representations give the same answer. Along $Y=\exp Z$, the usual chain rule uses the analytic dependence of $Y$ on $Z$. Differentiating the infinite exponential series term by term requires this extra analytic structure.

The linear expression $dZ-dY/Y$ measures the difference between these two rules for moving. It vanishes along the exponential curve. If it takes a nonzero value on a variation allowed by the polynomial equations, then the exponential law imposes an additional first-order constraint. In the notation of~\cite{A05}, this expression at an input $z$ becomes
\[
 w(z)=dz-\frac{d(e^z)}{e^z}.
\]
The identity $e^{u+v}=e^ue^v$ and the product rule give $w(u+v)=w(u)+w(v)$. For our two paths we obtain
\[
 w(1)=-de/e,\qquad w(i\pi)=i\,d\pi .
\]
In the second formula both $i$ and $-1$ have zero differential because they are algebraic. The two forms are independent precisely when $de$ and $d\pi$ are independent. For an arbitrary complex tuple, the proposed proof rests on the rank identity in Theorem~1.5 of~\cite{A05},
\[
 \dim_{\mathbb C}\langle w(z_1),\ldots,w(z_m)\rangle
  =\dim_{\mathbb Q}\langle z_1,\ldots,z_m\rangle .
\]
Why should this rank tell us how many algebraically independent numbers we have? Suppose we have chosen independent coordinates and one remaining number $u$ satisfies $u^2=A$, where $A$ is a rational function of those coordinates and $u\ne 0$. Then $du=dA/(2u)$ contributes no new direction. In general let $P$ be the minimal polynomial of $u$ over the field of the chosen coordinates. Differentiate $P(u)=0$. The coefficient of $du$ is $P'(u)\ne0$ in characteristic zero, and all the other terms come from differentiating the coefficients of $P$. We can again solve for $du$.

Conversely, each algebraically independent coordinate can vary on its own, just as $e$ could on the vertical line in Figure~\ref{fig:two-tangents}. The calculation with $P'$ extends each such differentiation rule to the algebraic entries. Thus the dimension of the span of the input and output differentials equals the transcendence degree. The $w(z_j)$ all lie in that span. If their rank is $r$, the transcendence degree is at least $r$, exactly Schanuel's inequality.

By additivity, every rational linear relation among the inputs gives the same relation among the $w(z_j)$, so their rank is at most $r$. Proving equality means ruling out \emph{extra} linear relations, even with arbitrary complex coefficients. Such a relation would confine the possible first-order changes to a smaller space. How much information could that restriction hide?

\subsection{Counting what a missing direction would hide}
Take a polynomial of total degree at most $4$ in $X,Y$. Its $15$ coefficients are unknown. If we see only its restriction to $Y=0$, we can recover just five of them, even with every derivative along the line. The other ten monomials have a factor $Y$. A single derivative across the line would already reveal more, since $\partial_Y Y=1$.

\par\noindent\begin{minipage}{\linewidth}
\begin{center}
\raisebox{0pt}[96.82413pt][0pt]{\includegraphics{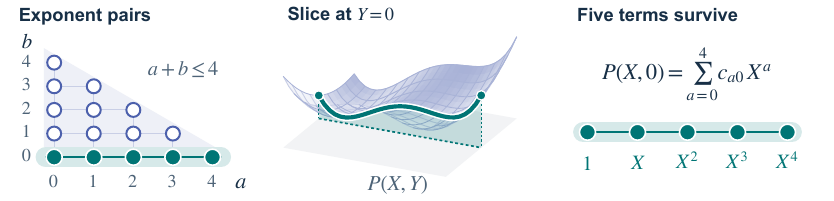}}
\end{center}
\figcap{Each dot represents $X^aY^b$ with $a+b\leq4$. Reading the polynomial along $Y=0$ keeps the bottom row. Every open circle represents a coefficient invisible to all derivatives along the line.}
\end{minipage}\par

With degree bounded by $d$ there are $(d+1)(d+2)/2$ monomials, of which only $d+1$ survive. Thus the visible fraction is $2/(d+2)$. Each invisible monomial vanishes identically on the line, so we count its order at the full cutoff $n=Ld$ for a positive integer $L$. These monomials alone give a lower bound
\[
 Ld\left(1-\frac{2}{d+2}\right)\ge Ld-2L
\]
for the mean truncated order. With $L$ fixed and $d$ large, this mean approaches the full cutoff as a fraction of $Ld$. In the period problem the arithmetic bound has the form $Cd$ with $C$ independent of $L$. If we can reproduce the count above for a missing direction, choosing $L>C$ and then taking $d$ large will give incompatible bounds on the same mean.

\subsection{How a change of path becomes an affine transformation}
What plays the role of the line $Y=0$ in the period problem? To answer that question, we need coordinates that record how paths change when their endpoints move.

Suppose the rank of the differentials is smaller than the rational rank of the inputs. We want to keep the freedom to change a path by one loop, so adjoin $\theta=2\pi i$ to the inputs. If it is in their rational span, both ranks stay fixed. Otherwise the rational rank increases by one and the differential rank by at most one. Either way, the deficit persists.

Keep a rational basis beginning with $\theta$. Among all counterexamples of this form choose one with the fewest entries, say $\theta,z_1,\ldots,z_s$. The fixed endpoint argument excludes the case in which every $y_j=e^{z_j}$ is algebraic. Relabel the inputs so that $y_1$ is transcendental.

Write $x=(\theta,z,y)$ for our point. Here $z$ and $y$ stand for the lists of inputs and endpoints. As in the right panel of Figure~\ref{fig:two-tangents}, take all the rational polynomial equations satisfied at $x$. The nearby solutions form the part of an algebraic variety $W$ that interests us. Denote a nearby solution by $(t,Z,Y)$. At $x$ we have $t=\theta$ and $Z=z$. Choose the local logarithms so that $\log y=z$.

For each endpoint we now have \emph{two} candidates for the period matrix. Integration along a chosen path to $Y$ gives $C(Y)$. A point on $W$ supplies a candidate loop integral $t$ and a candidate path integral $Z$. To measure the discrepancy in units of a full turn, express the columns of the second matrix in the basis given by the first.
\[
 \underbrace{\begin{pmatrix}\theta&\log Y\\0&1\end{pmatrix}^{-1}}_{C(Y)^{-1}}
 \begin{pmatrix}t&Z\\0&1\end{pmatrix}
 =
 \begin{pmatrix}t/\theta&\quad (Z-\log Y)/\theta\\0&1\end{pmatrix}.
\]
The upper left entry measures the new loop in units of the old one. The upper right entry measures the change in the path integral in the same units. Adding a full loop to $Z$ increases this entry by one. The two numbers act on a coordinate $u$ by the affine transformation $u\mapsto au+b$. For several endpoints the scale $a$ is common to all of them and $b$ becomes a vector. Thus we have the map
\[
 \Phi(t,Z,Y)=(a,b)=
 \left(\frac{t}{\theta},\,\frac{Z-\log Y}{\theta}\right).
\]
At $x$ the two matrices coincide, so $\Phi(x)=(1,0)$ is the identity. To differentiate along $W$, keep the actual loop integral $\theta$ fixed and let its candidate $t$ vary. The first coordinate of $\Phi$ gives $dt/\theta$. At $x$ the numerator represents the formal differential $d\theta$ of the loop coordinate. Since $e^\theta=1$, we also have $w(\theta)=d\theta$. Differentiating $Z_j-\log Y_j$ gives $dZ_j-dY_j/Y_j$, precisely $w(z_j)$ at $x$.

The tangent vectors to $W$ at $x$ describe all the first-order variations allowed by the polynomial equations. Applying the derivative of $\Phi$ to these vectors gives the \emph{tangent image}. Its dimension is the rank of the forms we want to count, since dividing them all by $\theta$ leaves their rank unchanged.

\textit{Which direction would give a contradiction?}
Suppose there are two endpoints and the tangent image contains a change of the translations in direction $(1,-1)$ with scale fixed. Combining $z_1,z_2$ into the single input $z_1+z_2$ multiplies their exponentials and adds their translations. A change of $+1$ in one translation and $-1$ in the other disappears in the sum. This is the only direction lost by the projection, up to scalar multiples. Both the number of independent inputs and the differential rank fall by one. The deficit survives, contradicting our choice of a shortest counterexample.

The same argument applies to any pure translation $(0,m)$ with $0\ne m\in\mathbb Q^s$. Take $s-1$ independent integer rows orthogonal to $m$. Applying them to $z$ forms integer combinations of the inputs and thus products and quotients of the endpoints. Together with $\theta$ the new inputs remain rationally independent. The projection has kernel $\mathbb C(0,m)$. Minimality therefore rules out every such translation. To obtain a contradiction we need a nonzero \emph{rational} direction in a space of \emph{complex} variations. Even a complex line can miss every nonzero rational vector, as the line spanned by $(1,i)$ illustrates.

\subsection{Fitting an arithmetic group into the local image}
Affine changes of path form a group. Composing $(a,b)$ after $(a',b')$ gives $(aa',b+ab')$, and we can undo either change. The arithmetic action on roots of the endpoints gives a family of such changes described by polynomial equations, an algebraic subgroup $H$. We want to realize small changes from this group by varying points on $W$.

To use the arithmetic comparison, we need algebraic points. Our point $x$ has a transcendental coordinate. The proposed proof approaches $x$ by algebraic points $p$ of controlled height along small branches $S$ in $W$. On each chosen branch we can use $Y_1$ as a local coordinate, so the first endpoint moves. To compare different approximations we give each the same starting value. Set $\Phi_p(w)=\Phi(p)^{-1}\Phi(w)$, so $\Phi_p(p)$ is the identity. Section~4 of~\cite{A05} asks for two inclusions near that identity,
\[
 \underbrace{\Phi_p(S)}_{\text{chosen branch}}
 \ \subseteq\ \underbrace{H}_{\text{arithmetic changes}}
 \ \subseteq\ \underbrace{\Phi_p(W)}_{\text{all allowed changes}} .
\]
Read the inclusions from left to right. Moving $Y_1$ along the branch gives changes inside $H$. Every sufficiently small change in $H$ comes from a nearby point of $W$. The two steps use different tools. The first relies on the separation of algebraic values. The second uses the bound on orders of vanishing.

To prove the first inclusion, the authors use multiplicative relations between endpoints to obtain equations for $H$. They bound both the coefficients and the error in testing these equations on the branch. The key arithmetic separation is familiar from rational numbers. A nonzero fraction of denominator at most $D$ has magnitude at least $1/D$. Here the analogous lower bound for a nonzero value exceeds the approximation error. The relevant equations must hold exactly.

For the second inclusion, suppose that some part of $H$ escapes the image in every neighborhood of the identity. The intersection of the image with $H$ now plays the role of the line $Y=0$ where we lost sight of most monomials. Write $h=\dim H$. In the affine coordinates $(a,b)$ the groups used here are given by linear equations in $b$ and $a-1$. Polynomials of degree at most $d$ on $H$ therefore have $q=\binom{d+h}{h}$ independent coefficients, just as in $h$ free variables.

How many of these coefficients can we recover on the intersection? Counting its points would miss the information in derivatives. A Taylor expansion through degree $j-1$ is called a \emph{jet} of order $j-1$. For example, the equation $u^r=0$ has only the solution $u=0$, yet reducing a polynomial modulo $u^r$ retains its first $r$ coefficients. A jet at this point retains the terms $1,u,\ldots,u^{\min(r,j)-1}$. If $r$ grows with $j$, all $j$ coefficients may remain visible.

To prevent this loss of control, Lemma~5.1 of~\cite{A05} bounds the order of contact uniformly as both $p$ and $H$ vary. If the local image fails to contain the group, at most $C_1j^{h-1}$ Taylor coefficients are visible. Lemma~5.2 identifies the kernel of this reading with the appropriate vanishing layer. At cutoff $j=Ld$ the visible fraction is at most
\[
 \frac{C_1(Ld)^{h-1}}{\binom{d+h}{h}}
 \le \frac{C_1h!\,L^{h-1}}{d}.
\]
For fixed $L$ this fraction tends to zero as $d$ grows. Every direction we fail to see belongs to all $Ld$ layers. Multiplying the invisible fraction by $Ld$ gives a lower bound on the mean. The upper bound comes from the mean order estimate in Section~\ref{sec:mean-order}. Both bounds refer to the same space of tests on $H$.
\[
 \underbrace{Ld-O_L(1)}_{\text{missing directions}}
 \ \leq\ \bar\nu_{Ld}\ \leq\
 \underbrace{Cd}_{\text{arithmetic comparison}} .
\]
Once $L$ is fixed, the subtracted term $O_L(1)$ stays bounded by $C_1h!\,L^h$ as $d$ grows. Proposition~6.1 of~\cite{A05} gives the upper estimate throughout the chosen families of approximations, called \emph{fine sheets}, at sufficiently large scale for each fixed degree and cutoff. The order of choices matters. First choose an integer $L>C$. Next choose $d$ so large that $(L-C)d$ exceeds the remainder for every $1\le h\le s+1$. Only then take approximations accurate enough for the upper bound to apply. The two bounds now contradict each other, proving the right inclusion.

How do we get back to $x$ if the group changes at each approximation? The uniform order of contact lets us test containment by finitely many equations in the Taylor coefficients. Section~7 of~\cite{A05} shows that the existence of a suitable group and tangent vector is a \emph{constructible} condition over $\mathbb Q$. It can be expressed by finitely many alternatives, each involving polynomial equalities and nonvanishing conditions. One alternative holds along a subsequence approaching $x$. Its equalities hold at $x$ by continuity. If one of its required nonzero polynomials vanished at $x$, it would vanish on all of $W$ by the definition of $W$, including the subsequence. Thus the condition holds at $x$ itself.

\subsection{How a residue recovers an integer}\label{sec:residue}
At the original point, Proposition~2.1 of~\cite{A05} gives two facts. Near the identity the group $H$ lies in the image of $\Phi$. Also, some direction moves $Y_1$ while mapping into the tangent space of $H$. Together these facts let us vary $Y_1$ while keeping $\Phi$ inside $H$. We still need a translation with rational coordinates. Where could those coordinates come from?

A path already carries one integer, its winding number. We can read this integer near a zero or pole by writing the function as $Y=s^m u(s)$, with $u(0)\ne0$. Then
\[
 \frac{dY}{Y}=m\frac{ds}{s}+\frac{du}{u}.
\]
For example, $Y=s^3(1+s)$ winds three times when $s$ goes once around a sufficiently small circle. The coefficient of $ds/s$, called the \emph{residue}, is $3$. The differential of a meromorphic function always has residue zero. In its Laurent series only a constant term could produce $s^{-1}ds$ upon differentiation, and that term differentiates to zero. This gives us a way to pick out the winding number even when other differentials occur in the same expression.

Near $x$ all the $Y_j$ are nonzero. We need to find a zero or pole elsewhere and then relate its winding number to the tangent space at $x$.

\textit{Finding the zero or pole.}
Form the graph of pairs $(w,\Phi(w))$ for $w$ in the local inverse image of $H$. Take its \emph{Zariski closure}, the smallest algebraic set containing the graph, and pass to a projective model, which includes the points at infinity. The elementary example is the punctured line with coordinate $Y$. Adding $0$ and $\infty$ makes its zero and pole visible. In the construction of~\cite[\S2]{A05}, $Y_1$ varies on the graph and hence on its closure. On the normal projective model it has a zero or pole along some boundary component. The orders there give a vector $m=(m_1,\ldots,m_s)\in\mathbb Z^s$ with $m_1\ne0$.

\textit{Bringing the integer back.}
Write $(a,b)$ for the group coordinate in the product that contains the graph. The function $F=(Z-\log Y)/\theta-b$ vanishes on the graph. Its derivative along the graph is therefore zero. Its derivative in the extra directions allowed by the Zariski closure can still tell us something. On the full tangent spaces of that closure we have
\[
 -\theta\,dF=\frac{dY}{Y}-dZ+\theta\,db .
\]
The logarithms have disappeared, so the formula makes sense all the way to the boundary as a meromorphic differential. The last two terms are exact differentials and have zero residue. Only the first contributes, and its residue vector is precisely $m$.

The proof after Proposition~2.1 shows that the image of $dF$ is a fixed subspace $D$ wherever the rank is maximal. It uses the constant rank theorem near the graph, where $F$ has the same value zero, together with the density of the graph in its Zariski closure.

To see how this brings $m$ back to the original neighborhood, write $D$ as the solution space of a system of homogeneous linear equations. The displayed differential satisfies every one of these equations. Taking the coefficient of $ds/s$ preserves each linear equality, so $m$ satisfies all of them too. Hence $m\in D$.

At a nearby graph point, local containment and constant rank let us realize a change in the group coordinate $b$ by varying $w$. After recentering, the difference recorded by $dF$ therefore gives a translation in the tangent image. Conjugating a translation by $u\mapsto au+b$ multiplies its vector by $a$. The tangent image is a vector space, so dividing by this nonzero factor recovers the same direction. The maximal-rank graph points approach $x$, and the recentered tangent spaces vary continuously there. We obtain $(0,m)$ at $x$, contradicting minimality.

The integer $m_1$ is nonzero because we chose a zero or pole of $Y_1$. Each component counts turns in exactly the way that distinguished the two semicircles at the outset. Arithmetic comparison supplied a group of allowed motions. The residue picked out a motion with integer coordinates, the one ingredient needed to shorten the list of exponential inputs. This is how the mean order bound leads to the rank assertion in~\cite{A05}.

\subsection{Four integrals on an elliptic curve}\label{sec:elliptic-period}

For the path from $1$ to $e$, the endpoint itself was part of the question. What can a period matrix tell us if we hold the geometry fixed and allow two independent loops?

Picture a parallelogram with opposite edges identified. Rolling it up in one direction makes a cylinder, and joining the two circular ends makes a torus. One loop goes around the cylinder, the other goes the long way through the join. An elliptic curve, for example the smooth projective curve given by $y^2=x^3-x+1$ together with its point at infinity, has this shape when we include its complex points. The two loops give independent cycles $\gamma_1,\gamma_2$. A path that makes one turn of each kind represents their sum.

Take an elliptic curve over a number field. Choose a rational basis of cycles and an algebraic de Rham basis represented by a regular differential $\omega$ and a differential $\eta$ of the second kind, which may have poles with zero residues. With paths now written as rows the matrix is
\[
 M=\begin{pmatrix}
 \int_{\gamma_1}\omega & \int_{\gamma_1}\eta \\[3pt]
 \int_{\gamma_2}\omega & \int_{\gamma_2}\eta
 \end{pmatrix}.
\]
The first column contains two periods and the second two quasiperiods. The entries measure how the rational description by paths and the algebraic description by forms fit together. Restricting the two choices of basis matters. With arbitrary complex changes of basis we could turn any invertible matrix into the identity and erase the arithmetic question.

Replace $\gamma_1$ by $\gamma_1+\gamma_2$. We add row two to row one, multiplying $M$ on the left by $\left(\begin{smallmatrix}1&1\\0&1\end{smallmatrix}\right)$. An equation among the four entries of a general matrix can easily fail after this operation. For instance, a zero in the top left corner disappears if the entry below it is nonzero. Which row operations must preserve every algebraic equation true at this particular matrix?

The integration matrix is denoted $c^{-1}$ in~\cite{A07}. To identify the allowed row operations, start with the matrix group given by the compatible Galois actions modulo $2,2^2,2^3,\ldots$. Keep all the polynomial equations satisfied by this group and look at their common solutions among invertible matrices. The connected component containing the identity gives the group $G$. In suitable bases its defining equations have rational coefficients. For the compatible cohomology systems of Theorem~7.3 in~\cite{A07}, the proposed orbit theorem states that every polynomial $P\in\overline{\mathbb Q}[X_{ij}]$ satisfies
\[
 P(M)=0\quad\Longrightarrow\quad P(gM)=0\quad
 \text{for every }g\in G(\mathbb C).
\]
Here $\overline{\mathbb Q}$ is the field of algebraic numbers. Under this assertion, every equation true at $M$ holds on its entire \emph{orbit} $G(\mathbb C)M$. Since $M$ is invertible, right multiplication by $M$ preserves dimension. The orbit thus has dimension $\dim G$.

How does this give a count of independent entries? For $(\pi,\pi^2)$ the smallest algebraic set over the algebraic numbers containing the pair is the parabola $Y=X^2$. Both its dimension and the transcendence degree are one. In general the smallest algebraic set defined over $\overline{\mathbb Q}$ containing $M$ has dimension equal to the transcendence degree of its entries. It contains the orbit, so this degree is at least $\dim G$.

Suppose now that the elliptic curve has no complex multiplication over the algebraic closure, so its only endomorphisms are multiplication by integers. Serre's open image theorem gives $G=\operatorname{GL}_2$. This is the group of all invertible two-by-two matrices. Every such matrix $B$ equals $(BM^{-1})M$. Hence under the orbit theorem a polynomial vanishing at $M$ must vanish at every invertible matrix. Since these matrices form an open set, the polynomial is identically zero. This gives algebraic independence of all four entries. Extra endomorphisms can shrink the orbit, which explains the role of the assumption on complex multiplication.

In higher dimensions the same reasoning shifts the difficulty to a question about symmetry. How large is the group of permitted changes? An \emph{abelian variety} $A$ over a number field gives a higher-dimensional version of the torus, with algebraic equations and an addition law. Multiplication by $\ell^k$ wraps each circular direction around itself $\ell^k$ times. Points returning to zero under this operation form a finite grid. For each prime $\ell$, arithmetic symmetries act on these grids at all depths $k$. Taking the connected algebraic group as above gives $G_\ell$.

Complex geometry gives a second group. As on our first torus, the complex structure distinguishes holomorphic differential forms from their complex conjugates. The resulting decomposition gives the Hodge structure. The Mumford--Tate group $\operatorname{MT}(A)$ is the smallest rational algebraic group accommodating the action that defines this structure. The Mumford--Tate conjecture predicts
\[
 G_\ell=\operatorname{MT}(A)_{\mathbb Q_\ell}.
\]
The subscript means we read the rational equations over $\mathbb Q_\ell$. A calculation with complex differential forms would then determine the dimension of the arithmetic group at every prime.

The argument in~\cite[Theorem~1.1 and \S6.1]{A08} first uses \cite[Theorem~6.1]{A07} to control the spans of conjugate orbits at $\ell=2$. The key issue is how the larger group acts on the smaller one by conjugation. If $gKg^{-1}=K$ for every $g$ in a group, we call its subgroup $K$ normal. The authors establish such a normality statement at $\ell=2$ for the subgroups generated by commutators. Their normalizer criterion and interpolation argument then identify the groups, and the conclusion extends to all primes. For the full period matrix $M_A$ of first cohomology, the orbit estimate and Deligne's upper bound then meet,
\[
 \dim G_\ell \ \le\ \operatorname{trdeg}_{\overline{\mathbb Q}}\overline{\mathbb Q}(M_A)
 \ \le\ \dim\operatorname{MT}(A).
\]
The proposed group equality would thus determine the exact number of algebraically independent entries. The Hodge conjecture asks a further question about which Hodge classes arise from algebraic cycles.

\subsection{Iterated integrals and odd zeta values}
The elliptic curve gave us two paths to integrate along. We can also keep one path and integrate several times in succession. This brings us back to the zeta function of Section~\ref{sec:erh}. To recover the sum $\zeta(3)$ along the unit interval, we need three factors of $1/m$ for each positive integer $m$.

Expand $1/(1-t_1)$ as a geometric series. Integrating $t_1^{m-1}$ from $0$ to $t_2$ gives $t_2^m/m$. Multiply by $1/t_2$ and integrate again to get $t_3^m/m^2$. One more such step with upper endpoint $1$ leaves $1/m^3$. The terms are nonnegative, so we may integrate the series term by term,
\[
 \int_{0<t_1<t_2<t_3<1}
 \frac{dt_1}{1-t_1}\frac{dt_2}{t_2}\frac{dt_3}{t_3}
  =\sum_{m=1}^{\infty}\frac{1}{m^3}=\zeta(3).
\]
Changing the order and number of the differential forms along the same path accommodates multiple zeta values. With $n_i$ positive integers and $n_r\ge2$, write
\[
 \zeta(n_1,\ldots,n_r)
  =\sum_{0<m_1<\cdots<m_r}\frac{1}{m_1^{n_1}\cdots m_r^{n_r}} .
\]
For example, split a double sum according to $m<n$, $m=n$, and $m>n$. Then
\[
 \zeta(3)^2=2\zeta(3,3)+\zeta(6),\qquad
 \zeta(3,3)=\sum_{0<m<n}\frac{1}{m^3n^3}.
\]
The diagonal gives $\zeta(6)$, and each of the two triangular regions gives $\zeta(3,3)$.

This identity came entirely from how we divided the lattice of pairs $(m,n)$. We never had to evaluate a sum. We can also work with symbols for the integrals, imposing the relations supplied by the geometry before we evaluate them. The resulting objects are called \emph{motivic multiple zeta values}. Evaluation sends each symbol to the number obtained by performing its integrals.

To see what evaluation might lose, group the integrals by their weight, the sum of their indices. Consider weight six. Brown's basis theorem for motivic multiple zeta values gives two independent symbols at this weight, indexed by $(2,2,2)$ and $(3,3)$. Could their numerical values have an algebraic ratio $\alpha$? If so, the formal combination
\[
 \zeta^{\mathfrak m}(2,2,2)-\alpha\,\zeta^{\mathfrak m}(3,3)
\]
would be a nonzero expression with value zero. The superscript $\mathfrak m$ marks a formal motivic value. Asking whether evaluation ever sends a nonzero expression to zero is asking whether the evaluation map is injective.

The proposed injectivity theorem~\cite[\S1.3 and \S\S3--5]{A09} allows algebraic coefficients. The argument fixes a weight cutoff and replaces paths with singular endpoints by geometric systems with ordinary endpoints. The point of this replacement is to show that the arithmetic group realizes the full group of symmetries of the formal integrals up to that cutoff. An extra cancellation at one numerical period matrix would then persist throughout the orbit, contrary to the independence of the formal expressions. Any proposed finite relation fits below some cutoff.

Combined with the motivic results, this would give joint algebraic independence of $\pi,\zeta(3),\zeta(5),\ldots$, meaning that every finite subset is algebraically independent. Even values already satisfy relations such as $\zeta(2)=\pi^2/6$. A second consequence is a vector space basis for the algebra of numerical multiple zeta values over $\mathbb Q$ and, after extending coefficients, over $\overline{\mathbb Q}$. Its elements are indexed by words in $2$ and $3$, including the empty word for $1$.

\boxnote{The dimension in a fixed weight}{
A word of weight $w>0$ ends in a $2$ or a $3$. Removing that last digit gives the recurrence $d_w=d_{w-2}+d_{w-3}$ for the number of words, with $d_0=1$ and negative subscripts giving zero. At weight $6$ the only words are $(2,2,2)$ and $(3,3)$. At weight $12$ there are the two pure words with six $2$'s or four $3$'s, and $\binom52=10$ arrangements of three $2$'s and two $3$'s, for a total of $12$. The orbit argument is what turns this count of formal words into a dimension statement about numbers.}

\subsection{Non-Archimedean exponentials and logarithms}\label{sec:padic-log}
Our path from $1$ to $e$ used the complex exponential. What survives when we measure distances at a prime? We can still write down the same exponential series. Over the complex numbers it converges everywhere. At the prime $2$ it converges at $4$ and diverges at $2$. Why should the larger integer work?

In the $p$-adic metric, each extra factor of $p$ brings an integer closer to zero. At $p=2$ this puts $4$ closer to zero than $2$. Normalize $v_p(p)=1$. A sequence tends to zero when its valuations tend to infinity. In a complete field with this metric, a series converges as soon as its terms tend to zero. The largest absolute value among the terms of a finite tail bounds the absolute value of their sum.

For $j=2^k$, the number of factors of $2$ in $j!$ equals $2^{k-1}+2^{k-2}+\cdots+1=j-1$. Thus $2^j/j!$ has valuation $1$ along this subsequence. The terms fail to tend to zero. For the input $4$, the bound $v_2(j!)<j$ gives $v_2(4^j/j!)>j$ for every positive $j$, enough for convergence.

More generally, in $\mathbb C_p$, the completion of an algebraic closure of $\mathbb Q_p$, the series $\exp_p(z)=\sum_{j\ge0}z^j/j!$ converges precisely on the disk $v_p(z)>1/(p-1)$. The integer $2$ sits on its boundary for $p=2$.

For the logarithm, start near $1$ with the familiar series $\log_p(1+u)=u-u^2/2+u^3/3-\cdots$ for $v_p(u)>0$. Products become sums. Extending this rule to the powers of $p$ requires choosing a value for $\log_p p$. Take $p$-adic logarithms of nonzero algebraic numbers, normalized by $\log_p p=0$. Here the subscript indicates the metric. A real logarithm to base $p$ would instead take the value $1$ at $p$. Theorem~1.1 of \cite{A10} asserts that if these logarithms are linearly independent over $\mathbb Q$, then they are algebraically independent. In this argument one can see the two-error bound of \cite[Theorem~1.1]{A02} at work directly \cite[\S\S1.4--1.5]{A10}.

Suppose the logarithms $L_1,\ldots,L_s$ satisfy a polynomial relation of degree at most $k$. Add a constant coordinate $1$ to make every term homogeneous of degree $k$. Just as for a period matrix, we now have a linear constraint on $(1,L_1,\ldots,L_s)^{\otimes k}$.

For instance, take $k=2$ and suppose $L_1L_2=L_3+2$. With index $0$ denoting the constant coordinate, the tensor square has entries $L_1L_2$, $L_3\cdot1$ and $1\cdot1$ at $(1,2),(0,3),(0,0)$. Taking their linear combination with coefficients $1,-1,-2$ gives zero. How could a single linear relation change the cost of sharing a label?

The construction in~\cite{A10} uses matrices over a number field with two useful descriptions. At a complex embedding their operations approximately copy a string of bits and read those bits at an intermediate site. At a $p$-adic place the linear constraint makes many columns of an interpolation matrix coincide. Think of a repeated block $I_c\otimes D$. Whatever the block label, the intermediate site performs exactly the same operation $D$. It can process the input without learning that label.

Call the input, intermediate and output sites $A,B,C$ and suppose the block label takes $c$ possible values. Changing from a label shared by all three to one shared only by the endpoints saves exactly
\[
 \frac{|AB|+|BC|-|AC|}{2}\log_2 c.
\]
On a unit equilateral triangle with a binary label this saves half a bit. The full argument uses a finer arrangement of sites and tensor powers to accumulate the savings. Field traces, rounding and interpolation bring the two descriptions into one approximation problem. With the parameters chosen in \cite{A10}, the repeated blocks would make the savings grow without bound. The two-error inequality keeps them bounded. In this way the cost of telling the intermediate site which block to process rules out the proposed polynomial relation.

\textit{Why a theorem about numbers gives a rank test.}
Suppose the entries of a matrix are $p$-adic logarithms of algebraic numbers. Choose a rational basis $L_1,\ldots,L_r$ of their span and write every entry as a rational linear form in this basis. A minor becomes a polynomial $P(L_1,\ldots,L_r)$. Under the independence statement of~\cite{A10}, the minor vanishes exactly when $P$ is the zero polynomial. For example, if $L_1,L_2$ are rationally independent, then
\[
 \det\begin{pmatrix}L_1&L_2\\L_2&L_1+L_2\end{pmatrix}
 =L_1^2+L_1L_2-L_2^2\ne0.
\]
The coefficient of $L_1^2$ already tells us that the polynomial is nonzero. More generally, to show a minor is a nonzero polynomial we can substitute \emph{any} numbers giving a nonzero determinant. For Leopoldt's conjecture the useful substitution comes from ordinary logarithms of absolute values. For Gross--Kuz'min it comes from valuations.

Let a number field $F$ have $r_1$ real embeddings, $r_2$ pairs of complex embeddings and $s$ places $v$ above $p$. Write $F_v$ for the corresponding completion. Theorem~1.2 of~\cite{A10} applies this test to two groups of units. In each case we extend the map $\mathbb Q_p$-linearly, allowing $p$-adic coefficients in linear combinations of the readings from individual units.

A unit and its reciprocal are both algebraic integers. In $\mathbb Q(\sqrt2)$ the number $3+2\sqrt2$ from Section~\ref{sec:trace} is a unit, since its reciprocal is $3-2\sqrt2$. Its ordinary logarithms at the two real embeddings are opposite, leaving one independent reading. In general, Dirichlet's unit theorem gives $r_1+r_2-1$ independent unit directions. Do they remain distinguishable using $p$-adic logarithms?

\textbf{Leopoldt's conjecture} predicts that all these directions remain distinguishable. For the ordinary unit group $\mathcal O_F^\times$, it says that the map $u\mapsto(\log_p u)_{v\mid p}$ from $\mathcal O_F^\times\otimes_{\mathbb Z}\mathbb Q_p$ to $\prod_{v\mid p}F_v$ is injective, with rank $r_1+r_2-1$.

\textbf{The Gross--Kuz'min conjecture} uses the $p$-unit group $\mathcal O_F[1/p]^\times$, allowing zeros and poles above $p$. It predicts that the map
\[
\begin{aligned}
\mathcal O_F[1/p]^\times\otimes_{\mathbb Z}\mathbb Q_p
  &\longrightarrow \mathbb Q_p^s,\\
u&\longmapsto\big(\log_p N_{F_v/\mathbb Q_p}(u)\big)_{v\mid p}
\end{aligned}
\]
has image the hyperplane of coordinate sum zero and rank $s-1$. Why must the sum vanish? For a $p$-unit the product of the local norms over all $v\mid p$ is the global norm. It is a signed integral power of $p$, whose $p$-adic logarithm is zero. The rank assertion says that this one equation accounts for every linear constraint.

With two places above $p$, for instance, every pair has the form $(t,-t)$. One nonzero pair suffices to span that line over $\mathbb Q_p$. With $s$ places one needs $s-1$ independent vectors. This explains why one rank question counts independent units and the other counts independent places subject to a single sum constraint.

\textit{From algebraic to arbitrary endpoints.}
What if an exponential value is itself transcendental? The $p$-adic form of Schanuel's conjecture in Theorem~A of~\cite{A11} allows such endpoints. For inputs in the open disk above, it predicts that the transcendence degree of the inputs and their exponentials together is at least the rational rank of the inputs.

The complex argument used the freedom to wind around zero. On the $p$-adic disk the exponential is injective. Where can a translation come from now? Choose an auxiliary prime $\ell\ne p$. If $\alpha$ is one $\ell^m$th root of a nonzero algebraic endpoint and $\omega$ is a primitive $\ell^m$th root of unity, every root is $\alpha\omega^j$. Multiplication by $\omega$ shifts $j$ by one modulo $\ell^m$. These finite translations play the role of turns in the complex plane. The approximation and orbit estimates in~\cite[\S1.4]{A11} determine which shifts arithmetic conjugation can realize.

\subsection{Rational approximation and the irrationality exponent}\label{sec:irrational}
So far we have asked whether a polynomial vanishes at a period. A calculation at finite precision raises a second question. How small can a nonzero value be if we limit the size of the coefficients? Take the linear polynomial $qX-p$ at $X=\pi$, where $\pi=\theta/(2i)$ comes from our original loop. Dividing its value by $q$ gives the error in approximating $\pi$ by $p/q$.

The fraction $355/113$ misses $\pi$ by about $2.67\times10^{-7}$, roughly $113^{-3.202}$. Can fractions this good keep turning up at ever larger denominators? For an irrational number $x$, its \emph{irrationality exponent} $\mu(x)$ is the supremum of exponents $\gamma$ for which $|x-p/q|<q^{-\gamma}$ holds for infinitely many reduced fractions with $q>0$.

Transcendence alone gives no answer. Zeilberger and Zudilin~\cite{ZZpi} obtained an upper bound of $7.10321$, which Bai~\cite{BaiPi} lowered to $7.10187$ (both rounded up). Neither bound rules out infinitely many errors below $q^{-3.2}$. An exponent of $2$ would settle the question.

OpenAI proposes a proof of $\mu(\pi)=2$ in~\cite[Theorem~1.1]{PiExponent}. We follow a second route through a polynomial estimate for periods of curves~\cite{L382,PiEstimate}. Sutherland~\cite{SuthPeriods} reports checks of the Lean statement for this estimate at $\pi$ (Appendix~\ref{app:status}).

Assume the degree-one case of the estimate. For each $\varepsilon>0$, once $H$ is sufficiently large, every nonzero linear polynomial $qX-p$ with integer coefficients of absolute value at most $H$ satisfies
\[
 |q\pi-p|\ge H^{-1-\varepsilon}.
\]
For any fraction within one unit of $\pi$, we have $|p|<5q$. Take $H=5q$ and divide by $q$ to obtain $|\pi-p/q|\ge 5^{-1-\varepsilon}q^{-2-\varepsilon}$. Given $\delta>0$, take $\varepsilon=\delta/2$. Once $q^{\delta/2}>5^{1+\varepsilon}$, the right side exceeds $q^{-2-\delta}$. Thus only finitely many reduced fractions can beat the exponent $2+\delta$.

The reverse direction follows from the pigeonhole principle. For any positive integer $N$, divide $[0,1)$ into $N$ equal intervals and mark the fractional parts of $0,\pi,2\pi,\ldots,N\pi$. Two lie in the same interval. Subtracting gives integers $p$ and $1\le q\le N$ satisfying
\[
 |q\pi-p|<\frac1N,\qquad
 \left|\pi-\frac pq\right|<\frac1{qN}\le\frac1{q^2}.
\]
Why must we obtain infinitely many distinct fractions? Any finite list of reduced fractions stays a positive distance from $\pi$, whereas our error is less than $1/N$. Reducing each fraction can only decrease its denominator, so the bound by the inverse square of the denominator still holds. This proves $\mu(\pi)\ge2$. The reverse inequality follows from the degree-one estimate. Together they give the proposed value $\mu(\pi)=2$~\cite{PiExponent}.

Our fraction $355/113$ has error smaller than $113^{-3.2}$. If the proposed bound holds, only finitely many reduced fractions can do this well. The exponent separates rates attained infinitely often from those attained only finitely often. The distribution of decimal digits is a separate question.

\boxnote{A transcendental number with very different approximations}{
Truncate $x=\sum_{k\ge1}10^{-k!}$ after term $n$. With denominator $q=10^{n!}$ the error is less than $2q^{-(n+1)}$. The decimal expansion has unbounded runs of zeros yet always another one ahead, so it is not eventually periodic. Suppose $x$ were algebraic of degree $d$ with minimal polynomial $P$ scaled to integral coefficients. For nearby rationals $p/q$ the nonzero integer $q^dP(p/q)$ has absolute value at least $1$. Also $|P(p/q)-P(x)|\le C|p/q-x|$ since the derivative is bounded nearby. Together these inequalities give error at least $1/(Cq^d)$, impossible for arbitrarily large $n$. Thus $x$ is transcendental and admits rational approximations to arbitrarily high powers of the denominator.}

The two constants that opened this section illustrate the difference between exact and approximate questions. Schanuel's inequality would exclude every nontrivial rational polynomial relation between $e$ and $\pi$. For $\pi$ alone, the proposed estimate would control the size of each nonzero error at sufficiently large heights.

We will face the same distinction when a network looks up an address in Section~\ref{sec:frontier}. Ruling out an exact fit leaves open how closely a network of a given width can approximate the ideal table. There we will bound the error by comparing the costs of two ways to connect the inputs. Even comparing two scores raises a subtle question. If the difference is tiny, more digits may reveal its sign. If the difference is zero, how can the machine know when to stop?

Macintyre and Wilkie~\cite{MW96} proved that the real case of Schanuel's conjecture suffices for decidability of the real exponential field. Under that hypothesis an algorithm can decide whether a system of equations and inequalities involving the real exponential function has a solution~\cite[Corollary~1.4]{A05}. Section~\ref{sec:ai} takes up this decision problem for a neural network. To see why the choice of question matters, we return to the shared bit.

\Needspace{10\baselineskip}
\readinggroup{IV}{Model design}{Which distinctions must}{a model preserve?}
\section{What distances, traces and entropy measure}
\label{sec:lineage}

A model might have to reproduce a table of scores exactly, or it might be judged by how often it gets the answer right. The difference already shows up in the triangle from the opening example. Let Alice, Bob and Carol share a fair bit at the vertices of a unit equilateral triangle. Every pair sits one unit apart. Watching all three people reveals just one random bit. Yet sharing a long string costs $3/2$ units per bit. What does this third number measure?

\subsection{From distances to diversities}

A distance tells us how far apart two points are. To measure the spread of a whole set, we could take its diameter, the distance between its two most distant points. We could also ask for the shortest network that connects all the points, allowing new junctions along the way. For a pair the two rules agree.

Both are examples of a \emph{diversity}, in the sense of Bryant and Tupper~\cite{B01,B02}. A diversity assigns a nonnegative number $\delta(A)$ to each finite set $A$. It vanishes exactly on sets of at most one point. For $B\ne\varnothing$ it satisfies
\[
 \delta(A\cup C)\le\delta(A\cup B)+\delta(B\cup C).
\]
For the network example, join a network for $A\cup B$ to one for $B\cup C$. They share at least one point of $B$, so together they connect all of $A\cup C$. With three singletons the inequality reduces to the triangle inequality. If we allow $\delta$ to vanish on larger sets as well, we get a pseudodiversity.

On our triangle the diameter is still one, while a shortest connecting network joins the three vertices to the center. The normalized mean width from Section~\ref{sec:geo} lies between these two values.
\begin{comparison}{Three extensions of distance to the vertices of a unit equilateral triangle}{lineage1}
\small
\begin{tabularx}{\linewidth}{@{}L{.31\linewidth}cY@{}}
\toprule
Functional & Value & Computation\\ \midrule
Diameter & $1$ & Keep the most distant pair.\\
Normalized mean width & $3/2$ & Average projections, calibrating on a segment.\\
Steiner tree length & $\sqrt3$ & Join all three points to the center by segments of length $1/\sqrt3$.\\
\bottomrule
\end{tabularx}
\end{comparison}
All three rules agree on every pair. Which rule should we use for the three people together? The theory of diversities relates the possible values to the distances between pairs and studies linearity under Minkowski addition and submodularity for overlapping sets~\cite{B02,B03,B09}. For the tensor problem we know more. Whatever price we assign to the triple must also work when the sites copy an index, take a direct sum or apply a local linear map.

This is where the diversities of Bryant and Tupper enter the geometry of sharing~\cite[Sections 1.2, 2 and 5]{B08}. Requiring the same rules to hold for every finite configuration in the plane selects the middle row of Table~\ref{tab:lineage1}, the normalized mean width~\cite{A01}. The arithmetic comparison uses this same price for a shared label~\cite[Section 4]{A02}. In the argument for $abc$, it measures how much a construction would have to save by exploiting divisibility~\cite[Section 1]{A03}.

\subsection{The e\~ne product and the big Witt ring}

The rule for direct sums suggests another way to look for a price. For a square table, can we find a function of the eigenvalues that adds under direct sums and multiplies under tensor products? Take two diagonal matrices $M=\operatorname{diag}(2,3)$ and $N=\operatorname{diag}(5,7)$. Record their eigenvalues in polynomials of the form $D_M(t)=\det(I-tM)$. We get
\[
 D_M=(1-2t)(1-3t),\qquad D_N=(1-5t)(1-7t).
\]
Direct sums pool the eigenvalues, giving $D_{M\oplus N}=D_MD_N$. Tensor products multiply them in pairs, giving
\[
 D_{M\otimes N}=(1-10t)(1-14t)(1-15t)(1-21t).
\]
For these split polynomials the operation that sends $D_M,D_N$ to $D_{M\otimes N}$ is called the \emph{e\~ne product} $D_M\star D_N$. Taking reciprocals gives the usual power series convention for the big Witt ring~\cite{B05,B06}. To see the quantities that add and multiply, take a logarithmic derivative. Each factor $1-\lambda t$ contributes $\lambda t/(1-\lambda t)$ to the expression on the left below. Expanding this fraction as a geometric series gives the coefficients known as \emph{ghost coordinates},
\[
 -t\frac{D'_M(t)}{D_M(t)}
 =\sum_{n\ge1}\operatorname{tr}(M^n)t^n .
\]
Here the $n$th coefficient is $2^n+3^n$. For each $n$ the trace of the $n$th power turns direct sums into addition and tensor products into multiplication. At $n=1$ we have $10+14+15+21=60=(2+3)(5+7)$. We used a similar logarithmic derivative to separate prime powers in Section~\ref{sec:erh}. Related constructions for zeta functions appear in~\cite{B04,B10}.

Traces therefore obey both arithmetic rules. A tensor price has one more test to pass. Changing basis on a single space sends $M$ to $AMA^{-1}$ and preserves its eigenvalues. At two sites the parties can choose bases independently, sending $M$ to $AMB^\top$. For instance, multiplying $I_2$ on the left by $\operatorname{diag}(2,3)$ changes the trace from $2$ to $5$. Multiplying by the inverse takes us back. A spectral point for tensor restriction must give the two matrices the same value, since the local map works in both directions. The trace fails this test.

Le Blanc's model-generated account~\cite[Sections 1 and 4]{B07} starts with the geometric comparison. Given spectral points $F_n(T)$ that already respect tensor restriction, we can use their values as the ghost coordinates of a real Witt vector and study its generating series.

These series also explain how digits interact. The big Witt ring collects one ghost coordinate for every positive integer $n$. For the carries in Section~\ref{sec:abc} we fixed a prime $p$ and worked with a finite list of $p$-typical Witt coordinates of weights $1,p,p^2,\ldots$. We can see the first binary carry directly in a generating series. Write the first two factors of a reciprocal series as
\[
 F_x(t)=\frac{1}{(1-x_0t)(1-x_1t^2)}
       =1+x_0t+(x_0^2+x_1)t^2+O(t^3).
\]
Witt addition multiplies series. Match the coefficients of $F_z$ and $F_xF_y$ through degree two. First $z_0=x_0+y_0$. At degree two we get
\[
 z_0^2+z_1=x_0^2+x_1+x_0y_0+y_0^2+y_1 .
\]
Substituting for $z_0$ gives $z_1=x_1+y_1-x_0y_0$. Modulo $2$ the minus sign becomes a plus. The extra term is $1$ precisely when both low bits are $1$. This is the carry from Section~\ref{sec:abc}. The same transfer between digit positions affects denominators and height.

\subsection{What changes when we copy a bit?}

There is a third way to describe our triangle. Ask how much an observer learns by watching all three sites. For a fair bit $B$, the tuple $(B,B,B)$ takes the values $000$ and $111$ with equal probability. Its Shannon entropy is one bit, exactly as for $(B,B)$. Now seat Carol between Alice and Bob, then move her off their line. The distribution stays fixed while the geometric price rises. Conversely, bias the coin while keeping both labels available. The entropy changes and the price of the two-label copying tensor stays fixed.

For a long string we need both measurements. Group the strings by the frequencies of their labels. Entropy tells us how fast each group grows with the length of the string. The tensor price tells us what it costs to make a choice from that group available at the specified sites.

Across many places, even small arithmetic losses can add up. Equation~\eqref{eq:height} bounds their weighted sum by a multiple of the global height. The distinction between a single example and a whole sequence also matters for $abc$. At $\varepsilon=1/3$ the last triple in Table~\ref{tab:abc1} gives $128>30^{4/3}$. The excess $\log 128-\tfrac43\log30$ is about $0.317$. A fixed allowance $\log K_{1/3}$ can cover it. To defeat every such allowance we would need a sequence of triples with unbounded excess at that same exponent. That is why Section~\ref{sec:abc} works with a list of triples.

For a model that produces a table of scores, the input distribution tells us which entries we will read most often. The sites that need each label determine its price. The arithmetic of the device determines which changes of coordinates preserve the answer. How much each constraint matters depends on what the next computation does with the scores.

\Needspace{7\baselineskip}
Suppose two scores differ by less than the last digit we store. Rounding them to the same number might barely change a prediction, yet it could reverse the answer to a question about an exact threshold. We first examine a threshold in an attention head, where the exponential function from Section~\ref{sec:periods} reappears. Then we ask how much a small network can afford to lose when it stores a whole table of scores.

\Needspace{7\baselineskip}
\section{Exact verification of a neural network}\label{sec:ai}

An attention head combines values from different positions by taking a weighted average. Suppose we want to know whether the first of two positions can receive at least three quarters of the weight. At exactly three quarters the test succeeds. Even a tiny shortfall changes the answer. A single input can establish success, but to rule it out we must consider every allowed input.

Give the positions scores $x$ and $-x$. Softmax turns each score into a positive weight by exponentiating it and dividing by the sum of both exponentials. If the values at the two positions are $1$ and $0$, the output is exactly the weight of the first position,
\[
 y=\frac{e^x}{e^x+e^{-x}} .
\]
Let $x$ vary between $-1/2$ and $1/2$. To compare $y$ with $3/4$, multiply through by the positive denominator. The first exponential must be at least three times the second,
\[
 y\ge3/4\quad\Longleftrightarrow\quad e^{2x}\ge3 .
\]
This would require $2x\ge\ln 3$. Throughout our interval $2x\le1$ and $e<3$, so the head falls short. If we raise the upper endpoint to $1$, the input $x=1$ works. The answer changes as soon as the endpoint reaches $x=(\ln 3)/2$.

In a deep network we can write down the conditions on the input even when we cannot solve for the threshold explicitly. For our head the whole question fits into one sentence,
\[
 \exists x\,\exists y\quad
 -\tfrac12\le x\le\tfrac12\ \land\
 y(e^x+e^{-x})=e^x\ \land\ 4y\ge3 .
\]
Read $\exists$ as \emph{there is} and $\land$ as \emph{and}. The first condition sets the input range, the second fixes the output of the head, and the third tests its size. All three use only arithmetic, order and the exponential function. This short list of operations connects verification to a question in transcendence theory.

\subsection{Where Schanuel's conjecture enters}

Mathematicians call the real numbers equipped with these operations the \emph{real exponential field},
\[
 \mathbb R_{\exp}=(\mathbb R,0,1,+,\cdot,<,\exp).
\]
A \emph{first-order sentence} in this language makes a claim about real numbers. It can ask whether some real number has a given property or whether every real number has it. We can combine finitely many of these quantifiers, binding every variable. A finite network fits this description because we can use one variable per input coordinate and per unknown weight.

Why does exact equality require special care? Suppose we enclose the difference of two scores at a given input in intervals that shrink to a point. If the scores differ, eventually a whole interval lies on one side of zero. At a tie every interval contains zero. An interval of positive length containing zero still leaves room for a small nonzero difference.

A theory is \emph{decidable} if one algorithm can determine the truth of any sentence in its language in finite time. Macintyre and Wilkie~\cite{MW96} proved that the real case of Schanuel's conjecture implies decidability for $\mathbb R_{\exp}$. Berarducci and Gallinaro~\cite[Theorem 14.4]{D02} reach the same conclusion by axiomatization. For Corollary~1.4 of~\cite{A05}, the key step is to restrict the proposed complex inequality (Theorem~1.1), formalized in~\cite{L382}, to real inputs.

How can an algorithm finish its search even when no input works? Suppose we can enumerate the axioms of a complete, consistent theory. For a sentence $S$, run two searches in parallel, one for a proof of $S$ and the other for a proof of $\neg S$. Completeness guarantees that one search will succeed, and consistency rules out a second success. Even a negative answer then arrives in finite time, though the search can be prohibitively long.

For some network classes the connection goes both ways. Theorem~1 of Isac et al.\ \cite{D01} shows that their verification problem and Tarski's exponential function problem are equivalent with respect to decidability. The reduction depends on their specification language and the permitted activations, which include ReLU, sigmoid, $\tanh$ and $\tau(x)=\ln(1+\max(0,x))$. We can see one direction of the reduction directly. We translate a given network into a sentence about real numbers, one operation at a time.

\subsection{A first-order description of a computation graph}

Give each intermediate value a name. Each node contributes a constraint relating its inputs to its output. When two nodes read the same value, their constraints use the same variable. In Table~\ref{tab:ai1}, $u$ denotes an input and $y$ an output. The verifier must also be able to specify every constant exactly. Rational weights are easy to write down. For $\sqrt2$ introduce a variable $c$ and require $c^2=2$ and $1<c<2$. A polynomial and an interval isolating the desired root serve the same purpose for any real algebraic number.

\begin{comparison}{Real formulas for common neural network operations}{ai1}
\small
\begin{tabularx}{\linewidth}{@{}L{.24\linewidth}Y@{}}
\toprule
Node & Constraint for exact verification\\\midrule
Affine or residual & $y=\sum_i a_i u_i+b$. Parameters can also be quantified variables.\\
ReLU & $(u\ge0\land y=u)\lor(u<0\land y=0)$.\\
Sigmoid & $(1+\exp(-u))y=1$.\\
$\tanh$ & $(\exp(2u)+1)y=\exp(2u)-1$.\\
Softmax & $y_i\sum_j\exp(u_j)=\exp(u_i)$. The denominator is positive.\\
Square root or logarithm & For $u\ge0$, impose $y\ge0$ and $y^2=u$ for the root. For $u>0$, impose $\exp(y)=u$ for the logarithm.\\
Layer normalization & Compute the mean and variance by polynomials. Add the given $\epsilon>0$ to the variance, take the positive square root and clear the denominator.\\
\bottomrule
\end{tabularx}
\end{comparison}

For a fixed sequence length, scaled dot-product attention $\operatorname{softmax}(QK^\top/\sqrt d)V$ uses just these operations~\cite{Transformer}. In a masked row, omit the forbidden positions and keep at least one term in the denominator. The fixed length matters because it lets us list all the nodes in advance. With unbounded generation or tool use, that list can grow as the computation proceeds.

The formulas describe the operations as written. For example, the common $\tanh$ approximation to the Gaussian error linear unit (GELU) fits the table directly. The exact GELU involves the error function and requires a separate argument for definability. A model of floating-point execution must specify the rounding rule at each step.

\subsection{Verification, approximation and attainment}

Suppose we want to replace a large model $f$ (the teacher) by a smaller one $g_\theta$ (the student). Fix the student's architecture and let $\theta$ vary over its possible weights. Assume that the input set $D$, the parameter domain and the graphs of all functions, including the loss $L$, have effective descriptions in $\mathbb R_{\exp}$. Each function must be defined on its stated domain. Read $\forall$ as \emph{for every}. Changing the order of $\exists$ and $\forall$ changes the guarantee.

\begin{enumerate}
 \item \textbf{Verification.} A competing score overtakes the designated score somewhere if
 \[
 \exists x\in D\quad f_j(x)>f_i(x).
 \]
 \item \textbf{Uniform approximation.} One student achieves tolerance $\eta$ throughout $D$ if
 \[
 \exists\theta\ \forall x\in D\quad
 \|g_\theta(x)-f(x)\|_2^2\le\eta^2.
 \]
 \item \textbf{Attainment.} The loss has a global minimizer if
 \[
 \exists\theta\ \forall\theta'\quad L(\theta)\le L(\theta').
 \]
\end{enumerate}

In the second formula, we choose the weights before seeing the input. One student must work throughout $D$ at the specified, effectively definable tolerance $\eta\ge0$. Reversing the quantifiers would let us fit a different student to each input. In the third formula we can write the squared loss on a finite rational training set as a finite sum. For an expected loss we need an effective description of the integral itself, a further requirement beyond describing the loss at each input.

Even a single sigmoid illustrates why attainment deserves its own question. For $\sigma(t)=1/(1+e^{-t})$, fit the target $1$ by minimizing $L(t)=(1-\sigma(t))^2$. As $t$ grows, the loss falls below any positive tolerance. At every finite $t$, however, $\sigma(t)<1$. The infimum is zero and there is no minimizer. On the closed interval $[-B,B]$ the answer changes, since $t=B$ gives the minimum.

Section~\ref{sec:head} returns to the two-position head and asks when we can eliminate the exponentials. For now, consider the student that has to serve every input. If we judge its predictions by the sum of squared errors across a finite table, how small can we make it?

\Needspace{7\baselineskip}
\section{Geometric limits on multimodal matching}\label{sec:bound}

For each of $d$ birds, suppose we have a photograph, a recording and a caption. Given an image $i$, a sound $j$ and a caption $k$, a teacher assigns score $1$ if all three describe the same bird and $0$ otherwise. Numbering the items by bird gives the table
\[
 Y_{ijk}=\mathbf{1}\{i=j=k\}.
\]
This is the equality table of Section~\ref{sec:start}. At $d=2$ it asks whether three bits agree. A student that sees the three identifiers together can simply compare them. What happens if the student can share information only in pairs?

\subsection{A model with pairwise shared indices}

Think of the photograph, recording and caption as three sites. Connect each pair by a wire. The image and sound share a hidden label $\ell$, the sound and caption share $m$, and the caption and image share $n$. Each site assigns a number to its own input and the two labels it can see. Multiply these three numbers and sum over all choices of the hidden labels. We call the resulting table one \emph{branch} of the student. In branch $a$ the labels have $r_a,s_a,t_a$ possible values, respectively. Adding $M$ branches gives
\begin{equation}
 \begin{aligned}
 X^{(a)}_{ijk}
 &=\sum_{\ell=1}^{r_a}\sum_{m=1}^{s_a}\sum_{n=1}^{t_a}
 A^{(a)}_{i,\ell n}B^{(a)}_{j,\ell m}C^{(a)}_{k,mn},\\
 X&=\sum_{a=1}^M X^{(a)} .
 \end{aligned}\label{eq:student}
\end{equation}
For example, when $r_a=s_a=t_a=1$, the branch reduces to a product of three functions, one for each input. Increasing $r_a$ lets the image and sound coordinate their contributions through $\ell$ while the caption remains unaware of that choice.

The factors may have arbitrary real entries. Once the weights are fixed, we can include even a complicated image encoder in $A$ by recording its response to each image. We can do the same for the sound and caption encoders. The bounds therefore depend on how the student combines the encoders, regardless of how it learned their weights.

\par\addvspace{\medskipamount}\noindent\begin{minipage}{\linewidth}
\centering
\raisebox{0pt}[115.13083pt][0pt]{\includegraphics{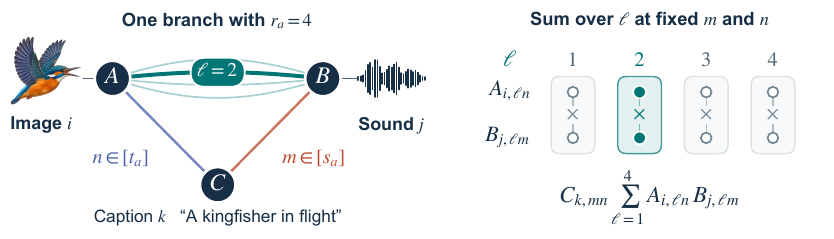}}
\par\raggedright
\figcap{Each label occurs in exactly two factors. For instance, the sum over $\ell$ couples the image and the sound. A single gate that saw all three inputs could perform the entire equality test itself.}
\end{minipage}\par\addvspace{\medskipamount}

\subsection{From the structure of a table to its error}

If the student returns $2Y$, a single scale factor repairs every score. We can allow the student this freedom by viewing $X$ and $Y$ as two vectors with $d^3$ coordinates and asking how close $Y$ lies to the line through $X$. For $X\ne0$ the absolute cosine of their angle is
\[
 \gamma=\frac{|\langle X,Y\rangle|}{\|X\|_F\|Y\|_F}\in[0,1].
\]
Here the inner product is the sum of the entrywise products, with no centering. A projection onto that line gives both the best rescaling and the error left over,
\begin{equation}
 \begin{aligned}
 \min_{c\in\mathbb R}\frac{\|Y-cX\|_F^2}{\|Y\|_F^2}
 &=1-\gamma^2, &
 c_*&=\frac{\langle X,Y\rangle}{\|X\|_F^2}.
 \end{aligned}\label{eq:cos}
\end{equation}
Thus $\gamma^2$ is the fraction of the target's squared norm recovered by the best multiple of $X$. How can the wiring of the student limit this fraction? Each branch has a price that we can estimate from its wires. The correlation theorem relates that price to the angle we just measured. For a product $Y$ of shared labels and $\gamma>0$ it gives
\begin{equation}
 w(Y)\le P(X)+\Delta(S)\log_2(\gamma^{-2}).\label{eq:correl}
\end{equation}
Here $P$ is the supremum over ordinary price systems for real tensors on the entire plane. The estimate is Theorem~8.3 of~\cite{A02}, with the required modular plane supplied by Theorem~5.8 there. It applies to arbitrary real entries of $X$. If $X$ costs much less than $Y$, the logarithm must be large and the tables must be poorly aligned.

To understand the logarithm, try to build $Y$ out of copies of $X$. When choosing the best scale we projected $Y$ onto the line through $X$. Now reverse the roles. Can we project $X$ onto the line through $Y$ using only local maps and averaging?

For the three-way match, first erase the off-diagonal entries in expectation. Assign independent fair signs $s_i,t_i$ to each label $i$. Multiply $X_{ijk}$ by $s_i t_j s_k t_k$. The image supplies $s_i$, the recording $t_j$ and the caption $s_kt_k$. At $(1,1,2)$ all four signs occur once and the mean is zero. At $(1,2,1)$ the two copies of $s_1$ cancel, leaving $t_2t_1$, again of mean zero. Only on the diagonal does every sign occur twice. Now apply the same uniformly random permutation of the labels at all three sites. In expectation every diagonal position receives the mean of the diagonal entries. This gives exactly the projection we wanted.

Each summand costs us a branch. How many random draws do we need to approximate the full average?

For $b$ copies, the norms and inner products multiply, so the absolute cosine is $\gamma^b$. Rescale $X^{\otimes b}$ until its projection equals $Y^{\otimes b}$. Apply the random signs and permutations independently to the copies. These transformations preserve the length of the rescaled table and fix the target. Every draw has the same projection $Y^{\otimes b}$ and length $\gamma^{-b}\|Y^{\otimes b}\|_F$.

By Pythagoras the perpendicular part has squared length $(\gamma^{-2b}-1)\|Y^{\otimes b}\|_F^2$. It has mean zero, so cross terms between independent draws vanish in expectation. Averaging $m$ draws divides the variance by $m$, giving expected relative squared error $(\gamma^{-2b}-1)/m$. Thus with
\[
 m=\lceil\varepsilon^{-2}\gamma^{-2b}\rceil,
\]
at least one average has relative error at most $\varepsilon$. Take $\varepsilon=1/b$. By \eqref{eq:branches}, the extra price per copy is at most $\Delta(S)(\log_2 m)/b$, which tends to $\Delta(S)\log_2(\gamma^{-2})$. The norm-only case of Theorem~8.1 in~\cite{A02} now yields \eqref{eq:correl}. The square in this expression comes from the variance calculation and the logarithm from adding branches.

\subsection{A bound for three-way matching}\label{sec:single-edge}

Place the sites at the vertices of a unit equilateral triangle. The three wires in branch $a$ have total price $\bits(r_as_at_a)$. Consequently,
\begin{align*}
 P(X)&\le \tfrac32\bits\left(\sum_{a=1}^{M}
                     (r_as_at_a)^{2/3}\right),\\
 w(Y)&=\tfrac32\bits d .
\end{align*}
The first line retains the sum in \eqref{eq:branches}, which can be sharper than charging every branch at the highest price. Substitution into the correlation theorem gives
\begin{equation}
 \boxed{\displaystyle
 \gamma^2\le\min\left\{1,\frac1d\sum_{a=1}^{M}
              (r_as_at_a)^{2/3}\right\}.}\label{eq:match}
\end{equation}
The inequality is automatic when $\gamma=0$. For $X=0$, the relative squared error is 1. Thus by \eqref{eq:cos}, a relative squared error of at most $\eta<1$ requires
\[
 \sum_a(r_as_at_a)^{2/3}\ge d(1-\eta).
\]
For instance, with one branch and three equal widths $r$, the left side is $r^2$. To recover half the squared norm we need $r\ge\sqrt{d/2}$. The next question is how close a student can come to this lower bound.

Could the rank of a single flattening reveal the same obstruction? Consider three branches, each with one edge of dimension $d$ and the other dimensions set to $1$. Give each branch a different edge. This allows any score of the form
\[
 X_{ijk}=U_{ij}u_k+V_{jk}v_i+W_{ki}w_j .
\]
The example $U$ of Section~\ref{sec:two} has this form and full rank in every flattening, just like the target. Yet \eqref{eq:match} gives $\gamma^2\le 3d^{-1/3}$ for every student in this class. At $d=4096$ the squared cosine is at most $3/16$. Even after rescaling, at least $13/16=81.25\%$ of the target's squared norm remains as error.

We can sharpen the bound by looking at all three inputs together. Each branch leaves one site isolated. For instance, $U_{ij}u_k$ can vary freely with $i,j$ but always points along $u$ in the third index. Let $P_i,P_j,P_k$ project onto the spans of $v,w,u$, respectively, using the zero projection for a zero vector. These projections commute because they act on different indices. Each projection captures one branch, so the student lies in the sum of the ranges. In a common eigenbasis each projection has eigenvalues $0$ or $1$, so the projection onto this sum satisfies
\[
 I-(I-P_i)(I-P_j)(I-P_k)\le P_i+P_j+P_k.
\]
Apply both sides to $Y$ and take the inner product with $Y$. On the left we get the squared length of its projection onto the whole student subspace. On the right, each one-site projection retains at most one unit of squared norm, since all $d$ singular values of that flattening of $Y$ equal $1$. The subspace therefore captures at most $3$ of the $d$ units available.

Can we attain this bound? Let each branch remember a different bird. For instance, $U_{ij}=\mathbf1\{i=j=1\}$ and $u_k=\mathbf1\{k=1\}$ recognize the first bird. Use the other branches for the next two birds, leaving any surplus branches idle. With $h=\min(3,d)$ the score is $X=\sum_{a=1}^h e_a^{\otimes3}$. We have $\langle X,Y\rangle=\|X\|_F^2=h$, so the projection bound is exact for this class of scores,
\[
 \max_{X\ne0}\gamma^2=\min\{1,3/d\}.
\]
At $d=4096$, the geometric upper bound $3/16$ is $256$ times the attainable maximum $3/4096$.

\subsection{An exact solution for sums of pairwise scores}

The first branch recognized its bird by checking $k$ as well as $i,j$. What if each branch sees only its pair? This amounts to fixing $u,v,w$ at the all-ones vector. The score reduces to $A_{ij}+B_{jk}+C_{ki}$. Under equal weights on all $d^3$ triples, averaging $Y$ over the missing $k$ gives $\mathbf1\{i=j\}/d$. Adding the three pair averages counts the overall mean $1/d^2$ three times. Subtracting it twice gives the optimal predictor,
\begin{equation}
 X^*_{ijk}=\frac{\mathbf1\{i=j\}+\mathbf1\{j=k\}+\mathbf1\{k=i\}}d
                -\frac{2}{d^2} .\label{eq:project}
\end{equation}

To see why, fix $i,j$ and sum over $k$. Both $Y$ and the first indicator term of $X^*$ give $\mathbf1\{i=j\}$. The other two indicator terms each contribute $1/d$, exactly canceled by the constant term after summation. Thus the residual sums to zero for every fixed pair. By symmetry this holds for the other pairs too. The residual is therefore orthogonal to every additive table. Since $X^*$ is itself additive, the Pythagorean theorem proves optimality. Its diagonal gives
\[
 \gamma_*^2=\frac{\langle Y,X^*\rangle}{d}=\frac3d-\frac{2}{d^2}.
\]
\begin{comparison}{Three-input matching under the uniform distribution}{bound1}
\small
\setlength{\tabcolsep}{.006\linewidth}
\begin{tabular*}{\linewidth}{@{\extracolsep{\fill}}rrrrl@{}}\toprule
$d$ & Geometry & Single-edge optimum & Additive optimum & $1-\gamma_*^2$\\\midrule
4 &1.000000&0.750000&0.625000& 0.375000\\
8 &1.000000&0.375000&0.343750& 0.656250\\
16&1.000000&0.187500&0.179688& 0.820312\\
64&0.750000&0.046875&0.046387& 0.953613\\
512&0.375000&0.005859&0.005852& 0.994148\\
4096&0.187500&0.000732&0.000732& 0.999268\\\bottomrule
\end{tabular*}
\end{comparison}
Table~\ref{tab:bound1} compares the geometric upper bound with the optimal squared cosines for three single-edge branches and for their additive subclass. The last column gives the relative squared error of the best additive score. For $d\ge3$, fixing the three vectors costs just $2/d^2$ in squared cosine. At $d=4096$ the two optima agree to six decimal places.

\subsection{Large regression error and perfect classification}

At $d=4096$ the best additive student incurs almost as much squared error as a student that always predicts zero. Does it also make mistakes when asked simply to classify each triple? Count the agreeing pairs. There can be $0$, $1$ or $3$, since two agreements force a third. The score in \eqref{eq:project} is an increasing function of this count. A single threshold classifies every triple correctly,
\[
 \mathbf1\left\{X^*_{ijk}>\frac{2.5}{d}-\frac2{d^2}\right\}=Y_{ijk}.
\]
\par\addvspace{\medskipamount}\noindent\begin{minipage}{\linewidth}
\centering
\raisebox{0pt}[59.03496pt][0pt]{\includegraphics{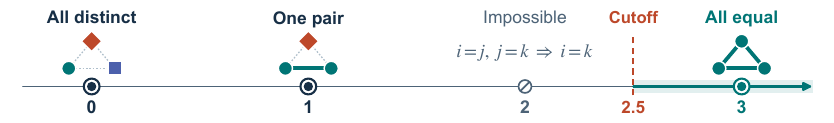}}
\par\raggedright
\figcap{The horizontal axis shows $dX^*+2/d$, the number of matched pairs. No input produces 2. A threshold exploits this gap, so perfect classification is compatible with a lower bound on the error in the scores.}
\end{minipage}\par\addvspace{\medskipamount}

There are only $d$ positive triples among $d^3$ possibilities. Predicting zero everywhere already gives accuracy $1-1/d^2$ on the uniform grid, while missing every positive example. The thresholded predictor finds all of them, even though its raw scores have almost the same relative squared error as the zero predictor. The distinction matters whenever another layer uses these scores directly. Equation~\eqref{eq:match} limits how well the raw scores can fit the entire grid before any nonlinear processing.

\subsection{Branches with different centers}

The projection argument above used the fact that each branch left one site isolated. Can we still apply it when each branch forms a path with two wires meeting at a central site? If the center changes from branch to branch, the cut that exposes a narrow wire in one path may pass through two wide wires in another.

Let $d=t^2$ and center three paths at $A,B,C$, respectively, with both wires of each path of dimension $t$. A cut at a path's center can see all $t^2=d$ pairs of labels. To attain rank $d$ there, assign a different basis vector to each pair at the center, use the first $t$ basis vectors at each endpoint and set the other branches to zero.

We can even obtain full rank at all three cuts simultaneously. For each cut the preceding construction makes some $d\times d$ minor nonzero. Each chosen determinant is therefore a nonzero polynomial in the parameters. Their product is a nonzero polynomial too, so some real parameter choice makes all three determinants nonzero at once.

Full rank at every cut still leaves us with $\gamma^2\le3t^{-2/3}=3d^{-1/3}$ by geometry. To improve the bound, look at the branches separately. Each path has rank at most $t$ at either endpoint. Choose one endpoint per path and project there. The same argument with three commuting projections gives $3t/d$.

In fact this comparison holds for \emph{every} choice of the dimensions in \eqref{eq:student}. In branch $a$ the three flattening ranks are at most $r_at_a,r_as_a,s_at_a$. Assign each branch to a site with the smallest bound and call that bound $k_a$. At each site project onto the span of the local column spaces of the branches assigned to it. Its dimension is at most the sum of their $k_a$'s. The three projections commute as before, so
\[
 \begin{aligned}
 \gamma^2&\le \min\!\left(1,\frac{\sum_a k_a}{d}\right)\\
 &\le \min\!\left(1,\frac{\sum_a(r_as_at_a)^{2/3}}{d}\right).
 \end{aligned}
\]
The last inequality follows because the smallest of three numbers is at most their geometric mean. For a single common label, then, the projection bound is always at least as strong as the geometric one. It works because projections on separate sites commute. With two labels shared by different pairs of sites, we may have to project on overlapping sets of sites. The order of the projections can then matter.

\subsection{Four inputs and the limits of individual cut tests}

To see what changes with two shared labels, read two sensors twice. They report $i,j$ on the first reading and $k,l$ on the second. Our target checks whether each sensor gave the same reading both times,
\[
 Y_{ijkl}=\mathbf1\{i=k\}\mathbf1\{j=l\}.
\]
Put the four readings at successive corners $A,B,C,D$ of a unit square. The target compares the opposite corners. Suppose the student can score only adjacent pairs. It multiplies the scores on opposite sides, then adds the results for the two possible pairings. With unrestricted scoring matrices this gives
\begin{equation}
 X_{ijkl}=U_{ij}V_{kl}+R_{il}S_{jk}.\label{eq:cross}
\end{equation}
\par\addvspace{\medskipamount}\noindent\begin{minipage}{\linewidth}
\centering
\raisebox{0pt}[90.9908pt][0pt]{\includegraphics{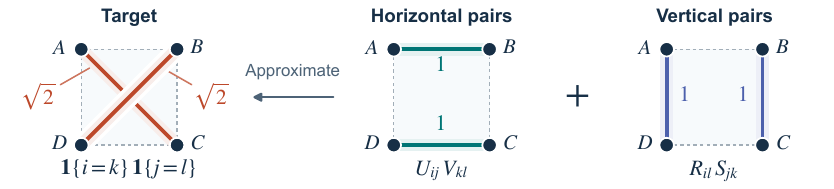}}
\par\raggedright
\figcap{Each line joins sites that share a label. The two target labels pass across the square independently. The crossing in the middle has no access to either label.}
\end{minipage}\par\addvspace{\medskipamount}

A rank test across $AB\mid CD$ groups the earlier readings into a row and the later readings into a column. The target is then the $d^2\times d^2$ identity. The first product in \eqref{eq:cross} has rank at most one across this cut, but the second can supply the full $d^2$. Across $AD\mid BC$ the roles reverse. The remaining cuts ask for rank $1$ across $AC\mid BD$ and rank $d$ at each single site.

If we were free to change the matrices from one cut to the next, we could always favor the product that supplies more rank. A student has to commit to one set of matrices. Can it still pass all seven tests?

Set all four matrices equal to the identity and call the result $X_0$. Across the first two cuts, one product sends a pair of indices to the same pair or to its reversal. The other product marks every pair of diagonal entries. Thus, up to row and column order, each flattening is an identity or swap matrix plus $\operatorname{vec}(I)\operatorname{vec}(I)^\top$, where $\operatorname{vec}(I)$ lists the entries of $I$ as a vector. The swap fixes this vector. Since the vector has squared length $d$, adding the outer product changes its eigenvalue from $1$ to $1+d$ and leaves the action on its orthogonal complement unchanged. Both flattenings are invertible. Each one-site flattening has nonzero rows with disjoint supports, hence full row rank. Every nonzero table meets the remaining rank-one requirement.

We have found enough independent rows and columns at every cut. To see whether the student can put its marks in the right cells, place both products in the same square. Each diagonal has length $\sqrt2$, so $w(Y)=2\sqrt2\log_2 d$. Each side has length $1$ and carries a score matrix of rank at most $d$, so a branch costs at most $2\log_2 d$. The semiperimeter of the square is $2$. Adding two branches gives $P(X)\le 2\log_2 d+2$. Substituting in \eqref{eq:correl} yields
\begin{equation}
 \boxed{\quad \gamma^2\ \le\ \min\{1,\,2d^{\,1-\sqrt2}\}.\quad}\label{eq:crossresult}
\end{equation}
At $d=8$ the right side is about $0.8452$, already ruling out an exact fit. At $d=256$ it falls to $0.2011$, leaving a relative squared error of at least $0.7989$ after optimal scaling. With $M$ branches split arbitrarily between the two pairings, the same argument replaces $2$ by $M$ in \eqref{eq:crossresult}. A fixed positive squared cosine $\tau$ therefore requires at least $\tau d^{\sqrt2-1}$ branches. This consequence of the correlation theorem~\cite[Theorems 5.8 and 8.3]{A02} detects a limitation that every individual rank test misses.

How well does $X_0$ actually fit? Each branch agrees with the target on just $d$ of its $d^2$ positive entries. Counting also the overlap between branches gives $\langle X_0,Y\rangle=2d$ and $\|X_0\|_F^2=2d^2+2d$. Hence $\gamma^2=2/(d^2+d)$. This leaves a wide gap between what we can achieve and what the geometric estimate permits.

Could a different placement close the gap? We are free to move the sites when proving a bound. For a rectangle of width $a$ and height $b$, both positive, the same calculation gives
\[
 \gamma^2\le
 \frac{d^{2a/(a+b)}+d^{2b/(a+b)}}{d^{2\sqrt{a^2+b^2}/(a+b)}} .
\]
The square balances the branch prices. As $b$ tends to zero one pairing becomes free and the other costs as much as the target, leaving a bound of at least $1$. Moving the sites leaves the student unchanged. Adding a branch that connects $(A,C)$ and $(B,D)$ would change the computation itself. Two identity matrices on those diagonals give an exact fit.

\subsection{A sharper bound by fixing two inputs}

A small change in the rank test gives a sharper estimate. Suppose we already know that the first sensor stayed at value $h$. Fixing $i=k=h$ leaves only the question of whether $j=l$. The target on this slice is the $d\times d$ identity. The student's prediction
\[
 B_h(j,l)=U_{hj}V_{hl}+R_{hl}S_{jh}
\]
is a sum of two outer products, hence has rank at most $2$. Its inner product with the identity is its trace. The absolute trace is bounded by the sum of at most two nonzero singular values, so $|\operatorname{tr} B_h|\le\sqrt2\|B_h\|_F$. Summing over $h$ and applying Cauchy--Schwarz yields
\[
 \begin{aligned}
 |\langle X,Y\rangle|^2
 &=\left|\sum_h\operatorname{tr} B_h\right|^2\\
 &\le 2d\sum_h\|B_h\|_F^2\le 2d\|X\|_F^2.
 \end{aligned}
\]
Dividing by $\|X\|_F^2d^2$ gives $\gamma^2\le2/d$, or $\gamma^2\le M/d$ with $M$ branches. The gain came from conditioning on two agreeing inputs \emph{before} taking a matrix rank. One more constraint remains. All the slices, including those where the first sensor changed, must use the same four matrices.

For real entries, $d\ge2$ and one branch per pairing in \eqref{eq:cross}, that constraint determines the optimum. In Appendix~\ref{app:optimal} we prove
\[
 \boxed{\displaystyle \max_{X\ne 0}\gamma^2=\frac4{d^2}.}
\]
It pays to concentrate on just two labels. On this two-label alphabet the two branches can implement all four desired matches exactly and return zero elsewhere. The four matches contribute $4$ of the target's $d^2$ units of squared norm. The proof shows why spreading the same effort over more labels cannot improve the cosine.

\begin{comparison}{Squared cosines for four inputs with crossed matches}{four1}
\small
\setlength{\tabcolsep}{.006\linewidth}
\begin{tabular*}{\linewidth}{@{\extracolsep{\fill}}rrrrr@{}}\toprule
$d$ & Geometry & Slice bound & Optimum & Achieved by $X_0$ \\ \midrule
$4$ & $1$ & $0.5$ & $0.25$ & $0.1$ \\
$8$ & $0.8452$ & $0.25$ & $0.0625$ & $0.02778$ \\
$16$ & $0.6343$ & $0.125$ & $0.015625$ & $0.00735$ \\
$256$ & $0.2011$ & $0.0078125$ & $0.0000610$ & $0.0000304$ \\
\bottomrule\end{tabular*}
\end{comparison}
At $d=8$ the slice argument allows a squared cosine of $1/4$, yet the best student reaches only $1/16$. Table~\ref{tab:four1} shows how the gap grows. All entries are squared cosines or upper bounds on them, with the geometric bound capped at $1$.

\Needspace{7\baselineskip}
\subsection{How a continuum of cuts constrains a sum of networks}
\label{sec:cuts}

For a single branch of each kind we could exploit the fact that the same four matrices serve every input. With many branches, a different branch might supply most of the rank at each cut. To see what any one branch can contribute across the whole square, we will average its capacity over cuts before adding the branches.

Imagine sliding a ruler across a drawing of the sites. Start with the ruler vertical and move it to the right. It separates two sites for a distance equal to the difference between their horizontal coordinates in absolute value. If we rotate the ruler, we measure the gap between the two projections onto the new direction of motion. For a group of sites we take the interval from the first projection to the last.

More precisely, let $S$ be a finite planar set with at least two points. The line perpendicular to $u_\theta=(\cos\theta,\sin\theta)$ at signed distance $t$ from the origin defines a cut $C$. Give the lines that split $S$ measure $d\theta\,dt$ for $0\le\theta<\pi$, ignoring boundary cases of measure zero. The projection formula of Section~\ref{sec:geo} gives total mass $2\Delta(S)$. After normalization to a probability $\mu$, any nonempty subset $I\subseteq S$ satisfies
\[
 \Pr_\mu\{C\text{ splits }I\}=\frac{\Delta(I)}{\Delta(S)} .
\]
A shared label of size $d$ contributes $\log_2 d$ to the log rank of a flattening precisely when the cut splits its sites. For a product $Y$ of such labels let $D(C)$ denote the sum of these contributions, the demand across the cut. Let $B_j(C)$ count the analogous contributions from the wires available to branch $j$. Include any internal sites in $S$ with scalar outputs. Averaging the contributions one wire at a time gives the target price and the wire budget $W_j$,
\[
 w(Y)=\Delta(S)\mathbb E_\mu D(C),\qquad
 W_j=\Delta(S)\mathbb E_\mu B_j(C).
\]
For a single branch, $B_1(C)\ge D(C)$ at every cut implies $W_1\ge w(Y)$. Averaging alone then reveals no shortage. For a sum of $m$ branches, combine the sum inequality~\eqref{eq:branches} with the correlation bound~\eqref{eq:correl} to obtain
\begin{equation}\label{eq:profile}
 \gamma^2\le\min\left\{1,\ \sum_{j=1}^m
  2^{\,\mathbb E_\mu[B_j(C)-D(C)]}\right\}.
\end{equation}
Indeed, each branch has price at most $W_j$ by local monotonicity. Exponentiating the sum inequality with scale $\Delta(S)$ and dividing by $2^{w(Y)/\Delta(S)}$ gives the result.

On the unit square a random line drawn this way cuts a given side with probability $1/2$ and a given diagonal with probability $\sqrt2/2$. Each branch has two sides, so its wires supply an average of $\log_2 d$ bits. The two diagonals demand $\sqrt2\log_2 d$ bits on average. Both branches run the same deficit. Each contributes $d^{1-\sqrt2}$ to~\eqref{eq:profile}, recovering~\eqref{eq:crossresult}.

Why did averaging help? An individual cut test adds the available ranks at that cut, so a different branch can supply most of the rank each time. In~\eqref{eq:profile} we first average each branch's surplus or deficit in bits. Only then do we exponentiate and add. For $Z=B_j(C)-D(C)$, Jensen's inequality gives $2^{\mathbb E Z}\le\mathbb E 2^Z$. Averaging the individual rank ratios would give the larger quantity on the right. The geometric theorem lets us use the smaller one on the left for the distribution of cuts induced by the placement.

\subsection{Asymmetric routing and an arithmetic obstruction}
\label{sec:routing}

Return to the two sensors and give the student far more ways to combine readings taken at the same time. For $d=2^n$ we now allow $d$ horizontal branches and just one vertical branch,
\begin{equation}\label{eq:manycross}
 X_{ijkl}=\sum_{s=1}^d U^{(s)}_{ij}V^{(s)}_{kl}+R_{il}S_{jk}.
\end{equation}
The target is still $Y_{ijkl}=\mathbf1\{i=k\}\mathbf1\{j=l\}$. We can recover $X_0$ by setting all but two terms to zero, so every cut test still passes. With these extra branches the slice bound becomes $(d+1)/d$ and the square gives $(d+1)d^{1-\sqrt2}$. Both exceed $1$, so neither rules out an exact fit. The exact calculation in Appendix~\ref{app:optimal} depends on having just one branch per pairing.

We can move the sites without changing the student's score. Stretching the square vertically makes the horizontal wires cheaper relative to the vertical ones. At the right height, all $d$ horizontal branches together cost as much as the single vertical branch. The two diagonals still cost more. We can use the resulting gap both for real scores and for scores read modulo a power of two.

\begin{proposition}\label{prop:asymmetric}
For all real choices of the matrices in~\eqref{eq:manycross} with $X\ne0$,
\begin{equation}\label{eq:asymcor}
 \frac{|\langle X,Y\rangle|^2}{\|X\|_F^2\|Y\|_F^2}
 \le \min\{1,2d^{(3-\sqrt{10})/2}\}.
\end{equation}
Suppose instead that the entries of $X$ lie in $2^{-b_n}\mathbb Z$ and we allow a correction $G$ with entries in $2^{q_n}\mathbb Z$, where $b_n\ge0$ and $q_n\ge1$ are integers. If $b_n/q_n\to0$, then
\begin{equation}\label{eq:asymarith}
 \liminf_{n\to\infty}\frac{\|Y-X-G\|_F}{\|Y\|_F}
 \ \ge\ \frac{2^\kappa-1}{3},\qquad
 \kappa=\frac{2\sqrt{10}-6}{6\sqrt{10}-6}.
\end{equation}
\end{proposition}

\begin{proof}
Start with a rectangle of width $1$ and height $h$. Its semiperimeter is $1+h$. Each horizontal branch costs at most $2n$, and the vertical branch at most $2hn$. In the sum inequality the two contributions balance when
\[
 d\,2^{2n/(1+h)}=2^{2hn/(1+h)}.
\]
Since $d=2^n$, this gives $h=3$. Place $A,B,C,D$ in cyclic order on this rectangle. Its semiperimeter is $4$, so
\[
 P(X)\le4\log_2\big(d\,2^{2n/4}+2^{6n/4}\big)=6n+4 .
\]
The two diagonal labels cost $w(Y)=2\sqrt{10}\,n$. Equation~\eqref{eq:correl} now yields~\eqref{eq:asymcor}.

For modular scores we need the price over the complex field. The real factors still give the same upper bound there. Set
\[
 \varepsilon_n=\frac{\|Y-X-G\|_F}{\|Y\|_F},\qquad
 t_n=\log_2(1+3\varepsilon_n)+\frac{b_n}{b_n+q_n}.
\]
The target has $2^{4n}$ entries and the rectangle has diameter $\sqrt{10}$. On any subsequence on which $t_n<1$, inequality~\eqref{eq:finite} gives
\[
 (1-t_n)\big((2\sqrt{10}-6)n-4\big)
 \le 4\sqrt{10}\,n t_n+4\log_2 3 .
\]
After division by $n$, the constant terms tend to zero. Moving the terms in $t_n$ to the right gives $\liminf t_n\ge\kappa$, since the coefficient of $t_n$ tends to $6\sqrt{10}-6$. Terms with $t_n\ge1$ obey this bound automatically. The fraction $b_n/(b_n+q_n)$ tends to zero, so solving for $\varepsilon_n$ proves~\eqref{eq:asymarith}.
\end{proof}

\begin{figure}[htbp]
\centering
\raisebox{0pt}[126.01167pt][0pt]{\includegraphics{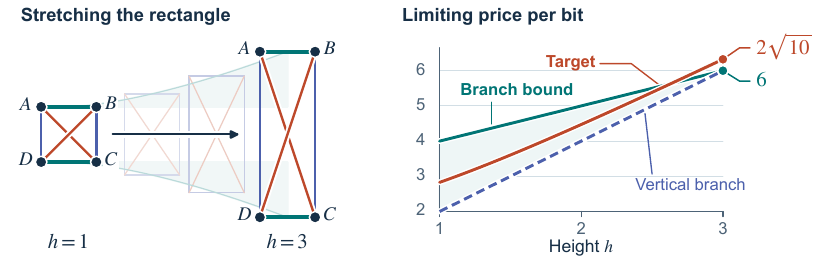}}
\caption{Stretching the square increases the cost of the single vertical branch until it balances all $d$ horizontal branches together. The two diagonals still cost more. The right panel compares the limiting prices per bit, using an upper bound for the branches.}\label{fig:asymmetric}
\end{figure}

At $d=65\,536$ the squared cosine is at most $0.8133$. The asymptotic lower bound on relative norm error in~\eqref{eq:asymarith} is about $0.00583$. In this second calculation $G$ may have arbitrarily large entries. The grid condition applies to the total score $X$, leaving the factors free to take any real values. Both bounds arise from the allowed pairings. A direct diagonal branch would reproduce the target immediately.

\subsection{Choosing a projection after seeing the factors}

The rectangle works for both types of error. For the raw real scores we can obtain a stronger bound by choosing a different cut for each part of the table. Write $X=P+Q$ for the horizontal sum and the vertical term in~\eqref{eq:manycross}. Across $AB\mid CD$, $P$ has rank at most $d$, while $Q$ is a Kronecker product up to a permutation. Choose a best rank-$d$ approximation $Q_d$ from the product singular vectors of its two factors~\cite{EY}. Each retained term is a product of four vectors, so it has rank at most one across \emph{every} cut.

We can therefore move $Q_d$ from the vertical branch to the horizontal group. Write $X=(Q-Q_d)+(P+Q_d)$. How large could the two pieces be if they nearly cancel? The matrix $-P$ has rank at most $d$ at this cut, so it was itself a candidate in the approximation of $Q$. Its error is $\|Q+P\|_F=\|X\|_F$. Optimality and the triangle inequality give
\[
 \|Q-Q_d\|_F\le\|X\|_F,\qquad
 \|P+Q_d\|_F\le2\|X\|_F .
\]
Now use $AB\mid CD$ for $P+Q_d$, whose rank there is at most $2d$. Use $AD\mid BC$ for $Q-Q_d$, whose rank there is at most $d+1$. The target is a permutation matrix at either cut. As in the slice argument, the absolute inner product with a rank-$r$ matrix is at most $\sqrt r$ times its Frobenius norm. Adding the contributions and dividing by $\|X\|_F\|Y\|_F$ gives
\[
 \gamma^2\le\frac{(2\sqrt{2d}+\sqrt{d+1})^2}{d^2}=O(d^{-1}).
\]
This improves the rate for real scores to $1/d$. The first norm estimate also shows exactly where modular decoding changes the problem. The right side uses the size of the raw table $X$, which can be arbitrarily large even when the decoded table $X+G$ is small.

One way to reduce a table is to keep its leading singular vectors. Another is to keep selected rows and columns. The first operation can move an integer off the grid. The second preserves every entry it keeps. Which entries should we choose? A designer wants to keep what matters most for prediction. A tester wants to find the rows where the model fails. We begin with the designer's problem and return to the test in Section~\ref{sec:minorcheck}.

\Needspace{7\baselineskip}
\section{Model compression, task distributions and attention}\label{sec:research}

A teacher turns two numbers $(x_1,x_2)$ into $(4x_1,x_2)$. A linear student has room to pass just one number through its hidden layer. Which direction should it keep?

Suppose $\mathbb E x_1^2=0.01$, $\mathbb E x_2^2=1$ and $\mathbb E[x_1x_2]=0$. Dropping the second coordinate costs $1$ in expected squared error. Dropping the first, despite its larger coefficient, costs only $16\cdot0.01=0.16$. If the two coordinates later have equal second moments of $1$, the cost of dropping the first rises to $16$. A change in the distribution has reversed the choice.

\subsection{Which directions should a smaller model inherit?}

Could we do better by keeping a linear combination of the two inputs? Let $T$ be the teacher's matrix and write the student's matrix as $S=UV$. The first layer $V$ compresses the input to $r$ numbers. The second layer $U$ uses those numbers to predict the teacher's output. Such products give exactly the matrices of rank at most $r$. Write $\Sigma=\mathbb E[xx^\top]$ for the second moment matrix of the input. Expanding the squared error and taking the expectation gives
\[
 \begin{aligned}
 \mathbb E\|Tx-Sx\|_2^2
 &=\operatorname{tr}\big((T-S)\Sigma(T-S)^\top\big)\\
 &=\|(T-S)\Sigma^{1/2}\|_F^2 .
 \end{aligned}
\]
The last expression turns the question into ordinary matrix approximation. The factor $\Sigma^{1/2}$ weights each principal direction by the root mean square of the input along it. When $\Sigma$ is positive definite, multiplication by this factor is invertible and preserves rank. We can therefore approximate $C=T\Sigma^{1/2}$ by keeping its leading $r$ singular directions in $C_r$, then undo the weighting. The Eckart--Young theorem~\cite{EY} gives
\begin{equation}
 \begin{aligned}
 \min_{\Rk S\le r}\mathbb E\|Tx-Sx\|_2^2
 &=\sum_{i>r}\sigma_i(C)^2,\\
 S_*&=C_r\,\Sigma^{-1/2}.
 \end{aligned}\label{eq:inherit}
\end{equation}
If $\Sigma$ is singular, the input has zero component in its null space almost surely. We can apply the same argument on the range of $\Sigma$, taking $\Sigma^{-1/2}$ to be the Moore--Penrose inverse of $\Sigma^{1/2}$. The retained right singular vectors with nonzero singular values belong to this range, so $C_r\Sigma^{-1/2}\Sigma^{1/2}=C_r$. We can choose the action on the null space freely within the rank budget.

The formula gives actual weights for the student. Write $C_r=U_rD_rV_r^\top$ and use the two matrices
\[
 U_rD_r \quad\text{and}\quad V_r^\top\Sigma^{-1/2}.
\]
The student uses the right matrix to compress its input to $r$ numbers and the left to reconstruct the output. Both steps run independently of the teacher.

For the two-coordinate example,
\[
 T=\begin{pmatrix}4&0\\0&1\end{pmatrix},\qquad
 \Sigma=\begin{pmatrix}0.01&0\\0&1\end{pmatrix},\qquad
 C=\begin{pmatrix}0.4&0\\0&1\end{pmatrix}.
\]
With $r=1$, truncating $T$ keeps the first direction, while truncating $C$ keeps the second. The discarded singular value of $C$ is $0.4$. Its square, $0.16$, is the best possible error even among all linear combinations. When $\Sigma=I$, keeping the second direction instead incurs sixteen times the error of keeping the first.

\par\addvspace{\medskipamount}\noindent\begin{minipage}{\linewidth}
\centering
\raisebox{0pt}[63.06635pt][0pt]{\includegraphics{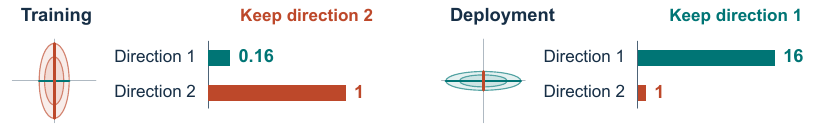}}
\par\raggedright
\figcap{A direction's contribution to expected squared output is exactly the price of dropping it in this example. The bars use a separate scale in each panel and the numbers give absolute values.}
\end{minipage}\par\addvspace{\medskipamount}

\textit{How many coordinates should we keep?}
Set $T=I$, so the student reconstructs its input. For a centered input the squared singular values in \eqref{eq:inherit} are the covariance eigenvalues $\lambda_1\ge\cdots\ge\lambda_N$. The smallest width that retains a fraction $\theta$ of the variance is
\[
 K_N(\theta)=\min\Bigl\{k:\ \sum_{j=1}^k\lambda_j
                 \ge\theta\sum_{j=1}^N\lambda_j\Bigr\}.
\]
If the eigenvalues are equal and positive, retaining half takes $\lceil N/2\rceil$ coordinates. How few might suffice when the variables interact?

Consider a network close to instability. Each variable damps its own fluctuations and receives weak signals from the others. When many variables move together, a few directions can account for much of the variance. To see how many, let $Y_t$ collect all $N$ values at time $t$ and let
\[
 dY_t=\bigl[A_N-(1+\delta_N)I\bigr]Y_t\,dt+dB_t .
\]
The term $A_NY_t$ describes the interactions. The entries of $A_N$ are independent fair signs divided by $\sqrt N$. The term $-(1+\delta_N)Y_t$ pulls the system back toward zero, and an independent standard Brownian motion $B_t$ in $N$ dimensions supplies fresh noise. Take $\delta_N=N^{-1/4}$. With probability tending to one the system is stable. For each stable draw of $A_N$, sample the input from its stationary distribution.

For this damping, Feng~\cite[Corollary~1.2]{FengCovariance} shows that the required width grows on the scale $N\delta_N^{3/2}=N^{5/8}$. For each fixed $0<\theta<1$, $K_N(\theta)/N^{5/8}$ converges in probability to a positive finite constant. To retain half the variance we therefore need a growing number of coordinates, even as the fraction we keep tends to zero.

The rank constraint here applies to the entire map from input to output. In LoRA the rank constraint falls on the update to a base model, which can itself have full rank. Distillation uses the teacher's output distribution to guide training~\cite{KD,LoRA}. Where a single linear bottleneck is a good description of the student, \eqref{eq:inherit} gives a task-weighted reference for comparing compression methods.

\subsection{Several interfaces along a chain}

A network can also compress several groups of indices in succession. For example, split the row and column labels of a matrix into two fields each. With the resulting four indices, a \emph{tensor train}~\cite{TT,TTN} takes the form
\[
 T_{ijkl}=\sum_{\alpha,\beta,\gamma}
 A_{i\alpha}B_{\alpha j\beta}C_{\beta k\gamma}D_{\gamma l}.
\]
If every external index has $d$ values and every internal index has $r$, the two end factors use $dr$ parameters each and the two middle factors use $dr^2$ each. This replaces $d^4$ table entries by $2dr+2dr^2$ parameters. What does the saving cost us? Cut the chain between $j$ and $k$. The two halves communicate only through $\beta$. Sum over $\alpha$ on the left and $\gamma$ on the right. If we allow the widths to differ and give $\beta$ exactly $r_\beta$ values, the resulting two matrices factor the $ij\mid kl$ matrix through $r_\beta$ coordinates.

As in the linear example, the squared error is at least the sum of the squared singular values beyond $r_\beta$ at this cut. Each of the other two cuts gives a lower bound of its own. We can take their maximum, since adding them could count the same error twice. Cohen, Sharir and Shashua use related hierarchical decompositions to study the expressive power of convolutional arithmetic circuits~\cite{Express}. In Section~\ref{sec:bound} even the order in which the inputs are paired can vary across branches.

For the crossed target $Y_{ijkl}=\delta_{ik}\delta_{jl}$ of \eqref{eq:cross}, changing the order of two inputs changes the middle width required for an exact fit by a factor of $d^2$. In the order $(i,j,k,l)$ both matching labels must cross the middle cut. Its matrix is the $d^2\times d^2$ identity, so a middle width $r\le d^2$ leaves relative squared error at least $1-r/d^2$. In the order $(i,k,j,l)$ each half can check its own pair. The two answers multiply to give $Y$, so widths $(d,1,d)$ suffice. The middle wire now carries only a scalar.

\subsection{A sharp transfer bound for independent input distributions}
\label{sec:weighted}

Which labels can we afford to lose when some occur more often than others? Return to the birds in Section~\ref{sec:bound}. Suppose one bird appears in half the photographs, half the recordings and half the captions. If we sample the three items independently, the probability that all three refer to this bird is $1/8$. Is that a large share of the matches? It depends on how often the other birds match.

Write $p,q,r$ for the label distributions on $\{1,\ldots,d\}$ and $\mu=p\otimes q\otimes r$ for their product. The chance of a match $Y_{ijk}=\mathbf1\{i=j=k\}=1$ is $Z=\sum_h p_hq_hr_h$. Assume $Z>0$ and order the labels in all three streams by their share of the matches,
\[
 \lambda_h=\frac{p_hq_hr_h}{Z},\qquad
 \lambda_1\ge\cdots\ge\lambda_d .
\]
Thus $\lambda_h$ is the probability of bird $h$ given that all three items match. Since $Y^2=Y$, a student that always predicts zero has mean squared error $Z$. We measure the error of a score table $X$ relative to that baseline,
\[
 \mathcal E_\mu(X)
 =\frac{\mathbb E_\mu[(Y-X)^2]}{\mathbb E_\mu[Y^2]}
 =\frac{\mathbb E_\mu[(Y-X)^2]}{Z}.
\]
Suppose the student remembers just the first $K$ birds. It returns one when all three items match a remembered bird and zero otherwise. Its relative squared error is the share of matches belonging to the remaining birds. Under the following rank constraints, even a student allowed to mix \emph{all} labels cannot improve on this strategy.
\begin{proposition}[Matching under a product law]\label{prop:weighted}
Suppose $X$ is a sum of branches. For each branch $a$, choose one site at which its flattening rank is at most $k_a$. The chosen site may vary across branches. Put $K=\sum_a k_a$. Then
\begin{equation}
 \mathcal E_\mu(X)\ \ge\ \sum_{h>K}\lambda_h .
 \label{eq:weightedtail}
\end{equation}
In \eqref{eq:student} one may take $k_a=\min\{r_at_a,r_as_a,s_at_a\}$. If each branch is a path with two incident wires of dimensions $u_a,v_a$ and unrestricted local factors, the infimum equals the right side for $k_a=\min(u_a,v_a)$, even when the centers of the paths differ. A student attaining it can be constructed explicitly.
\end{proposition}

\begin{proof}
The independence assumption lets us assign the input weights to the three sites separately. Multiply entry $(i,j,k)$ of each table by $\sqrt{p_iq_jr_k}$ and write a tilde for the result. Each site has simply rescaled its own coordinates. This rescaling cannot increase any flattening rank. It turns the weighted loss into a squared Frobenius norm,
\[
 \begin{aligned}
 \mathbb E_\mu[(Y-X)^2]&=\|\widetilde Y-\widetilde X\|_F^2,\\
 \widetilde Y&=\sum_{h=1}^d a_h e_h^{\otimes3},
 \qquad a_h=\sqrt{Z\lambda_h}.
 \end{aligned}
\]
Each one-site flattening of $\widetilde Y$ has orthogonal rows of lengths $a_h$. These lengths are its singular values, also called Schmidt coefficients. If all branches had a narrow dimension at the same site, we could now truncate the singular values at that site. The difficulty is that the narrow dimension can move from one branch to another.

Assign each branch to its chosen site. At site $j$, put the site's index on the rows of each assigned branch's flattening after scaling. Let $P_j$ project onto the span of all these column spaces. Write $m_j=\Rk P_j$ and $Q_j=I-P_j$. The rank budget gives $\sum_j m_j\le K$. Each $Q_j$ kills every branch assigned to site $j$. Applying all three complementary projections therefore removes the student entirely. Since orthogonal projection can only reduce the squared error,
\[
 \|\widetilde Y-\widetilde X\|_F^2
 \ge \|(Q_1\otimes Q_2\otimes Q_3)\widetilde Y\|_F^2.
\]
Why keep track of what remains after projection? If each $P_j$ kept the first coordinate, all three would capture the same $a_1^2$ units of squared norm. Adding the three amounts would count the most frequent label three times. We need a way to follow what survives the projections even when their directions mix several labels.

On the first two sites the target uses only the pairs $(h,h)$. Write $J e_h=e_h\otimes e_h$ and $D=\operatorname{diag}(a_1,\ldots,a_d)$. The target matrix with the third site labeling columns is $JD$. For any vector $v$ of coefficients on the pairs $(h,h)$, the squared length of $(Q_1\otimes Q_2)Jv$ is $v^\top Bv$, where
\[
 B=J^\top(Q_1\otimes Q_2)J .
\]
The map $J$ preserves lengths, and the projections can only shorten a vector. Thus $0\le B\le I$. The $h$th diagonal entry of $B$ is $(1-(P_1)_{hh})(1-(P_2)_{hh})$. Subtracting this product from one gives at most $(P_1)_{hh}+(P_2)_{hh}$. Summing over $h$ gives
\[
 \operatorname{tr}(I-B)\le m_1+m_2.
\]
We can now measure how much of the target survives. Flatten it with the third site labeling columns. After projection the matrix is $(Q_1\otimes Q_2)JDQ_3$. Its squared norm is $\operatorname{tr}(B DQ_3D)$, since $Q_3^2=Q_3$. Put $C=DQ_3D$ and list its eigenvalues $\nu_h$ in decreasing order.

The third projection alone leaves squared norm $\operatorname{tr} C$. How much more can the first two remove? In an eigenbasis of $C$, write $w_h$ for the diagonal entries of $I-B$. The amount removed is $\operatorname{tr}((I-B)C)=\sum_h w_h\nu_h$. Each weight lies in $[0,1]$ and their sum is at most $m_1+m_2$. Moving weight from a smaller eigenvalue to a larger one can only increase the sum. Even if we put all the available weight on the largest eigenvalues, we still have
\[
 \operatorname{tr}(BC)\ge\sum_{h>m_1+m_2}\nu_h.
\]
It remains to account for the third projection. Since $C=(DQ_3)(DQ_3)^\top$, we have $\nu_h=\sigma_h(DQ_3)^2$. Adding the missing matrix $DP_3$ to $DQ_3$ recovers $D$ while increasing the rank by at most $m_3$. In particular, adding $DP_3$ to a rank-$(h-1)$ approximation of $DQ_3$ gives an approximation of $D$ of rank at most $h-1+m_3$ with the same operator-norm error. Taking the best such approximation yields the interlacing bound $\sigma_h(DQ_3)\ge a_{h+m_3}$ when $h+m_3\le d$. Consequently
\[
 \operatorname{tr}(BC)
 \ge \sum_{h>m_1+m_2+m_3}a_h^2
 \ge Z\sum_{h>K}\lambda_h ,
\]
which proves \eqref{eq:weightedtail} after division by $Z$.

To attain the bound on paths, partition the first $\min(K,d)$ labels among the branches in disjoint sets $H_a$ of size at most $\min(u_a,v_a)$. Give each label in $H_a$ a distinct code on each wire of path $a$. Each endpoint checks that the code on its wire matches its observed label. The center checks that both codes represent its own label in $H_a$. Give unused codes zero weight. After summing over the codes, branch $a$ returns exactly $\mathbf1\{i=j=k\in H_a\}$. The student therefore misses only the omitted diagonal entries.
\end{proof}

For a relative squared error of at most $\eta$, with $0\le\eta<1$, the path student needs just enough capacity to remember the first labels whose combined share of matches reaches $1-\eta$. This sharpens the projection estimate of Section~\ref{sec:bound}. Following the singular values through the three projections lets us count each label only once, even when the labels have different weights.

For uniform inputs, $\lambda_h=1/d$ and the tail is $\max(0,1-K/d)$. At the other extreme let all three inputs have the same law, with probability $1/2$ on label 1 and $1/(2(d-1))$ on each remaining label. Then
\[
 \lambda_1=\frac{(d-1)^2}{1+(d-1)^2}.
\]
At $d=10$ this bird accounts for $81/82$ of all matches. Remembering it alone, with the rank-one table $e_1^{\otimes3}$, leaves relative squared error $1/82$. In general the error is $1/(1+(d-1)^2)$ and tends to zero even though every triple has positive probability. The lower bound vanishes exactly when $K$ reaches the support size of the conditional matching law. If $Z=0$, the target vanishes almost surely and there is no positive reference norm for the relative error.

\subsection{Correlated inputs with the same marginals}
\label{sec:correlated}

Suppose now that the person assembling a triple sometimes chooses the bird first and then draws all three items for that bird. The individual streams can look exactly as they did before. Does the same student still work?

For a general joint law $\pi$ the square root of the probability of a triple may no longer factor across sites. We can still compare the loss with that under a reference law $\mu$ if $\pi(z)\ge a\mu(z)$ on all triples and $\pi(z)\le b\mu(z)$ wherever $Y$ is nonzero, with $0<a\le b$. The first inequality bounds the numerator from below and the second bounds the denominator from above. Together they give
\[
 \mathcal E_\pi(X)\ \ge\ (a/b)\mathcal E_\mu(X).
\]
If $\pi$ omits a triple of positive $\mu$-probability, no positive $a$ works. Even with full support the ratio $a/b$ can be tiny. For the sampling rule just described, we can solve the additive prediction problem directly.

Let $U$ be uniform on all $d^3$ triples and $D_0$ uniform on the $d$ matched triples. With probability $\rho$ choose a single label for all three items. Otherwise sample them independently. This gives
\[
 \pi_\rho=(1-\rho)U+\rho D_0,\qquad 0\le\rho\le1.
\]
All three marginals are uniform for every $\rho$. With reference law $U$ the preceding estimate gives $a=1-\rho$ and $b=1-\rho+\rho d^2$ for $\rho<1$.

\begin{figure}[htbp]
\centering
\raisebox{0pt}[152.25507pt][0pt]{\includegraphics{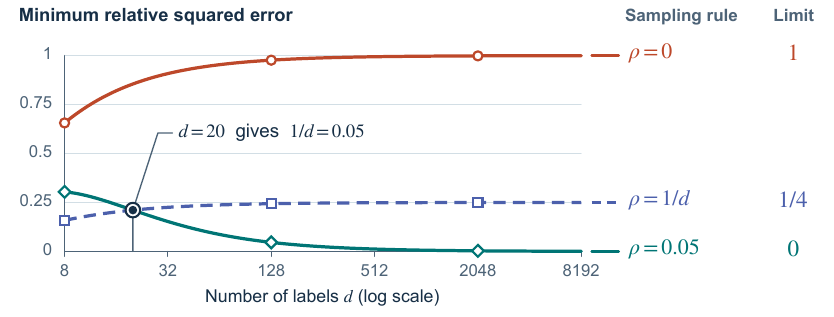}}
\caption{The same additive student class faces three different sampling rules. The individual labels are uniform in all three streams. When a single label is chosen for all three sites five percent of the time, the best relative squared error falls to zero in the limit. Choosing a common label with probability $1/d$ gives the dashed curve, which tends to one quarter. Equation~\eqref{eq:correlated} gives all three curves.}
\label{fig:dependence}
\end{figure}

For additive scores, moving probability mass to the diagonal suggests a simple adjustment to \eqref{eq:project}. Multiply every score by the same factor $c$. To see why this is enough, write $X^*$ for the optimum under $U$ and $\xi=3/d-2/d^2$ for its value at every diagonal entry. For any additive table $V$,
\[
 \mathbb E_U[X^*V]=\mathbb E_U[YV]=d^{-2}\mathbb E_{D_0}[V].
\]
The first equality says that the residual of the uniform fit is orthogonal to every additive score. The second uses the fact that $Y$ vanishes off the diagonal. On the diagonal $X^*$ is constant, so
\[
 \begin{aligned}
 \mathbb E_{\pi_\rho}[(Y-cX^*)V]
 &=\big[(1-\rho)d^{-2}(1-c)\\
 &\hspace{2em}+\rho(1-c\xi)\big]\mathbb E_{D_0}[V].
 \end{aligned}
\]
The bracket vanishes for the same $c$ whatever $V$ is. This makes the residual orthogonal to every additive table, so the best additive prediction is $c_\rho X^*$ with
\[
 c_\rho=\frac{\rho+(1-\rho)d^{-2}}
               {\rho\xi+(1-\rho)d^{-2}} .
\]
Since the residual is orthogonal to the fitted prediction, the squared norm recovered by the fit equals its inner product with $Y$. Only matches contribute to that inner product, and each receives score $c_\rho\xi$. Therefore
\begin{equation}
 \min_{X\ {\rm additive}}\mathcal E_{\pi_\rho}(X)
 =1-c_\rho\xi
 =\frac{(1-\rho)(1-\xi)}{1-\rho+\rho d^2\xi}.
 \label{eq:correlated}
\end{equation}
With independent inputs ($\rho=0$) the error tends to $1$. For any fixed $0<\rho<1$, it is asymptotic to $(1-\rho)/(3\rho d)$ and tends to zero, although every triple still has positive probability. At $\rho=1$ even the constant prediction $1$ is exact. The transition occurs at $\rho=c/d$ for fixed $c>0$, where the limiting error is $1/(1+3c)$. The model, target and three marginal distributions are identical in all these cases. Only the frequency with which the inputs occur together has changed (Figure~\ref{fig:dependence}).

\subsection{Exact rank, approximation and memory traffic in attention}

In the last example a single rescaling adjusted every score to the new distribution. An attention head first exponentiates each score and then rescales each row separately. Which of these two operations can raise the rank? Start with a head of dimension one. Take queries $q_i=i$ for $i=0,\ldots,n-1$ and keys $k_j=\ln j$ for $j=1,\ldots,n$. The score table $QK^\top$ has rank one when $n\ge2$. Exponentiating each entry gives successive powers of the column index,
\[
 E_{ij}=\exp(q_i k_j)=j^i,\qquad
 \det E=\prod_{1\le a<b\le n}(b-a)\ne0 .
\]
This is the Vandermonde determinant from Section~\ref{sec:erh}. Dividing each row by its positive sum multiplies the matrix on the left by an invertible diagonal matrix. The attention probabilities therefore have full rank $n$. Exponentiation alone produced the increase. The inputs grow with $n$. To ask how well a smaller matrix factorization can approximate these probabilities, we would also need the sizes of the singular values.

Taking logarithms of the row-wise softmax probabilities $P$ reverses the exponentiation. Each normalizing denominator contributes a constant along its row,
\[
 \ln P=QK^\top-b\mathbf1^\top,
 \qquad b_i=\ln\sum_j\exp\big((QK^\top)_{ij}\big).
\]
For head dimension $d$ the first term has rank at most $d$ and the second at most one. Hence $\Rk(\ln P)\le d+1$, a restriction related to the softmax bottleneck in language modeling~\cite{Softmax}. Even in a single head the raw scores, probabilities, log probabilities and output $PV$ can have different ranks. Which calculation determines the cost of running the head?

\begin{comparison}{Computational and representational questions about attention}{research1}
\small
\begin{tabularx}{\linewidth}{@{}L{.21\linewidth}Y Y@{}}
\toprule
Question & Quantity of interest & Starting point\\\midrule
Low rank? & Ranks and singular values of probabilities or their logarithms & The full-rank example and the bound on log probabilities above.\\
Less arithmetic? & Time to compute attention at a given error & Entry bounds and complexity assumptions in Alman and Song \cite{FastAtt}.\\
Less data movement? & Transfers between device memory and on-chip storage & Tiling and online normalization in FlashAttention \cite{Flash}.\\
All inputs? & Properties over the reals on a fixed computation graph & The translation in Section~\ref{sec:ai}.\\
\bottomrule
\end{tabularx}
\end{comparison}

The output $PV$ can be cheap to approximate even when the intermediate matrix $P$ has full rank. For example, Alman and Song use scores scaled as $QK^\top/d$. Under conditions including $d=O(\log n)$ and entries of $Q,K,V$ of magnitude $o(\sqrt{\log n})$, their algorithm achieves inverse-polynomial additive error in the maximum entry norm of $PV$ in near-linear time~\cite{FastAtt}. Table~\ref{tab:research1} distinguishes this arithmetic cost from the cost of moving entries between levels of memory. An implementation can save time by moving fewer entries even when it performs the same arithmetic.

\subsection{Sharing across tasks and routing among experts}

How much of one representation can a second task reuse? Suppose two tasks ask for $x_1$ and $2x_1$. A single shared coordinate serves both. If the second task asks for $x_2$ instead, an exact linear encoder needs two coordinates. In general, stack the task matrices $T_1,T_2$ vertically. The dimension of the row space of $\left[\begin{smallmatrix}T_1\\T_2\end{smallmatrix}\right]$ is the smallest width of an exact shared linear encoder. Indeed, if $T_i=A_iB$, every row of either map lies in the row space of $B$. Conversely, choose a basis of the combined row space as the rows of $B$ and let each $A_i$ read out the desired combinations.

With several modalities, a label may be shared by just a subset of tasks. To price it by the geometric width of those sites, we need to know who sees the label and which local maps each task can use. A tensor network makes these choices explicit. A list of pairwise cosine distances leaves them undetermined.

When a gate chooses how much to use each expert, we must also ask which inputs the gate can see. In Adaptive Hierarchical Representation Alliance (AHRA), Meng et al.~\cite[Section~3.5]{MengAHRA} use a gate that reads summaries from a shared expert and the individual modality experts to decide how much weight to give each one. A second gate combines the results across levels. A change in the image can therefore alter the weight given to the audio even when the recording stays the same. To draw a tensor network for this computation, we need to include the inputs to the gates as well as the outputs of the experts.

In a sparse mixture of experts a gate selects the experts for each input~\cite{MoE}. For a fixed linear combination we can apply \eqref{eq:branches}. If the coefficients factor into products of local features, we can absorb them into the local factors. A gate that sees all modalities, however, can compute three-way equality itself and send its single-bit answer to a trivial expert. The cost of such a system includes the routing computation, inter-device traffic and worst-case load as well as the total and active parameter counts.

\subsection{What happens to low bits when we average scores?}

Before we average the scores of several experts, consider how a device stores a single score. An unsigned eight-bit register with three fractional bits encodes $32.25$ as the integer $258$ before reduction. Only the low eight bits survive, leaving $2$, which represents $0.25$. We lost exactly $32$ even though $32.25$ already lay on the grid. This is wraparound.

Rounding to the nearest grid point of spacing $2^{-b}$ changes each entry by at most $2^{-b-1}$ in the absence of saturation. Over $D$ entries the Frobenius error is at most $\sqrt D\,2^{-b-1}$. Wraparound of a $w$-bit register changes the stored integer by $2^wk$ for some integer $k$. After rescaling, this becomes $2^{w-b}k$, so $q=w-b$ in \eqref{eq:two}. If $b$ grows as a fixed positive fraction of $w$, the ratio $b/q$ stays away from zero. Saturation clips to an endpoint and can destroy divisibility. Later real weights or nonlinearities can do the same to an intermediate error.

Now add $m$ separately stored arrays on the same grid. The triangle inequality bounds the total rounding error by $m\sqrt D\,2^{-b-1}$. With a common modulus, the sum of the wraparound errors still belongs to $2^{w-b}\mathbb Z$ entrywise. Averaging divides the guaranteed spacing by $m$. For $m=2^s$ we lose $s$ divisibility bits. For odd $m>1$ the error can even become nonintegral. To apply Section~\ref{sec:two} we therefore check the norm, denominator and branch count at the output, after normalization. What advantage can a narrow student gain if its final scores retain only the low bits?

\Needspace{10\baselineskip}
\readinggroup{V}{Neural computation}{What can a small network}{retrieve or verify?}
\section{Width limits for two competing retrieval routes}\label{sec:frontier}

A memory stores one value at each two-part address $(k,l)$. To look up $(2,3)$ we want to assign weight one to $(2,3)$ and zero to every other address. Two equality checks would do the job. One would compare the first field of the query with the first field of the address, and the other would compare the second fields.

Suppose the hardware pairs the fields differently. One bank of features compares the whole query with the whole address. The other pairs the first query field with the \emph{second} address field and vice versa. These are the same two ways of pairing four readings that we saw in the sensor example. Each bank can add many products of features. How many does it take to recover the lookup table? What changes if we read only the low bits of the sum?

The answer depends on how we read the memory. If we want the address alone, we can choose the highest score. If the next layer takes a weighted sum of the stored values, every score matters. Giving weight $1$ to the right address and $1/2$ to a wrong one retrieves half an unwanted value along with the right one. Let $U$ denote the table of returned scores and give each field $d$ possible values. For a uniform query $(i,j)$, the expected squared distance between the returned vector of weights and the desired one is
\[
 d^{-2}\sum_{i,j}\sum_{k,l}|Y_{ijkl}-U_{ijkl}|^2
 =\frac{\|Y-U\|_F^2}{\|Y\|_F^2},\qquad
 Y_{ijkl}=\mathbf1\{i=k\}\mathbf1\{j=l\}.
\]
Each of the $d^2$ target rows contains a single $1$, so $\|Y\|_F^2=d^2$. This error also measures the quality of the value we retrieve. Suppose the memory vector $z$ is independent of the query and satisfies $\mathbb E[zz^\top]=I_{d^2}$. A row error $e$ changes the retrieved value by $e^\top z$. Its mean squared effect is $\mathbb E(e^\top z)^2=e^\top I_{d^2}e=\|e\|_2^2$. Averaging over queries gives exactly the quantity above.

\subsection{Two ways to factor a table}

In each bank a \emph{channel} multiplies one feature of each pair of fields. For instance, the first bank might multiply an indicator for a class of queries by an indicator for a region of memory. Allow arbitrary real features and give the banks $m$ and $v$ channels, respectively. For a query $(i,j)$ and address $(k,l)$ the resulting score before decoding is
\begin{equation}\label{eq:twofamilies}
 X_{ijkl}=\sum_{a=1}^m A^a_{ij}B^a_{kl}
            +\sum_{c=1}^v C^c_{il}D^c_{jk}.
\end{equation}
Read the first sum as a matrix with query $(i,j)$ labeling a row and address $(k,l)$ labeling a column. Each product is an outer product, so the sum has rank at most $m$ across $ij\mid kl$. For the second sum put $(i,l)$ on the rows and $(j,k)$ on the columns instead. Its rank across $il\mid jk$ is at most $v$. Conversely, a rank factorization of either matrix supplies the features of the corresponding bank. The same factors serve all queries. The difficulty is that the two rank bounds refer to different arrangements of the same entries.

The widths count products. The storage space and the cost of reading the factors depend on the implementation. After a permutation of the sites, the allowed pairings give the crossing problem for restricted partitions posed by Naslund~\cite[Problem 12]{Naslund}. Exact constructions and bounds appear in~\cite{A01,PengCross}.

Now store the final score in the register from Section~\ref{sec:research}. It has $b\ge0$ fractional bits and $q\ge1$ integer bits. Require each entry of the sum $X$ to lie on the grid $2^{-b}\mathbb Z$, leaving the intermediate coefficients unrestricted. Scores that differ by a multiple of $2^q$ have the same low bits. The decoder chooses one representative of each returned entry. We measure relative \emph{norm} error, the square root of the mean squared error above,
\begin{equation}\label{eq:modloss}
 \epsilon=\frac{\|Y-U\|_F}{d},\qquad U=X+G,\qquad
 G\in 2^q\mathbb Z\quad\text{entrywise}.
\end{equation}
At $q=3$ the scores $1$ and $9$ have the same low bits. If the desired value is $1$, adding $-8$ to the second score recovers it exactly. We give the decoder this advantage at every entry by allowing it to choose the representative nearest the target. We call such a choice of representatives a \emph{lift}. A lower bound that holds even with access to the answer applies to every fixed decoding rule. To implement a construction we also need to specify the rule the device uses.

Modular sums occur in secure aggregation, and fixed-point products often undergo rescaling~\cite{SecureAgg,CrypTen}. To apply \eqref{eq:modloss} to a protocol with intermediate truncations, one must track their effects all the way to the final score.

\subsection{Shrinking one field while keeping the grid}\label{sec:minorcheck}

With just the first bank we could compare its rank bound $m$ with the $d^2$ independent rows of the target. A single product from the second bank can have rank $d^2$ in this arrangement. How can we reduce its rank while preserving the grid? One way is to delete rows and columns.

Restrict the first field of both query and address to the same set $I$ of $r$ labels and keep all $d$ choices for the second field. In the $ij\mid kl$ arrangement the target becomes $I_{rd}$. The first bank still has rank at most $m$. Each term $C^c_{il}D^c_{jk}$ of the second bank is now a Kronecker product of an $r\times d$ matrix and a $d\times r$ matrix up to column order. Each factor has rank at most $r$, so their product has rank at most $r^2$. The combined rank is at most $m+vr^2$.

Could deleting entries make the relative error much worse? Choose $I$ uniformly among the $r$-element subsets. Keeping an entry requires $i\in I$ and $k\in I$. Its survival probability is at most $r/d$, with equality when $i=k$. The expected squared error on the retained entries is therefore at most $(r/d)\epsilon^2d^2=\epsilon^2rd$. The restricted target has squared norm $rd$, so at least one choice of $I$ has relative norm error at most $\epsilon$. Every retained entry still lies on its original grid.

The size $r$ balances two effects. Shrinking the alphabet reduces the relative rank contributed by the second bank and increases that of the first. For the asymmetric example in Section~\ref{sec:routing}, take $m=d$, $v=1$ and $r=\lceil\sqrt d\rceil$. The ratio
\begin{equation}\label{eq:principal}
 \frac{m+vr^2}{rd}=\frac{m}{rd}+\frac{vr}{d}
\end{equation}
tends to zero. Without a modular correction, the singular values of the restricted identity give $\epsilon^2\ge 1-(m+vr^2)/(rd)$.

Can a modular correction rescue the two banks? The restricted target is an identity matrix, exactly the setting of Section~\ref{sec:rank-digits}. Even if the register keeps just one integer bit, the determinant estimate lets us answer this question for a whole range of widths.

\begin{proposition}[Retrieval with a fixed or growing modulus]\label{prop:fixedgrid}
Let $m,v$ be positive integers with $mv=o(d^2)$ as $d\to\infty$. If $q\ge1$ and $b/q$ stays bounded, the infimum of the relative error in~\eqref{eq:modloss} tends to one.
\end{proposition}
\begin{proof}
Suppose that for arbitrarily large $d$ the network improves on returning zero by a fixed margin, so $\epsilon\le1-\eta$ for some $0<\eta<1$. For each $r$ we can choose the restriction above with error at most $1-\eta$. Let $R$ denote the rank of the restricted $X$ \emph{before} decoding. With $b/q\le C$, the bound in Section~\ref{sec:rank-digits} gives
\[
 \frac{R}{rd}\ge (2\eta-\eta^2)\frac{q-\bits(2-\eta)}{q+b}
 \ge (2\eta-\eta^2)\frac{1-\bits(2-\eta)}{1+C}>0 .
\]
Here $q\ge1$ suffices because $\bits(2-\eta)<1$.

Now choose $r$ so that the two terms in~\eqref{eq:principal} are nearly equal. Exchanging $j$ and $l$ swaps the banks while preserving $Y$, both grids and the norm, so we may take $m\ge v$. Set $r=\lceil\sqrt{m/v}\rceil$. Since $\sqrt{m/v}\le\sqrt{mv}=o(d)$, eventually $r\le d$. Using $\sqrt{m/v}\le r\le2\sqrt{m/v}$ gives
\[
 \frac{R}{rd}\le\frac{m}{rd}+\frac{vr}{d}\le\frac{3\sqrt{mv}}d\longrightarrow0 .
\]
This contradicts the positive lower bound for every fixed margin $\eta$. Returning zero always gives error one.
\end{proof}

For $m=d$ and $v=1$ this sharpens the estimate of Section~\ref{sec:routing}. Write $m=d^{\rho+o(1)}$ and $v=d^{\sigma+o(1)}$. Then $\rho+\sigma<2$ implies $mv=o(d^2)$. On the line $\rho+\sigma=2$, smaller factors decide whether the determinant argument applies. Both $(\lfloor d/\log d\rfloor,d)$ and $(d,d)$ have exponents $(1,1)$. Only the first pair satisfies the product condition. With bounded $b/q$, Theorem~\ref{thm:routes} gives limiting error one for both.

\subsection{Simultaneous rank tests on every submatrix}\label{sec:pass}
What happens when both banks have at least $d$ channels? The term $vr/d$ in \eqref{eq:principal} is already at least $1$. We might try a more selective test. Arrange the four indices into rows and columns in any way, keep any subsets of those rows and columns, and compare the rank of the resulting submatrix with that of the target on the same entries. A rank below the target rank rules out exact equality over the reals. Could some choice of submatrix reveal such a deficit?

\begin{proposition}\label{prop:allcuts}
At widths $m=v=d$ a single integral choice of the parameters in~\eqref{eq:twofamilies} simultaneously reaches or exceeds every one of these target ranks over the reals.
\end{proposition}
\begin{proof}
We first build weights for each test separately. Then we will find one set of weights that works for all tests at once. Fix a test with target rank $r>0$ on its chosen submatrix. We need just one nonvanishing $r\times r$ minor of the student there. Tests with $r=0$ pass automatically.

If the cut splits at most one target pair, the full target rank is at most $d$. Up to reordering the rows and columns, the target consists of disjoint all-ones blocks and zero rows or columns. A nonsingular target minor of order $r$ therefore picks one entry from each of $r$ distinct blocks and is a permutation matrix. We can realize that minor by placing a $1$ at each of its $r$ marked positions and zeros elsewhere. Each of these single entries factors in the first bank.

If the cut splits both target pairs, the full target becomes the identity in suitable row and column orders. Exchanging $j$ and $l$ swaps the two banks, which have equal width, and preserves the target. We may therefore take the cut to be $ij\mid kl$. Identify the labels with residues modulo $d$. The second bank has room for one term per residue. Use it to form
\[
 X_{ijkl}=R_{il}\,\mathbf1\{i+l=k+j\pmod d\}
 =\sum_{t=0}^{d-1}R_{il}\,\mathbf1\{i+l=t\}\mathbf1\{k+j=t\},
\]
where the equalities inside the sum are also modulo $d$. Choose an integer matrix $R$ with no vanishing square minor. To see that such an $R$ exists, treat its entries as variables. The product of all square minors is a nonzero polynomial, and a nonzero polynomial cannot vanish on an entire integer grid.

Let $J$ be the set of address pairs common to the selected rows and columns. The target rank is $|J|$. In the principal submatrix of $X$ indexed by $J$, a nonzero entry requires $i-j=k-l$ modulo $d$. Grouping rows and columns by this difference gives a block diagonal matrix. Within each block, knowing $i$ determines the row and knowing $l$ determines the column. The block is therefore a square submatrix of $R$ up to order, with nonzero determinant. This gives the required minor of order $|J|$.

Each test has now singled out a minor whose determinant is nonzero for some choice of weights. Regard these determinants as polynomials in the same list of weights. Their product is a nonzero polynomial because there are only finitely many tests and each factor is a nonzero polynomial. Choose an integer point where the product is nonzero. At that point every chosen determinant is nonzero, so the same weights pass all tests.
\end{proof}

What did the tests actually establish? A single choice of weights supplies enough independent rows on every submatrix of the raw scores. A rank count leaves open whether those rows point in the right directions. Even the ordinary tensor rank, also called canonical polyadic rank, can match the target. A single product of two full-rank matrices already has tensor rank $d^2$, the same as $Y$. Expanding both matrices into rank-one terms gives the upper bound, and flattening across a cut that splits both factors gives the lower bound.

Could a low-degree polynomial identity detect a mismatch? Before imposing the grid, the model can place arbitrary real values on any $m+v$ or fewer coordinates and set everything else to zero, using one product per entry. A polynomial of total degree at most $m+v$ that vanishes on the model must vanish identically. Indeed, restrict it to the coordinates used by any one of its monomials. This leaves a polynomial that vanishes for all real values of those coordinates, so the chosen coefficient is zero. Even on the grid, the same proof works with arbitrary integer values since a polynomial vanishing on the entire integer grid vanishes identically. This observation leaves open higher-degree tests and inequalities coupling several cuts.

\subsection{The critical width under modular arithmetic}

Take $d=2^n$ and give each bank $\lfloor d^{6/5}\rfloor$ channels. Proposition~\ref{prop:allcuts} lets us meet all the rank bounds with $d$ channels per bank and leave the rest unused. Now give the banks all their channels and let them choose fresh weights to minimize the error after decoding. How much can they improve on returning zero? We will place both banks in one rectangle to test whether they can put their large entries at the right addresses.

Write $\mathcal E_n(m,v;b,q)$ for the infimum of \eqref{eq:modloss} over both banks and all allowed lifts. Predicting zero gives $\mathcal E_n\le1$. To compare widths across table sizes we measure $\log_2 m$ and $\log_2 v$ in units of $n$. A width of $d^{6/5}$ then has exponent $6/5$. The shifted crossing construction in~\cite[Theorem 4.1 and Corollary 6.2]{A01} gives exact fits on the boundary. We derive the converse for modular decoding by choosing the shape of the rectangle, applying the arithmetic comparison in~\cite[Theorems 5.8 and 8.1]{A02} and taking tensor powers of the error without changing the modulus.

\begin{theorem}[Width and precision for two routes]\label{thm:routes}
Let $d=2^n$, $b\ge0$, $q\ge1$ and $\rho,\sigma\ge0$. Suppose $\log_2 m\le \rho n+o(n)$ and $\log_2 v\le \sigma n+o(n)$, with $m,v\ge1$. If $\rho^2+\sigma^2<4$ and $b/q$ stays bounded, then $\mathcal E_n(m,v;b,q)\to1$. In particular, both bit counts may stay fixed.

For every point of the nonnegative arc $\rho^2+\sigma^2=4$ there are exact integer constructions of widths at most $d^{\rho+o(1)}$ and $d^{\sigma+o(1)}$. They require no modular correction. This achievability statement is the shifted crossing construction of~\cite[Theorem 4.1]{A01}.
\end{theorem}

\begin{figure}[htbp]
\centering
\includegraphics[width=\linewidth]{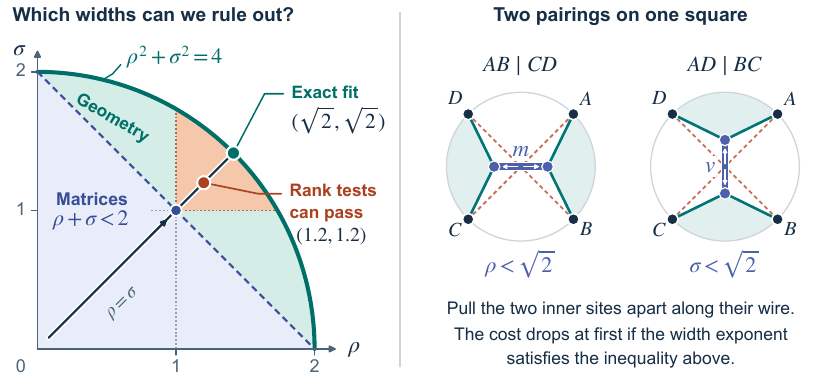}
\caption{Suppose $b/q$ stays bounded. Below the dashed line a determinant forces the best relative error to tend to one. A price comparison on a rectangle and tensor powers extend this limit to the entire open quarter disk, even at fixed precision. In the orange region both widths can reach $d$, so every coordinate rank test can pass. Exact constructions lie on the arc. At right, the target pairs opposite corners. Each bank groups adjacent corners around a wire of dimension $m$ or $v$.}
\label{fig:arc}
\end{figure}

Follow the diagonal $\rho=\sigma$ in Figure~\ref{fig:arc}. At $(1,1)$ we cross the line from Section~\ref{sec:minorcheck}. At $(6/5,6/5)$ the exponents add up to $2.4$, but their squares add up to only $2.88$. Even with a fixed register, the best relative error tends to one. One choice of weights passes every coordinate rank test before decoding, yet no choice retains a fixed advantage over returning zero.

The diagonal reaches the arc at $(\sqrt2,\sqrt2)$. This point minimizes the larger of the two exponents on the arc. Here exact recovery is possible with at most $d^{\sqrt2+o(1)}$ channels per bank. For a fixed $d$ the factor hidden in $d^{o(1)}$ still matters. If the first exponent stays at $1$, the second must reach at least $\sqrt3$ to sustain any fixed improvement as the table grows with bounded $b/q$. The construction on the arc returns binary scores, so an unsigned decoder works even for $q=1$. All of this cost comes from the two prescribed pairings. A single product using the missing pairing $(i,k),(j,l)$ would solve the problem at once.

\emph{The idea of the proof.}
Choose a rectangle in which both banks cost less than the target. Let $\bar\beta=\limsup b/(b+q)<1$. A single use of arithmetic comparison will give
\begin{equation}\label{eq:floor}
 \liminf_{n\to\infty}\mathcal E_n(m,v;b,q)
 \ \ge\ \frac{2^{1-\bar\beta}-1}{3}.
\end{equation}
To raise the bound to one, we take tensor powers of the error. The key is to keep the modulus fixed as we take more copies. After the proof we give a second argument by averaging that works when $q$ grows.

\needspace{5\baselineskip}\emph{Choosing the rectangle.}
Treating the $m$ products of the first bank as $m$ separate branches would charge us for adding them. Instead, let two internal sites share the index $a$ of a single product and sum over that index. One wire with $m$ possible labels then represents the whole rank factorization, following~\cite[Corollary 6.2]{A01}. We can choose where to put its endpoints. The second bank gets its own wire in the same rectangle.

Why does a circle appear in a question about widths? Start with the four corners at $(\pm c,\pm s)$ with $c^2+s^2=1$ and both internal sites at the origin. All four outer wires have length one. Move the two internal sites a small distance $x$ in opposite horizontal directions toward their respective pairs of corners. To first order each outer wire shortens by $cx$, saving $4ncx$ in all. The new central wire costs $2x\log_2 m$. Thus $2c>\rho$ guarantees a saving for small enough $x$ and large $n$. Moving vertically for the second bank gives the condition $2s>\sigma$. We can meet both conditions precisely when $(\rho,\sigma)$ lies inside the circle of radius two.

To make the savings equal for the two banks, write $\rho=2\cos\phi$ and $\sigma=2\sin\psi$, with both angles in $[0,\pi/2]$. On the circle the angles agree. Inside it we have $\psi<\phi$, so we can choose an angle strictly between the two. Taking the midpoint $\tau=(\phi+\psi)/2$ will give both banks the same saving. In the balanced case $\rho=\sigma$ the angles add to $\pi/2$, so $\tau=\pi/4$ and we get a square. Unequal widths change the aspect ratio. Set $c=\cos \tau$, $s=\sin \tau$ and put the four sites on the unit circle at
\[
 A=(c,s),\quad B=(c,-s),\quad C=(-c,-s),\quad D=(-c,s).
\]
The target has two wires of length $2$, each carrying $n$ bits. Hence $w(Y)=4n$. The rectangle has semiperimeter $\Delta=2(c+s)$.

For the first bank put internal sites at $(\pm x,0)$ with $0\le x\le c$. At the right site, the two exterior wires bring in $i,j$ and the internal wire supplies the index $a$ of size $m$. Use $A^a_{ij}$ as the local coefficients. At the left site use $B^a_{kl}$ in the same way. Summing over $a$ produces the first bank. Both internal sites have scalar outputs, so these contractions are allowed local maps. Each of the four exterior wires carries $n$ bits and the central wire has length $2x$. The total price is at most
\[
 4n\sqrt{(c-x)^2+s^2}+2x\log_2 m.
\]
Increasing $x$ shortens the four outer wires and lengthens the central one. After division by $4n$, the leading upper bound is $\sqrt{(c-x)^2+s^2}+x\cos\phi$. Its derivative vanishes at $x=c-s\cot\phi$, which lies in $[0,c]$ because $\tau<\phi$. Substitution gives
\[
 s/\sin\phi+x\cos\phi+o(1)
 =s\sin\phi+c\cos\phi+o(1)=\cos(\phi-\tau)+o(1).
\]
For the second bank interchange the axes and put the internal sites at $(0,\pm y)$ with $y=s-c\tan\psi$ in $[0,s]$. Its upper bound after division by $4n$ is $\cos(\tau-\psi)+o(1)$. By our midpoint choice the cosines agree and are strictly below one.

Give the two banks the same sites by putting scalars at their unused internal sites. This preserves the prices and the convex hull. The sum inequality~\eqref{eq:branches} charges at most $\Delta$ beyond the larger price for adding the two banks. If one bank vanishes we use the other's price alone. When $X=0$, each nonzero target entry has distance at least one from every multiple of $2^q$, so the error is at least one. For $X\ne0$ we obtain
\begin{equation}\label{eq:star}
 w(Y)-P(X)\ge gn-\Delta-o(n),\qquad
 g=4\big[1-\cos((\phi-\psi)/2)\big]>0 .
\end{equation}
For the literal width caps $m\le d^\rho,v\le d^\sigma$ the $o(n)$ loss can be dropped.

\emph{Why the price gap survives decoding.}
Write $Y=X+G+L$, where $G$ may be enormous but is divisible by $2^q$, and $L$ has relative norm $\epsilon$. Could these corrections erase a gap that grows linearly with $n$? Consider $b=q$, so $\beta=1/2$. On the right of~\eqref{eq:finite}, the contribution from $\beta$ alone is $(1/2)\cdot 2\cdot 4n=4n$, since the rectangle has diameter two and the table has $d^4$ entries. This allowance already covers the entire price of the target, even when the error is tiny.

We can see what the diameter estimate overlooks by gathering all four indices at the center. Each travels one unit and carries $n$ bits. At a cost of $4n$ a linear map there can produce \emph{any} table of this format, including either correction. The target itself already costs $4n$. The following form of the comparison keeps track of exactly this difference.

\begin{routelemma}[Two errors on the plane, {\cite[Theorems~5.8 and~8.1]{A02}}]\label{lem:fullprice}
Let $Y=\bigotimes_{\nu=1}^r D_{I_\nu}(d_\nu)$ be a product of shared labels on a finite set $S\subset\mathbb R^2$. Each support $I_\nu\subseteq S$ is nonempty and may repeat. The alphabet sizes $d_\nu$ are arbitrary positive integers. Group factors at the same site and put
\[
 \Delta=\Delta(S),\qquad w=w(Y)=\sum_{\nu=1}^r \Delta(I_\nu)\bits d_\nu .
\]
Fix $\mathbb R$ or $\mathbb C$ and let $P$ be the supremum of the ordinary compatible spectral prices on the whole plane over that field. For any decomposition $Y=Z+L+G$ into tables of the same format, suppose entrywise that
\[
 Z\in a^{-b}\mathbb Z,\qquad G\in a^q\mathbb Z
\]
for an even integer $a\ge2$ and integers $b\ge0$, $q\ge1$. Define
\[
 \epsilon=\|L\|_F/\|Y\|_F,\quad \alpha=\bits(1+3\epsilon),\quad
 \beta=b/(b+q),\quad \theta=1-\alpha-\beta .
\]
If $\theta>0$, then
\[
 \theta\,[w-P(Z)]\le \alpha K_L+\beta K_G+\Delta h(\theta,\alpha,\beta),
 \qquad h(p)=-\sum_i p_i\bits p_i ,
\]
where $0\log 0=0$, $K_0=0$ and $K_A=\max\{0,P(A)-w\}$ for $A\ne0$. Both $K_L$ and $K_G$ are at most the excess cost of gathering,
\[
 \chi=\min_{o\in\mathbb R^2}\sum_{\nu=1}^r(\bits d_\nu)
                   \sum_{x\in I_\nu}\|x-o\|-w .
\]
\end{routelemma}

Theorem~5.8 of the preprint supplies the modular plane required by its Theorem~8.1. We use the written proofs of these results. The formal checks listed in~\cite{L382} exclude the general tensor bounds. The table $Z$ can have any factorization. The condition $\theta>0$ is checked separately at each size.

For our rectangle take $a=2$, $Z=X$ and the field $\mathbb C$. The center gives $\chi=0$, so both excess costs vanish. For $\theta>0$ we obtain
\begin{equation}\label{eq:zerogather}
 \theta\,[w(Y)-P(X)]\le\Delta h(\theta,\alpha,\beta)
                  \le\Delta\bits 3 .
\end{equation}
The same cancellation for opposite terminals appears in~\cite[Corollary~8.5]{A02}. Labib~\cite[Hypothesis 3 and its derivation]{Labib} uses a related placement for a norm estimate. Here the cancellation also covers the divisible correction.

By~\eqref{eq:star} the gap grows at least linearly, so $\theta\le O(1/n)$ whenever it is positive. Thus $\alpha\ge1-\beta-O(1/n)$ in both cases. Solving for $\epsilon$ gives~\eqref{eq:floor} uniformly over the factors.

\par\medskip\noindent\phantomsection\label{sec:powerargument}\emph{Keeping the modulus fixed.}
An error of relative norm $0.9$ has a tensor square of relative norm $0.81$. Its twentieth power has relative norm about $0.12$. How can we bring this smaller error into the comparison without losing divisibility?

Move the correction to the target side. Write $V=Y-G$, so $V$ is integral, $V\equiv Y\pmod{2^q}$ and $V-L=X$. For two copies,
\[
 V\otimes V-L\otimes L=X\otimes L+V\otimes X .
\]
Each term on the right contains one copy of $X$. Gathering pays for the other factor, whatever its entries. Our next lemma extends this argument to any number of copies whenever gathering has zero excess cost.

\begin{routelemma}[Amplification at fixed modulus]\label{lem:fixedpower}
Use the setup of Lemma~\ref{lem:fullprice} with $a=2$, $Z=X$, $\chi=0$ and $\Delta>0$. Suppose $\epsilon<1$ and put $\Lambda=w-P(X)$. For every integer $k\ge1$, let
\[
 t_k=\frac{q}{kb+q},\qquad \alpha_k=\bits(1+3\epsilon^k).
\]
Whenever $\alpha_k<t_k$,
\begin{equation}\label{eq:powerentropy}
 (t_k-\alpha_k)(\Lambda-\Delta\bits k)
 \le\Delta h(t_k-\alpha_k,\alpha_k,1-t_k).
\end{equation}
\end{routelemma}
\begin{proof}
Group corresponding sites of the $k$ copies. Each alphabet size becomes $d_\nu^k$. The sites and $\Delta$ stay fixed. Both the target price and the cost of gathering at any given point scale by $k$, so the new excess is $k\chi=0$.

With $V=Y-G$ define
\[
 G_k=Y^{\otimes k}-V^{\otimes k},\qquad
 Z_k=V^{\otimes k}-L^{\otimes k}.
\]
Then $Y^{\otimes k}=Z_k+G_k+L^{\otimes k}$. Congruences multiply, so $G_k$ is divisible by $2^q$. Since $L=V-X$ lies on $2^{-b}\mathbb Z$, the table $Z_k$ lies on $2^{-kb}\mathbb Z$. The last term has relative norm $\epsilon^k$ because Frobenius norms multiply. Both $X$ and $Z_k$ are nonzero. Otherwise each one in the corresponding target would be at distance at least one from the divisible correction, contrary to $\epsilon<1$.

Replace one factor at a time to obtain
\[
 Z_k=\sum_{j=0}^{k-1} V^{\otimes j}\otimes X\otimes L^{\otimes(k-1-j)} .
\]
Each fixed compatible price adds on products. Gathering bounds the price of each nonzero factor $V$ or $L$ by $w$. Thus every nonzero term costs at most $(k-1)w+P(X)$. Apply the sum rule~\eqref{eq:branches} and then take the supremum to get
\begin{equation}\label{eq:powergap}
 kw-P(Z_k)\ \ge\ \Lambda-\Delta\bits k .
\end{equation}
Lemma~\ref{lem:fullprice} applies at bit counts $(kb,q)$, with both excess costs zero. Substituting~\eqref{eq:powergap} gives~\eqref{eq:powerentropy}.
\end{proof}

\begin{proof}[Proof of Theorem~\ref{thm:routes}]
The two prescribed pairings give the gap $\Lambda$ in~\eqref{eq:star}. From here on we use only this gap and the grids. In particular, $Z_k$ need not have a two-bank representation.

Fix $k$ and take $n$ large enough that $\Lambda>\Delta\bits k$. For $\epsilon<1$, Lemma~\ref{lem:fixedpower} and $h\le\bits 3$ give
\[
 \alpha_k\ge t_k-\frac{\Delta\bits 3}{\Lambda-\Delta\bits k}.
\]
This holds automatically if $\alpha_k\ge t_k$. For $b/q\le C$ the first term is at least $1/(1+kC)$, and the fraction tends to zero uniformly over the admissible tables. Errors of one or more already exceed the resulting lower bound. Hence
\begin{equation}\label{eq:rootfloor}
 \liminf_{n\to\infty}\mathcal E_n(m,v;b,q)
 \ \ge\ \left(\frac{2^{1/(1+kC)}-1}{3}\right)^{1/k}.
\end{equation}
Now let $k$ grow. The expression inside the parentheses is at least $(\ln 2)/(3(1+kC))$, whose $k$th root tends to one. Returning zero gives the matching upper bound. This proves the limit even for a single integer bit.

\emph{Exact recovery on the circle.}
For positive $\rho,\sigma$ on the arc, take both alphabet exponents equal to one and shift $\delta=\rho^2-2$ in~\cite[Theorem 4.1]{A01}. The integral crossing construction has two rank exponents $\sqrt{2+\delta}=\rho$ and $\sqrt{2-\delta}=\sigma$. Its two alphabet sizes are $2^{N+o(N)}$. For $d=2^n$ choose the first $N$ for which both sizes are at least $d$. For any fixed $0<\xi<1$ and large $n$, an index below $(1-\xi)n$ gives too few symbols, whereas $\lceil(1+\xi)n\rceil$ gives enough in both alphabets. Hence $N/n\to1$. Restrict both ends of each wire to the first $d$ symbols. This preserves integrality and cannot increase either rank. At either endpoint of the arc enumerate all $d^2$ matches in one bank and set the other to zero.
\end{proof}

\emph{Averaging when the register grows.}
When $q\to\infty$, averaging gives another way to raise~\eqref{eq:floor} to one. Suppose $\epsilon\le1-\eta$ along a subsequence for some fixed $\eta>0$. Averaging transformed copies of the decoded table preserves the part aligned with the target while the remaining errors tend to cancel. A fixed number of copies and a fixed number of extra bits will suffice.

Put $a=\langle U,Y\rangle/\|Y\|_F^2$. This is the mean score on the correct addresses. Cauchy--Schwarz gives $|a-1|\le\epsilon$, hence $\eta\le a\le2$, and the triangle inequality gives $\|U\|_F\le2\|Y\|_F$.

As in the three-way matching argument, apply a uniform signed permutation to both ends of one target wire and an independent one to both ends of the other. Write $T$ for this combined action. It preserves $Y$, both grids and both matrix ranks. If $i\ne k$, the signs at the two ends of the first wire are independent and have mean zero. The same holds on the other wire if $j\ne l$. On correct addresses the signs occur in identical pairs and multiply to one. The permutations then spread each matching entry uniformly over the diagonal. Thus $\mathbb E[TU]=aY$.

The signed permutations come from the proof of~\cite[Theorem 8.3]{A02}. Here we must also control the denominators. Dividing by $a$ would give the right mean but could take us off the grid. Round $1/a$ to the nearest nonnegative multiple $f$ of $2^{-h_0}$. Then $|1-fa|\le2^{-h_0}$ and $f\le2/\eta$. For $2^z$ independent actions put $U'=f2^{-z}\sum_jT_j U$. The squared bias is at most $2^{-2h_0}$ in relative units. Independence divides the variance by $2^z$. Using $f\le2/\eta$ and $\|U\|_F/\|Y\|_F\le2$ gives
\begin{equation}\label{eq:amplify}
 \mathbb E\frac{\|U'-Y\|_F^2}{\|Y\|_F^2}
 \le 2^{-2h_0}+16\,2^{-z}/\eta^2 .
\end{equation}
Choose fixed nonnegative integers $h_0,z$ so the last bound is smaller than the square of the positive floor in~\eqref{eq:floor}. At least one choice of the random actions achieves this bound. Apply the same linear operation to $X$ and $G$ separately. The sum uses at most $2^z$ times as many channels per bank. Each division by two adds one fractional bit to the first grid and removes one divisibility bit from the second. Hence we may take
\[
 b'=b+z+h_0,\quad q'=q-z-h_0,\qquad
 \frac{b'}{b'+q'}=\beta+\frac{z+h_0}{b+q}.
\]
Since $q\to\infty$, eventually $q'\ge1$ and the limiting upper fraction stays the same. Multiplication of both widths by a constant also leaves the exponents unchanged. The improved tables would violate~\eqref{eq:floor}. We conclude that the optimal error converges to one. For fixed $q$, however, the division by $2^{z+h_0}$ can use up every divisibility bit.

\subsection{Finite alphabets and numerical bounds}

How large an alphabet must we reach before the proof rules out an exact fit? Take equal exponents $\rho=\sigma=a<\sqrt2$. The normalized gap coefficient in~\eqref{eq:star} is $g/\Delta=\sqrt2-(a+\sqrt{4-a^2})/2$. For the literal width caps $m,v\le d^a$, put $z_n=ng/\Delta-1$. As soon as $z_n>0$, an exact modular fit is impossible. Indeed, $X=Y-G$ would then be integral, so we could set $b=0$ at zero error. Equation~\eqref{eq:zerogather} would force the price gap to vanish or be negative.

At $a=6/5$ this argument first rules out an exact fit at $n=71$. How far must the best fit fall short? Table~\ref{tab:prices} shows what we can guarantee when the two bit counts are equal.

\begin{comparison}{Lower bounds on relative norm error for $b=q$. The last row of each group gives the number of copies used in the preceding row.}{prices}
\small\setlength{\tabcolsep}{5pt}
\begin{tabular}{@{}rlrrrrr@{}}\toprule
 &&\multicolumn{5}{c}{Bits per label $n$, with $d=2^n$}\\
\cmidrule(lr){3-7}
Exponent & Comparison & 32 & 64 & 128 & 256 & 512\\\midrule
$1$ & One copy &0&0.00092&0.05261&0.09929&0.12123\\
    & Selected power &0&0.00092&0.12566&0.73293&0.99338\\
    & \textit{Copies $k$} &1&1&3&26&2036\\[2pt]\midrule
$6/5$ & One copy &0&0&0&0.00986&0.06614\\
      & Selected power &0&0&0&0.00986&0.23902\\
      & \textit{Copies $k$} &1&1&1&1&4\\\bottomrule
\end{tabular}
\end{comparison}
For $k$ copies let $t=t_k=1/(1+k)$, since $b=q$. By~\eqref{eq:powerentropy} and $\Lambda/\Delta\ge z_n$, we seek the least $x\in[0,t]$ satisfying
\[
 (t-x)(z_n-\bits k)\le h(t-x,x,1-t).
\]
For $x<t$ the entropy divided by $t-x$ increases with $x$, so bisection suffices. The error is at least $[(2^x-1)/3]^{1/k}$. We round down to five decimals.

At exponent $6/5$ and $512$ bits, four copies raise the guarantee from $0.06614$ to $0.23902$. The copies enter only in the proof. The register stays the same. A zero means the displayed estimate supplies no positive bound at this precision.

\subsection{How many fractional bits could change the limit?}\label{sec:precision-exponent}

Can a slowly increasing ratio $b/q$ rescue a narrow memory? Here the exact entropy in~\eqref{eq:powerentropy} matters. Replacing it by $\bits 3$ would lose too much when $t_k$ is small.

\begin{corollary}[Growth of the precision budget]\label{cor:precision}
Suppose the widths satisfy the bounds in Theorem~\ref{thm:routes} with $\rho^2+\sigma^2<4$. With $g$ and $\Delta$ from~\eqref{eq:star}, the best relative error tends to one whenever
\[
 \limsup_{n\to\infty}\frac{\bits(1+b/q)}{n}<\frac{g}{\Delta}.
\]
In particular, this holds for $1+b/q=d^{o(1)}$, including every polylogarithmic ratio.
\end{corollary}
\begin{proof}
Suppose some admissible tables have error at most $1-\eta$ along a subsequence, with fixed $0<\eta<1$. Lemma~\ref{lem:fixedpower} holds at each finite size, so we can take $k=n^2$ and put $t=t_k=1/(1+kb/q)$. Now $\alpha_k\le 3(1-\eta)^k/\ln 2$, while $1/t$ grows at most exponentially in $n$. Hence $u=\alpha_k/t\to0$.

The entropy in~\eqref{eq:powerentropy} is the cost of two choices. We first select the divisible term or its complement. Within that complement we select the small error or the main term. Thus it equals $h_2(t)+t h_2(u)$, where $h_2$ is binary entropy. For large $n$ we have $u<1$. Dividing~\eqref{eq:powerentropy} by $\Delta t$ gives
\[
 (1-u)\left(\frac{\Lambda}{\Delta}-\bits k\right)
 \le \frac{h_2(t)}t+h_2(u)
 \le \bits(e/t)+1 .
\]
The last step uses $-(1-t)\ln(1-t)\le t$. By~\eqref{eq:star}, the left side divided by $n$ has limit inferior at least $g/\Delta$. On the right, $1/t\le k(1+b/q)$ and $\bits k=o(n)$, so the limit superior after division by $n$ is strictly smaller. This is a contradiction.
\end{proof}

\Needspace{7\baselineskip}
\section{Two equivalent real encodings with opposite modular errors}
\label{sec:codes}

In the lookup problem we represented each query by a choice of address. Could we retrieve the same information more cheaply in a different basis? Start with a single query bit and a single address bit. Their equality table is the identity matrix. Replace its rows by their sum and their difference. The result is the matrix of signs
\[
 \begin{pmatrix}1&1\\1&-1\end{pmatrix},
\]
where the only negative entry occurs when both bits are $1$. Dividing this matrix by $\sqrt2$ gives an orthogonal matrix. Its columns point along the sum and difference directions.

Apply the same change of basis to every bit of a longer word. Over the reals we can absorb the transformation into the factors of our two banks. For a register that reads only the low bits, the signs have an extra property. The sign for two bits $x,y$ is $1-2xy$. When we multiply many such expressions, every choice of a term $-2xy$ contributes another factor of two. Enough factors make an entire term disappear from the register.

\subsection{A change of basis that keeps both tables integral}

An orthogonal change of basis would normally introduce fractions. We want integer entries on both sides of the comparison. For one bit we can cancel the factor $1/\sqrt2$ by applying the same orthogonal transformation to two identical copies of a number $u$. Their normalized sum is $\sqrt2\,u$ and their difference is zero.

To repeat this for each bit, write a label as an $n$-bit word, set $d=2^n$, and give each query field a spare $n$-bit field. The four sites now hold $(i,a),(j,b'),k,l$. We reserve $b$ for the number of fractional bits. Define two tables,
\begin{equation}\label{eq:codepair}
\begin{aligned}
 W_{(i,a),(j,b'),k,l}&=\mathbf1\{i=k\}\mathbf1\{j=l\},\\
 T_{(i,a),(j,b'),k,l}&=\mathbf1\{a=b'=0\}(-1)^{i\cdot k+j\cdot l}.
\end{aligned}
\end{equation}
Here $i\cdot k$ is the sum modulo two of the products of corresponding bits. The first table ignores $a,b'$. It repeats the original lookup for all $d^2$ choices of the spare fields. The second table is zero unless $a=b'=0$. For those queries every address receives a sign. Each table has $d^4$ nonzero entries of absolute value one. We measure the relative Frobenius error over all entries, including the zeros.

\begin{figure}[htbp]
\centering
\raisebox{0pt}[90.77194pt][0pt]{\includegraphics{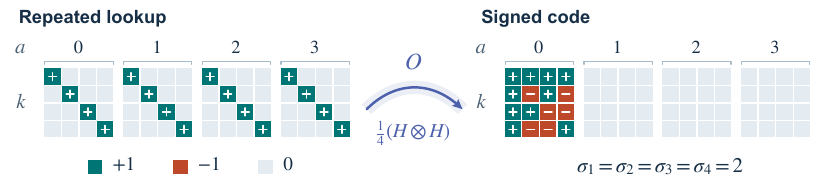}}
\caption{One factor of~\eqref{eq:codepair} at $d=4$. Rows index $k$ and columns group the four labels $i$ by the spare field $a$. The four identical copies of the identity on the left become a single block of signs on the right. The two matrices have exactly the same singular values.}
\label{fig:walsh}
\end{figure}

To pass from one table to the other, let $H_{ik}=(-1)^{i\cdot k}$, the Walsh matrix. Two different rows disagree on exactly half their entries. Indeed, flipping a bit of $k$ at which the row labels differ reverses the sign of their product. Thus $HH^\top=dI$ and $O=(H\otimes H)/d$ is orthogonal. Apply $O$ to a single query site. Summing over the old query $x$ and the spare field $c$ gives
\[
 \frac1d\sum_{x,c}(-1)^{i\cdot x+a\cdot c}\mathbf1\{x=k\}
   =(-1)^{i\cdot k}\mathbf1\{a=0\}.
\]
At $a=0$ all $d$ choices of $c$ contribute the same sign, canceling the denominator $d$. At every other $a$ the signs cancel in pairs. Figure~\ref{fig:walsh} shows the result. Applying $O$ at both query sites takes $W$ to $T$.

Orthogonal changes of basis act on the rows and columns of every flattening, so they preserve its singular values. At either query site we can absorb the change of coordinates into the corresponding factors of~\eqref{eq:twofamilies}. Its inverse works in the same way. At fixed widths, every real fit to $W$ therefore gives a real fit to $T$ with the same error, and conversely.

\subsection{Why the signed table needs so few channels}

To see how signs reduce the width, take two bits on each side and put $p=x_1y_1$, $r=x_2y_2$. The sign for this pair of words factors as
\[
 (1-2p)(1-2r)=1-2p-2r+4pr.
\]
Modulo four we can drop $4pr$ entirely. What remains is a constant and one term per bit. For longer words, the same expansion gives a short formula for the signed table $T$. Each copy of the lookup table in $W$ still has to satisfy the width bound from Theorem~\ref{thm:routes}.

\begin{proposition}[Same spectra, different attainable errors]\label{prop:codes}
Use widths $m=v=\lfloor d^{6/5}\rfloor$ and bit counts $2\le q=b\le\lfloor n/16\rfloor$ in the same model for both targets. For all sufficiently large $n$ the minimum relative modular error of $T$ equals zero, while the infimum for $W$ tends to one as $n\to\infty$.
\end{proposition}
\begin{proof}
Fix the spare fields $a,b'$ in $W$. This leaves exactly the lookup table $Y$ with the same two banks and both grids intact. Each of the $d^2$ slices has the same target norm, so the overall squared relative error is the average of their squared relative errors. Theorem~\ref{thm:routes} applies to every slice since $2(6/5)^2<4$ and $b/q=1$. The same lower bound $\mathcal E_n(m,v;b,q)$ holds on every slice, even if we allow separate weights on each. It tends to one. The zero prediction attains one on the full table.

For $T$ we give an explicit integer construction. Concatenate the two query words into $x=(i,j)$ and the two address words into $y=(k,l)$. Each now has $2n$ bits. Expanding one factor per bit gives
\begin{equation}\label{eq:walshlift}
 (-1)^{x\cdot y}
 =\prod_{r=1}^{2n}(1-2x_ry_r)
 =\sum_{S\subseteq[2n]}(-2)^{|S|}
  \bigg(\prod_{r\in S}x_r\bigg)\bigg(\prod_{r\in S}y_r\bigg).
\end{equation}
The coefficient of a subset $S$ contains $|S|$ factors of two, so every term with $|S|\ge q$ vanishes modulo $2^q$. Each remaining term factors into a function of the query and a function of the address. Multiply the query factor by the two zero-field indicators. Each retained subset now needs just one channel in the first bank. With $h_2$ denoting binary entropy, the channel count satisfies
\[
 \sum_{r=0}^{q-1}\binom{2n}{r}
 \le 2^{2n h_2(1/32)} < d^{0.402}.
\]
For the binomial bound, include each bit in a random set independently with probability $1/32$. Each particular set of size at most $2n/32$ then has probability at least $2^{-2nh_2(1/32)}$. Their probabilities sum to at most one. Thus the construction fits well within the first bank's width and uses integer coefficients. For $q\ge2$, returning the centered residue in $[-2^{q-1},2^{q-1})$ recovers each of the three possible values $-1,0,1$ exactly.
\end{proof}

Take $q=b=\lfloor n/16\rfloor$. At $n=32$ we have $q=2$ and just $65$ channels, one constant and one for each of the $64$ bit positions. On the active fields the expression is $1-2\sum_r x_ry_r$. When the two words both have a one in exactly three common positions, the expression yields $-5$, whose centered residue modulo four is $-1$. More generally the output before reduction for $j$ overlapping ones is $\sum_{r<q}(-2)^r\binom{j}{r}$. Checking $0\le j\le 2n$ covers every input. At $n=32,48,64$ the channel counts are $65$, $4\,657$ and $349\,633$, respectively. These are finite constructions for $T$. The conclusion about $W$ concerns growing $n$.

Suppose an algorithm receives only the lists of singular values of all the flattenings. It sees identical lists for the two tables, so it must give them the same error estimate. The optimal errors approach opposite ends of $[0,1]$. Any fixed additive tolerance below $1/2$ therefore fails on at least one table for large enough $n$. The same argument applies to real tensor ranks and distances to real model classes invariant under these local maps.

Where did the two calculations diverge? For $T$ we need only one fit. Each extra position in $S$ contributes a factor of two in~\eqref{eq:walshlift}, so the short expansion works. For $W$, the price comparison in Theorem~\ref{thm:routes} bounds the error of \emph{every} factorization and \emph{every} lift at these widths. The missing information is the orientation of the table relative to the integer grid. We can recover it from the entries or from a singular value decomposition that includes the singular vectors.

\subsection{Trading fractional bits for width}

The signed table is cheap because most terms vanish in the low bits. Can we also make the original lookup table $Y$ cheap by keeping more fractional bits? A variant of the rank-one example in Section~\ref{sec:two} suggests how. Consider the matrix
\[
 \begin{pmatrix}1&2^{-q}\\2^q&1\end{pmatrix}.
\]
The lower-left entry disappears modulo $2^q$, while the upper-right entry is small in ordinary magnitude. Only the two desired diagonal entries remain large after decoding.

To repeat the construction on a longer diagonal, write $Y$ as the identity of size $N=d^2$ in the first arrangement. Divide its diagonal into blocks of length $L$, with the last block possibly shorter. Within each block, index rows and columns starting at zero and set
\[
 X_{uv}=2^{q(u-v)}=2^{qu}2^{-qv}.
\]
Set entries between blocks to zero. Each block factors as an outer product, so the construction uses $\lceil N/L\rceil$ channels and $b=q(L-1)$ fractional bits. Below the diagonal every entry vanishes modulo $2^q$. Above the diagonal each row contributes at most the sum of a geometric series of squared errors. For $q\ge2$, centered decoding gives
\[
 \frac{\|Y-U\|_F^2}{\|Y\|_F^2}
 \le \sum_{r\ge1}2^{-2qr}=\frac{1}{2^{2q}-1}.
\]
An integer implementation multiplies $2^{qu}$ by $2^{b-qv}$ modulo $2^{b+q}$ and restores the scale $2^{-b}$ at the end. Choosing $L=d$ gives only $d$ terms and vanishing error as $q\to\infty$. The saving costs $b/q=d-1$. Thus no lower bound tending to one can hold for every rate of growth of $b/q$.

How much precision suffices at the point $(6/5,6/5)$ in Figure~\ref{fig:arc}? Set $m=v=\lfloor d^{6/5}\rfloor$, keep $q=2$ and choose $L=\lceil d^2/m\rceil$. Then $\lceil d^2/L\rceil\le m$. The first bank alone attains relative error at most $1/\sqrt{15}$ with $b/q=L-1=d^{4/5+o(1)}$. By Corollary~\ref{cor:precision}, if $1+b/q=d^{\gamma+o(1)}$ with $\gamma<\sqrt2-7/5$, even both banks together have limiting error one. The two exponents leave a large gap.

For one bank alone, Section~\ref{sec:rank-digits} requires at least $(1-o(1))Nq/(q+b)$ terms for vanishing relative error, since $\log_2(1+\varepsilon)/q\to0$ even for fixed $q\ge1$. With $b=q(L-1)$ the lower bound is $(1-o(1))N/L$. When $q$ grows and $L$ divides $N$, the blocks attain this scale.

\subsection{Designing a task-preserving code}

Suppose we need the original lookup scores. Can we encode the query, compute the signs cheaply and transform the answer back? Each inverse Walsh map contributes a denominator $d$. Before decoding, the two inverse maps can spread a single correction of size $2^q$ into entries of magnitude $2^q/d^2=2^{q-2n}$, consuming $2n$ divisibility bits. Decoding first recovers the signs exactly. We must then pay for the many queries in the signed basis that may be needed to reconstruct one original query.

One way to limit the cost of the inverse is to permute the coordinates at each site and change some signs. Such transformations preserve both grids, the Frobenius norm and both widths in either direction. They leave the optimal error unchanged. The Walsh map, at the other extreme, mixes every coordinate at a query site. Between these extremes we could work with small blocks and track the denominators of each transform. How small can the blocks be while still giving a lasting advantage once we count the cost of the inverse transform?

To test a proposed code, fix the precision, address distribution and allowed pairings. Compare direct lookup, truncated singular value decomposition, the best fit obtained with two banks at the chosen widths, the block construction and the polynomial features from~\eqref{eq:walshlift}. Measure the error in the returned vector \emph{in the original coordinates}. The top-ranked address can be correct even when that error is large. Recording storage in bits, peak accumulator width and entries read per query would show how much of the saving remains after encoding and decoding.

\Needspace{7\baselineskip}
\section{What two attention positions can verify}\label{sec:head}

The lookup example separates two questions about a vector of scores. We can identify the highest score even when the vector itself is a poor approximation. What if two scores tie? Then an arbitrarily small perturbation can change the answer. Return to the two-position head in Section~\ref{sec:ai}. At a score difference of $\ln 3$ the first position receives exactly three quarters of the weight. Write $t=2x$ for the difference and put $z=e^t$. The threshold equation becomes $z/(1+z)=3/4$, or simply $z=3$.

That substitution removed the exponential. Now let the first position carry a value $x$ supplied by the input. Its contribution becomes $xz/(1+z)$. The same input can now appear both inside and outside the exponential. We will use this dependence to check an entire arithmetic computation with a collection of heads.

\subsection{The question a verifier must answer}

Let $u\in\mathbb R^p$ be the input. Each head chooses a score $t(u)$ and a value $v(u)$, both affine functions with rational coefficients. Give the two positions scores $(t,0)$ and values $(v,0)$. The output at the first position is
\[
 H(t,v)=\frac{ve^t}{1+e^t}=v\sigma(t).
\]
Here $\sigma(t)$ is the weight assigned to the first position. To implement the formula with dot-product attention, use tokens $(1,u)$ and $0$. The key projection reads the leading coordinate. The query and value projections read $t$ and $v$ at the first token. With scalar heads the usual scale factor is one.

Run the heads in parallel and form a vector $F(u)$ by taking rational affine combinations of their outputs. The readout sees $u$ only through the heads. Given the coefficients, does there exist an input for which \emph{all} coordinates of $F(u)$ vanish? For example, if each coordinate is the difference between two scores, the question asks whether every specified pair can tie at the same input. Requiring all the heads to share an input lets us check several equations at once.

\subsection{Eliminating exponentials when the values are constant}

Start with a score $t=(u_1-2u_2)/3$. If we put $z_1=e^{u_1/3}$ and $z_2=e^{u_2/3}$, then $e^t=z_1/z_2^2$. A head with value $1$ returns $z_1/(z_1+z_2^2)$. Asking whether this equals $3/4$ gives the polynomial equation $z_1=3z_2^2$ with both variables positive. The same substitution turns an input constraint such as $u_1\le u_2$ into $z_1\le z_2$.

Suppose every $v$ is constant and the allowed inputs form a rational polyhedron, an intersection of finitely many linear inequalities with rational coefficients. Choose a common positive denominator $D$ for all score slopes and all coefficients of the input variables in those inequalities. The change $z_j=e^{u_j/D}$ sends $\mathbb R^p$ bijectively onto the positive orthant. For a score $a^\top u+b$ and a constraint $c^\top u\le h$ it gives
\[
 e^{a^\top u+b}=e^b z^{Da},\qquad
 c^\top u\le h\quad\Longleftrightarrow\quad z^{Dc}\le e^h ,
 \qquad z^k=\prod_j z_j^{k_j}.
\]
Every denominator we have introduced is positive. Clearing fractions and negative powers therefore preserves both equalities and inequalities.

The equations are now polynomial in the new variables. Some coefficients still involve numbers such as $e^{1/3}$. Take a common denominator $M$ for the offsets $b,h$. Each of their exponentials is an integer power of $\xi=e^{1/M}$. We can leave this single number unspecified until the last step.

For example, when does $z^2-\xi z+1=0$ have a positive real root? The two roots have product one, so they are both positive precisely when they are real with positive sum. It suffices to check $\xi^2-4\ge0$ and $\xi>0$. The variable $z$ has disappeared. Quantifier elimination over real closed fields does this systematically. After clearing negative powers, we can replace the question about the existence of $z$ by finitely many sign tests for polynomials in $\xi$ with rational coefficients.

If all the coefficients vanish, the sign test returns zero. Otherwise the polynomial cannot vanish at $\xi$, since $\xi^M=e$ is transcendental. Approximate its value by successively narrower rational intervals. Eventually an interval lies entirely on one side of zero. This gives a terminating test even when the original input set is unbounded.

The substitution follows Ivanov et al.~\cite[Theorem 3.3]{Verisig}. Keeping $\xi$ as a parameter allows exponentiated endpoints and biases to be irrational. With effectively specified algebraic offsets we can keep their exponentials as separate parameters. A final sign test then involves a rational linear combination of exponentials of algebraic numbers. Combine identical exponents and drop zero coefficients. The Lindemann--Weierstrass theorem makes any remaining nonempty sum nonzero, so interval evaluation again terminates. Both procedures use rational slopes. The constant-value case therefore has a decision procedure independent of Schanuel's conjecture.

\subsection{How one layer checks many gates}

If a head carries an input value $u_j$, the same substitution turns the value into $D\ln z_j$. The logarithm brings a transcendental function back into the equations. To see what the extra freedom buys us, imagine receiving a proposed answer to every intermediate calculation in a circuit. A multiplication gate comes with three numbers $x,y,z$ and asks whether $z=xy$. A verifier can check all the gates in parallel as long as any two gates using the same wire read the same input coordinate.

Suppose we are given a finite system of conditions built from arithmetic, order, exponentiation, rational constants and Boolean connectives. Deciding whether real numbers satisfy all the conditions simultaneously is called \emph{existential exponential feasibility}. We can translate such a system into a question about simultaneous ties, and vice versa. Each translation preserves the yes-or-no answer and takes polynomial time in the length of the input description. This is a polynomial-time many-one reduction.

\begin{proposition}[A single bank of parallel heads]\label{prop:headbank}
With unrestricted real inputs and rational coefficients encoded in binary, simultaneous zero reachability for the variable-value model and existential exponential feasibility admit polynomial-time many-one reductions in both directions. The number of heads and the input and output dimensions may grow with the instance.
\end{proposition}

\begin{proof}
For each head introduce a variable $w$ for its output and write $(1+e^t)w=ve^t$. Add the readout equations $F(u)=0$. This translates the network into an existential formula.

For the reverse translation, use the input coordinates $u$ for the proposed wire values. We build a readout that vanishes exactly when all the gate checks succeed.

The head $H(0,2x)=x$ passes a coordinate to the readout, so the readout can impose any affine equality. For an exponential gate the identity
\[
 H(x,1+y)-y=\frac{e^x-y}{1+e^x}
\]
makes $y=e^x$ equivalent to one zero test. Multiplication takes a little more care. A head can multiply a value $y$ by an attention weight, and that weight lies strictly between zero and one. To accommodate any real $x$, first scale it by a small positive number $\sigma(r)$ and add $1/2$. We can then use an attention weight $\sigma(s)$ to represent the result. Give the input two extra coordinates $r,s$ and require the two readouts
\begin{equation}\label{eq:prodheads}
 \begin{aligned}
 \delta_1&=H(s,1)-\tfrac12-H(r,x),\\
 \delta_2&=H(r,z)-H(s,y)+y/2
 \end{aligned}
\end{equation}
to vanish. The first asks for $\sigma(s)-1/2=x\sigma(r)$. The second asks for $z\sigma(r)=y(\sigma(s)-1/2)$. Substituting the first into the second amounts to the cancellation
\begin{equation}\label{eq:headcancel}
 \delta_2+y\delta_1=\sigma(r)(z-xy).
\end{equation}
Since $\sigma(r)>0$, making both residuals zero forces $z=xy$. Conversely, given a correct product, choose $r$ sufficiently negative that $|\sigma(r)x|<1/2$. Then $1/2+\sigma(r)x$ lies in $(0,1)$, so some $s$ has this sigmoid value. Both equations hold. The network computes the two residuals separately. The multiplication by $y$ in~\eqref{eq:headcancel} is a step in our proof that they certify the product.

It remains to translate statements involving inequalities, \emph{and}, \emph{or} and \emph{not}. First push each negation down to a comparison. For each comparison introduce an expression that must vanish, called its residual. Give it its own auxiliary variable $a$ when needed. For $p>0$, $p\ge0$ and $p\ne0$ use $pa^2-1$, $p-a^2$ and $pa-1$ respectively. In each case the comparison holds exactly when some witness makes the residual zero. For example, $pa^2=1$ forces $p>0$, and every positive $p$ admits $a=1/\sqrt p$. For $p=0$ take $p$ itself. Combine two residuals by summing their squares for a conjunction or multiplying them for a disjunction.

Require every gate to compute its residual correctly, and test the final Boolean result for zero. In a true disjunction, for instance, one branch may be false. Its residual must still be computed, and we allow it to be nonzero.

Each elementary gate uses a constant number of new coordinates and heads. Sharing intermediate wires keeps the number of gates linear in the length of the input formula. Each rational constant can be introduced on a separate wire by an affine equality. All other coefficients can be chosen from a fixed finite set, so even a dense encoding has polynomial bit length.
\end{proof}

\begin{figure}[htbp]
\centering
\raisebox{0pt}[115.09311pt][0pt]{\includegraphics{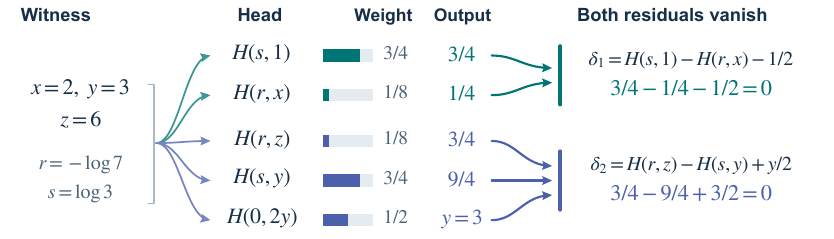}}
\caption{Checking a product with parallel scalar heads. Every arrow into the last column carries a head output. The second equation uses one additional head for the linear term. The verifier asks for the two residuals to vanish simultaneously.}
\label{fig:heads}
\end{figure}

\Needspace{5\baselineskip}
For a concrete multiplication, take $x=2$, $y=3$, $z=6$, $r=-\log 7$ and $s=\log 3$. Then $\sigma(r)=1/8$ and $\sigma(s)=3/4$. Figure~\ref{fig:heads} shows the parallel computation. The first equation reads $3/4-1/2-2/8=0$. The second reads $6/8-9/4+3/2=0$. The logarithms are values of witness coordinates. The network coefficients remain rational.

Here a witness is a list of real inputs to a network whose weights are already fixed. In the sigmoid training problem of Hankala et al.~\cite[Corollary 24]{TrainHard}, the weights themselves can be unknown. Isac et al.~\cite{D01} study the activations and specifications discussed in Section~\ref{sec:ai}.

Proposition~\ref{prop:headbank} translates simultaneous zero reachability into existential exponential feasibility and back. Both translations are unconditional. Under the real case of the Schanuel inequality stated in~\cite[Theorem 1.1]{A05}, the decision theorem of Section~\ref{sec:ai} guarantees an answer in finite time even when no witness exists~\cite{MW96,D02}. What if we replace exact equalities by small numerical tolerances?

\subsection{Sensitivity to a tolerance}

Take $x=y=0$, $z=1$ and $s=0$ in~\eqref{eq:prodheads}. The proposed product is wrong by one. Yet $\delta_1=0$ and $\delta_2=\sigma(r)$ tends to zero as $r\to-\infty$. The small factor $\sigma(r)$ in~\eqref{eq:headcancel} allowed us to encode any real $x$. It can also hide a large error in the product. No fixed positive tolerance on the residuals controls the gate error uniformly over all witnesses.

We can keep that factor away from zero. For $|x|,|y|\le1$, fix $r=-2$. Every correct product admits a witness $|s|\le1$ because $1/2\pm\sigma(-2)$ lie between $\sigma(-1)$ and $\sigma(1)$. Equation~\eqref{eq:headcancel} yields
\[
 \max\{|\delta_1|,|\delta_2|\}\le\epsilon
 \quad\Longrightarrow\quad |z-xy|\le2(1+e^2)\epsilon.
\]
The exponential identity gives the analogous factor $1+e^B$ for $|x|\le B$. Such bounds are local. At a multiplication gate whose true and reported inputs all stay in $[-1,1]$, the two incoming errors add to the local bound. Reusing one input twice can double its error in a single step. In a chain of squarings the derivative of $x^{2^k}$ at $1$ is $2^k$, so exponential amplification can actually occur.

For which bounded networks can we secure a prescribed output margin by tightening the gate tolerances by a factor polynomial in the size of the network? One way to investigate this question is to compare interval propagation with estimates that track cancellations when a quantity appears twice. At a tie the margin itself is zero. In that case we need a way to recognize exact relations between repeated computations.

\subsection{Symbolic rank for a sequence of tied gates}
\label{sec:taps}

Now reuse a single head. Set its values to $(1,0)$ and feed its output back as the next score difference, starting at $u_0=1$. The first three outputs are about $0.731$, $0.675$ and $0.663$. The three numbers are close. Do they also satisfy an exact algebraic relation?

A small matrix makes the question visible. Its determinant
\[
 \det\begin{pmatrix}u_1&u_2\\u_2&u_3\end{pmatrix}
   =u_1u_3-u_2^2
\]
would vanish if the three numbers formed a geometric progression. If we replaced them by independent symbols, the determinant would be a nonzero polynomial. We ask when this symbolic rank calculation remains valid after we put the actual gate values back in.

Write
\[
 u_{j+1}=\sigma(u_j),\qquad
 M(z)=M_0+\sum_{j=1}^h z_j M_j
\]
for rational matrices $M_j$ of the same shape. The tuple of gate values is \emph{algebraically independent} if no nonzero polynomial with rational coefficients vanishes there.

\begin{proposition}\label{prop:gates}
For a real tuple $u=(u_1,\ldots,u_h)$, equality
\begin{equation}\label{eq:genericrank}
 \Rk_{\mathbb R} M(u)=\Rk_{\mathbb Q(z_1,\ldots,z_h)} M(z)
\end{equation}
for every rational affine matrix of arbitrary finite size is equivalent to algebraic independence of the tuple. The real Schanuel inequality of Section~\ref{sec:periods} implies this property for the recurrence above.
\end{proposition}
\begin{proof}
The rank is the size of the largest nonzero minor. Every minor is a polynomial, so at an algebraically independent tuple precisely the identically zero minors vanish.

For the converse we must show that any polynomial relation can make a matrix lose rank. Let $P$ be a nonzero rational polynomial. Think of each monomial as a path along which we multiply its factors. Make an acyclic directed graph with a common source $a$, a common sink $b$ and a separate path for each monomial. Put the coefficient on one edge and the variables, with repetitions, on successive edges. Edges of weight one let us give each path its own intermediate vertices. Order the vertices so that every edge points forward.

The weighted adjacency matrix $A$ is now strictly upper triangular. Each path of length $k$ from $a$ to $b$ contributes the product of its edge weights to $(A^k)_{ab}$. Summing over all lengths gives $P(z)$ as the $(a,b)$ entry of $I+A+A^2+\cdots=(I-A)^{-1}$. The series stops because a path can never revisit a vertex.

To turn this entry into a determinant, border $I-A$ with one column and one row,
\[
 \begin{pmatrix} I-A&e_b\\ e_a^\top&0 \end{pmatrix}.
\]
Subtract the combination of the upper rows with coefficients $e_a^\top(I-A)^{-1}$ from the last row. Only its last entry survives, equal to $-e_a^\top(I-A)^{-1}e_b=-P(z)$. Since $\det(I-A)=1$, this is also the determinant of the whole affine matrix. The last entry is called the Schur complement of $I-A$. A relation $P(u)=0$ would lower the rank. This is the path-sum construction behind determinantal representations~\cite{DetABP}.

For the recurrence, suppose $u_1,\ldots,u_{h-1}$ are algebraically independent, with the empty case allowed. Then $1,u_1,\ldots,u_{h-1}$ are rationally linearly independent. Applying the real Schanuel inequality to these $h$ numbers gives transcendence degree at least $h$ after adjoining their exponentials. Since $e^{u_j}=u_{j+1}/(1-u_{j+1})$, that field is precisely $\mathbb Q(u_1,\ldots,u_h)$. The $h$ generators must be algebraically independent, proving the induction.
\end{proof}

For one gate, transcendence of $e$ already settles the question because $u_1=e/(1+e)$. At the next step, the exponent itself is transcendental. This is where the induction uses Schanuel's inequality. The converse explains the strength of asking about \emph{every} rational affine matrix. Any polynomial relation among these exact gate values would show up as a rank drop in some matrix.

\emph{How many linear states are needed?}
A single nonlinear update generates the entire sequence. Could a fixed number of linear states do the same? Such a model would use a fixed real matrix $F$ and vectors $p,r$ to produce $u_{k+1}=p^\top F^k r$ for every $k\ge0$. By Cayley--Hamilton the powers of $F$ satisfy a linear recurrence. So the outputs would satisfy $\sum_{j=0}^h a_j u_{k+j}=0$ for all sufficiently large $k$, with $a_0\ne0$ after discarding initial zero coefficients.

The shape of the sigmoid rules this out unconditionally. The function is strictly increasing with Lipschitz constant $1/4$. Since $u_1<u_0$, the terms strictly decrease to the unique fixed point $c>1/2$. A recurrence would imply that the real analytic function
\[
 g(x)=a_0x+\sum_{j=1}^h a_j\,\sigma^{\circ j}(x)
\]
would vanish at these distinct $u_k$, which accumulate at $c$. Here $\sigma^{\circ j}$ denotes $j$ successive applications of the sigmoid. The identity theorem would force $g$ to vanish on all of $\mathbb R$, impossible since each iterate is bounded while $a_0x$ is unbounded.

Under the real Schanuel inequality we can also bound the memory needed for \emph{every finite prefix}. Consider the $m$ by $m$ Hankel matrix $K_{ij}=u_{i+j+1}$, $0\le i,j<m$. For $m=2$ this is the matrix displayed above. For general $m$, every entry of the anti-diagonal is $u_m$. The symbolic determinant contains $z_m^m$ exactly once, from that anti-diagonal. It is therefore a nonzero polynomial, and Proposition~\ref{prop:gates} gives full rank under the stated hypothesis. Any linear realization of even these $2m-1$ outputs then needs state dimension at least $m$, since $K$ factors into rows $p^\top F^i$ and columns $F^j r$.

\emph{What changes under approximation?}
The same contraction that gave us distinct outputs also draws them rapidly toward $c$. Since $u_0=1$ and $c>1/2$, we have $|u_k-c|\le4^{-k}/2$. Substituting $k=i+j+1$ and summing the squared errors over the matrix gives
\[
 \|K-c\mathbf1\mathbf1^\top\|_F\le
 \frac{1}{8}\sum_{i\ge0}16^{-i}=\frac{2}{15},
 \qquad
 \frac{\|K-c\mathbf1\mathbf1^\top\|_F}{\|K\|_F}
 \le \frac{4}{15m}.
\]
A one-dimensional model returning the constant $c$ therefore suffices at this relative Frobenius tolerance. The loss counts each term of the sequence once for every occurrence on its anti-diagonal. As $m$ grows, the relative error tends to zero even though the exact rank is $m$ under the real Schanuel inequality. For numerical purposes we would also like to know the smallest nonzero singular value. For general rational matrices, a bound must take account of coefficient heights as well as size and depth. Rescaling a row by a tiny rational number preserves exact rank.

\subsection{Which calculation settles each question?}

The determinant of the Hankel matrix tests exact dependence. The contraction estimate tells us how well a single state can approximate the sequence. For lookup tables with bounded $b/q$, one restricted determinant suffices when $mv=o(d^2)$ (Section~\ref{sec:minorcheck}). Once both widths reach $d$, every coordinate rank test can pass. A price comparison on one rectangle and tensor powers of the error then give the limit throughout the open quarter disk. Table~\ref{tab:methods} summarizes which information each calculation uses.

\begin{comparison}{What determines the answer in each model}{methods}
\small
\setlength{\tabcolsep}{3pt}
\begin{tabularx}{\linewidth}{@{}L{.26\linewidth}YY@{}}
\toprule
Problem & Calculation & Consequence\\\midrule
Linear student, squared loss & Take the singular values of $T\Sigma^{1/2}$. & Summing their squares beyond rank $r$ gives the optimal loss.\\[3pt]
Two routes, $mv=o(d^2)$, including $m=d$, $v=1$ & Restrict one label to a smaller set and bound a determinant. & For bounded $b/q$, the best error tends to one even at fixed modulus.\\[3pt]
Two routes, $m=v=\lfloor d^{6/5}\rfloor$ & Compare the two pairings on one rectangle, then take tensor powers of the error. & All coordinate rank tests can pass. For bounded $b/q$ the best error still tends to one.\\[3pt]
Encodings $T,W$ in Proposition~\ref{prop:codes} & Compare the same singular values with the two modular computations. & At the same widths and bit counts, $T$ is exact while the best error for $W$ tends to one.\\[3pt]
Exact head constraints & Fixed values admit algebraic elimination. & Variable values already encode existential real exponential feasibility.\\[3pt]
Tied gates & Small perturbations are controlled by contraction. & A universal exact affine rank statement is equivalent to algebraic independence.\\
\bottomrule
\end{tabularx}
\end{comparison}

For the two retrieval routes we know the limiting width threshold at fixed precision. At a given table size, how close is the best error to the bounds in Table~\ref{tab:prices}? For tied gates, a quantitative estimate on how close a polynomial can come to zero would help us decide which exact rank differences survive rounding. Both questions assume we know the input and lose precision during the computation. Sometimes we lose information before the computation even starts. A sensor may report only the endpoint of a path. How accurately can we then predict what happened along the way?

\Needspace{10\baselineskip}
\readinggroup{VI}{Probability and PDEs}{What survives when we}{average over paths?}
\section{What does a statistic forget?}\label{sec:information}

A particle starts at zero and takes four independent steps, each equally likely to go up or down. A sensor tells us that the particle ended where it started. Did it ever reach height two?

To finish at zero the particle must have taken two steps up and two down. The six possible orders are equally likely. Only $(+1,+1,-1,-1)$ reaches two. Given the endpoint, our best forecast of a crossing is therefore $1/6$. A sensor with one extra bit could have told us for certain. How much was that bit worth?

\subsection{Putting a price on a better forecast}

We can measure the value of the bit by how much it improves our forecast. Once we learn what happened, we pay the negative logarithm of the probability we assigned to that outcome. A correct prediction made with certainty costs zero. With our forecast of $1/6$ for a crossing, we pay $\log 6$ if the particle crosses and $\log(6/5)$ otherwise. We use natural logarithms in this section and measure this \emph{log loss} in nats. The average loss over the six paths is
\[
 \frac16\log 6+\frac56\log(6/5)\simeq0.451 .
\]
Every other endpoint settles the question. A walk ending at two or four must have hit the barrier, while one ending below zero had too few upward steps to reach it. The bit helps only on the six paths that return to zero. Averaging over all sixteen paths, its value is therefore $(6/16)\times0.451\simeq0.169$ nats.

To extend the calculation, let $X$ be a uniform label with $2^m$ possible values. In our example $X$ specifies all four steps. The \emph{statistic} $S$ is the function of $X$ we choose to store, such as the endpoint. The outcome $Z$ we wish to predict is also a finite-valued function of $X$, such as the crossing bit. With access to $S$, the forecaster reports probabilities $a_z(S)$ and pays $-\log a_Z(S)$. Write $R_Z(S)$ for the smallest achievable expected loss.

Which forecast minimizes the expected loss? Given the record, write $p_z=\Pr(Z=z\mid S)$. The excess expected loss from reporting $a$ instead of $p$ is
\[
 \sum_z p_z\log(p_z/a_z)\ \ge\ 0.
\]
To see why, average $-\log(a_z/p_z)$ with weights $p_z$ over the outcomes with $p_z>0$. Convexity of $-\log$ bounds this average from below by $-\log\sum_{z:p_z>0}a_z$, which is nonnegative. Giving zero probability to any possible outcome incurs infinite loss. Reporting the conditional probabilities therefore minimizes the loss. Its expected value is the \emph{conditional entropy} $R_Z(S)=\mathsf H(Z\mid S)$, the average surprise that remains after seeing $S$~\cite{Proper}.

\subsection{How a prediction gain becomes a distance}

Suppose a second record $T$ contains enough detail to recover $S$. We call $T$ a \emph{refinement} of $S$. For the walk, $S$ gives the endpoint and $T$ adds the crossing bit. If we have to predict the endpoint, $T$ adds nothing. If we have to predict a crossing, we gain the full $0.169$ nats. Which question about the path benefits most from the extra information? We can find the largest possible gain by measuring a distance.

Start with two independent fair bits. Draw two perpendicular axes, one for each bit. Put the empty record at the origin and let observing a bit move us $\sqrt{\log 2}$ along its axis. The point for observing both bits is $(\sqrt{\log 2},\sqrt{\log 2})$. Its squared distance from the origin is $2\log 2$, and its squared distance from either one-bit record is $\log 2$. In each case the squared distance counts the extra information in nats.

Now enlarge the drawing by a scale factor $s$. Each point traces a ray from the origin. Its squared speed tells us how many nats the observation supplies. The geometry used for adelic comparison in Section~\ref{sec:periods} extends this picture to every finite observation $S$ of the uniform label. The authors of~\cite{A06} assign $S$ a ray $r_S(s)$ of constant squared speed $\mathsf H(S)$ in the normalization they call unit birth. For $s>0$, they prove the distance estimate~\cite[Section D2, Lemma D.2]{A06}
\begin{equation}\label{eq:readings}
 \frac{\operatorname{dist}(r_S(s),r_T(s))}{s}
 \le\sqrt{\mathsf H(S\mid T)}+\sqrt{\mathsf H(T\mid S)}.
\end{equation}
If $T$ determines $S$, they obtain the exact distance $s\sqrt{\mathsf H(T\mid S)}$.

For example, take $S$ to be constant and $T$ a fair bit. As we increase the scale, the first point stays at the origin and the second travels $s\sqrt{\log 2}$. Dividing the squared separation by $s^2$ gives $\log 2$ nats, exactly the gain from learning the bit before predicting it.

To see why entropy appears, imagine storing $B$ independent copies of $S$. On the exponential scale, about $\exp(B\mathsf H(S))$ typical records account for nearly all the probability. The construction in the cited lemma partitions the uniform block into equal cells, with a correction affecting a vanishing fraction of inputs. Refining a partition adds independent uniform coordinates. In the Euclidean space containing those coordinates, squared speeds add. Taking a normalized limit removes the dependence on the particular balanced partition.

The records need not be nested. Suppose one instrument records the endpoint and another records only the crossing bit. What can we gain by switching from the first to the second? To answer this, form the joint record $S\vee T=(S,T)$. It always refines $S$, so we know the distance from $S$ to $S\vee T$. This distance will tell us the largest possible gain even if we discard the first record when we switch.

\begin{proposition}[The largest gain from changing records]\label{prop:records}
At a fixed ray parameter $s>0$ define
\[
 D(S,T)=s^{-2}\operatorname{dist}\big(r_S(s),r_{S\vee T}(s)\big)^2 .
\]
For any two records of the uniform label,
\begin{equation}\label{eq:decision}
 \max_Z\{R_Z(S)-R_Z(T)\}=D(S,T)=\mathsf H(T\mid S),
\end{equation}
where the maximum ranges over finite-valued functions of the label. If $T$ determines $S$, then for each response
\[
 R_Z(S)-R_Z(T)=D(S,T)-D(S\vee Z,T\vee Z).
\]
\end{proposition}
\begin{proof}
The joint record refines $S$, so the equality case of~\eqref{eq:readings} gives $D(S,T)=\mathsf H(T\mid S)$. Now imagine predicting both $Z$ and $T$ after seeing $S$. We can predict $Z$ first and then $T$, or reverse the order. The entropy chain rule gives the same total loss either way. Rearranging gives
\[
 R_Z(S)-R_Z(S\vee T)=\mathsf H(T\mid S)-\mathsf H(T\mid S,Z).
\]
With both records we can always do at least as well as with $T$ alone, so replacing $S$ by $T$ saves at most $D(S,T)$. We can attain this bound by asking the forecaster to predict $T$ itself. With $S$ the loss is $\mathsf H(T\mid S)$, and with $T$ it is zero. For nested records, $R_Z(S\vee T)=R_Z(T)$ and the last conditional entropy is $D(S\vee Z,T\vee Z)$.
\end{proof}

For example, let $A,B$ be independent fair bits, $S=A$ and $T=(A,B)$. Storing $B$ buys $\log 2$ nats for predicting $B$ and nothing for predicting $A$. The reverse switch offers no possible gain. Although the underlying distance is symmetric, $D(S,T)=\log 2$ and $D(T,S)=0$. Both measurements end at the joint record. On the reverse trip we are already there.

\subsection{Which binary digits of a linear image carry information?}\label{sec:smith}

The distance formula lets us pinpoint the first digit at which a new label becomes visible. Think of a device that returns two integers, $x$ and $4y$, starting with their lowest binary digits. Suppose $x$ and $y$ are independent and uniform modulo $2^q$ with $q\ge3$. In each of the first two rounds the device reveals a random bit from $x$ and a zero from $4y$. In the third round, the lowest bit of $y$ finally appears. From then on each round reveals two bits. The sequence $1,1,2,2,\ldots$ tells us that the second coordinate carried a factor of four.

These two rounds of delay are the depth of the rank drop in Section~\ref{sec:trace}. Can we detect such delays when the device mixes all the coordinates? Let $A$ be an integer matrix with $p$ columns and $X$ uniform on $(\mathbb Z/2^q\mathbb Z)^p$. In round $k$ we see $T_k=AX\bmod 2^k$, with $T_0$ constant and $k\le q$. Each record determines its predecessor. The largest possible prediction gain is therefore a squared distance divided by $s^2$. Dividing by $\log 2$ converts nats to bits.

Integer changes of coordinates can put $A$ in diagonal form without changing the information in any round. The nonzero diagonal entries in Smith normal form are called the \emph{Smith factors}. Each factor of two in a diagonal entry delays that coordinate by one round.

\begin{corollary}[A statistical reading of the Smith factors]\label{cor:smith}
Let $a_1,\ldots,a_r$ be the nonzero Smith factors of $A$ and $v_i=v_2(a_i)$. For $1\le k\le q$,
\[
 \frac{\operatorname{dist}(r_{T_{k-1}}(s),r_{T_k}(s))^2}{s^2\log 2}
 =\#\{i:v_i<k\}.
\]
Consequently the successive prediction gains recover the multiset of valuations below the precision limit. For a square nonsingular $p$ by $p$ matrix,
\[
 \frac{\mathsf H(X\mid T_q)}{\log 2}=\sum_{i=1}^{p}\min(q,v_i),
\]
which equals $v_2(\det A)$ once $q\ge\max_i v_i$.
\end{corollary}
\begin{proof}
Smith normal form~\cite{Smith} diagonalizes $A$ using integer changes of basis with determinant $\pm1$. Both changes are bijections modulo every $2^k$. In a diagonal entry $a_i=2^{v_i}u_i$ the odd part $u_i$ permutes the residues. Multiplication by $2^{v_i}$ leaves $2^{(k-v_i)_+}$ possible outputs. Each has the same number of preimages. Thus the image is uniform and has size $\prod_i 2^{(k-v_i)_+}$, where $x_+=\max(x,0)$. Take its logarithm and subtract the value at $k-1$. The final identity follows from $\mathsf H(X\mid T_q)=p q\log 2-\mathsf H(T_q)$.
\end{proof}

For $\operatorname{diag}(1,2^m)$ with $m>0$ the gain is one bit per round through round $m$ and two thereafter. The jump at round $m+1$, if we reach it, tells us $m$. Taking $m=2$ recovers our device. This argument uses the freedom to choose coordinates for one matrix. In Section~\ref{sec:frontier} the same coordinates had to work for two different groupings of the indices.

\subsection{The cost of forgetting a barrier crossing}\label{sec:walk}

For binary digits we knew the order in which the extra information arrived. For the walker, the time of the first crossing is itself uncertain. Return to our four-step walk and allow $n$ steps. Each step is independently $+1$ or $-1$ with equal probability. Their ordered list is a uniform label of size $2^n$. Write $S_j$ for the position at time $j$ starting from zero. Keep the endpoint $S_n$ and consider also the bit
\[
 Z_n=\mathbf1\{\max_{0\le j\le n}S_j\ge b_n\},\qquad
 b_n=\lceil a\sqrt n\rceil,\quad a>0.
\]
The scale $\sqrt n$ is the standard deviation of the endpoint, so $a$ measures the height of the barrier in units of a typical displacement. To predict $Z_n$ we lose exactly $D(S_n,(S_n,Z_n))$ nats by forgetting the bit. We can compute this number by counting paths.

\begin{figure}[htbp]
\centering
\raisebox{0pt}[118.4206pt][0pt]{\includegraphics{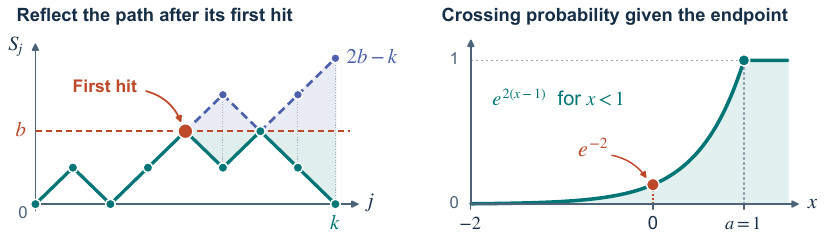}}
\caption{A path ending below the barrier can still have hit it. At left the reflected tail ends at $2b-k$. At right the continuous limit assigns crossing probability $e^{-2}$ even to a bridge ending back at the origin when the barrier is one.}\label{fig:bridge}
\end{figure}

A path ending at $k$ has $(n+k)/2$ upward steps, so its endpoint has probability $p_n(k)=2^{-n}\binom{n}{(n+k)/2}$. Set $p_n(k)=0$ for unreachable endpoints. Suppose $k<b_n$ is reachable. For each path that hits $b_n$ and ends at $k$, reverse the sign of every step after the first hit. The path now ends at $2b_n-k$. Every path to that higher point hits the barrier, so reflecting again recovers the original path. This pairing gives
\[
 q_n(k)=\Pr(Z_n=1\mid S_n=k)=
 \begin{cases}
 1,& k\ge b_n,\\
 p_n(2b_n-k)/p_n(k),&k<b_n .
 \end{cases}
\]
With $h(u)=-u\log u-(1-u)\log(1-u)$ extended continuously to the endpoints, the loss is $\ell_n=\sum_{k:p_n(k)>0}p_n(k)h(q_n(k))$. For $n=4$ and $a=1$, reflection pairs the crossing path ending at zero with the unique path ending at four. The ratio $p_4(4)/p_4(0)=1/6$ recovers our original count. The same ratio of endpoint probabilities will give the limit for long walks.

\begin{proposition}[A limit of finite reading distances]\label{prop:bridge}
For fixed $a>0$, writing $\varphi$ for the standard normal density, we have
\begin{equation}\label{eq:bridge}
 \ell_n \longrightarrow
 \int_{-\infty}^a \varphi(x)\, h\!\left(e^{-2a(a-x)}\right)\,\dd x .
\end{equation}
\end{proposition}
\begin{proof}
Fix a window $|k|\le C\sqrt n$. On the accessible sites in this window, Stirling's formula gives the uniform estimate
\[
 p_n(k)=\frac{2}{\sqrt n}\,\varphi(k/\sqrt n)(1+o(1)).
\]
The factor two is the spacing between successive possible endpoints. The reflected endpoint has the same parity and stays within a fixed multiple of $\sqrt n$ on this window. For $k/\sqrt n\to x<a$ the ratio of endpoint probabilities tends to $\varphi(2a-x)/\varphi(x)=e^{-2a(a-x)}$. At $x=a$ this expression reaches one, in agreement with the certain crossing to the right. The conditional entropies therefore converge uniformly on bounded windows. The central limit theorem gives the integral on each window. We may then let $C$ grow because $h\le\log 2$ and $\Pr(|S_n|>C\sqrt n)\le C^{-2}$.
\end{proof}

A Brownian bridge is a Brownian path conditioned to end at a specified point. For standard Brownian motion starting at zero and ending at $x<a$ at time one, the reflection principle~\cite[Section 2.3]{Chapon} gives the crossing probability $\varphi(2a-x)/\varphi(x)$. At $a=1$ and $x=0$ this is $e^{-2}\simeq0.135$. Averaging the entropy over the endpoints gives exactly~\eqref{eq:bridge}. In this way, the squared distances we computed for finite walks converge to the expected cost of forgetting a Brownian crossing.

\begin{comparison}{Extra log loss in nats for retaining only the endpoint}{walk}
\small
\begin{tabular}{@{}rrrrrr@{}}\toprule
Barrier scale $a$ & $n=4$ & $100$ & $400$ & $10\,000$ & Brownian limit\\ \midrule
$0.5$&0.37928&0.37778&0.37456&0.37622&0.37630\\
$1$&0.16896&0.26739&0.27215&0.27401&0.27411\\
$1.5$&0.14058&0.13722&0.13433&0.13570&0.13578\\
$2$&0&0.04793&0.04989&0.05066&0.05070\\
\bottomrule\end{tabular}
\end{comparison}
The finite columns use binomial probabilities and the last column uses numerical quadrature of~\eqref{eq:bridge}. At $a=2$ a walk of four steps can hit the barrier only by going straight up. Its endpoint already tells us whether it did so. For longer walks the crossing flag becomes useful. We still need just one bit to store it, even as its value to the forecaster changes.

\textit{How much memory does it take to keep a record up to date?}
Once our walker has crossed the barrier, the flag stays on. Given the current position, we can update it without revisiting the path. Now imagine a sensor that reports the number of upward steps among the last $n$ steps. A count between $0$ and $n$ takes just $\lceil\log_2(n+1)\rceil$ bits to report. Can the sensor run on that much memory?

Write an upward step as $1$ and a downward step as $0$. The windows $1000$ and $0001$ both have count one. Append a zero to each and discard the oldest bit. The first count drops to zero while the second stays at one. The sensor has to remember something about the order in which the steps arrived.

Could a little error in the count save much memory? Start with $n$ independent fair bits. Each new bit copies the bit $n$ places back with probability $3/4$ and flips it otherwise, using fresh randomness each time. If the window contains $k$ ones, the probability that the next $n$ bits are all ones is $(3/4)^k(1/4)^{n-k}$. To forecast this event, all we need is the count. To update the count at every step, we have to anticipate which bit leaves next.

Feng and Meng~\cite[Theorem~5.1]{FengMengMemory} show that a deterministic recursive estimator needs $\Theta(n)$ bits of state to keep the mean squared error of the count below a fixed positive constant uniformly over time. A sensor can report the answer in a short message even though it needs memory proportional to the window length to update that message.

\Needspace{7\baselineskip}
\section{What random observations reveal}\label{sec:stochastic}

Mark the position of a particle in the plane at the beginning, midpoint and end of its journey. Put a laboratory at each mark. How much does it cost to share a bit when the path chooses the triangle?

\subsection{A price on a Brownian path}

Let $B$ be standard planar Brownian motion starting at zero. Observe the path at $2^j+1$ equally spaced times from $0$ to $T$ and let $S_j=\{B_{kT/2^j}:0\le k\le 2^j\}$. With $j=1$ we have three sites. At the next level we keep all three and add two more. How does the price change as we sample the path more often? For each realized path, Section~\ref{sec:geo} gives the price of a common bit as half the perimeter of the convex hull. With $u_\theta=(\cos\theta,\sin\theta)$ this is
\[
 \Delta(S_j)=\frac12\int_0^\pi
 \left(\max_{x\in S_j}\langle u_\theta,x\rangle-
       \min_{x\in S_j}\langle u_\theta,x\rangle\right)\dd\theta.
\]
Fix a direction $\theta$ and watch the shadow of the particle on the line through $u_\theta$. The shadow follows a one-dimensional Brownian motion. The integrand is the distance between its leftmost and rightmost observed positions. Each new round of observations can only enlarge this range. By continuity, the ranges increase to the full range over $[0,T]$, so monotone convergence lets us take the limit inside the expectation and the integral.

Recall how we counted paths that reached a barrier and ended below it. Reflection paired them with paths that ended above it. Thus for a positive barrier the probability of reaching it is twice the probability of finishing above it. By symmetry the maximum has the same law as $|B_T^{(1)}|$, the absolute value of the first coordinate at time $T$. Its mean is $\sqrt{2T/\pi}$. The minimum has the opposite mean. Every direction therefore contributes the same expected range, giving
\[
 \lim_{j\to\infty}\mathbb E\,\Delta(S_j)
 =\frac{\pi}{2}\,2\sqrt{2T/\pi}=\sqrt{2\pi T}.
\]
The classical Brownian hull calculation~\cite{Hulls} tells us that following the particle for four times as long doubles the limiting expected price of a common bit. Each finite set of observations gives a tensor to which we can apply~\eqref{eq:finite} as we increase the number of copies. If we also increase the number of sites, we need to track how the dimension terms in that bound grow.

\subsection{Why a heat equation appears in arithmetic comparison}\label{sec:heat}

We have been using a clock to decide when to observe the particle. What if the particle itself determines when we look? Draw a small circle around the starting point and wait until the particle touches it. Draw a new circle around that point and repeat. How much time has elapsed after a hundred circles?

This random clock enters Theorem C.25 of~\cite{A06}, where repeated interpolation on disks approximates heat flow for geometric data. To see why the clock matters, first put an ordinary number $f(x)$ at every point $x$ of the plane. We can read the number under the particle after a fixed time or after a fixed number of stops. How close are the two averages over paths?

To match the heat equation $\partial_t f=\Delta_{\rm Lap}f$, where $\Delta_{\rm Lap}$ is the sum of second spatial derivatives, we run the planar Brownian motion at twice the previous speed. Each coordinate now has variance $2t$ at time $t$. Start at $x$ and stop each time the path moves a distance $\rho$ from its most recent stop. Let $\tau_j$ be the time of the $j$th stop and $\tau_0=0$.

Rotational symmetry makes the first exit point uniform on the circle. By the strong Markov property the motion starts afresh at each stop. Each stop therefore applies one more circle average. In symbols,
\[
 (M_\rho^j f)(x)=\mathbb E_x f(B_{\tau_j}),\qquad
 (P_t f)(x)=\mathbb E_x f(B_t),
\]
where $M_\rho$ averages on a circle of radius $\rho$ and $P_t$ is the heat semigroup.

To compare the two clocks, we need the mean and variance of one waiting time. Take a disk centered at zero and start the particle at distance $r$ from the origin. Write $u(r)$ and $v(r)$ for the mean and second moment of the exit time $\tau$. At an interior point the expected remaining wait drops by $h$ to first order over a short time $h$. We can also calculate this change by averaging over a Brownian step. Consider the effect of that step on a smooth function $f$. In the Taylor expansion the linear terms and the mixed quadratic term average to zero. Each coordinate has variance $2h$, so the two pure quadratic terms contribute $h\Delta_{\rm Lap}f$ in all. Matching this rate of change with the drop in waiting time gives $-\Delta_{\rm Lap}u=1$ inside the disk. On the boundary the wait is zero.

For the second moment the equation is $-\Delta_{\rm Lap}v=2u$, again with zero boundary data. To see the factor of two, write the square of the waiting time as an integral. At any $t<\tau$, the conditional mean time still to wait is $u(|B_t|)$ by the Markov property. Thus
\[
 \mathbb E\tau^2
   =2\mathbb E\int_0^\tau(\tau-t)\,\dd t
   =2\mathbb E\int_0^\tau u(|B_t|)\,\dd t .
\]
In a short time $h$ the last integral accumulates $2u(r)h$ to first order, which gives the source term $2u$. For a radial function $f$ the planar Laplacian is $f''(r)+f'(r)/r$ away from the origin. Substitution verifies the two solutions
\[
 u(r)=\frac{\rho^2-r^2}{4},\qquad
 v(r)=\frac{3\rho^4-4\rho^2r^2+r^4}{32}.
\]
The particle starts at the center of each new circle. At $r=0$ the formulas give a mean waiting time $\rho^2/4$ and variance $\rho^4/32$. The strong Markov property makes successive waiting times independent. A hundred circles thus take $25\rho^2$ units of time on average. Halving the radius requires four times as many circles to cover the same mean time.

How much error do the fluctuations of this clock introduce? Suppose $f$ is $L$-Lipschitz, so moving its input a distance $d$ changes the output by at most $Ld$. Jensen's inequality and the stopped It\^o isometry give
\begin{align*}
 |M_\rho^j f(x)-P_t f(x)|^2
 &\le L^2\mathbb E_x|B_{\tau_j}-B_t|^2
 =4L^2\mathbb E_x|\tau_j-t|\\
 &\le 4L^2\left(|t-j\rho^2/4|+\rho^2\sqrt{j/32}\right).
\end{align*}
For the equality, take the increment of the same Brownian path between the earlier and the later of $\tau_j,t$. Each coordinate contributes twice the expected elapsed time, even though the path determines the stops. The last line separates the mismatch in the mean time from the standard deviation of the clock. Choose $j$ to be the nearest integer to $4t/\rho^2$. For fixed $t$ the mismatch is then $O(\rho^2)$ and the standard deviation is $O(\rho)$. Both clocks give the same limiting average.

What if the values we want to average are geometric objects that we cannot add? The proof in~\cite{A06} compares squared distances and controls the random clock on the covering surface. We return to this argument in Section~\ref{sec:pde} to see why the resulting flow respects tensor products.

\subsection{The cost of remembering a block of matches}\label{sec:source}

In the triangle experiment the path chose the sites. Now fix the sites and let the labels vary. Recall the photograph, recording and caption in Section~\ref{sec:weighted}. With independent draws, let $Z>0$ be the probability that all three refer to the same bird and let $\lambda_h$ be the probability that this bird is $h$, given a match. By Proposition~\ref{prop:weighted}, a path model with room for $K$ labels does best by keeping the $K$ most likely matches.

Repeat the experiment $N$ times independently. Each site now holds a word of $N$ labels. The three words agree with probability $Z^N$. For $Z<1$, always predicting a mismatch gives a squared error of just $Z^N$. A model that misses every match can therefore look excellent on long words.

Divide the squared error by $Z^N$. For a model that recognizes selected matches and returns zero elsewhere, this ratio is the fraction of matches it misses. Conditional on a match, the common word has law $\lambda^{\otimes N}$. Let $K_N(\eta)$ be the least total capacity an unrestricted path model needs to keep this relative squared error at most $\eta$, where $0<\eta<1$. By the matching result, $K_N(\eta)$ is the smallest number of words carrying probability at least $1-\eta$.

If two labels are equally likely given a match, every binary word has probability $2^{-N}$. To cover $90\%$ we need $\lceil0.9\cdot2^N\rceil$ words. If one label is much more common, a relatively small collection of words carries most of the mass. How many bits does that save?

Assign a distinct index to each word we keep. Minimizing the bits needed to store an index gives the fixed-length source coding problem~\cite{Hayashi} for the conditional law. The surprise of a single matching label $H\sim\lambda$ is $J=-\log_2\lambda_H$ bits. Write $\mu=\mathbb E J$, $V=\operatorname{Var}J$ and let $\Phi$ be the standard normal distribution function. For $V>0$ we obtain
\begin{equation}\label{eq:secondorder}
 \log_2 K_N(\eta)=N\mu+\sqrt{NV}\,\Phi^{-1}(1-\eta)+o(\sqrt N).
\end{equation}
The first term is the mean number of bits of surprise in a word. The second allows for the fluctuation in that number at the requested error level. When one of two labels accounts for $90\%$ of the matches, the first term is about $0.469N$ bits, the same entropy per label we encountered in Section~\ref{sec:spectrum}.

To see both terms, let $J_N$ be the sum of $N$ independent copies of $J$ and let $e_N(K)$ be the omitted probability of the $K$ most likely words. For every $t>0$,
\[
 \Pr(J_N>\log_2 K+t)-2^{-t}
 \ \le e_N(K)\le\Pr(J_N>\log_2 K).
\]
For the upper bound, every word of probability at least $1/K$ fits among the $K$ most likely, since there are at most $K$ such words. For the lower bound, any $K$ words together capture at most $2^{-t}$ of the mass on words lighter than $2^{-t}/K$.

Take $t=N^{1/4}$, so $2^{-t}$ vanishes and $t$ is small compared with $\sqrt{NV}$. At $\log_2 K=N\mu+\sqrt{NV}\,x$, up to integer rounding, the central limit theorem sends both bounds to $1-\Phi(x)$. Taking $x$ just below and just above $\Phi^{-1}(1-\eta)$ brackets the required capacity and proves~\eqref{eq:secondorder}. For $V=0$ the law is uniform on its support of size $r$ and $K_N(\eta)=\lceil(1-\eta)r^N\rceil$. Proposition~\ref{prop:weighted} makes the coding calculation exact even when branches use different path centers.

\subsection{A change of measure that preserves both grids}\label{sec:mask}

The distribution of matches told us which labels to keep. How does the distribution of queries affect the two retrieval banks in~\eqref{eq:twofamilies}? To halve a query's weight in squared error we could multiply its error row by $1/\sqrt{2}$, but such a rescaling can turn integer scores into irrational numbers. We can achieve the same weighting up to an additive constant with a fair coin. On heads we keep the score row intact. On tails we replace it by zero and incur a loss of one. The expected loss is half the original loss plus one half, and both arithmetic grids survive.

Let $\pi_{ij}$ be the probability of the query $(i,j)$. Write $U=X+G$ for the decoded table and set
\[
 L_\pi(U)=\sum_{i,j}\pi_{ij}\sum_{k,l}
       |Y_{ijkl}-U_{ijkl}|^2 .
\]
Each query asks for a whole row of scores. Its target row contains a single one, so returning zero costs one. Under uniform queries the smallest achievable loss is $\mathcal E_n^2$, with the width and precision arguments of Theorem~\ref{thm:routes} understood. We will compare this benchmark with the loss under a new query distribution by choosing a different retention probability for each row.

\begin{proposition}[Nonuniform queries]\label{prop:mask}
Let $\pi_{ij}=p_i r_j$ with $dp_i\le C$ and $dr_j\le D$. For every admissible output,
\begin{equation}\label{eq:mask}
 L_\pi(U)\ge 1-CD(1-\mathcal E_n^2).
\end{equation}
The same bound holds for a mixture of such laws with common bounds $C,D$. In particular, below the arc of Theorem~\ref{thm:routes} the optimal loss tends to one whenever $C,D$ and $b/q$ stay bounded. The exact constructions on the arc still work.
\end{proposition}
\begin{proof}
Independently retain each first-field label with probability $dp_i/C$ and each second-field label with probability $dr_j/D$. Write $M_i,N_j$ for the resulting zero-one masks. Replace $U_{ijkl}$ by $M_i N_j U_{ijkl}$. For the first bank multiply $A^a_{ij}$ by both masks. For the second multiply $C^c_{il}$ by $M_i$ and $D^c_{jk}$ by $N_j$. Mask $G$ entrywise. Both grid constraints are preserved and no width increases.

Row $(i,j)$ survives with probability $d^2\pi_{ij}/(CD)$. If its original squared error was $e_{ij}$, retaining it saves $1-e_{ij}$ relative to returning zero. Multiplying by the probability of retention and averaging over the $d^2$ equally weighted rows gives $(1-L_\pi(U))/(CD)$. Every masked table has uniform loss at least $\mathcal E_n^2$, so the saving is at most $1-\mathcal E_n^2$. This proves~\eqref{eq:mask}. For a mixture, keep $U$ fixed and average over components. The zero table supplies the matching asymptotic upper bound.
\end{proof}

What goes wrong if we control the two marginals separately? Take $i=j$ uniform on the diagonal. Each marginal is uniform, yet the single second-bank term $\mathbf1\{i=l\}\mathbf1\{j=k\}$ is exact on every observed query. As the dimension grows, no mixture with both constants bounded can realize this joint law, since every cell of such a mixture has mass at most $CD/d^2$. The proof uses independence only to produce masks that the competing factorizations can both absorb.

\subsection{When do Gaussian probes test a width bound?}\label{sec:probe}

So far we have measured the error in an entire row of scores. What happens if we can observe only the values returned by the table? Fill the memory with random numbers and check each returned value. This test gives us one linear combination of the entries of each row. If the table passes, will it still work on a fresh memory?

The answer depends on when we choose the table. If we commit to a decoded table before drawing the random memory, we get an unbiased estimate of the true loss. Now show the memory to the model first and let it choose which multiple of $2^q$ to add to each score. With fewer probes than addresses, unbounded choices of these multiples can make the test loss arbitrarily small even when every stored score is zero.

Write $N=d^2$ and put the query and candidate pairs in the same order, so that $Y=I_N$. Let $\mathcal U$ be the class of decoded matrices $U=X+G$ in~\eqref{eq:modloss}, with fixed widths and bit counts. Draw $s\ge1$ independent standard Gaussian vectors in $\mathbb R^N$ and assemble them as the columns of $Z$. For a fresh independent vector $z$ of the same law, define the population and test losses by
\[
 L(U)=\frac{\mathbb E_z\|(I_N-U)z\|_2^2}{N}
     =\frac{\|I_N-U\|_F^2}{N},\qquad
 \widehat L_Z(U)=\frac{\|(I_N-U)Z\|_F^2}{sN}.
\]
Thus $\inf_{U\in\mathcal U}L(U)=\mathcal E_n(m,v;b,q)^2$. This squares the relative norm error in Theorem~\ref{thm:routes}. The products with memory vectors are ordinary real matrix products computed after decoding. In particular, a representative shifted by a multiple of $2^q$ can change the test result.

\emph{A table chosen before testing.}
Fix $U$ independently of $Z$ and condition on it. Let $\lambda_i$ be the squared singular values of $I_N-U$. In the basis of right singular vectors, each probe still has independent standard Gaussian coordinates by rotational invariance. Along direction $i$, their squares sum over $s$ probes to a chi-squared variable $V_i$ with $s$ degrees of freedom. Thus $sN\widehat L_Z(U)$ has the law of $\sum_i\lambda_i V_i$. The $V_i$ are independent with mean $s$ and variance $2s$. Hence
\[
 \mathbb E_Z\widehat L_Z(U)=L(U),\qquad
 \operatorname{Var}_Z\widehat L_Z(U)
 =\frac{2\sum_i\lambda_i^2}{sN^2}\le\frac{2L(U)^2}{s}.
\]
For $L(U)>0$, Chebyshev's inequality bounds the chance of relative error exceeding $\delta>0$ by $2/(s\delta^2)$, independently of the address count. For instance, $s=800$ gives an upper bound of $0.04$ on the chance of a relative error above $25\%$ for a fixed table, whatever the number of addresses.

\emph{Choosing the table after the test is revealed.}
Consider one probe with first two coordinates $z_1,z_2$. Their ratio is almost surely irrational. The fractional parts of $kz_1/z_2$ are then dense in the unit interval. By choosing $k$ to fit the fractional part and $j$ to fit the integer part, we can bring $2^q(kz_1+jz_2)$ arbitrarily close to any target. Each row can choose its own integers $k,j$. With several probes, the same row must fit them all at once. The number of addresses now sets a threshold.

\begin{proposition}[Choosing the table after observing the probes]\label{prop:probes}
If $s\ge N$, for any $t\ge0$ put $a=(\sqrt N+t)/\sqrt s$. With probability at least $1-2e^{-t^2/2}$, simultaneously for every real matrix $U$ of order $N$,
\[
 (1-a)_+^2 L(U)\le\widehat L_Z(U)\le(1+a)^2L(U),
 \qquad x_+=\max(x,0).
\]
If $1\le s<N$, almost surely $\inf_{G\in 2^q\mathbb Z^{N\times N}}\widehat L_Z(G)=0$ with $X=0$ alone. No such $G$ attains zero, and every one has $L(G)\ge1$.
\end{proposition}

\begin{proof}
For $s\ge N$, the Gaussian singular value bound~\cite[Corollary 5.35]{ProbeV} puts the singular values of $Z^\top/\sqrt s$ between $(1-a)_+$ and $1+a$ on the indicated event. Apply this estimate to each transposed row of $I_N-U$ and sum the squares. Also, $Z$ has full row rank almost surely, even when the displayed lower bound is zero.

For $s<N$, the first $s$ rows of $Z$ form an invertible matrix $B$ almost surely. Write the next row as $\alpha B$. Conditional on $B$, the row $\alpha$ has a density. Thus $1,\alpha_1,\ldots,\alpha_s$ are rationally linearly independent almost surely. The exceptional set lies in a countable union of hyperplanes. The discrete Kronecker--Weyl theorem~\cite[Theorem 2.2]{ProbeK}, with angles $2\pi\alpha_i$, makes the integer multiples of $\alpha$ dense modulo $\mathbb Z^s$. Consequently the rows
\[
 2^q(k+j\alpha)B,\qquad k\in\mathbb Z^s,\quad j\in\mathbb Z,
\]
are dense in $\mathbb R^s$. To approximate a desired row $w$, first express it in the new coordinates as $2^{-q}wB^{-1}$. Choose $j$ to approximate the fractional parts of all these coordinates at once, then use the entries of $k$ to adjust their integer parts. Multiplication by the fixed matrix $2^q B$ carries arbitrarily close approximations back to $w$. Each such row is available in $GZ$ by using coefficients $2^q k$ on the first $s$ rows of $Z$ and $2^q j$ on the next. We can make the choice separately for every desired row of $Z$.

Since $q\ge1$, each diagonal entry of $G$ differs from one by at least one. This proves the population bound. For every fixed $G$ the nonzero matrix $I_N-G$ annihilates a Gaussian vector with probability zero. A countable union over $G$ proves nonattainment.
\end{proof}

For $s<N$ and $X=0$, any sequence of these grid matrices whose test loss tends to zero must have population loss tending to infinity. Indeed, a bound on population loss leaves only finitely many grid matrices, each with strictly positive test loss almost surely.

With many more probes than addresses, the two optima agree in the limit. For $s/N\to\infty$ the uniform estimate gives convergence of the empirical optimum to the population optimum in probability, as we see by taking $t=s^{1/4}$. In particular, below the width boundary of Theorem~\ref{thm:routes}, if $b/q$ stays bounded, the best test loss tends to one in probability. When $s<N$, the population lower bound still holds, yet unbounded representatives chosen after seeing the data give a test loss with infimum zero.

A decoder that always takes residues in $[-2^{q-1},2^{q-1})$ returns only finitely many matrices at fixed precision and dimension. If none equals $I_N$, the same null-space argument makes the minimum test loss strictly positive almost surely. To quantify the error, we can freeze the decoded table and draw fresh probes. The variance bound then applies conditionally on everything used to select the table.

\textit{A sufficient sample size with a row norm constraint.}
We can still let the model choose $U$ after seeing the probes if we limit how far it can move each row. Suppose every row of $I_N-U$ has norm at most $R$, fixed before testing. The grid forces each nonzero entry to have magnitude at least $2^{-b}$. Hence the rows have at most $k=\min(N,\lfloor 4^b R^2\rfloor)$ nonzero entries each. When $k=0$ the error vanishes. For $k\ge1$ there are $\binom Nk$ supports of size $k$, including extensions of smaller supports. On each support use the Gaussian estimate for the corresponding $s$ by $k$ matrix as in Proposition~\ref{prop:probes}. A union bound gives the same simultaneous loss inequality for this restricted class with
\[
 a=\frac{\sqrt k+\sqrt{2\log(2\binom Nk/\delta)}}{\sqrt{s}},
 \qquad s\ge k,\quad 0<\delta<1,
\]
and probability at least $1-\delta$. One event covers every vector on every such support, so we need no extra factor for the number of rows. For fixed $R,b$, a logarithmic number of probes in $N$ suffices for a fixed relative tolerance and confidence. Bounding the entries individually by using centered residues still allows a row to accumulate error over all $N$ columns.

\emph{What if the table can adapt to the past?}
We have seen what happens when the model knows all the probes in advance. Suppose it sees them one at a time, as increments of a random path. Before the next increment arrives, the model may use all the previous ones to revise its table. Can it improve on the best fixed table?

Let $W$ be standard $N$-dimensional Brownian motion with its usual filtration, the information accumulated up to each time. For $T>0$ allow predictable matrices $U_t\in\mathcal U$ almost everywhere with $\mathbb E\int_0^T\|U_t\|_F^2\,\dd t<\infty$. For a step process this means choosing each table before observing the next increment. The multidimensional It\^o isometry~\cite[Chapter 3]{ProbeI} gives
\[
 \frac{1}{NT}\mathbb E\left\|W_T-\int_0^T U_t\,\dd W_t\right\|_2^2
 =\frac1T\int_0^T\mathbb E L(U_t)\,\dd t
 \ \ge\ \mathcal E_n(m,v;b,q)^2 .
\]
For a step process, condition on the past at the start of each interval. The next increment has mean zero and covariance equal to the interval length times $I_N$. Thus the cross terms vanish in expectation, and the squared errors add with weights given by the interval lengths. The isometry extends this calculation by mean-square approximation. Constant tables can approach the static infimum, so adapting to past observations leaves the optimal loss unchanged.

The model has to track the path we actually observe. For example, $W_T$ and $-W_T$ have identical laws, yet their mean squared separation is $4NT$. A model can reproduce the law of a signal and still miss the particular signal it was asked to follow.

\Needspace{7\baselineskip}
\section{Partial differential equations and tensor prices}\label{sec:pde}

In the circle experiment of Section~\ref{sec:heat}, a Brownian particle sampled a function of its position at each stop. What if that position controls the price of sharing a bit?

Return to Alice, Bob and Carol at the corners of the unit equilateral triangle. Give Alice a dial with two coordinates $x,y$. Its setting changes the coefficient of one outcome in their shared table,
\[
 T(z)=e_0^{\otimes 3}+z^2e_1^{\otimes 3},\qquad z=x+iy .
\]
At $z=1$ they share the original bit. At $z=0$ only one label survives. For any nonzero $z$, Alice can restore the original table by multiplying her second coordinate by $z^{-2}$. The smaller $|z|$ gets, the more she has to amplify that coordinate.

The ordinary geometric price stays the same for all nonzero settings because Alice can undo the change. The local price in~\eqref{eq:adel1} also accounts for how much she has to amplify. Plot this price as a height above the $(x,y)$ plane. If a particle starts at the center of a disk, its first stop is uniform on the rim. Is the price there higher on average than at the center?

\subsection{What a circle measures}

\begin{figure}[!htb]
\centering
\includegraphics[width=\linewidth]{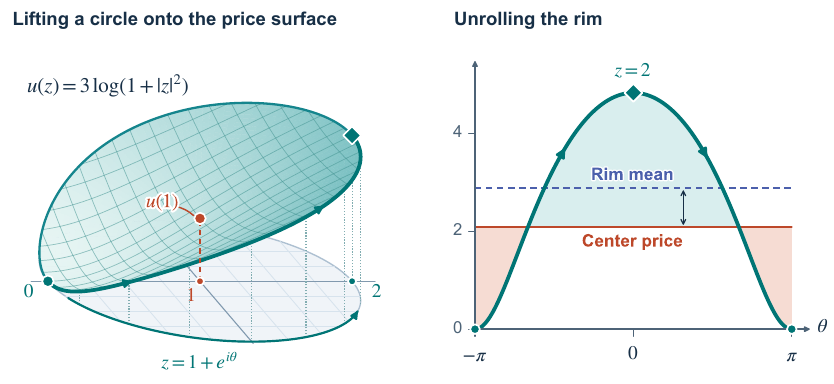}
\caption{Along the shifted circle $z=1+e^{i\theta}$, the price in~\eqref{eq:pde-bit} peaks at the diamond, $z=2$. The teal area above $u(1)$ exceeds the orange area below it, so the average exceeds the center price.}\label{fig:pde-circle}
\end{figure}

Fix a complex place $v$ and a local functional $P_v$ from the adelic comparison theorem. With natural logarithms and $\lambda>0$, scaling by a nonzero $c$ adds $\lambda\log|c|$ to the price. When alternatives occupy separate blocks at every site of $S$, the direct sum rule~\cite[Theorem~A.1(2)]{A06} gives
\begin{equation}
 P_v\left(\bigoplus_j T_j\right)
 =w\log\sum_j \exp\big(P_v(T_j)/w\big),
 \qquad w=W(S)+\lambda/2 .
 \label{eq:pde-sum}
\end{equation}
Here $W(S)$ is the mean width from Section~\ref{sec:geo}. A zero block has price $-\infty$ and contributes zero. For our triangle $W(S)=3/2$. Taking $\lambda=3$ gives $w=3$. Each of the two labels occupies its own block. The first is a unit product of price zero, and scaling the second by $z^2$ gives it price $3\log|z^2|$ for $z\ne0$. Their contributions inside the logarithm are therefore $1$ and $|z|^2$, giving
\begin{equation}
 u(z)=P_v(T(z))=3\log(1+|z|^2).
 \label{eq:pde-bit}
\end{equation}
Squaring the dial setting keeps the surface smooth at the origin, where the price is zero. A particle starting there reaches the unit circle at price $3\log 2$ wherever it lands. Now start it at $z=1$ and keep the same radius. As Figure~\ref{fig:pde-circle} shows, some exits cost less than the starting point. To decide which effect wins, we need the average.

Write $M_\rho f(z)$ for the average of $f$ around a circle of radius $\rho$ centered at $z$. If $f$ has four continuous derivatives, Taylor expansion gives
\begin{align}
 M_\rho f(z)
 &=\frac{1}{2\pi}\int_0^{2\pi} f(z+\rho e^{i\theta})\,\dd\theta \notag\\
 &=f(z)+\frac{\rho^2}{4}\Delta_{\rm Lap}f(z)+O(\rho^4),
 \qquad \Delta_{\rm Lap}f=f_{xx}+f_{yy}.
 \label{eq:pde-circle}
\end{align}
Opposite points of the circle cancel the odd terms. In the quadratic term the mixed factor $\cos\theta\sin\theta$ averages to zero. Both $\cos^2\theta$ and $\sin^2\theta$ average to $1/2$. This leaves equal contributions from the two coordinate directions, each weighted by $\rho^2/4$. The Laplacian gives the leading change in the circle average.

For $u$ in~\eqref{eq:pde-bit}, differentiation gives
\[
 \Delta_{\rm Lap}u(z)=\frac{12}{(1+|z|^2)^2}.
\]
The positive Laplacian tells us that the average on any sufficiently small circle exceeds the price at its center. Can we say as much about the full circle in the figure? And what can we conclude when the two terms share coordinates and the direct sum formula no longer applies?

\subsection{How tensor powers rule out a peak}

Suppose the entries of $T(z)$ are holomorphic, that is, complex differentiable on a neighborhood of a closed disk. Keep the format of the tensor and the positions of the sites fixed. If $T$ is not identically zero, the local price $u(z)=P_v(T(z))$ is \emph{subharmonic}. On every disk in the domain of the family,
\begin{equation}
 u(z)\ \le\ M_\rho u(z)\ \le\ \max_{|\zeta-z|=\rho}u(\zeta).
 \label{eq:pde-mean}
\end{equation}
This is the one-variable consequence of plurisubharmonicity in~\cite[Theorem~A.1]{A06}. We follow the proof in~\cite[Section~A9]{A06}. We will first bound the center price by the largest price on the rim. A change of scale that varies along the rim will then turn the maximum into an average.

Translate and rescale the disk to center zero and radius one. Suppose first that the entries are polynomials of degree at most $d$. We want to reconstruct the tensor at the center, where only the constant terms survive. On the rim, equally spaced samples can cancel the other terms. Indeed, for $1\le k<N$ the numbers $\zeta^k$ with $\zeta^N=1$ sum to zero by the geometric series formula.

\begin{figure}[!htb]
\centering
\includegraphics[width=\linewidth]{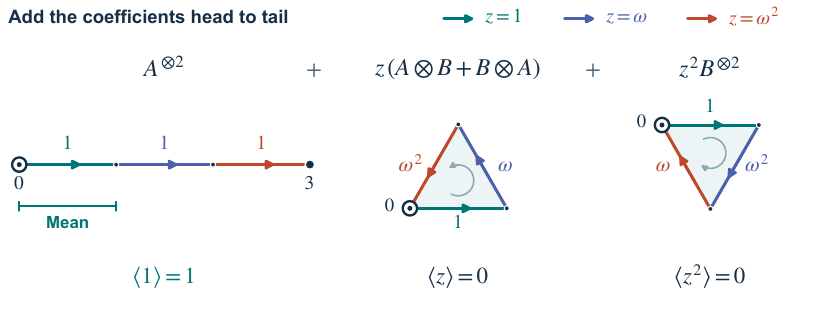}
\caption{Expand $T(z)^{\otimes 2}$ for $T(z)=A+zB$ and average each coefficient over $1,\omega,\omega^2$, where $\omega=e^{2\pi i/3}$. The three copies of the constant coefficient point in the same direction. The other two paths close, one clockwise and one counterclockwise, so their averages vanish. Only $A^{\otimes 2}$ remains.}\label{fig:pde-roots}
\end{figure}

Take $n$ copies and put $N=dn+1$. Each entry of $T(z)^{\otimes n}$ has degree less than $N$, so the cancellation gives
\[
 T(0)^{\otimes n}=\frac1N\sum_{\zeta^N=1}T(\zeta)^{\otimes n}.
\]
For linear $T$ and two copies, only $1,z,z^2$ occur. Figure~\ref{fig:pde-roots} shows how three equally spaced samples on the circle recover the center value.

This identity recovers a tensor by averaging tensors. The price of the average still needs a bound. We can implement the sum by storing the $N$ tensors in separate blocks at each of the $\ell=|S|$ sites and then merging the blocks.

By additivity on products and~\eqref{eq:pde-sum}, the direct sum costs at most $n\max_{|\zeta|=1}u(\zeta)+w\log N$. At each site apply the map
\[
 (x_1,\ldots,x_N)\longmapsto N^{-1/2}\sum_{j=1}^N x_j .
\]
Cauchy--Schwarz bounds the operator norm by one, with equality when all $x_j$ coincide. These maps therefore preserve the upper bound on price. Each of the $\ell$ sites contributes a factor $N^{-1/2}$ to each term, giving $N^{-\ell/2}$ in all. We want the coefficient $1/N$, so we multiply the result by $N^{\ell/2-1}$. The scaling rule now gives
\[
 n u(0)\le n\max_{|\zeta|=1}u(\zeta)
              +\big[w+\lambda(\ell/2-1)\big]\log N .
\]
Taking copies multiplies the target price by $n$, while the cost of combining the samples grows only logarithmically. Dividing by $n$ leaves an extra $O(\log(dn+1)/n)$, which vanishes in the limit. This proves the maximum principle for polynomial families. For a holomorphic family the Taylor polynomials converge uniformly on the closed disk. Continuity of $\exp P_v$ then lets us pass to the limit, even at zeros.

\emph{From the largest price to the average.}
One short, expensive arc can determine the maximum. To give every part of the rim its proper weight, choose a complex polynomial $g$ whose real part lies just above $u$ on the rim. Multiplying $T$ by $e^{-g/\lambda}$ subtracts $\operatorname{Re}g$ from the price. The new price is at most zero on the rim, hence also at the center. Since all positive powers of $z$ average to zero on the circle, we obtain
\[
 u(0)\le\operatorname{Re}g(0)
       =\frac{1}{2\pi}\int_0^{2\pi}\operatorname{Re}g(e^{i\theta})\,\dd\theta .
\]
How closely can we follow the boundary price? On the unit circle the real parts of complex polynomials give all real trigonometric polynomials. We can approximate the continuous function $\max(u,-L)$ uniformly by such polynomials and shift them up by the approximation error. This bounds $u(0)$ by the average of $\max(u,-L)$.

For large $L$ the cutoff matters only near common zeros of the entries. Near such a zero $a$, write $T(z)=(z-a)^m R(z)$ with $R(a)\ne0$. Its price is $\lambda m\log|z-a|$ plus a continuous term. The logarithmic singularity is integrable both along the circle and over the disk. Letting $L\to\infty$ therefore gives~\eqref{eq:pde-mean}.

In the language of partial differential equations, $\Delta_{\rm Lap}u\ge0$ even where ordinary second derivatives fail to exist. For every smooth nonnegative test function $\varphi$ with compact support in the domain,
\[
 \int u\,\Delta_{\rm Lap}\varphi\,\dd x\,\dd y\ge0 .
\]
This is the distributional form of the inequality. It puts both derivatives on the smooth test function, where they always exist. To derive it, integrate $(M_\rho u-u)\varphi\ge0$ for small $\rho$. Symmetry of the circle lets us transfer the average to $\varphi$, giving the integral of $u(M_\rho\varphi-\varphi)$. Divide by $\rho^2/4$ and apply~\eqref{eq:pde-circle} to $\varphi$ as the radius tends to zero.

\subsection{The cost of using the wrong label weights}

Alice can also use the dial to set odds for a prediction. Divide the two terms $1$ and $|z|^2$ inside the logarithm by their sum. At radius $1$ this gives a fair bit. At radius $2$ it gives probabilities $1/5$ and $4/5$. If the bit is fair but Alice predicts it with the second pair of probabilities, how much does she lose?

Put $s=\log r$, so doubling the radius always adds $\log 2$. Give each of finitely many labels a nonzero coefficient $a_j$ and a nonnegative integer exponent $k_j$. Set
\[
 T(z)=\sum_j a_j z^{k_j}\bigotimes_{x\in S} e_j,\qquad
 b_j(s)=|a_j|^{\lambda/w}e^{\lambda k_js/w},\qquad
 p_j(s)=\frac{b_j(s)}{\sum_i b_i(s)} .
\]
By~\eqref{eq:pde-sum}, the price on $|z|=r$ is $U(s)=w\log\sum_j b_j(s)$. Draw a label $j$ with probability $p_j(s)$ and record its exponent $k(j)=k_j$.

The circle inequality has a simple form on the log scale. For a smooth radial price, the chain rule gives $U''(s)=r^2\Delta_{\rm Lap}u$. The right side is nonnegative, so $U$ is convex. Extending the tangent line to the new setting underestimates the price whenever the slope changes. The size of the gap tells us exactly how much a mistaken forecast costs.

\Needspace{9\baselineskip}
\begin{proposition}[Price and prediction]\label{prop:pde-prediction}
For this family, the first two derivatives with respect to log radius are
\begin{equation}
 U'(s)=\lambda\,\mathbb E_{p(s)} k,\qquad
 U''(s)=\frac{\lambda^2}{w}\operatorname{Var}_{p(s)} k
        =r^2\Delta_{\rm Lap}u(z),\qquad |z|=r>0 .
 \label{eq:pde-var}
\end{equation}
If the true setting is $s$ and the forecaster uses the weights at $s+h$, the excess expected log loss, multiplied by $w$, is the gap above the tangent at $s$,
\begin{equation}
 U(s+h)-U(s)-hU'(s)
   =w\sum_j p_j(s)\log\frac{p_j(s)}{p_j(s+h)} .
 \label{eq:pde-kl}
\end{equation}
\end{proposition}

\begin{proof}
Each term $b_j$ has derivative $(\lambda k_j/w)b_j$, so differentiating $w\log\sum_j b_j$ gives the weighted mean of the $\lambda k_j$. The quotient rule gives the change in each weight,
\[
 p'_j(s)=\frac{\lambda}{w}\,p_j(s)
                 \big(k_j-\mathbb E_{p(s)}k\big).
\]
Increasing the radius favors the labels whose exponents exceed the current mean. Multiplying the last identity by $\lambda k_j$ and summing gives $\lambda^2/w$ times the variance of $k$. For a radial function, $U'=r u_r$ and $U''=r^2u_{rr}+ru_r$, which gives the Laplacian identity. For the prediction error, take the logarithm of the ratio of the two normalized weights,
\[
 w\log\frac{p_j(s)}{p_j(s+h)}
   =U(s+h)-U(s)-\lambda k_j h .
\]
Averaging over $j\sim p(s)$ gives~\eqref{eq:pde-kl} by the log loss calculation in Section~\ref{sec:information}.
\end{proof}

\begin{figure}[htbp]
\centering
\includegraphics[width=\linewidth]{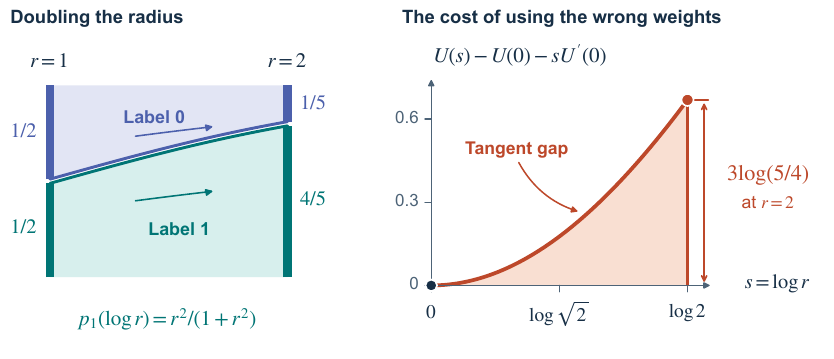}
\caption{As $r$ doubles, the weights change from $(1/2,1/2)$ to $(1/5,4/5)$. The graph shows the price after subtracting its tangent at $s=0$, where $s=\log r$. The height at $\log 2$ equals three times the excess log loss of using the new weights to predict a fair bit.}
\label{fig:pde-bit}
\end{figure}

For Alice's dial the exponents are $0$ and $2$. If $p=r^2/(1+r^2)$ is the weight of label $1$, then $U''=12p(1-p)$. The slope changes fastest when the weights are equal. Near either extreme one label dominates and the graph is nearly straight.

At $s=0$ the slope is $3$. As Figure~\ref{fig:pde-bit} shows, doubling the radius leaves a gap
\[
 3\log 5-3\log 2-3\log 2=3\log(5/4).
\]
Dividing by $w=3$ gives $\log(5/4)$ nats. We can check this directly. Alice pays $\log 5$ for one outcome and $\log(5/4)$ for the other, each half the time. Subtracting the fair forecast's loss of $\log 2$ from their average gives exactly $\log(5/4)$.

These identities come from differentiating a log partition function. The direct sum rule tells us which terms to include and how the geometry of the sites sets the scale. When blocks overlap, the circle inequality still holds, but we can no longer read off the label weights from that rule.

\subsection{What repeated averaging preserves}

So far we have used a single circle to compare prices. Now replace each height by the average on a small circle around it. Use the old surface for all these averages, then repeat. One step changes a smooth function by approximately $(\rho^2/4)\Delta_{\rm Lap} f$ by~\eqref{eq:pde-circle}. The factor $\rho^2/4$ is exactly the mean waiting time for a Brownian step between circles. Measuring time in these units gives the limiting heat equation
\[
 \partial_t f=\Delta_{\rm Lap} f .
\]
Section~\ref{sec:heat} made this passage precise for Lipschitz data by following a Brownian particle from one circle to the next. Here we need to know what survives the smoothing.

\begin{figure}[!htb]
\centering
\includegraphics[width=\linewidth]{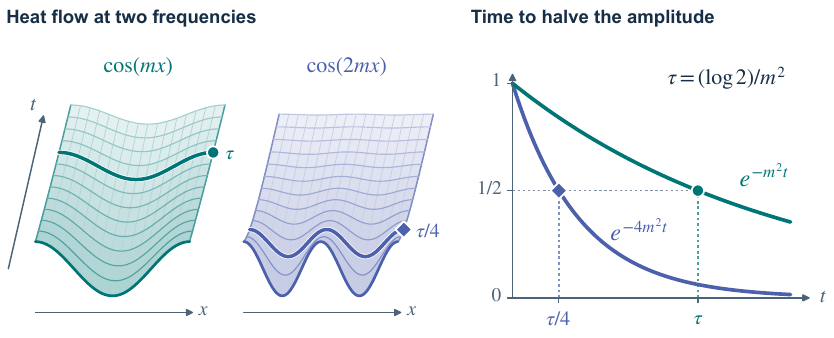}
\caption{Time runs toward the back of each surface over $0\le x\le 2\pi/m$. The circle and diamond mark the profiles with half their original amplitude. Doubling the frequency cuts the waiting time from $\tau$ to $\tau/4$.}\label{fig:pde-heat}
\end{figure}

Consider the initial profile $f(0,x,y)=a+b\cos(mx)$ with a positive integer $m$. Differentiating twice in $x$ multiplies the cosine by $-m^2$, so the solution is
\[
 f(t,x,y)=a+b e^{-m^2t}\cos(mx).
\]
The constant term survives unchanged. A ripple with twice the frequency decays to the same fraction of its amplitude in a quarter of the time (Figure~\ref{fig:pde-heat}). The arithmetic comparison also calls for smoothing out rapid variations. There the values at each point are geometric objects, and we need to keep two of them distinguishable as they move. How can we measure the effect of smoothing when we cannot even add the objects?

\emph{Comparing two moving objects.}
For two scalar heat solutions $f$ and $g$, the product rule gives
\[
 (\partial_t-\Delta_{\rm Lap})(f-g)^2
       =-2|\nabla(f-g)|^2\le0.
\]
Imagine starting with two temperature profiles on a flat torus. We can square their difference first and let that single profile diffuse. Or we can let the two profiles diffuse separately and then square the difference. By the maximum principle the second procedure gives a value at most as large as the first. This comparison uses only the squared distance between the two values at each point, so we can ask for the same property in a metric space.

In the geometric construction of~\cite[Section~C10]{A06}, a field $F$ assigns a state $F(q)$ to each point $q$ of a surface. For intuition, picture a family of inner products, one at each point. The state spaces used in the proof are complete metric spaces of nonpositive curvature in the sense of $\mathrm{CAT}(0)$. To see what this condition says, draw a triangle whose sides are shortest paths, then draw a Euclidean triangle with the same side lengths. Any two points on the sides of the first triangle lie at most as far apart as their Euclidean counterparts. The construction also supplies a rule for filling in a disk from its boundary values.

The base is an oriented flat torus or a complete oriented hyperbolic surface of finite area and finite type. We use the hypotheses of~\cite[Section~C10]{A06}. In particular, changes of chart act by isometries preserving the disk rule and the energy. The initial fields are locally Lipschitz, with local Lipschitz bounds growing at most polynomially in distance from a fixed point. On identified oriented disks with the same target, the geometric flows satisfy
\begin{equation}
 (\partial_t-\Delta_{\rm Lap})\,d(F_t,G_t)^2\le0
 \label{eq:pde-distance}
\end{equation}
in the distributional sense~\cite[Lemma~C.23]{A06}. Here the Laplacian acts on the surface. One of the two fields can even be a stationary disk filling of the prescribed kind. By holding that filling fixed, we can compare one step of disk interpolation with a moving solution.

Write $W_\rho F(q)$ for the value at the center after filling the disk of radius $\rho$ around $q$ on the covering surface. For $0<\rho\le1$ and $t,n\rho^2\le T$, the disk approximation theorem~\cite[Theorem~C.25]{A06} gives, at a fixed $q$,
\begin{equation}
 d\big(W_\rho^n F_0(q),F_t(q)\big)^2
 \le C(q,T,F_0)\left(\rho+\left|t-\frac{n\rho^2}{4}\right|\right).
 \label{eq:pde-disk}
\end{equation}
The absolute value measures the mismatch with the clock of Section~\ref{sec:heat}. The $O(\rho)$ term covers its fluctuations and the correction for curvature. On a hyperbolic surface $\rho^2/4$ gives the mean exit time only to leading order. As $\rho$ shrinks with $n\rho^2/4\to t$, the disk construction recovers the flow.

This approximation lets us check a property of the whole flow one disk at a time. Suppose appending a constant tensor factor before filling a disk gives the same result as appending it afterwards. Repeating the argument gives the same property for any number of steps, and passing to the limit gives it for the flow. We can thus append a factor to compare two fields, smooth them, and remove the factor afterwards.

\subsection{How far can the field move?}

The disk construction explains why the flow respects tensor operations. A second construction tells us how far it can move the field. Let $J(F)$ denote the transport energy in~\cite[Section~C10]{A06}, which measures spatial variation of the field. Measure displacement by the integrated squared distance
\[
 d_2(F,G)^2=\int d(F(q),G(q))^2\,\dd A(q),
\]
where $\dd A$ is surface area. Starting from $F$, choose the next field $X$ by minimizing
\[
 J(X)+\frac{d_2(X,F)^2}{2\tau}.
\]
To lower this sum, $X$ must save enough energy to justify the move. In particular, choosing $X=F$ would give $J(F)$, so a minimizer cannot have higher energy. Smaller time steps $\tau$ make long moves more expensive. In the limit we recover the same flow together with a bound on movement.

\begin{figure}[!htb]
\centering
\includegraphics[width=\linewidth]{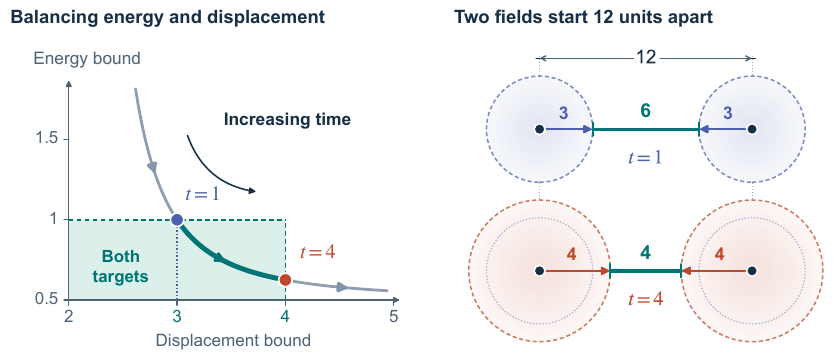}
\caption{For $\delta=1$ and $J(G)=1/2$, each point on the curve pairs the two upper bounds in~\eqref{eq:pde-trade} at the same time. On the teal arc, $1\le t\le4$, the energy is at most $1$ and the displacement at most $4$. For two such fields initially $12$ units apart, the disks show how the guaranteed separation falls from $6$ to $4$.}\label{fig:pde-motion}
\end{figure}

Take any fixed comparison field $G$ of finite energy. Suppose it lies at distance $\delta=d_2(F_0,G)$ from the initial field. The evolution variational inequality of~\cite[Proposition~C.22, (C4)]{A06} gives
\begin{equation}
 \frac12 d_2(F_t,G)^2+\int_0^t J(F_s)\,\dd s
       \le \frac12\delta^2+tJ(G).
 \label{eq:pde-evi}
\end{equation}
We can bound each term on the left separately. Since energy decreases, the integral is at least $tJ(F_t)$. Dropping the integral gives a bound on distance, $d_2(F_t,G)\le\sqrt{\delta^2+2tJ(G)}$. The triangle inequality now yields, for $t>0$,
\begin{equation}
 J(F_t)\le J(G)+\frac{\delta^2}{2t},\qquad
 d_2(F_t,F_0)\le 2\delta+\sqrt{2tJ(G)} .
 \label{eq:pde-trade}
\end{equation}
Waiting longer improves the bound on energy and weakens the bound on displacement. For example, set $\delta=1$ and $J(G)=1/2$. The energy bound falls to one or below when $1/2+1/(2t)\le1$, or $t\ge1$. The displacement bound stays at or below four when $2+\sqrt t\le4$, or $t\le4$. Figure~\ref{fig:pde-motion} shows the full interval on which both guarantees hold.

\emph{Where the arithmetic enters.}
Recall the elliptic curves in Section~\ref{sec:elliptic-period}. Varying the shape of the period lattice gives a surface of parameters. On a fixed modular curve, the proof of Theorem~F.16 in~\cite[Section~F14]{A06} compares a field built from the elliptic data with a tensor power $G=\Psi^{\otimes m}$ built using theta functions. The fields are placed in a common space by restricting the first field and appending constant factors. In the units of that proof, with $k$ the growing approximation parameter, the inputs to~\eqref{eq:pde-trade} are
\[
 J(G)=O(1/k),\qquad \delta^2=o(\log k).
\]
The second estimate has to cover the whole surface. A bound on one compact region would miss the contribution to $\delta^2$ from the noncompact ends of the curve, called cusps.

Take $t=k$ in~\eqref{eq:pde-trade}. The bound on $kJ(F_k)$ becomes $kJ(G)+\delta^2/2$, a bounded term plus $o(\log k)$. In the displacement bound, $\sqrt{2kJ(G)}$ stays bounded and $2\delta$ is $o(\sqrt{\log k})$. Thus
\[
 \frac{k\,J(F_k)}{\log k}\longrightarrow0,\qquad
 \frac{d_2(F_k,F_0)}{\sqrt{\log k}}\longrightarrow0 .
\]
If two fields each move by $o(\sqrt{\log k})$, their mutual distance changes by at most the sum of these errors. A separation of order $\sqrt{\log k}$ survives. The disk argument lets us remove the temporary factors. For the resulting homogeneous field, symmetry makes the distance moved the same at every point on the covering surface. An integrated estimate then controls the displacement at each point.

Why does a calculation for elliptic curves help with the more general periods of Section~\ref{sec:periods}? A Hodge decomposition groups the data into pieces indexed by pairs $(i,j)$. Under an infinitesimal change of the parameter, the part of the derivative that moves down the filtration couples $(i,j)$ to $(i-1,j+1)$. The elliptic curve supplies the simplest such pair, $(1,0)$ and $(0,1)$. Section~G1 of~\cite{A06} uses this pair as the starting point for a construction along a whole sequence of neighboring types. The energy estimate controls how much the field varies as the parameter changes. The displacement estimate ensures that this same field still distinguishes the two original types.

\Needspace{7\baselineskip}
\section{The price of a shared label}\label{sec:conclusion}

When Alice saw $4$ and $10$ on her two wires, she could fill in the missing $7$. She knew the three labels were equally spaced because of the tests that Bob and Carol had agreed to use with her. None of them had to see the whole triangle. On every accepted trial, each could recover the same triple.

This is why counting worked so well in the opening problem. Adding the three requirements on the wires counted each wire twice, giving a lower bound of $3/2$ bits per shared bit. The construction with arithmetic progressions showed that the three could approach this bound while making all their decisions separately.

In the lookup problem, the model has to put a one at the right address in every row. Give each of its two banks $d$ channels. One choice of weights supplies enough rank on every coordinate submatrix. How close can any choice come to putting the ones where they belong?

Let the table grow while the register stays fixed. Even the smallest relative error tends to one. A model that returns zero has error one at every table size.

At a single cut, either bank may supply the missing rank. A rectangle forces us to compare both banks with the same target at the same distances. Its center has a second job. Gathering all four labels there costs exactly as much as the target, so the two corrections have no excess cost in~\eqref{eq:zerogather}. Now take several copies. The error shrinks with each copy if we start below one, while the modulus stays the same. In~\eqref{eq:powergap} the price of combining $k$ terms grows only as $\bits k$. This rules out any lasting gain over returning zero.

What information is missing from a rank calculation? In Proposition~\ref{prop:codes} even the singular values of every matrix arrangement agree for the two encodings. A change of basis preserves all those lengths while moving the grid on which the machine reads the scores. We can recover the entire table in one encoding. In the other, the limiting error is again one.

Why did we care about the size of the error once we knew that an exact fit was impossible? Recall the fraction $355/113$ from Section~\ref{sec:irrational}. Knowing that $\pi$ is irrational tells us the fraction will eventually give a wrong digit. It tells us little about how well we could do with a larger denominator. For a network we can ask the same question as we increase its width.

For a fraction in lowest terms, both numerator and denominator contribute to its height. For a tensor we measure the whole array of coefficients at once, using a different absolute value at each place. Its height bounds the sum of the gaps in the local prices. For periods, we also need to compare measurements as a parameter moves. The heat flow of Section~\ref{sec:pde} smooths the field enough to control this variation while preserving the separation between the types we need to distinguish.

\begin{figure}[htbp]
\centering
\raisebox{0pt}[221.93147pt][0pt]{\includegraphics{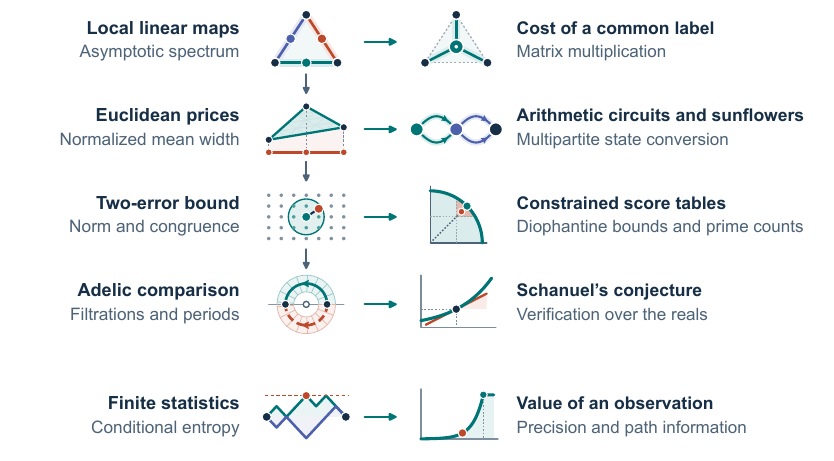}}
\caption{Each horizontal arrow pairs a mathematical tool with a problem where it is used. The vertical arrows show how the comparison gains structure. The link to verification passes through a statement about exponentials. The prediction calculation uses the geometry of observations directly.}\label{fig:map}
\end{figure}

Figure~\ref{fig:map} traces two ways to use the price of a shared label. We can ask what it costs to build a table, or what we can infer from a partial record of it.

Even a perfectly accurate record of where a walk ended can leave us uncertain about whether it crossed a barrier. Recording one more bit, the crossing itself, improves the expected log loss by an amount that tends to the integral in~\eqref{eq:bridge}. Once we have that bit, the endpoint contributes nothing further to this prediction.

It also matters when we choose what to measure. Gaussian probes give an unbiased estimate of population loss for a table fixed in advance. Now show the model the probes before it chooses its table. With fewer probes than addresses and no bound on the representatives, it can drive the measured loss arbitrarily close to zero while the population loss grows. The observation rule is the same in both experiments. What changes is which decisions the model can base on the observations.

\subsection{Questions suggested by the examples}

\emph{How should we place the sites?}
For matrix multiplication, every Euclidean triangle in Section~\ref{sec:complex} gives the same lower bound of two on the exponent. In Section~\ref{sec:routing}, changing a square to a rectangle improves the bound. With several competing branches, how should we place the sites to make the target as expensive as possible relative to the branches? Each placement gives a distribution of cuts. The challenge is to find good weights on the cuts that can all arise from one configuration of points in the plane.

\emph{Which estimates control the effective bound for $abc$?}
An explicit cutoff leaves a finite search. Its size determines whether we can carry out that search. Three estimates contribute to it. We pay for the height of the probes, for the loss in passing between local descriptions and for the tensor inequality itself. Which contribution dominates at the scale where the contradiction occurs?

\emph{How much would it help to know which population generated a query?}
For a product distribution, the law of a label conditional on a match determines the best path approximation. For a mixture of product laws, a model that knows which component generated a query can use the best factors for that component. Without this information a single set of factors must serve them all. The gap between the two optima measures the value of knowing the source of the query.

\emph{Can a bound on individual query probabilities replace independence?}
Proposition~\ref{prop:mask} handles mixtures of diffuse product laws. Suppose instead that $\max_{ij}\pi_{ij}\le C/d^2$ for fixed $C$. Below the arc of Theorem~\ref{thm:routes}, does the optimal loss still tend to one for bounded $b/q$? The condition rules out the diagonal counterexample. The obstacle is that an arbitrary mask preserves divisibility but can raise the rank of the second bank.

\emph{How many fractional bits buy a lasting gain?}
Fix $q=2$ and $m=v=\lfloor d^{6/5}\rfloor$. Suppose $1+b/q=d^{\gamma+o(1)}$. What is the infimum of the exponents $\gamma$ for which the relative error can stay below $1-\eta$ for some fixed $\eta>0$? Corollary~\ref{cor:precision} and the block construction in Section~\ref{sec:codes} put it between $\sqrt2-7/5\approx0.0142$ and $4/5$. How much can the second bank save? On the arc itself, what is the minimum common width for exact retrieval at a given alphabet size?

Bob's first decision was whether to keep a pair of bits. He could decide because he saw both of them and knew what agreement meant. If his register displays $65$ as $1$, even the meaning of agreement changes.

Give the shared bit unequal odds and the question changes once more. A person who always predicts equal odds can still distinguish the two labels perfectly. What does that person lose by assigning the wrong probabilities? On the price curve of Section~\ref{sec:pde}, draw the tangent at the true setting and move to the forecast setting. The height above that line, divided by the scale of the price, is exactly the extra expected log loss. The triangle that first told us how much wire we need to share a bit now tells us the cost of predicting it badly.

\begin{appendix}
\Needspace{7\baselineskip}
\pdfbookmark[0]{Proofs and sources}{reading-end}
\addtocontents{toc}{\protect\contentsgroup{}{Proofs and sources}{}{}}
\section{The exact optimum for two branches with crossed matches}
\label{app:optimal}\label{app:solve}
When we fixed the first sensor at a common reading, we could bound the fit on each slice separately. We now use a constraint that links the slices. The same four matrices serve every pair of readings, including those on which the first sensor changes its value. We first build a student that answers perfectly on two labels, then show that no choice of the four matrices can recover more of the target's squared norm.
\begin{proposition}
Work over the reals and let $d\ge2$. Let $Y_{ijkl}=\delta_{ik}\delta_{jl}$, and put $X=P+Q$ with
\[
 P_{ijkl}=U_{ij}V_{kl},\qquad Q_{ijkl}=R_{il}S_{jk}.
\]
For $X\ne0$,
\[
 \frac{|\langle X,Y\rangle|^2}{\|X\|_F^2\|Y\|_F^2}\le \frac4{d^2},
\]
and equality is attainable.
\end{proposition}

\begin{proof}
Throughout the proof $\|\cdot\|$ denotes the Frobenius norm for matrices and four-index tables and the Euclidean norm for vectors.

\emph{Four matches from two labels.} Set $U=V$ with upper-left block $\left(\begin{smallmatrix}0&1\\-1&0\end{smallmatrix}\right)$, and $R=S$ with upper-left block $I_2$. Set all other entries to zero. When all indices belong to $\{1,2\}$, expansion of a two-by-two determinant gives
\[
 U_{ij}U_{kl}=\delta_{ik}\delta_{jl}-\delta_{il}\delta_{jk}.
\]
Adding the second branch cancels the last term. Thus $X$ is exactly $Y$ restricted to $\{1,2\}^4$ and extended by zero. We have $\langle X,Y\rangle=\|X\|^2=4$ and $\|Y\|^2=d^2$, as required.

\emph{Removing the freedom in the second branch.} Bounding $P$ and $Q$ separately could be wasteful because their entries can cancel. Instead, fix $R$ and vary $S$. The possible second branches fill a linear subspace. Split $X$ into its projection onto this subspace and the part perpendicular to it. Only the first branch contributes to the perpendicular part. We will bound the inner product of each part with $Y$ by its length times a constant, $1$ for the projection and $\sqrt3$ for the remaining part. Orthogonality will then combine the two constants into $\sqrt{1+3}=2$.

Absorb scale factors into $V,S$ so that $\|U\|=\|R\|=1$. For a zero branch take its second factor to be zero and its first factor to have unit norm. Let $\Pi$ project orthogonally onto the subspace of arrays $R_{il}H_{jk}$ with arbitrary $H$. For each fixed $j,k$ this is just projection of a matrix onto the unit vector $R$ in the $(i,l)$ coordinates. Thus
\[
 \begin{aligned}
 (\Pi Z)_{ijkl}&=R_{il}\sum_{a,b}R_{ab}Z_{ajkb},\\
 (\Pi Y)_{ijkl}&=R_{il}R_{kj},\qquad \|\Pi Y\|=1 .
 \end{aligned}
\]
The same summation gives $(\Pi P)_{ijkl}=R_{il}(WV^\top)_{jk}$ with $W=U^\top R$. To compute $\langle Y,P\rangle$, set $k=i$ and $l=j$ and sum the resulting products $U_{ij}V_{ij}$. For $\langle Y,\Pi P\rangle$ the analogous sum is $\sum_{i,j}R_{ij}(WV^\top)_{ji}=\langle RW,V\rangle$. Subtracting gives the first identity below. The second follows by Pythagoras,
\begin{align}
 \langle Y,(I-\Pi)P\rangle
 &=\langle U,V\rangle-\langle RW,V\rangle \notag\\
 &=\langle U-RW,V\rangle, \label{eq:p1}\\
 \|(I-\Pi)P\|^2&=\|V\|^2-\|WV^\top\|^2. \label{eq:p2}
\end{align}
Choose orthonormal bases of right and left singular vectors $e_i,f_i$, respectively, so that $We_i=x_i f_i$, $W^\top f_i=x_i e_i$ and $x_i\ge0$. By Cauchy--Schwarz,
\[
 \begin{aligned}
 \sum_i x_i&=\sum_i\langle U f_i,R e_i\rangle\\
 &\le\left(\sum_i\|U f_i\|^2\sum_i\|R e_i\|^2\right)^{1/2}=1 .
 \end{aligned}
\]
To expand \eqref{eq:p2}, measure $WV^\top$ one row at a time in the $f_i$ basis. Row $i$ is $f_i^\top WV^\top=x_i(Ve_i)^\top$. Its squared length is $x_i^2\|Ve_i\|^2$. Subtracting the sum of these squared lengths from $\|V\|^2=\sum_i\|Ve_i\|^2$ gives
\[
 \|(I-\Pi)P\|^2=\sum_i(1-x_i^2)\|Ve_i\|^2 .
\]
When $x_i$ is close to $1$, even a large $Ve_i$ can contribute very little to this sum. To bound the ratio of \eqref{eq:p1} to the square root of \eqref{eq:p2}, we need to see why the numerator also becomes small in that direction. We will keep $U-RW$ together to preserve the cancellation.

\emph{One singular direction.} Since $(U-RW)e_i=Ue_i-x_iRf_i$, it suffices to control the length of this difference. Suppressing the index $i$, we claim
\begin{equation}
 \|Ue-xRf\|^2\le(1-x^2)\big(\|Ue\|^2+2x\big).\label{eq:dir}
\end{equation}
For $x=0$ there is equality. For $x>0$, expand the square and divide by $2x$. The desired inequality is equivalent to
\[
 D:=\tfrac x2\big(\|Ue\|^2+\|Rf\|^2\big)-\langle Ue,Rf\rangle
 \ \le\ 1-x^2 .
\]
The singular vector equations tell us that $\langle Uf,Re\rangle=x$. The expression for $D$ involves $Ue$ and $Rf$, with $e$ and $f$ interchanged. To relate the two pairs, resolve each singular vector into its component along the other and a perpendicular part. Let $c=\langle e,f\rangle$ and $s=\sqrt{1-c^2}$. Write $e=cf+sg$ and $f=ce+sh$ for unit vectors $g\perp f$ and $h\perp e$. If $s=0$, choose any unit vectors with the indicated orthogonality. Set
\[
 \begin{gathered}
 a=Uf,\quad b=Re,\quad u=Ug,\quad v=Rh,\\
 B=(\|a\|^2+\|b\|^2)/2.
 \end{gathered}
\]
The singular vector equations give $\langle a,b\rangle=x$ and $\langle u,b\rangle=\langle a,v\rangle=0$. Cauchy--Schwarz and the unit Frobenius norms give $x\le B\le1$. Since $f,g$ and $e,h$ are orthonormal pairs, $\|u\|^2+\|v\|^2\le2(1-B)$. Thus $\|a-b\|^2=2(B-x)$ and $\|u-v\|^2\le4(1-B)$. Together these estimates bound the cross term,
\[
 \begin{aligned}
 |\langle a,u\rangle+\langle b,v\rangle|
 &=|\langle a-b,u-v\rangle|\\
 &\le 2\sqrt{2(B-x)(1-B)} .
 \end{aligned}
\]
Substitute $Ue=ca+su$ and $Rf=cb+sv$ into $D$, then use $-\langle u,v\rangle\le(\|u\|^2+\|v\|^2)/2$. This gives
\[
 \begin{aligned}
 D&\le -c^2x(1-B)+s^2(1+x)(1-B)\\
  &\hspace{1.5em}+2|cs|x\sqrt{2(B-x)(1-B)} .
 \end{aligned}
\]
Since $0\le x\le1$, we have $2x^2\le x(1+x)$. Applying $2pq\le p^2+q^2$ to the last term now yields
\[
 \begin{aligned}
 2|cs|x\sqrt{2(B-x)(1-B)}
 \le c^2x(1-B)+s^2(1+x)(B-x).
 \end{aligned}
\]
The first term on the right cancels the negative term in the bound for $D$. The remaining terms give $D\le s^2(1-x^2)\le1-x^2$, proving \eqref{eq:dir}.

\emph{Summing the directions.} Expand the right side of \eqref{eq:p1} as $\sum_i\langle Ue_i-x_iRf_i,Ve_i\rangle$. The factor $1-x_i^2$ from \eqref{eq:dir} now supplies exactly the weights in the squared norm of $(I-\Pi)P$. By Cauchy--Schwarz,
\[
 \begin{aligned}
 |\langle U-RW,V\rangle|^2
 &\le \left(\sum_i\|Ue_i\|^2+2\sum_i x_i\right)
       \sum_i(1-x_i^2)\|Ve_i\|^2\\
 &\le 3\|(I-\Pi)P\|^2 .
 \end{aligned}
\]
The constant $3$ comes from $\|U\|^2=1$ and $\sum_i x_i\le1$. Since the second branch lies in the range of $\Pi$, we have $(I-\Pi)X=(I-\Pi)P$. The projection of $Y$ has norm one. Applying Cauchy--Schwarz first to the projected part and then to the two component lengths gives
\[
 |\langle Y,X\rangle|
 \le\|\Pi X\|+\sqrt3\|(I-\Pi)X\|
 \le 2\|X\|.
\]
Square and divide by $\|X\|^2d^2$ to prove the claim.
\end{proof}

This gives the exact Frobenius optimum against which we compared the geometric bound in Section~\ref{sec:bound}. Fixing a single matrix $R$ allowed us to project away the entire second branch. Additional independent branches can enlarge that subspace. A nonlinear readout changes the class of scores, and different input weights change the inner product that defines the projection.

\Needspace{7\baselineskip}
\section{Sources, derivations and formal statements}\label{app:status}

The construction on the arc in Theorem~\ref{thm:routes} and the determinant proof in Proposition~\ref{prop:fixedgrid} are independent of arithmetic comparison. Our lower bound in the rest of the quarter disk uses it. Table~\ref{tab:provenance} identifies the sources. Tables~\ref{tab:widthproof} and~\ref{tab:proofinputs} trace the individual steps.

\begin{comparison}{How the arguments use earlier results}{provenance}
\small\setlength{\tabcolsep}{4pt}
\begin{tabularx}{\linewidth}{@{}L{.19\linewidth}Y Y@{}}\toprule
Question & Results used & What we derive or explain here\\ \midrule
Sharing a label & Euclidean prices~\cite{A01} and estimates for modular error and correlation~\cite{A02} & A matrix proof, finite bounds and the cost of conditioning on success in a quantum experiment.\\[3pt]
Heights and periods & Arithmetic comparison and its applications~\cite{A02,A03,A04,A05,A06,A07} & Worked examples of the steps linking the cited theorems to the arithmetic conclusions.\\[3pt]
Matching labels & Singular values, projection and tensor correlation~\cite{EY,A02} & The three-branch optimum in \S\ref{sec:single-edge}, the weighted tail and the two-branch optimum in Appendix~\ref{app:optimal}.\\[3pt]
Retrieval with modular scores & Exact crossings~\cite{A01} and the two-error inequality~\cite{A02} & Separate width budgets, the cost of precision, the effect of a basis change and the extension to nonuniform queries.\\[3pt]
Attention at two positions & Logic of the real exponential field~\cite{MW96,D02} and the Schanuel inequality stated in~\cite{A05} & Unconditional reductions for reachability and a conditional rank calculation for finite Hankel matrices.\\[3pt]
Statistical prediction & Geometry of observations~\cite{A06}, log loss and stochastic isometries & The largest prediction gain, the value of recording a crossing and the effect of choosing a table before or after a test.\\
\bottomrule
\end{tabularx}
\end{comparison}

\subsection{What a formal check establishes}

We cite the preprint editions listed in the references. The repository~\cite{repo} describes results at several stages of verification. We distinguish a formal check of a theorem from peer review of a manuscript. A Lean \emph{challenge} states the hypotheses and conclusion. The comparator matches a proof to that statement. Kernel replay checks the derivation under the declared axioms.

For example, the network argument in Section~\ref{sec:ai} has three steps. Schanuel's inequality concerns algebraic independence. Macintyre and Wilkie use its real case to prove decidability. We express the network's operations in the real exponential field. A check of the inequality covers the first step. Table~\ref{tab:scope} gives further examples.

\noindent In Section~\ref{sec:geo} the price compares two tensors under exact conversion. Section~\ref{sec:two} needs an inequality for \emph{every} split of their difference into a small remainder and a multiple of the modulus. The second statement involves both bit counts.

\clearpage
\begin{table}[!ht]
\caption{Formal statements in Lean and the conclusions they support.}\label{tab:scope}
\centering\footnotesize
\setlength{\tabcolsep}{3pt}
\begin{tabularx}{\linewidth}{@{}L{.18\linewidth}YY@{}}
\toprule
Family & Examples of formal statements & How to read the statement\\ \midrule
Geometry~\cite{L379} & Finite-dimensional Euclidean prices, the mean-width formula under the specified hypotheses, the square matrix exponent and a fixed-petal sunflower bound. & An extension to infinite-dimensional Hilbert spaces needs another argument. Fixing the number of petals allows the constant to depend on it.\\[4pt]
Transcendence~\cite{L382} & Complex Schanuel and the $p$-adic statement on the convergence disk, with several independence and approximation results. & The general tensor inequalities, comparison of Hodge filtrations, monodromy theorem, Mumford--Tate conjecture and decidability of the real exponential field fall outside this set of statements.\\[4pt]
Diophantine geometry~\cite{L383} & Classical and effective $abc$, attainment of the best constant below an explicit cutoff, and results on exceptional sets. & An effective cutoff allows a finite search. Its size governs feasibility. The higher-dimensional results specify boundaries and exceptional loci.\\[4pt]
Zeta functions~\cite{L384} & Zeros of Dedekind zeta functions in the open critical strip for all number fields, including the classical case, and results for Dirichlet characters. & Locating zeros and poles of Artin $L$-functions in the strip does not establish general holomorphy.\\
\bottomrule
\end{tabularx}
\end{table}

\subsection{Independent verification}

All four reports use commit \href{https://github.com/openai/math/commit/0a7d702ba75db81ba09de7600adeefcd637588c1}{\texttt{0a7d702ba75d}} of \texttt{openai/math}. The results below refer to the dated reports in the references. Checking an individual theorem and replaying every declaration on which it depends are separate tests.

\emph{Which forms of $abc$ passed?}
Sutherland~\cite{R01} completed all four checks. The classical, effective and sharp higher $abc$ challenges passed every test. For the four-term exception, two Comparator runs rejected different proofs of auxiliary propositions. The propositions themselves agreed, so proof irrelevance identifies the two proofs.

\emph{Which checks were still running?}
All nine Schanuel challenges passed their individual tests~\cite{R02}. The full replay with \texttt{lean4lean} had finished successfully. The one with \texttt{leanchecker} was still running. In the report on periods~\cite{SuthPeriods}, all eight challenges passed their individual tests and both full replays were still running.

\emph{What does this tell us about $\pi$?}
The periods report covers \href{https://github.com/openai/math/blob/main/lean/ComparatorChallenges/PiPolynomialApproximation.lean}{\textit{PiPolynomialApproximation}}~\cite{PiEstimate}. Its degree-one case is the input to Section~\ref{sec:irrational}. OpenAI lists the direct claim $\mu(\pi)=2$ from~\cite{PiExponent} separately under \href{https://github.com/openai/math/blob/main/lean/docs/017.md}{\textit{PiExponent}}. The periods report checks the polynomial estimate.

\emph{Which zeta functions?}
Hooley's argument in Section~\ref{sec:erh} needs Dedekind zeta functions for a family of fields. The classical hypothesis covers only $\mathbb Q$. Rubinstein~\cite{R03} completed kernel replay and both Comparator checks successfully.

\emph{Which comparisons are covered?}
The scope of~\cite{L379} includes finite-dimensional Euclidean prices. The Comparator statements in~\cite{L382} exclude the general tensor bounds. We use the proofs of Theorems~5.8 and~8.1 of~\cite{A02} for Lemma~\ref{lem:fullprice}. The checks in Table~\ref{tab:scope} do not establish those intermediate results.

\clearpage
\subsection{How the two width bounds depend on earlier results}\label{app:retrievalproof}

Suppose each score has as many fractional bits as integer bits. Then $b=q$ and $\beta=1/2$. Even for a relative error tending to zero, the right side of~\eqref{eq:finite} contains a term proportional to $\log_2 D_Y=4n$. That term grows just as fast as the price difference we want to exploit. Where did it come from?

The finer estimate in~\cite[Theorem~8.1]{A02} bounds the extra price of each correction by the extra cost of bringing all four indices to one point. In the rectangle of Theorem~\ref{thm:routes}, bringing them to the center costs $4n$, exactly the price of the target. Both extra costs vanish. The right side of~\eqref{eq:zerogather} is then bounded independently of $n$. Inside the circle with $b=q$, the optimal relative error has limit inferior at least $(\sqrt{2}-1)/3$. Taking tensor powers raises this guarantee to one even for a fixed register.

Table~\ref{tab:widthproof} traces the dependence on this cancellation. Proposition~\ref{prop:codes} needs it for the lower bound in one encoding. In the other, integer coefficients give an exact fit.

\begin{comparison}{Which steps in the width argument require arithmetic comparison?}{widthproof}
\footnotesize\setlength{\tabcolsep}{3.4pt}
\begin{tabularx}{\linewidth}{@{}L{.195\linewidth}L{.34\linewidth}Y@{}}
\toprule
Result & Input to the proof & What follows here\\ \midrule
Appendix~\ref{app:optimal}\newline p.~\pageref{app:optimal}
& Orthogonal projection and singular vectors over the reals.
& For $d\ge2$, one product in each pairing gives an optimal squared cosine of $4/d^2$.\\[4pt]
Prop.~\ref{prop:asymmetric}\newline p.~\pageref{prop:asymmetric}
& Sum rule~\eqref{eq:branches}, correlation~\eqref{eq:correl} from~\cite[Theorems 5.8 and 8.3]{A02} and the two errors in~\cite[Theorem 1.1]{A02}.
& One rectangle bounds real correlation and gives a modular error bound for $b/q\to0$.\\[4pt]
Prop.~\ref{prop:weighted}\newline p.~\pageref{prop:weighted}
& A product input law and one projection at each site.
& The discarded probability mass gives~\eqref{eq:weightedtail}. Paths attain the bound by storing the most frequent matches.\\[4pt]
Prop.~\ref{prop:fixedgrid}\newline p.~\pageref{prop:fixedgrid}
& Our projection estimate in \S\ref{sec:rank-digits} sharpens the determinant argument in~\cite[Theorem 2.1]{A02}.
& If $mv=o(d^2)$ and $b/q$ stays bounded, the best error tends to one even at fixed modulus.\\[4pt]
Prop.~\ref{prop:allcuts}\newline p.~\pageref{prop:allcuts}
& A nonzero minor for each test and a product of finitely many nonzero polynomials.
& At widths $d,d$ one integer assignment meets every coordinate rank lower bound over the reals. The proof needs no price bound.\\[4pt]
Thm.~\ref{thm:routes}\newline p.~\pageref{thm:routes}\newline Price gap
& Internal wires as in~\cite[Corollary~6.2]{A01}, the planar prices and~\eqref{eq:branches}.
& Choosing the aspect ratio gives both routes the same deficit in~\eqref{eq:star} when $\rho^2+\sigma^2<4$.\\[4pt]
Lemma~\ref{lem:fullprice}\newline p.~\pageref{lem:fullprice}
& The modular plane of~\cite[Theorem~5.8]{A02} and the estimate before simplification in~\cite[Theorem~8.1]{A02}.
& The cancellation at the center gives the positive bound~\eqref{eq:floor} when $b/q$ is bounded. The modulus may stay fixed.\\[4pt]
Lemma~\ref{lem:fixedpower}\newline p.~\pageref{lem:fixedpower}
& We apply~\eqref{eq:zerogather} to a difference of tensor powers using the sum rule~\eqref{eq:branches}.
& The modulus stays fixed while the error is raised to the $k$th power. The alternative proof by averaging in~\eqref{eq:amplify} uses $q\to\infty$.\\[4pt]
Cor.~\ref{cor:precision}\newline p.~\pageref{cor:precision}
& Equation~\eqref{eq:powerentropy} with $k=n^2$ and the entropy of two successive choices.
& The limit persists for $1+b/q=d^{\gamma+o(1)}$ if $\gamma<g/\Delta$.\\[4pt]
Exact recovery\newline Thm.~\ref{thm:routes}, p.~\pageref{thm:routes}
& Integral crossing construction~\cite[Theorem~4.1]{A01}.
& Restriction of the two alphabets gives exact recovery on the arc. At its endpoints one bank can list all matches.\\[4pt]
Prop.~\ref{prop:codes}\newline p.~\pageref{prop:codes}
& For $W$, the limit in Theorem~\ref{thm:routes}. For $T$, the expansion~\eqref{eq:walshlift}.
& Each slice of $W$ inherits the lower bound. For $T$, terms of degree $|S|\ge q$ in the bit products vanish modulo $2^q$, giving an exact fit.\\[4pt]
Prop.~\ref{prop:mask}\newline p.~\pageref{prop:mask}
& Independent masks on the two fields give~\eqref{eq:mask} directly.
& Theorem~\ref{thm:routes} supplies the limit for uniform queries. This transfers to mixtures of product laws if each component has marginal masses bounded by $C/d$ and $D/d$ with common constants.\\
\bottomrule
\end{tabularx}
\end{comparison}

\clearpage
\subsection{Which conclusions need an extra hypothesis?}\label{app:otherproofs}

Can we describe a network with exponential gates by equations in the real exponential field? An explicit translation suffices. Can an algorithm always decide whether those equations have a solution? The decision theorem used here assumes an inequality about exponentials. Table~\ref{tab:proofinputs} separates these steps and makes the same distinction for statistical distances and heat flow.

\begin{comparison}{Inputs to the arguments about verification, prediction and smoothing}{proofinputs}
\footnotesize\setlength{\tabcolsep}{3.4pt}
\begin{tabularx}{\linewidth}{@{}L{.195\linewidth}L{.34\linewidth}Y@{}}
\toprule
Result & Direct argument & Where an additional result enters\\ \midrule
Prop.~\ref{prop:headbank}\newline p.~\pageref{prop:headbank}
& Gate equations give polynomial-time reductions in both directions for the stated variable-value heads.
& Decidability follows from~\cite{MW96,D02} if the real case of Schanuel's inequality holds. The reductions stand on their own.\\[4pt]
Prop.~\ref{prop:gates}\newline p.~\pageref{prop:gates}
& Minors and a determinant representation of polynomials give the equivalence in~\eqref{eq:genericrank} for arbitrary tuples.
& The real Schanuel inequality in Section~\ref{sec:periods} would imply independence for the gate sequence and hence full rank for the finite Hankel matrices.\\[4pt]
Prop.~\ref{prop:records}\newline p.~\pageref{prop:records}
& The entropy chain rule bounds the gain from changing records. Predicting the new record itself attains the bound.
& The distance interpretation in~\eqref{eq:decision} uses~\cite[Lemma~D.2]{A06} for a record and its refinement by the joint record.\\[4pt]
Cor.~\ref{cor:smith}\newline p.~\pageref{cor:smith}
& Smith normal form~\cite{Smith} counts the additional bits in the image at each precision.
& Proposition~\ref{prop:records} identifies these entropy increments with squared distances after normalization.\\[4pt]
Prop.~\ref{prop:bridge}\newline p.~\pageref{prop:bridge}
& Reflection of a walk and Stirling's formula yield the limiting conditional entropy in~\eqref{eq:bridge}.
& Proposition~\ref{prop:records} gives the distance for each finite walk. Brownian reflection~\cite{Chapon} interprets the limiting crossing probability.\\[4pt]
Prop.~\ref{prop:probes}\newline p.~\pageref{prop:probes}
& For $s\ge N$, apply the Gaussian singular value bound~\cite[Corollary~5.35]{ProbeV} to each row.
& For $s<N$, density modulo the integer lattice~\cite[Theorem~2.2]{ProbeK} allows arbitrarily small test loss when representatives are unbounded.\\[4pt]
Circle means\newline \eqref{eq:pde-mean}, p.~\pageref{eq:pde-mean}
& Tensor powers and roots of unity control a polynomial family on a disk.
& The local price and the mean inequality come from~\cite[Theorem~A.1 and Section~A9]{A06}. We work out the one-variable argument.\\[4pt]
Prop.~\ref{prop:pde-prediction}\newline p.~\pageref{prop:pde-prediction}
& Differentiating a logarithm of a sum of exponentials gives the variance in~\eqref{eq:pde-var}. Taking the expected log ratio gives~\eqref{eq:pde-kl}.
& The direct sum rule~\cite[Theorem~A.1(2)]{A06} identifies that logarithm, up to scale, with a local price for this family.\\[4pt]
Heat flow\newline \eqref{eq:pde-trade}, p.~\pageref{eq:pde-trade}
& Integrating the energy inequality~\eqref{eq:pde-evi} bounds how far a field moves during smoothing.
& The geometric evolution and disk approximation use~\cite[Proposition~C.22 and Theorem~C.25]{A06}. The application to periods uses the comparison field in Section~F14 there.\\
\bottomrule
\end{tabularx}
\end{comparison}

\medskip
\noindent Consider the calculation on page~\pageref{guide:paths}. The value $\log(5/4)$ follows from the two probabilities alone. Differentiating a logarithm of a sum of exponentials gives the corresponding gap above the tangent. The direct sum rule then identifies that function with the local price of a weighted bit. The heat flow argument asks a further question. Can we keep two types apart while smoothing a field that varies over a whole surface? The displacement bound in~\eqref{eq:pde-trade} explains why separation on the required scale survives.
\clearpage

\end{appendix}

\bibliographystyle{atg-ims-number}
\bibliography{references}
\end{document}